%% file: main.tex
\documentclass[11pt,letterpaper,onecolumn]{article}
\usepackage[linenumbers=false,tocappendix=true,tocsubsubsections=false,tocreferences=true]{fullversion}
\usepackage{needspace}
\input{macros}
\AtBeginEnvironment{thebibliography}{\small}

\title{4-VASS Reachability and Beyond}
\author{Qizhe Yang}
\email{qzyang@shnu.edu.cn}
\AddToHook{cmd/fv@authorname/after}{\par\vspace{.35em}{\small\itshape joint with ChatGPT\par}}

\newcommand{\OpenVASS}{\href{https://github.com/OpenVASS/Reachability-in-Fixed-Dimensions}{\small\mbox{OpenVASS/\noprotrusion}\allowbreak{}Reachability-in-Fixed-Dimensions}}

\newcommand{\FiveVASSManuscript}{\href{https://github.com/OpenVASS/Reachability-Upper-bound-for-5-vass}{\small\mbox{OpenVASS/\noprotrusion}\allowbreak{}Reachability-Upper-bound-for-\mbox{5-vass}}}

\begin{document}
\addtocontents{toc}{\protect\linespread{1.05}\protect\selectfont}
\makefrontmatter{\input{contents/0-Abstract}}

\input{contents/1-Introduction}
\input{contents/2-Preliminaries}
\input{contents/3-Overview}
\input{contents/4-Geometry}
\input{contents/5-Restoration}
\input{contents/6-Flows}
\input{contents/7-Preparation}
\input{contents/8-Synchronization}
\input{contents/9-Scheduling}
\input{contents/Timeline-and-AI-Usage}

\bibliography{references}
\addtocontents{toc}{\protect\needspace{4\baselineskip}}
\appendix
\crefalias{section}{appendix}
\crefalias{subsection}{appendix}
\crefalias{subsubsection}{appendix}
\input{appendices/A-Preliminaries}
\input{appendices/B-Geometry}
\input{appendices/C-Restoration}
\input{appendices/D-Flows}
\input{appendices/E-Preparation}
\input{appendices/F-Synchronization}
\input{appendices/G-Scheduling}
\end{document}

%% file: macros.tex
\usepackage{xspace}

\newcommand{\OpName}[1]{\mathop{\operatorname{\textup{#1}}}\nolimits}
\newcommand{\OpNameSC}[1]{\mathop{\operatorname{\textup{\textsc{#1}}}}\nolimits}

\renewcommand{\Vec}[1]{\bm{#1}}

\newcommand{\ndsize}[1]{\operatorname{nd}(#1)}

\newcommand{\Supp}{\OpName{supp}}
\newcommand{\CycleSpace}{\OpNameSC{cyc}}

\newcommand{\Span}{\OpName{span}}
\newcommand{\Drop}{\OpNameSC{drop}}
\newcommand{\Cone}{\OpName{cone}}
\newcommand{\SeqCone}{\OpName{SeqCone}}

\newcommand{\Rank}{\operatorname{rank}\nolimits}

\newcommand{\PolyF}[1]{\operatorname{poly}\left(#1\right)}

\newcommand{\Size}{\OpNameSC{size}}
\newcommand{\LocSize}{\OpNameSC{LocSize}}

\newcommand{\PSPACE}{\ensuremath{\mathsf{PSPACE}}\xspace}

\newcommand{\NP}{\ensuremath{\mathsf{NP}}\xspace}

\newcommand{\EXPSPACE}{\ensuremath{\mathsf{EXPSPACE}}\xspace}

\newcommand{\TOWER}{\ensuremath{\mathsf{TOWER}}\xspace}

\newcommand{\ACKERMANN}{\ensuremath{\mathsf{ACKERMANN}}\xspace}

\newcommand{\RotToEq}{\mathbin{\underline{\curvearrowright}}}
\newcommand{\NotRotToEq}{\mathbin{\not\kern -0.3em \RotToEq}}
\newcommand{\Inner}[1]{\langle {#1} \rangle}

\newcommand{\NN}{\ensuremath{\mathbb{N}}}
\newcommand{\ZZ}{\ensuremath{\mathbb{Z}}}
\newcommand{\RR}{\ensuremath{\mathbb{R}}}
\newcommand{\QQ}{\ensuremath{\mathbb{Q}}}
\newcommand{\Eff}{\ensuremath{\OpNameSC{eff}}}

\usepackage[utf8]{inputenc}
\usepackage{CJKutf8}
\usepackage{xcolor}
\usepackage[most]{tcolorbox}

\newtcolorbox{basicstodo}[2][orange]{%
    enhanced,
    arc=1pt,                    
    boxrule=0.5pt,              
    colback=#1!5!white,        
    colframe=#1!50!white,       
    fontupper=\small,
    before upper={\small\textmd{#2}\textbf{: }},
    width=\linewidth,           
    left=2pt, right=2pt,        
    top=1pt, bottom=1pt,        
    breakable                   
}

\definecolor{col1}{HTML}{0056b3} 
\definecolor{col2}{HTML}{1b5e20} 
\definecolor{col3}{HTML}{b71c1c} 
\definecolor{col4}{HTML}{4a148c} 
\definecolor{col5}{HTML}{e65100} 
\definecolor{col6}{HTML}{006064} 
\definecolor{col7}{HTML}{880e4f} 
\definecolor{col8}{HTML}{756000} 

\ExplSyntaxOn
\NewDocumentEnvironment{human}{O{pass}}
  {
    \str_case:nnF {#1}
      {
        {new}{\fontfamily{ccr}\selectfont\color{col1}}
        {mod}{\fontfamily{ccr}\selectfont\color{red!60!black}}
        {pass}{}
      }
      {\PackageError{human}{Unknown~status~'#1'}{Use~new,~mod,~or~pass.}}
  }
  {}
\ExplSyntaxOff

\newcommand{\reach}{\xrightarrow{*}}

\usepackage{tikz}
\usetikzlibrary{arrows.meta,shapes.geometric}

\newcommand{\sbound}{\mathsf S}
\newcommand{\hbound}{\mathsf H}

\newcommand{\budgetcap}{K_{\mathrm{cap}}}

%% file: contents/0-Abstract.tex
The reachability problem for vector addition systems with states (VASS)
asks whether a run connects two given configurations. For binary-encoded
\(4\)-VASS, some reachable pairs of configurations can be connected only
by runs of doubly exponential length. We prove a matching upper bound:
every positive instance has a witnessing run of length at most doubly
exponential in the input size. Consequently, reachability for
\(4\)-VASS is in \EXPSPACE.

New separation results for fixed dimension VASS reachability problems have emerged very recently. For every fixed even
dimension \(d \ge 6\), the \OpenVASS{} project provides a Lean~4 proof
that reachability for \(d\)-VASS is \(\mathsf{F}_{d/2}\)-complete,
giving a machine-checked complexity classification across an infinite
family of fixed dimensions. In dimension five, the
\FiveVASSManuscript{} project reports a \mbox{\(5\)-\EXPSPACE} upper bound for
reachability.

%% file: contents/1-Introduction.tex
\section{Introduction}\label{sec:introduction}
A vector addition system with states (VASS) is a finite automaton
with nonnegative integer counters. Each transition adds an integer
vector, provided all counters remain nonnegative. A configuration
$p(\Vec{x})$ consists of a state $p$ and a counter vector $\Vec{x}$.
Given a VASS and two configurations $p(\Vec{s})$ and $q(\Vec{t})$,
the \emph{reachability problem} asks whether $p(\Vec{s})\reach q(\Vec{t})$.
We write $d$-VASS for a system with $d$ counters and assume binary
encoding of updates and endpoints.

Karp and Miller introduced vector addition systems (VAS) to
study parallel programs~\cite{KM69}. Hopcroft and Pansiot added
finite control~\cite{HP79}, giving the VASS model, equivalent in
expressive power to Petri nets~\cite{CLLLM20}. In 1976 Lipton proved
\EXPSPACE-hardness~\cite{Lip76} while decidability was still open.
Mayr proved decidability in 1981~\cite{May81}. The simplification
by Kosaraju~\cite{Kos82} and the refinement by Lambert~\cite{Lam92}
led to the Kosaraju--Lambert--Mayr (KLM) algorithm. In 2019
Leroux and Schmitz proved an Ackermannian upper bound~\cite{LS19}
and Czerwi{\'n}ski et al.\ proved \TOWER-hardness~\cite{CLLLM19}.
In 2021 Czerwi{\'n}ski and Orlikowski~\cite{CO21} and, independently,
Leroux~\cite{Ler21} established the matching Ackermannian lower bound.

\paragraph{Reachability in fixed dimension.}
The \ACKERMANN-completeness result allows the dimension to grow
with the input. What happens when the dimension is fixed?
For $d\ge3$, Fu, Yang and Zheng~\cite[Theorem~6.5]{FYZ} improved
the $\mathsf{F}_{d+4}$ upper bound of Leroux and Schmitz~\cite{LS19}
to $\mathsf{F}_d$. Here $\mathsf{F}_d$ is the $d$th class in the
fast-growing complexity hierarchy, with $\mathsf{F}_3=\TOWER$~\cite{Sch16}.

Reachability is \NP-complete for $1$-VASS~\cite{HKOW09} and
\PSPACE-complete for $2$-VASS~\cite{B}. In dimension two a finite family of linear path schemes describes
the entire reachability relation~\cite[Theorem~3.1]{B}. Each scheme
specifies a path with repeatable cycles. Such a description yields
semilinear reachable sets. Hopcroft and Pansiot exhibited a
$3$-VASS with a nonsemilinear reachable set~\cite{HP79}.
For the decision problem it suffices to ask how long a run is
needed to connect a given reachable pair.

For $3$-VASS, Yang and Fu obtained a \TOWER{} upper bound~\cite{YF23}.
Czerwi{\'n}ski et al.~\cite[Lemma~2]{CJLO} proved that triply
exponential length suffices, giving the first elementary upper
bound, \mbox{$2$-\EXPSPACE}. Chen et al.~\cite[Proposition~1.2]{CF26}
reduced the length bound to doubly exponential and the space bound
to \EXPSPACE. Chen et al.~\cite[Theorems~1.1 and~1.2]{LEP}
subsequently proved a singly exponential length bound and
established \PSPACE-completeness.

Their \emph{linear endpoint property} allows a linear set at each
end of a sequential $3$-VASS. A linear set consists of a base vector
plus all nonnegative integer combinations of finitely many periods.
Let $\Vec{a}$ and $\Vec{b}$ be the two bases. If a run connects the sets,
some such run has endpoint norms summing to at most
\mbox{$C(1+\|\Vec{a}\|+\|\Vec{b}\|)$}. The coefficient $C$ depends
only on the VASS and the period sets~\cite[Theorem~1.2]{LEP}.

\paragraph{Main contribution.}
The fourth counter changes the answer to the length question.
Czerwi{\'n}ski et al.~\cite[Theorem~11]{CLLLM20} constructed
binary $4$-VASS of size $O(k^3)$ in which every successful
run has length at least $2^{2^{\Omega(k)}}$. Their halt instruction tests
one counter for zero. For a point target, add a zero-update edge
from the halt location to a fresh state with decrement loops on
the other three counters. The zero vector is then reachable
exactly when the original program can halt.
We show that doubly exponential length always suffices.
Write $|\mathcal I|$ for the length of the binary encoding of an
instance $\mathcal I$.

\Needspace{5\baselineskip}
\begin{restatable}[Main theorem]{theorem}{mainUpperBound}\label{thm:mainX}
There is an absolute integer $c\ge1$ such that every reachable
$4$-VASS instance $\mathcal I$ has a witnessing run of length
at most $2^{2^{(|\mathcal I|+2)^c}}$. Consequently, binary
$4$-VASS reachability belongs to \EXPSPACE.
\end{restatable}

This improves the general $\mathsf{F}_4$ upper bound to \EXPSPACE.
The number of exponentials in the length bound is optimal.
The exact complexity of the decision problem remains open.
Adding two unused counters to a $2$-VASS gives \PSPACE-hardness.
The length lower bound alone does not imply \EXPSPACE-hardness,
since an algorithm need not follow the run step by step.
For $4$-VAS, the special case with one state, Chen, Fu and Zheng
proved a \PSPACE{} upper bound~\cite{CFZ26}.

\paragraph{Matching the endpoints.}
Consider the following $4$-VASS. For which $m,n\in\NN$ can a run
start at $p$ with counter vector $(0,0,m,0)^\top$ and end at $q$
with counter vector $(0,0,0,n)^\top$?
\[
\begin{tikzpicture}[>=Latex,semithick,
  state/.style={circle,draw,minimum size=7.5mm,inner sep=1pt}]
  \node[state] (p) at (0,0) {$p$};
  \node[state] (q) at (3.5,0) {$q$};
  \draw[->] (p) -- node[above=1pt] {$(0,0,0,0)^\top$} (q);
  \draw[->] (p.158) .. controls +(-1.25,0.05) and +(-0.05,1.15)
    .. node[left=6pt] {$(2,1,-1,0)^\top$} (p.100);
  \draw[->] (p.260) .. controls +(-0.05,-1.15) and +(-1.25,-0.05)
    .. node[left=6pt] {$(1,2,-1,0)^\top$} (p.202);
  \draw[->] (q.33) .. controls +(1.35,0.7) and +(1.35,-0.7)
    .. node[right=4pt] {$(-1,-1,0,1)^\top$} (q.-33);
\end{tikzpicture}
\]
Let $a$ and $b$ be the numbers of occurrences of the upper and
lower loops at $p$. The third counter must be empty on leaving $p$,
and the loop at $q$ must occur exactly $n$ times. Matching the first
two counters at the bridge gives
\[
 a+b=m,\qquad 2a+b=n,\qquad a+2b=n .
\]
Hence $a=b$, and the reachable pairs are precisely
$(m,n)=(2r,3r)$ for $r\in\NN$. Indeed, take each loop at $p$
$r$ times and the loop at $q$ $3r$ times.
When $m=n=1$, either coordinate can be matched separately.
Matching the first requires the lower loop, while matching the
second requires the upper loop. Both sides of the bridge must
agree on a \emph{single} counter vector.

In this example each component uses only three counters.
Applying a $3$-VASS algorithm separately to the two components
would still leave the common vector to be chosen. There is a second
difficulty. Encoding a bounded counter in the control states can
produce doubly exponentially many strongly connected components
(SCCs). For instance, the exponent
in the $3$-VASS length bound of~\cite[Theorem~1.2]{LEP} depends
polynomially on the number of SCCs. Substituting the expanded
count into this estimate would allow triply exponential length.
We first retain the SCCs and bridges of a witnessing run.
On this sequential VASS, Theorem~\ref{thm:restoration} gives a short
run or a reachable instance with polynomially many segments of
dimension at most three. The three-dimensional segments together
have only polynomially many distinct cycle cones. Theorem~\ref{thm:assembly71} bounds the length of
a witnessing run of the sequential instance. Its proof uses the
repetition of cycle cones to bound all boundary vectors simultaneously.
The run then projects back to the original instance.

\Needspace{7\baselineskip}
\paragraph{Organization.}
Section~\ref{sec:preliminaries} introduces rigidity constraints
and the quantitative tools used throughout. Their proofs are in
Appendix~\ref{app:preliminaries}.
Section~\ref{sec:overview} proves Theorem~\ref{thm:mainX} from
Theorems~\ref{thm:restoration} and~\ref{thm:assembly71} and outlines
their proofs. Section~\ref{sec:geometry} develops the geometric tools
used in both proofs. Section~\ref{sec:restoration} proves
Theorem~\ref{thm:restoration}. Sections~\ref{sec:homogeneous}
and~\ref{sec:main-preparation} treat homogeneous systems and endpoint
preparation. Section~\ref{sec:synchronization} matches runs at
one-dimensional gates. Section~\ref{sec:scheduling} combines these
results to prove Theorem~\ref{thm:assembly71}.
The remaining appendices contain the technical proofs.

\Needspace{6\baselineskip}
\paragraph{Reachability in higher dimensions.}
For every fixed even dimension $d=2k\ge6$, \OpenVASS{}
establishes $\mathsf{F}_k$-completeness for binary $d$-VASS
reachability~\cite[Corollary~1.3]{OpenVASS26}. The Lean~4
formalization covers both the upper and the lower bound.
For fixed odd $d=2k+1\ge7$, reachability is
$\mathsf{F}_k$-hard and belongs to
$\mathsf{F}_{k+1}$~\cite[Section~10.6]{OpenVASS26}.

For binary $5$-VASS, \FiveVASSManuscript~\cite{FiveVASS26}
shows that a tower of six exponentials over a polynomial in the
input length suffices for a witnessing run. This yields a
\mbox{$5$-\EXPSPACE} upper bound.

\Needspace{5\baselineskip}
\paragraph{Comment 1.}
ChatGPT produced the whole proof for \OpenVASS{} and \FiveVASSManuscript. It 
also wrote the Lean code and ran the verification for  \OpenVASS{}. As for the $5$-VASS result, Qizhe Yang
believes that the five-dimensional bound is correct and take the full responsibility. He also believes that the result can be improved.

Yangluo Zheng, who leads the project on fixed dimensions, and Qizhe
Yang, who leads the five-dimensional project, believe that GitHub
is the best place to share these drafts while we work towards a
better understanding of how reachability depends on dimension.
We would like to invite researchers from the VASS community to join
forces to understand and verify these results, and hopefully write
a better paper together. For more information, please see the GitHub repository we have listed.

\Needspace{6\baselineskip}
\paragraph{Comment 2.}
On 7~December~2026, Wang and Tan submitted the first version
of their preprint~\cite{WT26} to arXiv, reporting
\PSPACE-completeness for $3$-VASS reachability. Their second version,
submitted on 14~December, added an \EXPSPACE{} upper bound for
$4$-VASS and an $\mathsf{F}_{d-2}$ upper bound for every fixed $d\ge5$.

I believe that the overall strategy of their paper is sound.
In my judgment, however, the proofs omit far too many essential
details to be considered complete. I think anyone who reads the
paper can tell who really wrote it. Careful readers may draw their own conclusions about who did the writing, but authorship is not usually something one leaves as an exercise for the reader. Given the uncertainty, I find it hard to justify asking researchers who have worked independently on the problem to cite the manuscript in its current form. This will therefore be my last citation of this version of the preprint.

The first complete version of this work, committed to Qizhe Yang's private
GitHub repository on 8~December~2026. This was six days before Wang and Tan submitted the
version of their preprint in which they first announced their four-dimensional result.

The work is joint with ChatGPT. But after spending considerable time working through the proof and
refining its exposition, I believe that the proof is now reasonably
easy to follow despite its length. The main technical difficulty
arises from the fact that a single three-dimensional segment can
contain doubly exponentially many SCCs. We must choose mutually
compatible counter vectors across all these SCCs while ensuring
that the total length of the resulting run remains at most doubly
exponential. Readers are welcome to contact me for the timestamps if you need or to discuss any part of the proof.

%% file: contents/2-Preliminaries.tex
\section{Preliminaries}\label{sec:preliminaries}
The proofs of the lemmas in this section are in Appendix~\ref{app:preliminaries}.

\paragraph*{Numbers and vectors.}
Write $\NN=\{0,1,\ldots\}$, $[d]=\{1,\ldots,d\}$ and $[0]=\varnothing$.
We write vectors as bold columns and use the inner product
$\Inner{\Vec{u},\Vec{x}}=\sum_i u_i x_i$.
For a set $S$ of vectors, $\Inner{\Vec{u},S}$ denotes the set
of these values on $S$, with inequalities understood pointwise.
Write $S^\perp$ for the vectors orthogonal to all of $S$,
and $\Vec{u}^\perp$ for $\{\Vec{u}\}^\perp$.
Write $x_i$ or $\Vec{x}(i)$ for coordinate $i$ of $\Vec{x}$, and
$\Vec{x}_j(i)$ for coordinate $i$ of the $j$th vector of a family.
The projection $\pi_I\Vec{x}=\Vec{x}_I$ lists the coordinates in
$I\subseteq[d]$ in increasing order. We compare vectors componentwise
and write $\Vec{x}\gg\Vec{0}$ if every entry is positive.
Write $\Vec{0},\Vec{1},\Vec{e}_i$ for the zero, all-ones and $i$th unit
vectors. A nonzero integer vector is \emph{primitive} if its entries
have greatest common divisor one.

Put $\|\Vec{x}\|=\|\Vec{x}\|_\infty=\max_i|x_i|$,
$\|\Vec{x}\|_1=\sum_i|x_i|$ and
$\|D\|=\|D\|_\infty=\max_{i,j}|D_{ij}|$ for a matrix $D$.
Take the maximum over a finite list or set, with empty maximum zero.
For $x=a/b$ in lowest terms with $b>0$, put
$\ndsize{x}=\max\{|a|,b\}$~\cite[Definition~40.1]{Poonen09}
and extend this by the entrywise maximum. A \emph{coefficient bound}
$B\ge1$ on $D$ means $\ndsize{D}\le B$. Bounds on common denominators
are stated separately.

Unless specified otherwise we work over $\QQ$.
For $F\subseteq\QQ^d$, $\Span F$ and $\Cone F$ consist of the finite
linear combinations of elements of $F$ with coefficients in $\QQ$ and
$\QQ_{\ge0}$, respectively, including the empty sum.
The rank of $F$ is $\dim\Span F$. For a matrix $D$, we write
$\Span(D)$ and $\Cone(D)$ for the span and the cone of its columns,
respectively. The rank of $D$ is $\dim\Span(D)$.
For a family $F$ of nonnegative vectors put
$\Supp(F)=\{i:\Vec{x}(i)>0\text{ for some }\Vec{x}\in F\}$.
For a nonnegative vector take its singleton family.
For a matrix of nonnegative periods take the family of its columns.

For a rational polyhedral cone $C$ we write $\operatorname{relint}C$
for the rational points in the interior of $\Cone_{\RR}(C)$
relative to $\Span_{\RR}(C)$. For a subspace $W\subseteq\QQ^d$ and
$K=W\cap\QQ_{\ge0}^d$ this gives
\begin{equation}\tag{RI}\label{eq:relative-support}
 \operatorname{relint}K
   =\{\Vec{x}\in K:\Vec{x}(h)>0\text{ for all }h\in\Supp K\}.
\end{equation}
Appendix~\ref{app:prelim-cones} proves~\eqref{eq:relative-support}
and justifies the use of real extensions for separation.

We write $\PolyF{u_1,\ldots,u_k}$ for a polynomial with fixed
nonnegative coefficients. Different occurrences may denote different
polynomials. A named polynomial in a recurrence is fixed throughout.

\subsection{VASS and reachability}\label{sec:segments}

To check whether a transition is enabled we need both the current
control and the counter values.

\begin{definition}[VASS and configurations]\label{def:vass}
A $d$-dimensional vector addition system with states, or $d$-VASS,
is a finite directed graph $\mathcal V=(Q,T)$ with
$T\subseteq Q\times\ZZ^d\times Q$. The states in $Q$ are called
\emph{controls}. A configuration $p(\Vec{x})$ consists of $p\in Q$
and a \emph{counter vector} $\Vec{x}\in\NN^d$. A transition
$e=(p,\Vec{a},q)$ has update $\Vec{\delta}(e)=\Vec{a}$ and induces
$p(\Vec{x})\xrightarrow{e}q(\Vec{x}+\Vec{a})$ if
$\Vec{x}+\Vec{a}\ge\Vec{0}$. Put $\|T\|=\max_{e\in T}\|\Vec{\delta}(e)\|$, taking $\|T\|=0$ if $T=\varnothing$.
\end{definition}

\paragraph*{Paths and runs.}
A path $\pi=e_1\cdots e_m$ is a sequence of transitions with
matching controls. Its length, \emph{effect} and \emph{variation}
are $m$, $\Eff(\pi)=\sum_{j=1}^m\Vec{\delta}(e_j)$ and
$\sum_{j=1}^m\|\Vec{\delta}(e_j)\|_1$, respectively.
We allow the empty path at any control. A simple path repeats no
control. A cycle is a nonempty path from a control to itself,
simple if only the endpoints repeat.
A path is \emph{fireable} from $p(\Vec{x})$ if it starts at $p$ and
all successive counter vectors are nonnegative. Its execution is a
\emph{run}, written $p(\Vec{x})\xrightarrow{\pi}q(\Vec{y})$.
We write $p(\Vec{x})\reach q(\Vec{y})$ if such a run exists.
In a $\ZZ$-run, written $\xrightarrow{\pi}_{\ZZ}$, all counters may
be negative. When only the counters in $I$ range over $\ZZ$, we test
nonnegativity on $[d]\setminus I$.

\paragraph*{Reachability and size.}
A \emph{VASS instance} $\mathcal I=(\mathcal V,p(\Vec{x}),q(\Vec{y}))$
is \emph{reachable} if $p(\Vec{x})\reach q(\Vec{y})$.
A run between these configurations is a \emph{witnessing run}
of $\mathcal I$. We use the unary graph size of~\cite[Section~2]{LEP}
and include both endpoints in the instance size.
\[
 \Size(\mathcal V)=\max\{2,|Q|+|T|+d|T|\|T\|\},\qquad
 \Size(\mathcal I)=\Size(\mathcal V)+d(\|\Vec{x}\|+\|\Vec{y}\|+1).
\]
The binary encoding of length $|\mathcal I|$ lists all controls
and transitions explicitly. For fixed $d$,
\[
 |Q|+|T|=O(|\mathcal I|),\qquad
 \Size(\mathcal I)\le 2^{O(|\mathcal I|)}.
\]

\paragraph*{Guards and reversal.}
The \emph{drop} of $\pi$ has entries
$\Drop(\pi)_i=\max_{\sigma\text{ prefix of }\pi}(-\Eff(\sigma)_i)$,
including the empty prefix. We call $\Drop(\pi)_i$ the \emph{debt}
on coordinate $i$ and $\Vec{x}\ge\Drop(\pi)$ the \emph{guard}.
The reverse VASS $\mathcal V^{\mathrm{rev}}$ replaces each transition
$(p,\Vec{a},q)$ by $(q,-\Vec{a},p)$. The path $\pi^{\mathrm{rev}}$
uses the reversed transitions in reverse order.

Once the endpoint displacement agrees with the effect of a fixed
path, we can check its guard from either end.

\begin{restatable}{lemma}{fixedPathGuard}\label{lem:fixed-path}
For a path $\pi$ from $p$ to $q$ in a $d$-VASS and $\Vec{x},\Vec{y}\in\NN^d$,
\[
 p(\Vec{x})\xrightarrow{\pi}q(\Vec{y})
 \quad\Longleftrightarrow\quad
 \Vec{y}=\Vec{x}+\Eff(\pi)\ \text{ and }\ \Vec{x}\ge\Drop(\pi).
\]
Under the same equality the guard is equivalent to
$\Vec{y}\ge\Drop(\pi^{\mathrm{rev}})=\Drop(\pi)+\Eff(\pi)$.
Reversing a run exchanges its endpoints. Translating a run by a vector
in $\NN^d$ gives a run of the same VASS. A cycle at $p$ can be repeated
arbitrarily often from $p(\Vec{x})$ exactly when its guard holds
and its effect is nonnegative.
\end{restatable}

A run visits SCCs in sequence, never returning to one it has left.
We group consecutive visits into segments.

\begin{definition}[Sequential VASS and segments]\label{def:sequential}
A \emph{sequential VASS} with $k\ge1$ strongly connected
components (SCCs) has the form
\[
 \mathcal V=(\mathcal V_1)\tau_1(\mathcal V_2)\cdots\tau_{k-1}(\mathcal V_k).
\]
The $\mathcal V_i$ are disjoint strongly connected VASSs of the same dimension.
For each $i<k$ there is one \emph{bridge} $\tau_i$ from $\mathcal V_i$ to
$\mathcal V_{i+1}$. There are no other transitions between SCCs. The entrance lies
in $\mathcal V_1$ and the exit in $\mathcal V_k$. For $1\le a\le b\le k$, the \emph{VASS segment}
$\mathcal V[a,b]$, or simply \emph{segment}, consists of
$\mathcal V_a,\ldots,\mathcal V_b$ and the bridges between them. Its entrance lies
in $\mathcal V_a$ and its exit in $\mathcal V_b$. A partition $0=i_0<i_1<\cdots<i_m=k$ gives segments
$\mathcal V^{(j)}=\mathcal V[i_{j-1}+1,i_j]$ joined by the
bridges $\tau_{i_j}$ for $j<m$.
\end{definition}

Keeping all internal edges of the visited SCCs and precisely the
bridges used by the run gives a \emph{sequential sub-VASS} containing
it. Every run of this sub-VASS is a run of the original VASS.
A \emph{visit} is the traversal of one SCC, possibly by an empty path.

A \emph{cut} pairs the exit of a segment with the next entrance.
Their \emph{boundary relation} for a fixed bridge word $\pi$ is the
equality and guard of Lemma~\ref{lem:fixed-path}. The empty word
identifies the two vectors. Eliminating a portion gives its induced
relation on the remaining endpoints. Auxiliary variables are local
to each relation, and any variable common to two relations must
have the same value in both.

\paragraph*{Geometric dimension.}
Let $F$ be the set of effects of simple cycles in $\mathcal V$.
The \emph{cycle space} of $\mathcal V$ is $\CycleSpace(\mathcal V)=\Span F$,
its \emph{cycle cone} is $\Cone(\mathcal V)=\Cone F$ and its
\emph{geometric dimension} is $\dim\CycleSpace(\mathcal V)$.
Following~\cite[Section~2]{FYZ}, $\mathcal V$ is geometrically
$k$-dimensional if $\dim\CycleSpace(\mathcal V)\le k$.
For a segment, $\CycleSpace(\mathcal V[a,b])=\sum_{i=a}^b\CycleSpace(\mathcal V_i)$.

\begin{definition*}[Sequential cone {\cite{CJLO,LEP}}]
For $X_1,\ldots,X_k\subseteq\QQ^d$ put
\[
 \SeqCone(X_1,\ldots,X_k)=
 \left\{\sum_{i=1}^k\Vec{v}_i :
 \Vec{v}_i\in\Cone(X_i),\
 \sum_{j=1}^i\Vec{v}_j\ge\Vec{0}\ \text{for every }i\in[k]\right\}.
\]
For a sequential VASS $\mathcal V$ we write $\SeqCone(\mathcal V)$
when $X_i$ is the cycle cone of the $i$th SCC. Bridge updates
play no role.
\end{definition*}

Equivalently, starting from $F_0=\{\Vec{0}\}$, the possible sums
at the end of group $i$ form the cone
\[
 F_i=\SeqCone(X_1,\ldots,X_i)
    =(F_{i-1}+\Cone(X_i))\cap\QQ_{\ge0}^d .
\]

\subsection{Rigidity and dimension reduction}\label{sec:rigidity}

A control may determine $x_1-x_2$ even when both counters vary.
We express such information by an equation at each control that
every transition must preserve.

\begin{definition}[Rigidity constraints]\label{def:rigidity}
A \emph{rigidity constraint} on a $d$-VASS $\mathcal V=(Q,T)$
is a pair $(\Vec{\alpha},h_{\Vec{\alpha}})$ with
$\Vec{\alpha}\in\ZZ^d\setminus\{\Vec{0}\}$ and
$h_{\Vec{\alpha}}:Q\to\ZZ$ such that
\[
 h_{\Vec{\alpha}}(q')-h_{\Vec{\alpha}}(q)=\Inner{\Vec{\alpha},\Vec{v}}
 \qquad\text{for every }(q,\Vec{v},q')\in T.
\]
We call $\Vec{\alpha}$ the \emph{defining vector} and
$h_{\Vec{\alpha}}(q)$ the \emph{reading} at $q$.
The \emph{norm} of the constraint is
\[
 \|(\Vec{\alpha},h_{\Vec{\alpha}})\|
 =\max\bigl\{\|\Vec{\alpha}\|,\ \max_{q\in Q}|h_{\Vec{\alpha}}(q)|\bigr\}.
\]
A configuration $q(\Vec{x})$ satisfies the constraint if
$\Inner{\Vec{\alpha},\Vec{x}}=h_{\Vec{\alpha}}(q)$.
Runs must satisfy the specified constraints and the guards.

Fix $r$ constraints with linearly independent vectors
$\Vec{\alpha}_1,\ldots,\Vec{\alpha}_r$.
Their \emph{direction space} and its orthogonal complement are
\[
 W=\{\Vec{v}\in\QQ^d:\Inner{\Vec{\alpha}_i,\Vec{v}}=0
               \text{ for all }i\in[r]\},
 \qquad W^\perp=\Span\{\Vec{\alpha}_1,\ldots,\Vec{\alpha}_r\}.
\]
Thus $\dim W^\perp=r$. We call a segment \emph{$k$-dimensional}
if its direction space has dimension $k$. Here $k=d-r$.
At each $q$ the constraints define the affine subspace
\[
 A_q=\{\Vec{x}\in\QQ^d:\Inner{\Vec{\alpha}_i,\Vec{x}}=h_{\Vec{\alpha}_i}(q)
                           \text{ for all }i\in[r]\}
      =\Vec{a}_q+W,
\]
where $\Vec{a}_q$ is any rational solution of these equations.

For nonzero $\Vec{\beta}\in\QQ^d$ we call $\mathcal V$
\emph{$\Vec{\beta}$-rigid} if $\Vec{\beta}\in W^\perp$.
In this case we also write $h_{\Vec{\beta}}(q)$ for the common
value of $\Inner{\Vec{\beta},\Vec{x}}$ on $A_q$. For $\Vec{\beta}$
outside the specified list this value need not be integral.
If $\mathcal V$ is $\Vec{e}_j$-rigid, we also say it is
\emph{$j$-rigid} and call coordinate $j$ \emph{rigid}.
Otherwise coordinate $j$ is \emph{varying}.
\end{definition}

A translation by $\Vec{v}$ preserves $A_q$ exactly when $\Vec{v}\in W$.
The inner product $\Inner{\Vec{\alpha},\Vec{x}}$ is constant on $A_q$
exactly when $\Vec{\alpha}\in W^\perp$. Its value may differ between controls.
With no constraints, $W=\QQ^d$.

\paragraph*{Local size.}\phantomsection\label{par:local-size}
For a nonempty VASS $\mathcal V$ with the specified rigidity
constraints, put
\[
 \LocSize(\mathcal V)=
 \max\Bigl\{\max_{\mathcal V_\ast\text{ SCC of }\mathcal V}\Size(\mathcal V_\ast),\
             \max_{i\in[r]}\|\Vec{\alpha}_i\|\Bigr\}.
\]
Neither bridge updates nor readings enter $\LocSize(\mathcal V)$.
A bound on the norms of the constraints also bounds their readings.

The following lemma characterizes when a given vector $\Vec{\alpha}$
and an entrance reading uniquely determine a rigidity constraint.

\begin{restatable}{lemma}{rigidityFromCycles}\label{lem:propagation}
Let $\mathcal U=(Q,T)$ be a VASS segment with entrance $p$.
For every nonzero $\Vec{\alpha}\in\ZZ^d$ and every $c\in\ZZ$,
there exists a unique rigidity constraint $(\Vec{\alpha},h_{\Vec{\alpha}})$
with $h_{\Vec{\alpha}}(p)=c$ if and only if
$\Vec{\alpha}\in\CycleSpace(\mathcal U)^\perp$.
In this case, for every $q\in Q$,
\[
 |h_{\Vec{\alpha}}(q)-c|\le (|Q|-1)\|T\|\cdot\|\Vec{\alpha}\|_1 .
\]
\end{restatable}

Every cycle effect lies in $W$, so the geometric dimension of a
segment is at most its dimension. Conversely, if
$\CycleSpace(\mathcal U)\subseteq W$, prescribing
$A_p=\Vec{a}_p+W$ determines all $A_q$.
Each edge $(q,\Vec{v},q')$ satisfies $A_{q'}=A_q+\Vec{v}$.
Thus a run starting in $A_p$ respects all constraints.
If $A_p$ contains an integer vector, each nonzero integer vector
in $W^\perp$ has integral readings throughout the segment.

Lemma~\ref{lem:rigid-bases} bounds the cost of passing between
bases of $W$ and $W^\perp$ and between readings and representatives
$\Vec{a}_q$.

If $x_j$ stays in a finite set along a run, we can store its
value in the control state. The same construction works for
any linear form.

\begin{definition}[Encoding a linear form in the control states]\label{def:encoding}
Let $\mathcal V=(Q,T)$ be a $d$-VASS,
$\Vec{\alpha}\in\ZZ^d\setminus\{\Vec{0}\}$ and $H$ a finite subset of $\ZZ$.
To \emph{encode $\Inner{\Vec{\alpha},\Vec{x}}$ in the control states}
with values in $H$, replace each $q\in Q$ by copies $q_h$ for $h\in H$.
For $h,h'\in H$ put
\[
 q_h\xrightarrow{\Vec{v}}q'_{h'}
 \quad\Longleftrightarrow\quad
 (q,\Vec{v},q')\in T\ \text{ and }\ h'=h+\Inner{\Vec{\alpha},\Vec{v}}.
\]
Keep all guards and constraints. At each $q_h$, including the
entrance, impose $\Inner{\Vec{\alpha},\Vec{x}}=h$.
\end{definition}

The resulting VASS has $|Q||H|$ controls and at most $|T||H|$
transitions. Forgetting the subscripts gives a length-preserving
bijection onto the runs of $\mathcal V$ on which
$\Inner{\Vec{\alpha},\Vec{x}}$ stays in $H$.

\begin{restatable}{lemma}{encodeLinearForm}\label{lem:rigidity}
Encoding $\Inner{\Vec{\alpha},\Vec{x}}$ in the control states
changes the direction space from $W$ to $W'=W\cap\Vec{\alpha}^\perp$.
Then $(W')^\perp=W^\perp+\Span\{\Vec{\alpha}\}$, and the dimension
drops by one exactly when $\Vec{\alpha}\notin W^\perp$.
\end{restatable}

If $\Vec{\alpha}\in W^\perp$, discard copies $q_h$ with
$h\ne\Inner{\Vec{\alpha},\Vec{a}_q}$. On the others the new
equation is redundant. Otherwise append $\Vec{\alpha}$ to the
defining vectors.
For nonzero rational $\Vec{\alpha}$ and finite $H\subseteq\QQ$,
clear the denominators of $\Vec{\alpha}$ by $D\in\NN_{>0}$ and
encode $\Inner{D\Vec{\alpha},\Vec{x}}$ with values in
$\{Dh:h\in H\}\cap\ZZ$.

For example, starting from $W=\QQ^4$, encoding $x_4$ gives the
equation $v_4=0$ on directions. Encoding $x_1-x_2$ next leaves
$(a,a,b,0)^\top$ for $a,b\in\QQ$, even if neither $x_1$ nor $x_2$
is bounded. Encoding $x_4$ again leaves this space unchanged.

\paragraph*{Preprocessing rigid coordinates.}
Whenever we impose rigidity constraints on a reachability
instance, delete every control $q$ with $h_{\Vec{e}_j}(q)<0$
for some rigid coordinate $j$. No run satisfying the constraints
can visit $q$. A general linear form may have a negative reading.
Recompute the SCCs after deletion. A sequential instance with
constraints uses a sequential sub-VASS of the resulting graph,
with all internal edges of its selected SCCs. All SCC and cycle
cone bounds for such instances refer to this choice. A fixed
run selects one such sub-VASS. For the full reachability relation
take the union over all choices. In particular, encoding $x_j$ in the control states enforces its guard.

A varying coordinate can still be bounded on the nonnegative part
of $A_q$. For example, both coordinates vary on the line
$x_1+x_2=1$ in $\QQ^2$, but its only nonnegative direction is zero.

\begin{restatable}{lemma}{boundedCoordinates}\label{lem:bounded-coordinates}
Fix $d$ and let $W\subseteq\QQ^d$ be a subspace such that $W^\perp$
has a basis of integer vectors of norm at most $B\ge1$.
Put $K=W\cap\QQ_{\ge0}^d$ and $J=[d]\setminus\Supp(K)$.
Then for any $\Vec{a}\in\QQ^d$ and
$\Vec{x}\in(\Vec{a}+W)\cap\QQ_{\ge0}^d$,
\[
 \|\Vec{x}_J\|\le\PolyF{B}\|\Vec{a}\|,\qquad
 W\cap\{\Vec{v}:\Vec{v}_J=\Vec{0}\}=\Span K .
\]
If $W=\Span K$, then $\Supp(K)=\{j\in[d]\mid \Vec{e}_j\notin W^\perp\}$.
\end{restatable}

\subsection{Linear path schemes and linear sets}\label{sec:endpoint-sets}

\paragraph*{Linear path schemes.}
A linear path scheme (LPS) is an expression
\[
 \Lambda=\alpha_0\beta_1^*\alpha_1\cdots\beta_m^*\alpha_m,
\]
where the $\alpha_i$ are fixed paths and the $\beta_i$ are cycles,
with matching endpoint states. It represents the paths obtained
by choosing a nonnegative integer repetition count for each cycle.
Its length is
$|\Lambda|=\sum_{i=0}^m|\alpha_i|+\sum_{i=1}^m|\beta_i|$.
The local update norm is the largest norm of a transition
occurring in the expression. Bounds on the lengths, effects,
and drops of the cycle words are stated separately when needed.
A \emph{simple linear path scheme} (SLPS) is a scheme over update
vectors in which each starred factor is a single update.
For either kind of scheme put
$\CycleSpace(\Lambda)=\Span\{\Eff(\beta_i):1\le i\le m\}$.
We call the scheme geometrically $k$-dimensional when this space
has dimension at most $k$.
Replacing selected stars by a fixed number of copies is a
\emph{detailing}, or partial unfolding, of the scheme.
A \emph{slot} is an occurrence of a starred factor. When fixed paths
are split into individual updates we count each such update as a
fixed slot as well.
The \emph{fixed variation} of a scheme or a partition is the
sum of the variations of all prescribed fixed words. Count each
bridge once, including bridges inside a segment, and omit
variable repetitions. We count fixed lengths in the same way.

To describe the possible outputs of a scheme we use linear sets,
sometimes with a bound on the total weight of the periods used.

\begin{definition}[Linear and hybrid sets]\label{def:hybrid}
Let $P=(\Vec{p}_1,\ldots,\Vec{p}_r)$ be a list in $\NN^d$, viewed
also as a matrix. For $\Vec{b}\in\NN^d$, weights
$\Vec{w}\in\NN^r$ and $\budgetcap\in\NN\cup\{\infty\}$, put
\[
 P^*=\{P\Vec{\lambda}:\Vec{\lambda}\in\NN^r\},\qquad
 P^{\le\Vec{w},\budgetcap}
 =\{P\Vec{\lambda}:\Vec{\lambda}\in\NN^r,\
                    \Inner{\Vec{w},\Vec{\lambda}}\le\budgetcap\}.
\]
A \emph{linear set} is $\Vec{b}+P^*$, a \emph{semilinear set} is a
finite union of linear sets, and a \emph{hybrid set} is
$\mathcal H=\Vec{b}+P^{\le\Vec{w},\budgetcap}$. For the given base
and period list, its \emph{underlying linear set} is $\Vec{b}+P^*$.
A \emph{coefficient vector} $\Vec{\lambda}\in\NN^r$ is
\emph{admissible} for $\mathcal H$ if its \emph{total weight}
$\Inner{\Vec{w},\Vec{\lambda}}$ is at most $\budgetcap$.
A period is \emph{free} if its weight is zero and \emph{restricted} if
its weight is positive, as in~\cite[Section~2]{LEP}. The base,
periods and weights are the coefficient data. We keep the cap
$\budgetcap$ separate. For $0\le L\le U\le\infty$ put
\[
 P^{[L,U]}=\{P\Vec{\lambda}:\Vec{\lambda}\in\NN^r,\
                  L\le\|\Vec{\lambda}\|_1\le U\}.
\]
Thus $P^{[0,U]}=P^{\le U}$ uses unit weights, and
$P^{[0,\infty]}=P^*$. With a designated sublist of periods we
apply this notation only to that sublist.
An \emph{exact cover} of a set is a finite family whose union is that
set. A \emph{sound} family consists of subsets of that set.
\end{definition}

An \emph{arithmetic interval} is
$\{\Vec{a}+j\Vec{p}: j\in\NN,\ j\le J\}$, where
$\Vec{a},\Vec{p}\in\NN^d$ and $J\in\NN\cup\{\infty\}$.
It is a singleton if $\Vec{p}=\Vec{0}$ or $J=0$, and a ray if
$\Vec{p}\ne\Vec{0}$ and $J=\infty$.
An \emph{inlet} prescribes the admissible vectors at an entry
control. A linear or hybrid inlet is \emph{coherent} with $W$ if
each of its periods belongs to $W$.
For a linear set $\mathcal X=\Vec{a}+P^*$ we use
the \emph{pumping index} of~\cite[Definition~3.2]{LEP} in dimension $d$. We write
\[
 I(\mathcal X)=\{i\in[d]:\sup_{\Vec{x}\in\mathcal X}x_i=\infty\}
              =\Supp(P),\qquad
 \iota(\mathcal X)=|I(\mathcal X)|.
\]
For a hybrid set with underlying linear set $\mathcal X$,
$I(\mathcal X)$ uses all periods. With a finite cap only free
periods contribute to the unbounded coordinates of the hybrid set.
A cone or a period list has \emph{full support} on $W$ if its support
contains every varying coordinate. For a linear inlet we use the
entire period list even when lifting restricts the coefficients.

We can encode a choice of endpoints from linear sets by adding
loops~\cite[Section~3 and Definition~6.1]{LEP}.

\begin{definition*}[Extended and augmented instances]
Let $\mathcal V$ be a $d$-VASS with $d\ge1$, let $p,q$ be controls
of $\mathcal V$, and let
$\mathcal X=\Vec{b}+P^*$ and $\mathcal Y=\Vec{c}+R^*$ be linear sets
in $\NN^d$. Write $p(\mathcal X)=\{p(\Vec{x}):\Vec{x}\in\mathcal X\}$.
An \emph{extended instance} $\mathcal I=(\mathcal V,p(\mathcal X),q(\mathcal Y))$
is reachable if $p(\mathcal X)\reach q(\mathcal Y)$, meaning that
\[
 \exists\Vec{x}\in\mathcal X\ \exists\Vec{y}\in\mathcal Y
 \quad p(\Vec{x})\reach q(\Vec{y})\text{ in }\mathcal V .
\]
For these bases and period lists, the \emph{augmented instance} is
\[
 \mathcal I^{\mathrm{aug}}=(\mathcal V[+P,-R],p(\Vec{b}),q(\Vec{c})).
\]
Here $\mathcal V[+P,-R]$ adds a loop at $p$ for each column of $P$
and a loop at $q$ for each column of $-R$, with that column as
update. Write $\mathcal V[+P]$ if only the loops at $p$ are added.
When counting uses, mark each added loop by its role (source or target)
and column index, even if its transition already exists.
\end{definition*}

At either end we may need to increase all counters while returning
to the same control.

\begin{definition*}[Diagonality]
A configuration $p(\Vec{b})$ is \emph{diagonal} in $\mathcal V$ if
$p(\Vec{b})\reach p(\Vec{b}+\Vec{u})$ for some $\Vec{u}\gg\Vec{0}$.
An instance $(\mathcal V,p(\Vec{b}),q(\Vec{c}))$ is \emph{diagonal}
if $p(\Vec{b})$ is diagonal in $\mathcal V$ and $q(\Vec{c})$ is
diagonal in $\mathcal V^{\mathrm{rev}}$.
\end{definition*}

\subsection{Auxiliary results}\label{sec:quantitative}

\paragraph*{Integer programming.}
The first bound below describes the full solution set.
The second decomposes any given solution with bounds independent
of the number of variables.

\begin{restatable}{lemma}{integerSystemsFewRows}\label{lem:fixedrows}
Let $A\in\ZZ^{r\times m}$ and $\Vec{b}\in\ZZ^r$. Consider the system
\[
 A\Vec{z}=\Vec{b},\qquad \Vec{z}\in\NN^m .
\]
Let $S_{\Vec{b}}$ be its solution set and $\Delta_A$ the largest
absolute value of a minor of $A$, including the empty minor.
\begin{enumerate}[nosep]
\item There are finite sets $X_0,P\subseteq\NN^m$ such that
\[
 S_{\Vec{b}}=\bigcup_{\Vec{z}_0\in X_0}(\Vec{z}_0+P^*),\qquad
 \|X_0\|\le\Delta_A(\|\Vec{b}\|_1+m),\qquad
 \|P\|\le\Delta_A .
\]
\item Let $B\ge\max\{1,\|A\|\}$ and put $U=(2B+1)^r(r+1)r!B^r$.
Every $\Vec{z}\in S_{\Vec{b}}$ admits a decomposition
\[
 \Vec{z}=\Vec{z}_0+\sum_{i=1}^{k}\Vec{p}_i,\qquad
 \|\Vec{z}_0\|_1\le U\|\Vec{b}\|_1,\qquad
 \|\Vec{p}_i\|_1\le U ,
\]
where $k\ge0$, $\Vec{z}_0$ is componentwise minimal in $S_{\Vec{b}}$
and $\Vec{p}_i\in S_{\Vec{0}}\setminus\{\Vec{0}\}$ for all $i\in[k]$.
\end{enumerate}
\end{restatable}

In (2), $\Vec{z}_0\le\Vec{z}$, so $R\Vec{z}_0\le R\Vec{z}$ for
every nonnegative matrix $R$ with $m$ columns. After introducing
slacks or splitting signed variables, this comparison applies to
the nonnegative variables of the enlarged system.

\paragraph*{Coverability.}
A configuration $q(\Vec{t})$ is \emph{coverable} from $p(\Vec{s})$
if $p(\Vec{s})\reach q(\Vec{y})$ for some $\Vec{y}\ge\Vec{t}$.
The counters may reach the threshold in part~(2) at different
points of the run.

\begin{restatable}[{\cite{SU}, Theorems~14 and~20}]{lemma}{shortCoveringRuns}\label{lem:sim-cover}
Fix $d$. Let $\mathcal V=(Q,T)$ be a $d$-VASS and $\Vec{t}\in\NN^d$.
There is an integer $1\le B\le\PolyF{\Size(\mathcal V),\|\Vec{t}\|}$
such that for all $p,q\in Q$ and $\Vec{s}\in\NN^d$ the following hold.
\begin{enumerate}[nosep]
\item If $q(\Vec{t})$ is coverable from $p(\Vec{s})$, then a run
of length at most $B$ from $p(\Vec{s})$ covers $q(\Vec{t})$.
\item If a run $p(\Vec{s})=q_0(\Vec{x}_0)\to\cdots\to q_\ell(\Vec{x}_\ell)$
with $q_\ell=q$ satisfies
\[
 \forall i\in[d],\qquad \max_{0\le j\le\ell}\Vec{x}_j(i)\ge B ,
\]
then $q(\Vec{t})$ is coverable from $p(\Vec{s})$.
\end{enumerate}
\end{restatable}

\paragraph*{Diagonality in a projection.}
For $\varnothing\ne J\subseteq[d]$, the projection
$\mathcal V\upharpoonright_J$ retains the controls and projects
each update onto $J$. We keep track of the original transitions.
Only the guards on $J$ are tested. For diagonality the source
loops let us omit all coordinates in their support.

\begin{restatable}{lemma}{augmentedDiagonality}\label{lem:augmented}
Let $\mathcal I=(\mathcal V,p(\mathcal X),q(\mathcal Y))$ be an
extended instance with $\mathcal X=\Vec{b}+P^*$ and $\mathcal Y=\Vec{c}+R^*$.
Put $J=[d]\setminus I(\mathcal X)$.
\begin{enumerate}[nosep]
\item $\mathcal I$ is reachable if and only if $\mathcal I^{\mathrm{aug}}$
is reachable.
\item $p(\Vec{b})$ is diagonal in $\mathcal V[+P,-R]$ if and only if
$J=\varnothing$ or $p(\Vec{b}_J)$ is diagonal in
$\mathcal V\upharpoonright_J$.
\end{enumerate}
For the test at $q(\Vec{c})$, reverse $\mathcal V$ and exchange
the endpoints.
\end{restatable}

%% file: contents/3-Overview.tex
\section{Overview of the proof}\label{sec:overview}

A witnessing run selects a sequential sub-VASS.
Theorem~\ref{thm:restoration} either gives a short run in this
sub-VASS or reduces it to polynomially many segments of dimension
at most three. Theorem~\ref{thm:assembly71} gives a short run
through these segments. We first derive Theorem~\ref{thm:mainX}
and then outline the two proofs.

\subsection{Proof of the main theorem}\label{sec:main-proof}

Suppose the fourth counter stays bounded along part of a run.
Encoding $x_4$ in the control states may create doubly exponentially many SCCs,
all with direction space $\{\Vec{v}\in\QQ^4:v_4=0\}$. We can group
the consecutive SCCs visited in the resulting VASS into one three-dimensional
segment.

More generally, we encode bounded linear forms to reduce the dimension
to at most three and merge adjacent segments of equal direction.
Across a fixed bridge the two endpoint vectors must change by the
same amount. This change lies in the intersection of two distinct
direction spaces, leaving at most two independent directions in
which to match the endpoints.

\begin{definition*}
A partition of a sequential $4$-VASS into segments with
rigidity constraints is \emph{refined} if each segment has dimension
at most three and adjacent segments have distinct direction spaces.
\end{definition*}

We start with a point-to-point instance without constraints.
The reduced instance also specifies a partition with rigidity
constraints. A witnessing run must satisfy the constraints of
each segment and all bridge guards.

We bound $\Size(\mathcal I)$ and the norms of the specified constraints
separately. To compute $\Size(\mathcal I)$, expand each fixed bridge
word into a private path, using a single zero-update edge for the
empty word. In the expanded graph $(Q,T)$ these paths are edge-disjoint.
Their total length and variation are at most $|T|$ and $4|T|\|T\|$,
respectively, both bounded by $\Size(\mathcal V)$.
For each SCC $\mathcal V_\ast$ use all its internal transitions to compute
$\Size(\mathcal V_\ast)$ and $\Cone(\mathcal V_\ast)$ after preprocessing the rigid coordinates.

SCCs with the same cycle cone admit the same rational increments
(Section~\ref{sec:homogeneous}). We therefore count distinct cycle
cones across all three-dimensional segments.

\Needspace{4\baselineskip}
\begin{theorem}[Reduction to low-dimensional segments]\label{thm:restoration}
There is a polynomial $f$ with nonnegative integer coefficients
such that for every reachable sequential $4$-VASS instance
$\mathcal I=(\mathcal V,p(\Vec{x}),q(\Vec{y}))$ at least one
of the following holds.
\begin{enumerate}[nosep]
\item $\mathcal I$ has a witnessing run of length at most $2^{2^{f(|\mathcal I|)}}$.
\item There is a reachable sequential $4$-VASS instance
$\mathcal I'=(\mathcal V',p'(\Vec{x}),q'(\Vec{y}))$ with a refined
partition into at most $f(|\mathcal I|)$ segments. It satisfies the following conditions.
\begin{enumerate}[label=(\alph*),nosep]
\item $\Size(\mathcal I')$ and the norm of each rigidity constraint are at most $2^{2^{f(|\mathcal I|)}}$.
\item $\Size(\mathcal V_\ast)\le 2^{f(|\mathcal I|)}$ for every SCC $\mathcal V_\ast$ in a three-dimensional segment.
\item All such SCCs together have at most $f(|\mathcal I|)$ distinct cycle cones.
\item Every witnessing run of $\mathcal I'$ projects to one of $\mathcal I$ without increasing its length.
\end{enumerate}
\end{enumerate}
\end{theorem}

\noindent
The next theorem shows that the reduced instance in case~\textup{(2)}
also admits a short witnessing~run.

\begin{theorem}[Short runs in low-dimensional segments]\label{thm:assembly71}
There is a polynomial $g$ with the following property.
Let $t\ge2$ be an integer and let $\mathcal I$ be a reachable
sequential $4$-VASS instance with a refined partition into at most
$t$ segments. Assume the following bounds.
\begin{enumerate}[label=(\alph*),nosep]
\item $\Size(\mathcal I)$ and the norm of each rigidity constraint are at most $2^{2^t}$.
\item $\Size(\mathcal V_\ast)\le 2^t$ for every SCC $\mathcal V_\ast$ in a three-dimensional segment.
\item All such SCCs together have at most $t$ distinct cycle cones.
\end{enumerate}
Then $\mathcal I$ has a witnessing run of length at most $2^{2^{g(t)}}$.
\end{theorem}

\Needspace{4\baselineskip}
\begin{proof}[Proof of Theorem~\ref{thm:mainX}]
Fix a witnessing run $\rho$ of an arbitrary reachable $4$-VASS
instance $\mathcal I$. Retain the visited SCCs with all their
internal transitions and only the bridges used by $\rho$,
as in~\cite{CJLO}. The resulting sequential instance
$\mathcal I_\rho$ contains $\rho$, has $|\mathcal I_\rho|=O(|\mathcal I|)$
and admits only runs of $\mathcal I$.

Apply Theorem~\ref{thm:restoration} to $\mathcal I_\rho$ and
put $t=\max\{2,f(|\mathcal I_\rho|)\}$. In case~\textup{(2)}
the reduced instance $\mathcal I'$ has at most $t$ segments and
satisfies \textup{(a)}--\textup{(c)} of Theorem~\ref{thm:assembly71}.
By Theorem~\ref{thm:restoration}\textup{(2d)}, the resulting run
projects to $\mathcal I_\rho$ without increasing its length.
Thus in either case $\mathcal I$ has a witnessing run of length
at most $L=\max\{2^{2^t},2^{2^{g(t)}}\}$. Since $t$ is polynomial
in $|\mathcal I|$, we have $\log_2 L\le s=2^{(|\mathcal I|+2)^c}$
for some absolute integer $c\ge1$.

A nondeterministic machine searches the original VASS for at most
$2^s$ steps, checking the target initially and after each step.
With initial norm $M$ and update norm $U$, every counter value
is at most $M+2^sU$. Since $M,U\le\Size(\mathcal I)\le 2^{O(|\mathcal I|)}$,
storing the control, four counters and step count in binary takes space
\[
  O\bigl(|\mathcal I|+s+\log_2(2+M+2^sU)\bigr)\le 2^{\PolyF{|\mathcal I|}}.
\]
Savitch's theorem~\cite{Sav70} squares this space bound, which
leaves it singly exponential. Hence reachability belongs to \EXPSPACE.
\end{proof}

\subsection{Proof strategy}\label{sec:strategy}

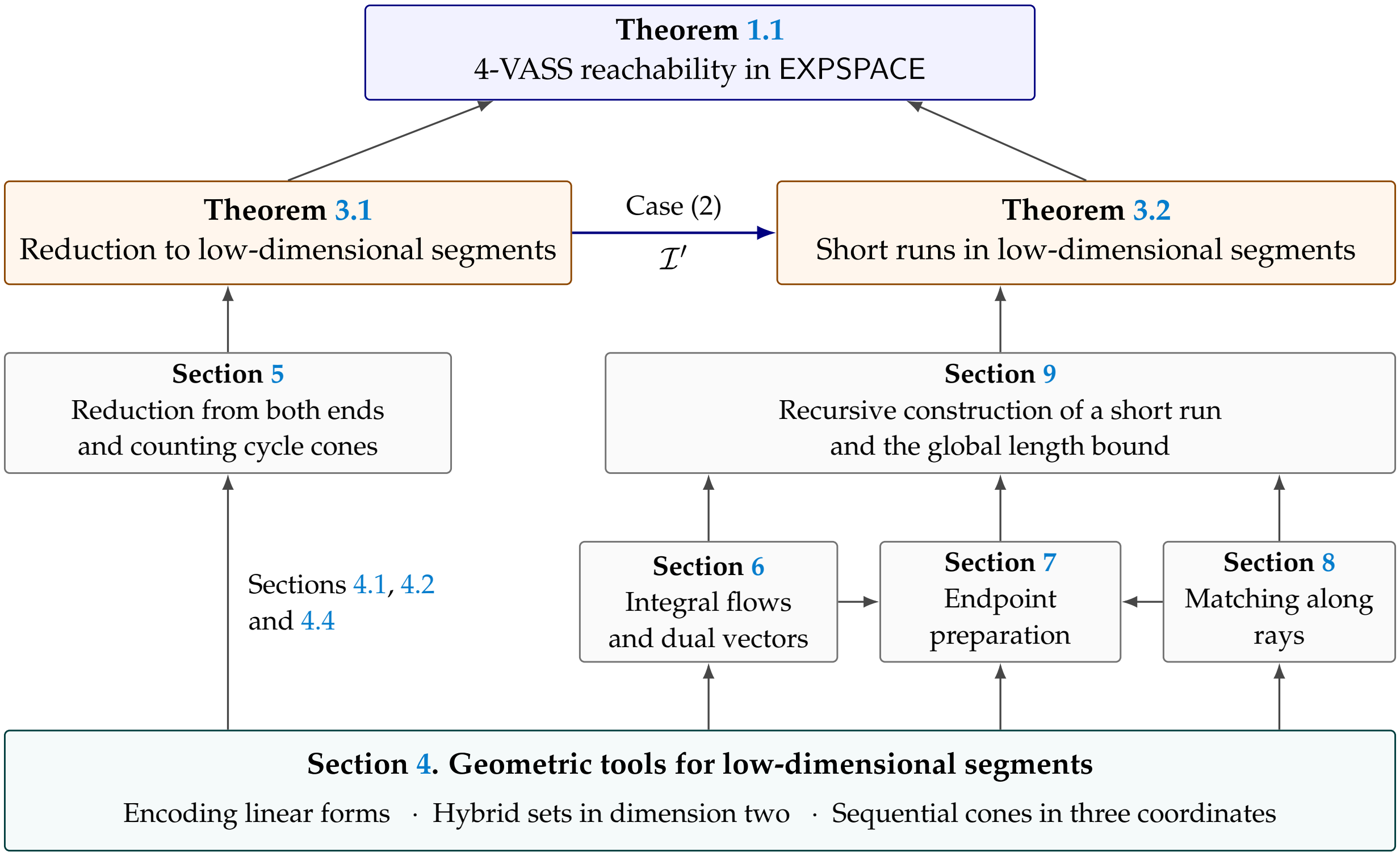
\begin{figure}[!htb]
\centering
\begin{tikzpicture}[
  x=1mm,y=1mm,
  box/.style={align=center,font=\small,rounded corners=1.6pt,
    inner xsep=2pt,inner ysep=2.5pt,line width=.55pt},
  goal/.style={box,draw=blue!50!black,fill=blue!5,minimum width=78mm,minimum height=11mm},
  result/.style={box,draw=orange!55!black,fill=orange!7,minimum height=12mm},
  tool/.style={box,draw=black!55,fill=black!2,minimum height=14mm,font=\footnotesize},
  upward/.style={-{Latex[length=1.85mm]},draw=black!72,line width=.62pt},
  apply/.style={-{Latex[length=2.25mm]},draw=blue!50!black,line width=.84pt}]
\node[goal] (main) at (81,0)
  {\textbf{Theorem~\ref{thm:mainX}}\\$4$-VASS reachability in \EXPSPACE};
\node[result,minimum width=66mm] (reduction) at (33,-21)
  {\textbf{Theorem~\ref{thm:restoration}}\\Reduction to low-dimensional segments};
\node[result,minimum width=72mm] (runs) at (126,-21)
  {\textbf{Theorem~\ref{thm:assembly71}}\\Short runs in low-dimensional segments};
\node[tool,minimum width=52mm] (leftproof) at (26,-42)
  {\textbf{Section~\ref{sec:restoration}}\\Reduction from both ends\\and counting cycle cones};
\node[tool,minimum width=92mm] (rightproof) at (116,-42)
  {\textbf{Section~\ref{sec:scheduling}}\\Recursive construction of a short run\\and the global length bound};
\node[tool,minimum width=30mm] (flows) at (82,-64)
  {\textbf{Section~\ref{sec:homogeneous}}\\Integral flows\\and dual vectors};
\node[tool,minimum width=28mm] (ends) at (116,-64)
  {\textbf{Section~\ref{sec:main-preparation}}\\Endpoint\\preparation};
\node[tool,minimum width=27mm] (rays) at (148.5,-64)
  {\textbf{Section~\ref{sec:synchronization}}\\Matching along\\rays};
\node[box,draw=teal!48!black,fill=teal!4,minimum height=14mm,minimum width=162mm] (geom) at (81,-86)
  {\textbf{Section~\ref{sec:geometry}. Geometric tools for low-dimensional segments}\\[1mm]
   \footnotesize Encoding linear forms \enspace$\cdot$\enspace
   Hybrid sets in dimension two \enspace$\cdot$\enspace
   Sequential cones in three coordinates};
\draw[upward] (reduction.north) -- ([xshift=-24mm]main.south);
\draw[upward] (runs.north) -- ([xshift=24mm]main.south);
\draw[apply] (reduction.east) -- node[above,font=\footnotesize]{Case (2)}
  node[below,font=\small]{$\mathcal I'$} (runs.west);
\draw[upward] (leftproof.north) -- (reduction.south -| leftproof.north);
\draw[upward] (rightproof.north) -- (runs.south -| rightproof.north);
\foreach \source in {flows,ends,rays}{
  \draw[upward] (\source.north) -- (\source.north |- rightproof.south);
  \draw[upward] (geom.north -| \source.south) -- (\source.south);
}
\draw[upward] (geom.north -| leftproof.south) -- (leftproof.south)
  node[midway,right=1mm,font=\footnotesize,align=left]{Sections~\ref{sec:encoding-sizes}, \ref{sec:hybrid-segments}\\and~\ref{sec:cone-approximation}};
\draw[upward] (flows.east) -- (ends.west);
\draw[upward] (rays.west) -- (ends.east);
\end{tikzpicture}
\caption{Main proof dependencies. Arrows point from a result to its use.
Case~(2) passes the reduced instance $\mathcal I'$ to
Theorem~\ref{thm:assembly71}. Section~\ref{sec:homogeneous} extends
the geometry of Section~\ref{sec:cone-approximation} to different
three-dimensional spaces. Section~\ref{sec:between-rays} also uses the
planar calculation in Lemma~\ref{lem:two71}.}
\label{fig:proof-dependencies}
\end{figure}

Both proofs use the geometric estimates of Section~\ref{sec:geometry}
(Figure~\ref{fig:proof-dependencies}). For Theorem~\ref{thm:restoration}
we use them to reduce the given instance from both ends.
For Theorem~\ref{thm:assembly71} we use them to match runs across
segments. Section~\ref{sec:scheduling} proves the latter theorem
for any instance satisfying its hypotheses. At the end we apply it
to $\mathcal I'$ in case~\textup{(2)} of Theorem~\ref{thm:restoration}.

In each proof we fix a witnessing run, called the \emph{reference run},
to choose the SCCs, bridges and cuts. The decision procedure needs
only the resulting length bound.
Write $\sbound$ and $\hbound$ for singly and doubly exponential
bounds in $|\mathcal I|$ for Theorem~\ref{thm:restoration} and in $t$
for Theorem~\ref{thm:assembly71}. The polynomials in these bounds
may vary from one occurrence to the next.

\Needspace{4\baselineskip}
Both proofs reduce dimension in the same way. In a segment with
direction space $W$, we seek
$\Vec{\alpha}\in\ZZ^4\setminus W^\perp$ such that
$\Inner{\Vec{\alpha},\Vec{x}}$ stays bounded along part of the
reference run. Encoding its value in the control states reduces $\dim W$ by one
(Lemma~\ref{lem:rigidity}). The difficulty is to control the
size and structure of the resulting VASS.

\paragraph{Theorem~\ref{thm:restoration}. A short run or polynomially many low-dimensional segments.}
Encoding a bounded value can produce doubly exponentially many
SCCs. Unless we already have a short run, we must therefore find
constraints that let us group these SCCs into polynomially many
segments, each of dimension at most three.

\emph{Processing the SCCs from both ends.}
We work from the initial configuration in the given VASS and from
the target in the reversed VASS. Removing a prefix may leave many
possible entrance vectors. Initially both ends are singletons.
Until a signed representation is needed, a hybrid set specifies
which coefficient vectors must lift through the prefix. Its underlying linear
set $\mathcal X=\Vec{b}+P^*$ contains the reference vector.

At each end we add one loop per column of $P$ at the entrance
and test diagonality there. Put $I=I(\mathcal X)$ and
$J=[4]\setminus I$.
If $J$ is empty, the periods already support all four coordinates.
Otherwise, by Lemma~\ref{lem:augmented}(2), we seek a cycle fireable
from $\Vec{b}_J$ in projection that strictly increases every
coordinate of $J$. Adding enough periods covers the deficits on $I$
and gives a strict gain in all four coordinates. These copies count
towards the coefficient bounds when we restore the prefix.
If no such cycle exists, Section~\ref{sec:both-ends} outlines how to
enlarge the support or find bounded coordinates.

Encoding two coordinates leaves dimension at most two.
In Lemma~\ref{lem:prefix-plane}, Corollary~\ref{lem:cap60} supplies
the output approximation and Lemma~\ref{lem:point-two} gives a short prefix
for each admissible coefficient vector.
If we can encode only $x_j$, we first seek a period positive on
the other three coordinates. Such a period can be carried through
successive $j$-rigid SCCs until we can also increase $x_j$ or the
two scans meet.

\emph{The remaining interval.}
If the scans meet, keep the rigidity constraints and the intervening
bridge. Otherwise each end supplies a strictly positive period.
On the three varying coordinates of each intervening segment we
form the sequential cone starting from the inlet periods. We add
small integer generators of an outer approximation as loops at
the ends of the remaining central SCCs.

If the sequential cone of the augmented VASS is the whole
nonnegative orthant, Proposition~\ref{prop:wide-centre} gives
a short run. Lemma~\ref{lem:fixedrows} bounds the central solution,
while Lemmas~\ref{lem:alphabet65} and~\ref{lem:trace-interpolation}
allow us to recover both segments. Otherwise, separating a missing
unit vector gives a bounded linear form in each central SCC
(Proposition~\ref{prop:nonwide-centre}). Encoding its value leaves
dimension at most three.

\emph{Counting segments and cycle cones.}
Each end gains support at most four times. Between increases,
the two ends process $O(n)$ portions of the reference run, where
$n$ counts the input controls (Lemma~\ref{lem:local-calculations}).
This gives $O(n)$ segments in total. We discard the auxiliary
periods and project runs back to the input by forgetting the copies
and erasing auxiliary zero edges.

Before merging, the SCCs containing a cycle in each three-dimensional
segment come from one encoding. The encoded form is nonnegative on
cycle effects, so subtracting a potential makes the stored value
nondecreasing along transitions. The shifted value is constant in
each SCC, which therefore contains at most one copy of each control.
Since we encode an interval, each control enters and leaves at most
once as the shifted value increases. This gives at most $2n+1$
graphs per encoding, each with at most $n$ SCCs
(Lemma~\ref{lem:encoded-cones}). We keep entire SCCs. Merging adjacent
segments of equal direction preserves their cycle cones.

\paragraph{Theorem~\ref{thm:assembly71}. Constructing a short run through low-dimensional segments.}
We must find short runs whose endpoints match across every
bridge, even when a segment contains doubly exponentially many SCCs.

\emph{Matching adjacent segments.}
At a cut between segments of directions $W,W'$ joined by a bridge
word $\pi$, which nonnegative translations preserve both sets of
rigidity constraints? The bridge equation forces the same translation
on both sides. We call this cut a \emph{gate} and the cone of
common directions its \emph{gate cone}
\[
 G=W\cap W'\cap\QQ_{\ge0}^4.
\]
Its \emph{rank} is $\dim\Span G$, at most two since $W\ne W'$ and
both spaces have dimension at most three. A gate of rank $r$ is
\emph{$r$-dimensional}.

At a zero-dimensional gate we fix the bounded reference pair and
treat the sides independently. At a one-dimensional gate, with
primitive generator $\Vec{g}$, we choose a bounded origin $\Vec{a}$
so that the reference pair has the form
\[
 \bigl(\Vec{a}+u\Vec{g},\ \Vec{a}+\Eff(\pi)+u\Vec{g}\bigr),
 \qquad \text{for some }u\in\NN.
\]
All these pairs respect the constraints and the bridge guard
(Lemma~\ref{lem:sched-gates}). The two sides must agree
on the \emph{ray index} $u$. Each endpoint subject to this
condition is a \emph{shared endpoint}.

\emph{Segments joined by two-dimensional gates.}
The directions of growth must agree. For example, no positive
multiple of $(1,2,0,0)^\top$ equals a positive multiple of
$(2,1,0,0)^\top$.

For each maximal sequence joined by such gates and containing a
three-dimensional segment we seek a homogeneous flow with the
same rate vector on both sides of every gate.

To ensure fireability, we first prepare the endpoints using a
single cycle or an ordered sequence of cycles
(Section~\ref{sec:main-preparation}). We keep the coefficient
constraints needed to restore the removed parts of the run.
If preparation stops early, we retain the relation at the cut and
recurse only after the strict decrease in Lemma~\ref{lem:sched-step}.

We then test for flows satisfying all positivity requirements,
including a positive count for every internal edge. If all tests
succeed, Corollary~\ref{cor:flow-vass}(1) gives small integral rates
after compression in dimension two. In dimension three, SCCs
with equal cycle cones give positions of the same type.
Thus hypothesis~\textup{(c)} of Theorem~\ref{thm:assembly71}
bounds the total number of types arising from these SCCs by $t$.

If a test fails, Corollary~\ref{cor:flow-vass}(2) gives an
ordered sequence of mixed integral dual vectors on consecutive
whole segments. Summing the dual inequalities along the reference run
bounds each inner product with the counter vector. Since a mixed
vector takes both signs on the nonnegative directions of its
segment, encoding the inner product lowers the dimension. At least
one three-dimensional segment is replaced by segments of dimension
at most two.

\emph{Matching along one-dimensional gates.}
The ray indices at the two ends of a segment may depend on each
other. Matching them one gate at a time could multiply the bound
doubly exponentially often. Lemma~\ref{band66} gives a hybrid cover
for a segment of dimension at most two. Lemma~\ref{lem:compose-planes}
tracks the arithmetic intervals obtained at successive gates.
Section~\ref{sec:synchronization} chooses compatible rates along
whole chains.

We solve the local affine equations with small signed values,
preserving the reference ray indices modulo a common modulus.
After accounting for shifts of origin, we add multiples of the
rates to match the indices exactly, respect the coefficient
constraints and cover the debts. We can then restore the removed
prefixes and suffixes and concatenate the runs.

\paragraph{Bounding the length of the run.}
Each reduction by mixed dual vectors eliminates at least one
three-dimensional segment. Between reductions we retain a constant
number of changes per surviving endpoint and fix small ray indices
simultaneously.
Thus the depth is $O(t^2)$ independently of the SCC count
(Lemma~\ref{lem:sched-depth}).

For a segment $\mathcal U$ of dimension at most two and a fixed
inlet step, Lemma~\ref{band66} bounds periods in terms of
the \hyperref[par:local-size]{local size} $\LocSize(\mathcal U)$ alone.
With both quantities fixed, the output base bound is linear in
$\Size(\mathcal U)$ and the inlet base norm.
We make the same distinction between ray directions and origins,
and between the defining vectors and readings of rigidity constraints.

Lemma~\ref{lem:sched-growth} bounds directions independently
of bases and readings. At each step the logarithm of the direction
bound grows by at most a singly exponential factor. Over $O(t^2)$
steps it remains singly exponential in $t$. The logarithm of the
bound on bases and readings then grows by at most a singly
exponential amount per step. Adding the run lengths at fixed cuts
and accounting for all cuts and lifts gives $2^{2^{\PolyF{t}}}$.

%% file: contents/4-Geometry.tex
\section{Geometric tools for low-dimensional segments}\label{sec:geometry}

Encoding a bounded linear form can leave a long sequence of small SCCs.
We first bound their sizes and the number of distinct cycle cones.
In dimension at most two we then describe the vectors reachable at
the exit of a segment and show how to compose these descriptions.
In three coordinates we study which directions of growth can pass
through a sequence of cones. Only the latter calculation omits
the fixed paths and their guards.

\subsection{Encoding linear forms in the control states}\label{sec:encoding-sizes}

The number of copies of a control depends on the range of the form.
The next two bounds are independent of that range.

\begin{lemma}[SCC sizes and cycle cones after encoding]\label{lem:encoded-cones}
Let $\mathcal V=(Q,T)$ be a $d$-VASS with $n=|Q|$. Let
$\Vec{\alpha}\in\ZZ^d\setminus\{\Vec{0}\}$ satisfy
$\Inner{\Vec{\alpha},\Eff(\theta)}\ge0$ for every cycle $\theta$ of $\mathcal V$.
Let $\mathcal V'$ be obtained by encoding
$\Inner{\Vec{\alpha},\Vec{x}}$ in the control states with values
in $[l,u]\cap\ZZ$, before any deletions. Then
\begin{enumerate}[nosep]
\item $\Size(\mathcal V_\ast)\le\Size(\mathcal V)$ for every SCC $\mathcal V_\ast$ of $\mathcal V'$, and
\item the SCCs of $\mathcal V'$ have at most $n(2n+1)$ distinct cycle cones.
\end{enumerate}
\end{lemma}

\begin{proof}
Give $e:q\to q'$ cost $c(e)=\Inner{\Vec{\alpha},\Vec{\delta}(e)}$.
There is no negative cycle, so shortest path distances $\pi$ from
a new source with zero-cost edges to all controls satisfy
$c(e)+\pi(q)-\pi(q')\ge0$. This is the change in $z(q_h)=h-\pi(q)$
along a copy of $e$. Hence $z$ is constant on each SCC.

For \textup{(1)}, fixing $z$ determines $h=z+\pi(q)$ at each $q$.
Projection is therefore injective on the controls and transitions
of each SCC and preserves updates. This proves the size bound
even for arbitrary finite sets of encoded values and after
deleting controls or transitions.

For \textup{(2)}, at fixed $z$ we obtain exactly the graph on
$\{q:l-\pi(q)\le z\le u-\pi(q)\}$ with the original transitions
between these controls satisfying $c(e)+\pi(q)-\pi(q')=0$.
A path leaving this value cannot return, so the SCCs of this graph
give precisely the SCCs at $z$, with the same cycle cones.
As $z$ increases, each control enters and leaves at most once.
This gives at most $2n+1$ graphs, each with at most $n$ SCCs.
\end{proof}

Call the graph $\mathcal U$ before encoding the \emph{native graph}
and its SCCs the \emph{native SCCs}. Let $W$ be its direction space,
with $\dim W\le3$, and let $\Vec{\alpha}\in\ZZ^d\setminus W^\perp$.
In each native SCC assume that either all cycles have nonnegative
effect on $\Inner{\Vec{\alpha},\Vec{x}}$ or all have nonpositive effect.
After encoding this form, every nonempty sequential sub-VASS
$\mathcal U'$ with the inherited constraints satisfies
\[
 \dim(W\cap\Vec{\alpha}^\perp)\le2,\qquad
 \LocSize(\mathcal U')\le\max\{\LocSize(\mathcal U),\|\Vec{\alpha}\|\}.
\]
Indeed, Lemma~\ref{lem:rigidity} adds only $\Vec{\alpha}$ to the
defining vectors. Each new SCC projects into a single native SCC,
so Lemma~\ref{lem:encoded-cones}(1) applies there, negating the form
and its values if necessary.

\subsection{Reachability in geometric dimension two}\label{sec:hybrid-segments}

For a sequential VASS $\mathcal U$ with entrance $p$ and exit $q$, write
\[
 \operatorname{Reach}_{\mathcal U}^{q}(p(S))
 =\{\Vec{y}:\exists\,\Vec{x}\in S,\;
       p(\Vec{x})\reach q(\Vec{y})\text{ in }\mathcal U\}.
\]
We use $\LocSize(\mathcal U)$ to control the periods and
$\Size(\mathcal U)$ to control the bases. With the local size
and the inlet step fixed, the period bound is independent of
the length of the sequence and the base bound is linear in
the size of the VASS and the inlet base norm.

For three counters, Chen et al.~\cite[Theorem~4.2]{CF26} obtained a
hybrid cover. We extend the sharper estimate of~\cite[Lemma~5.2]{LEP}
to four counters.

\Needspace{9\baselineskip}
\begin{restatable}{lemma}{planarBands}\label{band66}
Let $\mathcal U$ be a sequential $d$-VASS, $d\le4$, with entrance
$p$, exit $q$ and direction space $V$ of dimension at most two.
Let $S\subseteq A_p$ be an arithmetic interval with base $\Vec{a}$
and step $\Vec{u}\in V$. Then $\operatorname{Reach}_{\mathcal U}^{q}(p(S))$
has an exact cover by hybrid sets $\Vec{b}+P^{\le\Vec{w},\budgetcap}$
satisfying
\[
 \begin{aligned}
 \|\Vec{b}\|&\le \PolyF{\LocSize(\mathcal U),\|\Vec{u}\|}
                       (\Size(\mathcal U)+\|\Vec{a}\|),\\
 \|P\|&\le \PolyF{\LocSize(\mathcal U)}(1+\|\Vec{u}\|),\\
 \|\Vec{w}\|&\le \PolyF{\LocSize(\mathcal U),\|\Vec{u}\|}.
 \end{aligned}
\]
\end{restatable}

\begin{proof}[Proof sketch of Lemma~\ref{band66}]
Outside a bounded region we represent the counters by three
nonnegative integers. A run ending inside contributes a singleton.
If a run ends outside after visiting the region, we represent
only the suffix starting just after its last exit.

The offsets in this representation may be large, but their changes
within one SCC are bounded by $\PolyF{\LocSize(\mathcal U)}$.
We split large bridge updates into unit steps. The cycle
effects and the inlet step lie in a common plane, so
\cite[Lemma~5.2]{LEP} applies to the resulting sequential $3$-VASS.
The inlet has at most one period, giving the linear dependence
of $\|P\|$ on $1+\|\Vec{u}\|$. Appendix~\ref{app:single-plane} verifies the representation
and the bounds in the original coordinates.
\end{proof}

\paragraph{Approximation from a fixed configuration.}
For a reference output $\Vec{y}$ we seek a linear set containing
it. If we can guarantee reachability only up to $L$ period copies
in total, we require a base bound independent of $L$. In this case
$\Vec{y}$ itself may use more than $L$ copies.

\Needspace{9\baselineskip}
\begin{corollary}\label{lem:cap60}
In a $d$-VASS $\mathcal V$, $d\le4$, with direction space of
dimension at most two, let $\mathcal Y$ be the set of vectors
reachable at $q$ from $p(\Vec{x})$. Put
$N=\max\{\Size(\mathcal V),\LocSize(\mathcal V),\|\Vec{x}\|\}$.

There is an integer $1\le A\le\PolyF{N}$ such that for every
$\Vec{y}\in\mathcal Y$ and every integer $L\ge1$ there is a linear
set $\Vec{a}+P^*$ containing $\Vec{y}$ with $\|P\|\le A$ and
at least one of the following properties.
\begin{enumerate}[nosep]
\item $\Vec{a}+P^*\subseteq\mathcal Y$ and $\|\Vec{a}\|\le A(L+1)$.
\item $\Vec{a}+P^{\le L}\subseteq\mathcal Y$ and $\|\Vec{a}\|\le A$.
\end{enumerate}
\end{corollary}

\begin{proof}[Proof of Corollary~\ref{lem:cap60}]
A run to $\Vec{y}$ selects a sequential sub-VASS of size and local
size at most $N$. Apply Lemma~\ref{band66} with inlet $\{\Vec{x}\}$
and step $\Vec{0}$.
Thus some $\Vec{b}+Q^{\le\Vec{w},\budgetcap}\subseteq\mathcal Y$
contains $\Vec{y}$, where a uniform integer $1\le H\le\PolyF{N}$
bounds $\|\Vec{b}\|,\|Q\|,\|\Vec{w}\|$.

If $\budgetcap\ge HL$, every coefficient vector of $1$-norm at most $L$
has weight at most $\budgetcap$, giving \textup{(2)}.
Otherwise fix the restricted coefficients of a representation
of $\Vec{y}$ in this hybrid set and keep the free periods.
The fixed counts sum to at most $\budgetcap$ since positive weights
are integers. This gives \textup{(1)} with base norm at most
$H+H\budgetcap\le H+H^2L$. Take $A=H+H^2$.
\end{proof}

For a coherent inlet $\Vec{b}+P_{\rm in}^*$ with $\Vec{b}\in A_p$,
apply the corollary at $p(\Vec{b})$ in the augmented VASS.
Its marked loops preserve the constraints. Their counts determine
the input vector used by the resulting run in the original VASS.

\Needspace{7\baselineskip}
\subsection{Composition with prescribed exit intervals}\label{sec:compose-planes}

To compose segments we must restrict the outputs of Lemma~\ref{band66}
to those that can enter the next segment. In a half-space $3$-VASS,
fixing the readings of two nonparallel normals at a change of plane
restricts the exit to a line~\cite[Section~5.2, Fig.~3]{LEP}.
We prescribe an arithmetic interval at each exit and bound the
intermediate vectors for each reachable final vector.

Let $\mathcal U=\mathcal U_1\pi_1\mathcal U_2\cdots\pi_{s-1}\mathcal U_s$
be a sequential $d$-VASS, $d\le4$, with $s\ge1$ segments of
dimension at most two. Segment $\mathcal U_i$ has entrance $p_i$
and exit $q_i$. Each fixed word $\pi_i$ joins $q_i$ to $p_{i+1}$
along a private path.

Let $S\subseteq A_{p_1}$ and $T_1,\ldots,T_s$ be arithmetic
intervals. We concatenate one run in each $\mathcal U_i$ with
the $s-1$ joining words and impose the following restrictions.
\begin{equation}\tag{R}\label{eq:interval-run}
\begin{gathered}
 p_1(\Vec{x}_1)\reach q_1(\Vec{y}_1)
 \xrightarrow{\pi_1}p_2(\Vec{x}_2)\reach\cdots
 \xrightarrow{\pi_{s-1}}p_s(\Vec{x}_s)\reach q_s(\Vec{y}_s),\\
 \Vec{x}_1\in S,\qquad \Vec{y}_i\in T_i\quad(i\in[s]).
\end{gathered}
\end{equation}

\newcommand{\exitIntervalBounds}{%
Write $\Vec{a}_1,\Vec{u}$ for the base and step of $S$ and
$\Vec{r}_i,\Vec{t}_i$ for those of $T_i$. Assume $\Vec{u}$ lies in
the direction space of $\mathcal U_1$. For $2\le i\le s$ choose
any $\Vec{a}_i\in A_{p_i}$ and put
\[
 \ell=\max_{i\in[s]}\{\LocSize(\mathcal U_i),\|\Vec{t}_i\|\},
 \qquad
 L=\Size(\mathcal U)+\max_{i\in[s]}\{\|\Vec{a}_i\|,\|\Vec{r}_i\|\}.
\]}
\exitIntervalBounds

\Needspace{6\baselineskip}
\begin{restatable}{lemma}{composePlanes}\label{lem:compose-planes}
For some absolute constant $c$, the following hold.
\begin{enumerate}[nosep]
\item The set of final vectors $\Vec{y}_s$ in~\eqref{eq:interval-run}
is a finite union of arithmetic intervals with base norm at most
$(\ell(1+\|\Vec{u}\|))^{cs^2}L$ and step norm at most
$\ell^{cs}(1+\|\Vec{u}\|)$.
\item Each such $\Vec{y}_s$ admits a run~\eqref{eq:interval-run} with
\[
 \max_{i\in[s]}\{\|\Vec{x}_i\|,\|\Vec{y}_i\|\}
 \le (\ell(1+\|\Vec{u}\|))^{cs^2}(L+\|\Vec{y}_s\|).
\]
\end{enumerate}
\end{restatable}

\begin{proof}[Proof sketch of Lemma~\ref{lem:compose-planes}]
We propagate intervals as in the proof
of~\cite[Lemma~5.6]{LEP}. If the line of a nonsingleton $T_i$
lies in $A_{q_i}$, \cite[Lemma~D.8]{LEP} gives intervals on this
line in the three-counter representation. We then impose the step
and cap of $T_i$. In all other cases at most one point remains.

For $i<s$, a reachable exit $\Vec{y}_i\in T_i$ gives an admissible
entrance to $\mathcal U_{i+1}$ exactly when
\[
 \Vec{y}_i\ge\Drop(\pi_i),\qquad
 \Vec{x}_{i+1}=\Vec{y}_i+\Eff(\pi_i)\in A_{p_{i+1}}.
\]
Each interval gives a translated tail, a singleton or the empty set.
Since each interval has at most one period, the step bound grows by
a factor of at most $\PolyF{\ell}$ per segment.

For a fixed $\Vec{y}_s$ we work backwards. At each segment choose
a bounded entrance $\Vec{x}_i$ among those reached by the preceding
prefix and from which $\Vec{y}_i$ is reachable. For $i>1$ this fixes
the preceding exit $\Vec{y}_{i-1}=\Vec{x}_i-\Eff(\pi_{i-1})$.
Appendix~\ref{transfer66} proves the bounds on these choices.
\end{proof}

\paragraph{Counting bridges.}\phantomsection\label{par:bridge-estimate}
In Lemmas~\ref{band66} and~\ref{lem:compose-planes} we may replace
$\Size(\mathcal U)$ by $k+M$, where $k$ counts the SCCs in the
segments and $M$ is the total variation of their bridges and
the joining words. Appendices~\ref{app:single-plane} and~\ref{transfer66} prove this sharper
estimate, which avoids charging the largest bridge update to
every transition.

\subsection{Three-dimensional sequential cones}\label{sec:cone-approximation}

With three varying coordinates we ask which directions of growth
can pass through the SCCs. We omit fixed shifts and guards.
Exact boundary directions may require large coefficients, so we
approximate them from both sides.

Let $P\in\NN^{3\times n_0}$, $D_i\in\ZZ^{3\times n_i}$ and
$C_i=\Cone(D_i)$ for $i\in[m]$. In the application $P$ lists
the entrance periods and $C_i$ is the cycle cone of SCC $i$,
both projected onto these coordinates.
At cut $0\le j\le m$,
$F_j=\SeqCone(P,C_1,\ldots,C_j)$ consists of the final vectors
$\Vec{x}_j$ of the system
\begin{equation}\tag{C}\label{eq:cone-recurrence}
 \Vec{x}_0=P\Vec{\lambda}_0,\qquad
 \Vec{x}_i=\Vec{x}_{i-1}+D_i\Vec{\lambda}_i\quad(1\le i\le j),
\end{equation}
where $\Vec{x}_i\in\QQ_{\ge0}^3$ and
$\Vec{\lambda}_i\in\QQ_{\ge0}^{n_i}$ for $0\le i\le j$.
In particular $F_0=\Cone(P)$. Write
$\widehat{\Vec{v}}=\Vec{v}/\|\Vec{v}\|_1$ for $\Vec{v}\ne\Vec{0}$.

\begin{definition*}[Angular endpoints]
For distinct $r,s\in[3]$ put
$\Vec{v}(t)=t\Vec{e}_r+(1-t)\Vec{e}_s$ and
$I=\{t\in[0,1]:\Vec{v}(t)\in F_j\}$.
If $I\ne\varnothing$, then $\Vec{a}=\Vec{v}(\min I)$ is an
\emph{angular endpoint}. Its \emph{outer} and \emph{inner}
approximations are points $\Vec{v}(t^-)$ and $\Vec{v}(t^+)$
with $0\le t^-\le\min I$ and $t^+\in I$, respectively.
\end{definition*}

Exchanging $r$ and $s$ gives the other endpoint, counting a singleton
twice. Thus two cuts have at most twelve endpoints. We use small
outer vectors to solve the matching equations and integer solutions
of~\eqref{eq:cone-recurrence} to supply the inner directions.

\Needspace{9\baselineskip}
\begin{restatable}{lemma}{approximateSequentialCones}\label{lem:alphabet65}
Consider one or two sequences $(P,D_1,\ldots,D_m)$ with
$m,n_0,\|P\|\le N$, $\|D_i\|\le A$ and at most $k$ distinct
$C_i$ in total, where $N,A\ge2$ and $k\ge1$.
For an absolute constant $c$ put $d(L)=(2+A+L)^{c(1+k^2)}$.
Fix an integer $L\ge10$ and select at most twelve angular endpoints
at arbitrary cuts. There are common integers
\mbox{$N\le H\le N^{d(L)}$} and \mbox{$1\le q\le N^{d(L)}$}
such that each selected $\Vec{a}$ at cut $j$ admits an outer approximation
$\widehat{\Vec{y}}$ and an inner approximation $\widehat{\Vec{w}}$
for nonzero $\Vec{y},\Vec{w}\in\NN^3$ satisfying
\[
 \|\Vec{y}\|_1\le H,\qquad \|\Vec{w}\|_1=q,\qquad
 \|\widehat{\Vec{y}}-\widehat{\Vec{w}}\|_1\le H^{-L}.
\]
There is a nonnegative integer solution of~\eqref{eq:cone-recurrence} with
$\Vec{x}_j=\Vec{w}$ and
$\max_{0\le i\le j}\{\|\Vec{x}_i\|,\|\Vec{\lambda}_i\|\}\le N^{d(L)}$.
Both approximations are exact on axes, and
$\widehat{\Vec{y}}=\Vec{a}$ implies $\widehat{\Vec{w}}=\Vec{a}$.
\end{restatable}

The next lemma gives the precision needed to replace two outer
directions by inner ones while preserving their weighted sum.

\Needspace{6\baselineskip}
\begin{restatable}{lemma}{interpolateConeEndpoints}\label{lem:trace-interpolation}
Let $\Vec{a}',\Vec{b}'$ lie on the segment $[\Vec{a},\Vec{b}]$ and let $\lambda,\mu>0$.
If
\[
 \max\{\|\Vec{a}'-\Vec{a}\|_1,\|\Vec{b}'-\Vec{b}\|_1\}
 <\frac{\min\{\lambda,\mu\}}{\lambda+\mu}\|\Vec{a}-\Vec{b}\|_1,
\]
then $\Vec{a}',\Vec{b}'$ are distinct and occur in this order from
$\Vec{a}$ to $\Vec{b}$. There are $\lambda',\mu'>0$ with
\mbox{$\lambda'+\mu'=\lambda+\mu$} and
$\lambda'\Vec{a}'+\mu'\Vec{b}'=\lambda\Vec{a}+\mu\Vec{b}$.
\end{restatable}

Appendix~\ref{sec:angles59} constructs the approximations using
axes as temporary inputs. Appendix~\ref{sec:trace-matching}
proves Lemma~\ref{lem:trace-interpolation} and uses it to supply
these axes, completing the proof of Lemma~\ref{lem:alphabet65}.

%% file: contents/5-Restoration.tex
\section{Reduction to low-dimensional segments}\label{sec:restoration}

We prove Theorem~\ref{thm:restoration}. We process the instance
from both ends, replacing a prefix of dimension at most two by a
hybrid set as in Section~\ref{sec:hybrid-segments}. For ends with three varying coordinates,
Section~\ref{sec:cone-approximation} lets us match their growth
through the remaining SCCs.

\subsection{Proof of Theorem~\ref{thm:restoration}}\label{sec:reduction-proof}

We first bound the number and size of the segments obtained by
reducing the instance from both ends. Section~\ref{sec:both-ends}
outlines the construction and Appendix~\ref{app:restoration}
gives the proof.

\Needspace{7\baselineskip}
\begin{restatable}[Reduction from both ends]{lemma}{reductionFromBothEnds}\label{lem:stop60}
There is a polynomial $f$ with nonnegative integer coefficients
such that for every reachable sequential $4$-VASS instance
$\mathcal I=(\mathcal V,p(\Vec{x}),q(\Vec{y}))$ with no witnessing
run of length at most $2^{2^{f(|\mathcal I|)}}$, there is a reachable
sequential $4$-VASS instance $\mathcal I'=(\mathcal V',p'(\Vec{x}),q'(\Vec{y}))$
satisfying the following conditions.
\begin{enumerate}[nosep]
\item $\mathcal I'$ admits a partition into at most $f(|\mathcal I|)$
segments of dimension at most three.
\item $\Size(\mathcal I')$ and the norm of each rigidity constraint
are at most $2^{2^{f(|\mathcal I|)}}$.
\item Every witnessing run of $\mathcal I'$ projects to one of
$\mathcal I$ without increasing its length.
\end{enumerate}
\end{restatable}

The construction in Appendix~\ref{sec:finish-reduction} also identifies
the encoding that produced each three-dimensional segment. This lets
us apply Lemma~\ref{lem:encoded-cones} before merging segments.

\begin{proof}[Proof of Theorem~\ref{thm:restoration}]
Let $f$ be the polynomial of Lemma~\ref{lem:stop60} and put
$M=2^{2^{f(|\mathcal I|)}}$. If there is no witnessing run of
length at most $M$, use the instance $\mathcal I'$ and partition constructed
in the proof of that lemma (Appendix~\ref{sec:finish-reduction}).

Before merging, all SCCs containing a cycle in any one
three-dimensional segment are retained intact from a single
encoding of a subgraph of $\mathcal V$. The form is nonnegative
on every cycle effect of that subgraph. After preprocessing rigid
coordinates and before selecting SCCs, the encoding still uses an
integer interval. By Lemma~\ref{lem:encoded-cones}, these SCCs have
size at most $\Size(\mathcal V)$ and at most $n(2n+1)$ distinct
cycle cones per segment, where $n$ counts the input controls.
An SCC without a cycle has size two and cone $\{\Vec{0}\}$.
Thus the total number of distinct cycle cones in three-dimensional
segments is at most $f(|\mathcal I|)n(2n+1)+1$.

Merge each maximal sequence of adjacent segments with common
direction space $W$.
Across a joining bridge $\pi$ from $q_L$ to $p_R$,
$A_{q_L}+\Eff(\pi)=A_{p_R}$ since both spaces have direction $W$
and contain the reference vector at $p_R$. All cycle effects lie
in $W$, so the first segment's constraints propagate throughout
the merged segment by Lemma~\ref{lem:propagation}. This preserves
the affine spaces, guards, SCCs and projection.

The resulting partition is refined. Each defining vector has norm
at most $M$ and each simple path has variation at most
$\Size(\mathcal I')\le M$. Hence the propagated readings have
absolute value at most $M+M^2\le 2^{2^{f(|\mathcal I|)+2}}$.
Since $n=O(|\mathcal I|)$ and $\Size(\mathcal V)\le2^{O(|\mathcal I|)}$,
a polynomial with nonnegative integer coefficients dominating
$f(|\mathcal I|)+2$, $f(|\mathcal I|)n(2n+1)+1$ and
$\log_2\Size(\mathcal V)$ suffices.
\end{proof}

\subsection{Reduction from both ends}\label{sec:both-ends}

Fix a reference run. We remove prefixes from the left and, in
the reverse VASS, suffixes from the right. We start with singleton
endpoints. Until a signed representation is needed, the reference
run witnesses reachability in the extended instance on the
underlying linear sets.

\begin{proof}[Proof sketch of Lemma~\ref{lem:stop60}]
\leavevmode\par\nobreak
\noindent\textbf{Linear reductions and lifts (Appendix~\ref{sec:prefix-four}).}
We describe the left end. To restore a removed prefix we adapt
the lifting condition of~\cite[Definition~3.4]{LEP}.

\begin{definition*}
Let $\mathcal U$ be a $d$-VASS with controls $r,r'$, and let
$\mathcal X=\Vec{b}+P^*$ and $\mathcal X'=\Vec{b}'+(P')^*$
be linear sets in $\NN^d$.
A \emph{linear reduction} from $r(\mathcal X)$ to $r'(\mathcal X')$
in $\mathcal U$ specifies a set of coefficient vectors
$\Vec{\lambda}'\in\NN^{|P'|}$ for which we require a \emph{lift},
i.e., a run
\[
 r(\Vec{b})\xrightarrow{\pi} r'(\Vec{b}'+P'\Vec{\lambda}')
 \quad\text{in }\mathcal U[+P].
\]
\end{definition*}

The counts of the marked source loops form the coefficient vector
$\Vec{\lambda}$ returned by the lift. Moving these loops first
and deleting them gives a run from
$r(\Vec{b}+P\Vec{\lambda})$ through $\mathcal U$ by the proof of
Lemma~\ref{lem:augmented}(1). Lifts compose when the returned
coefficient vector satisfies the conditions at the preceding cut.

In this section and Appendix~\ref{app:restoration} we use the
following convention at every cut where~\eqref{eq:repetition-bounds}
is not imposed.
A hybrid set $\mathcal H=\Vec{b}+P^{\le\Vec{w},\budgetcap}$ specifies
which coefficient vectors must lift. The reference vector belongs to the underlying
linear set $\mathcal X$ and may lie outside $\mathcal H$.
Two representations of the same vector may have different weights,
so we test the returned coefficient vector.

\paragraph*{Testing diagonality (Appendix~\ref{sec:access-four}).}
Put $I=I(\mathcal X)=\Supp(P)$. We need growth on $J=[4]\setminus I$.

\begin{definition*}[Increasing and positive cycles in a projection]
For $\varnothing\ne J\subseteq[d]$, a cycle $\gamma$ at $r$ is
\emph{$J$-increasing} at $r(\Vec{b})$ if
$\Vec{b}_J\ge\Drop(\gamma)_J$ and
$\Eff(\gamma)_J\ge\Vec{0}$ with $\Eff(\gamma)_J\ne\Vec{0}$.
It is \emph{$J$-positive} there if it also satisfies
$\Eff(\gamma)_J\gg\Vec{0}$.
\end{definition*}

Test diagonality of $r(\Vec{b})$ in $\mathcal V_\ast[+P]$ for the first
remaining SCC $\mathcal V_\ast$. By Lemma~\ref{lem:augmented}(2) we need a
$J$-positive cycle, or the empty word if $J=\varnothing$.
We call it the \emph{access word}. Enough inlet periods cover
its drop on $I$ and give a strict gain there. We count these
copies when lifting.

\paragraph*{Failure of diagonality (Appendix~\ref{sec:failure-four}).}
We seek two bounded coordinates to encode. If $|J|=2$,
Lemma~\ref{lem:two-supported} bounds both until the ends meet or
a $J$-increasing cycle permits a \emph{support increase}
$I(\mathcal X)\subsetneq I(\mathcal X')$.

Otherwise apply Lemma~\ref{lem:access-or-bounds} to the projection
onto $J$. Either the projected cycle cone contains a strictly
positive vector, or there is a nonzero $\Vec{\nu}\in\NN^4$
supported on $J$ with $\Inner{\Vec{\nu},\Eff(\theta)}\le0$ for
every cycle $\theta$ of $\mathcal V_\ast$. In the latter case erasing cycles
bounds every coordinate in $\Supp(\Vec{\nu})$.

\smallskip\noindent
\textbf{(B1)} In the first case some $j\in J$ stays bounded on
the reference visit. Lemma~\ref{lem:band65} splits the visit into
a prefix, at most one edge and a suffix in a subgraph with no
cycle of positive $j$-effect. On a nonempty prefix we encode
$x_j$ and a second bounded coordinate in $J$.

\smallskip\noindent
\textbf{(B2)} If $|\Supp(\Vec{\nu})|\ge2$, encode two such coordinates throughout the visit.

\smallskip\noindent
\textbf{(B3)} If $\Supp(\Vec{\nu})=\{j\}$, encode $x_j$.
Every cycle of $\mathcal V_\ast$ has nonpositive $j$-effect.

After encoding two coordinates in $J$, the reference prefix selects
a sequential sub-VASS $\mathcal U$. Cycle effects and inlet periods
vanish on both, so $\mathcal U[+P]$ is geometrically $2$-dimensional.
Lemma~\ref{lem:prefix-plane} gives a hybrid set at the exit with
unit weights. Either the cap is infinite or the base bound is
independent of the chosen cap.

\paragraph*{Continuing with one rigid coordinate (Appendix~\ref{sec:59-direction}).}
On the suffix of \textup{(B1)} and in \textup{(B3)}, encoding $x_j$
leaves three coordinates, called \emph{live}. The augmented VASS can now have
geometric dimension three, beyond the scope of Lemma~\ref{lem:prefix-plane}.
If any SCC remains, the reductions of
Proposition~\ref{prop:rigid-extension} reach the exit, increase the
support or give full support on the three live coordinates.
In the last case the sum of the periods translates the entire
$j$-rigid segment without changing any
$j$-reading. We carry this growth until a $\{j\}$-positive cycle
supplies the last gain or the ends meet.

If all cycles preserve $x_j$, repeat the test on the other three
coordinates. Otherwise a visit may traverse many SCCs after encoding.
Only cycles of zero $j$-effect survive. If their effects and the
inlet periods span at most a plane, Lemma~\ref{lem:prefix-plane}
applies. Lemma~\ref{lem:neutral-plane} treats a plane of cycle
effects with a single supported axis outside it. In rank three
we either construct a walk visiting the cycle bases in a prescribed
order or follow the reference order. Both constructions use three
independent cycles to correct the final displacement
(Lemma~\ref{lem:three-cycle-correction}).

With full live support the final reduction may require a minimum
number of copies of selected periods to cover fixed paths and the
correction. In~\eqref{eq:repetition-bounds} only coefficient vectors meeting
this lower bound and the cap must lift. The reference vector may
then have only a signed integer representation. This suffices for
the affine equations, and~\eqref{eq:source-error} bounds its
negative contribution to the dual argument. We use such a cut
only at a meeting or in the central calculation.

\paragraph*{Matching the growth at both ends (Appendix~\ref{sec:central-interval}).}
The ends \emph{meet} if no SCC remains. We then keep the segments
and the guarded bridge. Otherwise both diagonality tests have
succeeded. We replace the two ends by loops at the entrance and
exit of the remaining \emph{central interval}. For an end with
three live coordinates the loop updates use the outer integer
vectors of Lemma~\ref{lem:alphabet65}. After solving the central
equations, Lemma~\ref{lem:trace-interpolation} lets us replace
each positively weighted pair by a combination of inner vectors
with integer solutions of~\eqref{eq:cone-recurrence}.

\begin{definition*}[Wideness {\cite{CJLO,LEP}}]
A sequential $d$-VASS $\mathcal V$ is \emph{wide} if
$\SeqCone(\mathcal V)=\QQ_{\ge0}^d$, and \emph{non-wide} otherwise.
\end{definition*}

We test wideness on the augmented central VASS.
In the wide case, Proposition~\ref{prop:wide-centre} balances
the two strictly positive gains and lifts a small integral
solution to a short run. In the non-wide case,
Proposition~\ref{prop:nonwide-centre} separates a missing unit
vector from the sequential cone. This gives a nonzero dual vector
in each central SCC whose inner product with the counters stays
bounded on the reference run. Encoding this value leaves dimension
three.

\paragraph*{Completing the proof (Appendix~\ref{sec:link60}).}
Each end gains support at most four times.
Lemma~\ref{lem:local-calculations} counts the reductions between
increases. Proposition~\ref{prop:recursive-bound} uses this count
to choose the coefficient bounds before the tests and to bound
the cost of lifting. The hypothesis excludes a short run.
At a meeting or in the non-wide case we encode the bounded forms
and keep the sequential sub-VASS selected by the reference run.
Forgetting the copies and erasing auxiliary zero edges gives the
projection in Lemma~\ref{lem:stop60}(3).
\end{proof}

%% file: contents/6-Flows.tex
\section{Small solutions and duality for ordered homogeneous systems}\label{sec:homogeneous}

In case~\textup{(2)} of Theorem~\ref{thm:restoration}, a segment
may contain doubly exponentially many SCCs. We seek increases in
cycle counts that agree on the change at each common boundary.
The prescribed counts must increase strictly, and the changes
at all intermediate cuts must be nonnegative. With one balance
per SCC the number of rows can already be doubly exponential.
The dependence on this number in Lemma~\ref{lem:fixedrows}\textup{(2)}
would cost an extra exponential in the worst case.

Section~\ref{sec:cone-approximation} treats one sequence of cones in
three coordinates. Here each block can lie in a different subspace of
$\QQ^4$ of dimension at most three. Consecutive blocks must agree on a
common vector in at most two independent directions. We bound the
coefficients needed for a positive solution, then bound dual vectors
when positivity fails. Section~\ref{sec:flows-vass} applies the two
bounds to sequential VASS.

\Needspace{7\baselineskip}
\subsection{Ordered homogeneous systems}\label{sec:ordered-systems}
Let $D=[D_1\mid\cdots\mid D_s]\in\ZZ^{4\times N}$, where $s\ge1$.
Write each block as
\[
 D_i=[D_i^-\mid D_{i,1}\mid\cdots\mid D_{i,m_i}\mid D_i^+\mid D_i^{\rm bas}],
 \qquad m_i\ge1,\qquad d_i=\Rank D_i\le3 .
\]
The entrance and exit matrices $D_i^-,D_i^+$ are nonnegative.
The $d_i$ direction columns of $D_i^{\rm bas}$ are nonnegative
and form a basis of $\Span(D_i)$ over $\QQ$.
The columns of $D_{i,j}$ are the increments at \emph{position}
$(i,j)$. A \emph{cut} is a boundary before or after a position.
Write $g=\sum_i m_i$ for the number of positions.
Submatrices may have no columns. Equal columns retain distinct
indices. For $i<s$ we require $D_i^+=D_{i+1}^-$ and
$\Rank D_i^+\le2$. Both copies count towards $N$.

Assign a vector $\Vec{\lambda}\in\QQ_{\ge0}^N$ of coefficients
to the columns of $D$. Denote the subvectors by the same indices
as the submatrices. Set $\Vec{\lambda}_i^{\rm bas}=\Vec{0}$ for
all $i$ and $\Vec{\lambda}_i^+=\Vec{\lambda}_{i+1}^-$ for $i<s$.
The exterior vectors $\Vec{\lambda}_1^-,\Vec{\lambda}_s^+$ are independent.
The prefix at cut $j$ of block $i$ is
\[
 \Vec{x}_{i,j}=D_i^-\Vec{\lambda}_i^-+
      \sum_{\ell=1}^j D_{i,\ell}\Vec{\lambda}_{i,\ell}
 \qquad (0\le j\le m_i).
\]
A \emph{homogeneous flow} consists of these coefficients and prefixes
with all prefixes nonnegative and each final prefix equal to
$D_i^+\Vec{\lambda}_i^+$. It is \emph{integral} if all coefficients
and prefixes are integral.

Let $\mathcal L$ be a finite list of linear forms, each selecting
one coefficient, one prefix coordinate or a sum over a subset of
the entries of one $\Vec{\lambda}_{i,j}$. We distinguish a test on
an individual coefficient from a subset sum even for a singleton,
since Section~\ref{sec:flows-vass} treats them differently
when deleting positions. A flow is \emph{positive}
if $L(\Vec{\lambda})>0$ for every $L\in\mathcal L$.
By common rescaling, a positive flow exists exactly when the system
\begin{equation}\label{eq:ordered-rate-matrix}
 \Vec{x}_{i,j}\ge\Vec{0},\qquad
 \Vec{x}_{i,m_i}=D_i^+\Vec{\lambda}_i^+,\qquad
 L(\Vec{\lambda})\ge1\quad(L\in\mathcal L)
\end{equation}
has a rational solution. In particular,
$\Vec{x}_{i,m_i}=\Vec{x}_{i+1,0}$ for $i<s$.

Even in a single block of rank one, the prefix constraints can
have arbitrarily large rank. Taking $D_{1,j}=[\Vec{e}_1]$ at every
position gives a unit lower triangular matrix on the coefficients.
We instead exploit repetition among the cones
$C_{i,j}=\Cone(D_{i,j})$ generated by the columns of $D_{i,j}$.
Two positions have the same \emph{type} if their cones coincide.

\paragraph{Parameters.}
Let $\mathcal P_3$ consist of the positions in blocks of rank three.
For integers $k,a_0,B\ge2$ we use the following bounds on $D$,
with $\mathcal E\subseteq\mathcal P_3$.
\newcommand{\uniformFlowAssumptions}{%
\begin{alignedat}{2}
 s &\le k, &\qquad
 \bigl|\{C_{i,j}:(i,j)\in\mathcal P_3\setminus\mathcal E\}\bigr|&\le k,\\
 |\mathcal P_3|&\le 2^{a_0}-2, &\qquad
 \max\bigl\{|\mathcal E|,\max_{(i,j)\in\mathcal P_3}\|D_{i,j}\|\bigr\}&\le a_0,
 \qquad \|D\|\le B .
\end{alignedat}}
\begin{equation}\tag{S}\label{eq:flow-bounds}
 \uniformFlowAssumptions
\end{equation}
Thus $\mathcal E$ allows positions of additional types.
The bound on $|\mathcal P_3|$ places no restriction on the lengths
of blocks of rank at most two.
In both estimates below we write
$s_0=(2+a_0+k)^{(k+1)^C}$, where $C$ is an absolute constant.

\Needspace{10\baselineskip}
\begin{restatable}[Small integral solutions]{proposition}{coupledSmallRates}\label{prop:rates69}
Under~\eqref{eq:flow-bounds}, consider system~\eqref{eq:ordered-rate-matrix}
with two additional conditions
\[
 \Inner{\Vec{u}^-,\Vec{x}_{1,0}}\bowtie_- 0,\qquad
 \Inner{\Vec{u}^+,\Vec{x}_{s,m_s}}\bowtie_+ 0,
\]
where $\Vec{u}^\pm\in\ZZ^4$, $\|\Vec{u}^\pm\|\le B$ and
$\bowtie_\pm\in\{=,\ge,>\}$ are chosen independently.
Let $r$ count the strict conditions among these two.
If the system has a rational solution, it has an integral solution with
\[
 \max\left\{\|\Vec{\lambda}\|,\;
            \max_{i,\,0\le j\le m_i}\|\Vec{x}_{i,j}\|,\;
            \max_{i,\,1\le j\le m_i}\|\Vec{\lambda}_{i,j}\|_1
     \right\}\le (|\mathcal L|+r)(2B)^{s_0^c}
\]
for absolute constants $C,c\ge1$.
\end{restatable}

A bound on a flow controls all three quantities on the left,
including the sum of the coefficients at each position.
The endpoint conditions let us retain prescribed signs when
restricting the system to an interval. Setting $\Vec{u}^\pm=\Vec{0}$
and using equality recovers the original system.
Appendix~\ref{sec:ratesX} proves Proposition~\ref{prop:rates69}
by matching prefixes and suffixes for one strict inequality at
a time and adding the resulting integral solutions.

\subsection{Ordered sequences of dual vectors}\label{sec:ordered-duals}

We now characterize when system~\eqref{eq:ordered-rate-matrix}
has no rational solution. In that case some $L\in\mathcal L$ vanishes
on every homogeneous flow. We first give a dual certificate for this
vanishing and then ask when we can find small integral dual vectors
that take both signs.

For each block $i$ put
\[
 W_i=\Span(D_i),\qquad K_i=W_i\cap\QQ_{\ge0}^4,\qquad
 E_i^\pm=\Cone(D_i^\pm).
\]
The direction columns give $\Span K_i=W_i$.
For $i<s$ put $G_i=E_i^+=E_{i+1}^-\subseteq K_i\cap K_{i+1}$.

\begin{definition*}[Ordered sequence of dual vectors]
An \emph{ordered sequence of dual vectors} assigns
$\Vec{p}_{i,j}\in W_i$ to each position $(i,j)$ so that
\begin{align*}
 \Inner{\Vec{p}_{i,j},C_{i,j}}&\ge0 &&(1\le j\le m_i),\\
 \Inner{\Vec{p}_{i,j+1}-\Vec{p}_{i,j},K_i}&\ge0 &&(1\le j<m_i),\\
 \Inner{\Vec{p}_{i+1,1}-\Vec{p}_{i,m_i},G_i}&\ge0 &&(i<s),\\
 \Inner{\Vec{p}_{1,1},E_1^-}&\ge0,\qquad
 \Inner{\Vec{p}_{s,m_s},E_s^+}\le0 .
\end{align*}
The sequence is \emph{nonzero} if some $\Vec{p}_{i,j}\ne\Vec{0}$.
A dual vector $\Vec{p}\in W_i$ is \emph{mixed} if
$\Inner{\Vec{p},K_i}$ contains both positive and negative values.
It is \emph{integral} if $\Vec{p}\in\ZZ^4$.
\end{definition*}

\paragraph{Separation.}
In a homogeneous flow every prefix of block $i$ lies in $K_i$.
Express each internal cut
vector as a nonnegative combination of the primitive generators of
the extreme rays of $K_i$. At the ends of a block use the given
columns of $D_i^-$ and $D_i^+$. Use the same coefficients on both
sides of each cut. Collect these coefficients and the increment
coefficients in $\Vec{z}\ge\Vec{0}$, omitting the fixed zeros.
Write $R\Vec{z}=\Vec{0}$ for the equations
\[
 \Vec{x}_{i,j-1}+D_{i,j}\Vec{\lambda}_{i,j}-\Vec{x}_{i,j}=\Vec{0}
 \qquad (1\le i\le s,\ 1\le j\le m_i).
\]
These equations describe exactly the homogeneous flows. Each
$L\in\mathcal L$ now reads $\Inner{\Vec{\ell}_L,\Vec{z}}$ with
$\Vec{\ell}_L\ge\Vec{0}$.

Stack the dual vectors in the order of the equations to form
$\Vec{p}$. The \emph{charge} of a column of $R$ is its inner product
with $\Vec{p}$. An increment column $\Vec{v}$ has charge
$\Inner{\Vec{p}_{i,j},\Vec{v}}$. A cut generator $\Vec{v}$ has charge
$\Inner{\Vec{p}_{\rm right}-\Vec{p}_{\rm left},\Vec{v}}$, taking
the missing vector at either end to be zero. Thus
$R^\top\Vec{p}\ge\Vec{0}$ expresses exactly the inequalities above.

\Needspace{6\baselineskip}
\begin{lemma}[Separation]\label{lem:flow-separation}
System~\eqref{eq:ordered-rate-matrix} has no rational solution if
and only if for some $L\in\mathcal L$ there is an ordered sequence
of integral dual vectors $\Vec{p}$ satisfying
$R^\top\Vec{p}\ge\Vec{\ell}_L$.
If $\Vec{\ell}_L\ne\Vec{0}$, every such sequence is nonzero.
\end{lemma}

\begin{proof}[Proof of Lemma~\ref{lem:flow-separation}]
The inequality forces
$0=\Inner{\Vec{p},R\Vec{z}}\ge\Inner{\Vec{\ell}_L,\Vec{z}}\ge0$
for every flow.
Conversely, if each form were positive on some flow, adding these
flows would make all the forms positive. Hence for some $L$ the
system
\[
 R\Vec{z}=\Vec{0},\qquad
 \Inner{\Vec{\ell}_L,\Vec{z}}-u=1,\qquad \Vec{z}\ge\Vec{0},\quad u\ge0
\]
has no solution. By Farkas' lemma there are rational multipliers
$\Vec{p}$ and $\alpha>0$ with $R^\top\Vec{p}\ge\alpha\Vec{\ell}_L$.
Divide by $\alpha$ and orthogonally project each component at
$(i,j)$ onto $W_i$. These projections are rational and preserve
every charge, since the columns in the corresponding equation
belong to $W_i$. Clearing denominators by a common positive integer
preserves the inequality because $\Vec{\ell}_L\ge\Vec{0}$.
A positive entry of $\Vec{\ell}_L$ forces a nonzero dual vector.
\end{proof}

A nonzero sequence alone can coexist with a positive flow.
For example, take one block with direction columns $\Vec{e}_1,\Vec{e}_2$.
Use the single column $\Vec{e}_1+\Vec{e}_2$ for the entrance,
the only increment and the exit. Prescribe positivity of these
three coefficients. The values $1,1,2$ give a positive flow,
yet the mixed vector $(1,-1,0,0)^\top$ gives zero charge to every column
of $R$.

\paragraph{Mixed integral dual vectors.}
Lemma~\ref{lem:flow-separation} gives no norm bound and allows
zero vectors at some positions. We seek a bounded sequence on
consecutive whole blocks in which every vector is mixed.
For each block, omitting its index, consider the condition
\begin{equation}\tag{A}\label{eq:segment-access}
 (E^-+C_1)\cap\operatorname{relint}K\ne\varnothing,\qquad
 (E^+-C_m)\cap\operatorname{relint}K\ne\varnothing .
\end{equation}
We call this \emph{access from both ends}. By~\eqref{eq:relative-support}
the two conditions require vectors in $K$ positive on $\Supp K$.
On restricting to an interval of blocks, use the columns at each
newly exposed end independently of the omitted blocks.

\begin{restatable}[Mixed integral dual vectors on consecutive blocks]{theorem}{coupledPricing}\label{thm:coupled-price}
Assume~\eqref{eq:flow-bounds}, access from both ends in each block,
and $G_i=K_i\cap K_{i+1}$ for $i<s$.
If a nonzero ordered sequence of dual vectors exists, some nonempty
interval of whole blocks admits an ordered sequence of mixed
integral dual vectors with
\[
             \max_{i,j}\|\Vec{p}_{i,j}\|\le (2B)^{s_0^c}
\]
for absolute constants $C,c\ge1$.
\end{restatable}

Appendix~\ref{sec:priceX} takes a shortest interval admitting
a nonzero sequence. Access forces every vector on it to be mixed.
The resulting sequence need not retain the strict charge used
in Lemma~\ref{lem:flow-separation}.

\paragraph{Size of the bounds.}
For fixed $k,a_0$ the factor $(2B)^{s_0^c}$ is polynomial in $B$.
The flow bound is linear in the number of strict requirements.
More generally suppose that, for $t\ge2$, $k$ is polynomial in $t$,
$a_0$ is at most singly exponential and $B$ at most doubly exponential.
Then
\[
 \log_2(s_0^c)=c(k+1)^C\log_2(2+a_0+k)\le\PolyF{t},
 \qquad s_0^c\log_2(2B)\le 2^{\PolyF{t}}.
\]
If $g,N$ are also at most doubly exponential in $t$, both
constructions give doubly exponential bounds even for an arbitrarily
long test list. In a given solution choose one positive summand
per required subset sum. After removing duplicates there are at most
$N+4(g+s)$ required coefficients and prefix coordinates. Apply
Proposition~\ref{prop:rates69} to these tests with the same two
endpoint conditions. Every original test is then positive.

\subsection{Homogeneous flows in sequential VASS}\label{sec:flows-vass}

We test positivity on all SCCs of a sequential $4$-VASS.
If the test succeeds we may compress the sequence before choosing
an integral flow. If it fails we keep every SCC in the selected segments.

In a refined partition take $s\ge1$ consecutive segments joined by two-dimensional gates. Write
\[
 \mathcal V=(\mathcal V^{(1)})\pi_1\cdots\pi_{s-1}(\mathcal V^{(s)}),
 \qquad
 \mathcal V^{(i)}=(\mathcal V_{i,1})\tau_{i,1}\cdots
                 \tau_{i,m_i-1}(\mathcal V_{i,m_i}).
\]
Here $\mathcal V_{i,j}$ is the $j$th SCC of segment $i$, with
transition set $T_{i,j}$ and set of simple cycles $\Theta_{i,j}$.
The bridges may be fixed words. For the direction space $W_i$ of
$\mathcal V^{(i)}$ put $K_i=W_i\cap\QQ_{\ge0}^4$ and assume
$W_i=\Span K_i$. The gate between segments $i$ and $i+1$ has
cone $G_i=K_i\cap K_{i+1}$.

Use one block $D_i$ per segment in~\eqref{eq:ordered-rate-matrix}.
For $D_i^{\rm bas}$ choose a basis of $W_i$ consisting of primitive
generators of extreme rays of $K_i$. Put
\[
 D_{i,j}=\bigl[\,\Eff(\theta)\,\bigr]_{\theta\in\Theta_{i,j}},
 \qquad C_{i,j}=\Cone(D_{i,j})=\Cone(\mathcal V_{i,j}).
\]
The columns lie in $W_i$ by Lemma~\ref{lem:propagation}.
Distinct cycles index distinct columns, even for equal effects.
A fixed bridge preserves the change in the counter vector, so
$D_i^+=D_{i+1}^-$ lists the primitive extreme ray generators of $G_i$.
The columns of $D_1^-$ and $D_s^+$ generate the allowed changes
in $K_1$ and $K_s$ at the two ends. A fixed end has no columns.

Each $\Vec{\lambda}_{i,j}$ specifies a nonnegative circulation
in $\mathcal V_{i,j}$. Let $S_{i,j}\subseteq\Theta_{i,j}$ be the
cycles whose coefficients must individually be positive.

\Needspace{10\baselineskip}
\begin{definition*}[Positive homogeneous flow]
A homogeneous flow for $\mathcal V$ is \emph{positive} if
\begin{equation}\tag{V}\label{eq:vass-positivity}
\begin{aligned}
 \sum_{\theta\in\Theta_{i,j}:\,e\in\theta}
          \Vec{\lambda}_{i,j}(\theta)&>0
        &&(e\in T_{i,j}),\\
 \Vec{x}_{i,j}(h)&>0
        &&(j\in[m_i-1],\ h\in\Supp K_i),\\
 \Vec{x}_{i,m_i}(h)&>0
        &&(i<s,\ h\in\Supp G_i),\\
 \Vec{\lambda}_{i,j}(\theta)&>0 &&(\theta\in S_{i,j}),\\
 \Vec{\lambda}_1^-&\gg\Vec{0},\qquad
 \Vec{\lambda}_s^+\gg\Vec{0}.
\end{aligned}
\end{equation}
Let $\mathcal L$ list the forms in~\eqref{eq:vass-positivity}.
Write $r_0$ for the number of scalar inequalities in the last two lines.
\end{definition*}

Equal columns of $D_1^-$ or $D_s^+$ count separately in $r_0$.
Edge counts are subset sums even for singleton sets.

Segment $i$ has \emph{access from both ends} precisely when each of
$\Cone(D_i^-)+C_{i,1}$ and $\Cone(D_i^+)-C_{i,m_i}$ contains
a vector in $K_i$ positive on $\Supp K_i$.

\paragraph{Compression in rank two.}
In a two-dimensional segment, positions from the initial decomposition
are \emph{static} and those created by later encodings are \emph{dynamic}.
Merging planes preserves these designations. Mark all static positions,
both ends, the SCCs supplying access and each $j$ with $S_{i,j}\ne\varnothing$.
For each distinct dynamic cycle effect mark one position containing it.
Let $M_i$ be the set of marks.

\begin{definition*}[Compression]
A \emph{compression} of $(D,\mathcal L)$ selects $J_i\subseteq[m_i]$
for each $i\in[s]$ with
\[
\begin{aligned}
 J_i&=[m_i] &&(d_i\ne2),\\
 M_i&\subseteq J_i &&(d_i=2),\\
 |J_i\cap(a,b)|&\le2 &&(d_i=2,\ a,b\text{ consecutive in } M_i).
\end{aligned}
\]
For $J_i=\{j_1<\cdots<j_r\}$ replace $D_i$ by
\[
 D_i'=[D_i^-\mid D_{i,j_1}\mid\cdots\mid D_{i,j_r}
             \mid D_i^+\mid D_i^{\rm bas}].
\]
Obtain $\mathcal L'$ by applying~\eqref{eq:vass-positivity} to
the retained positions in order, counting identical tests at a
merged cut once. Keep all individual coefficient requirements.
\end{definition*}

Only the homogeneous system is compressed. Omitted SCCs keep
their fixed paths and their signed cycle counts move to marked SCCs
with the same effects (Appendix~\ref{sec:flow-traversal}).

\Needspace{11\baselineskip}
\begin{corollary}\label{cor:flow-vass}
Let $t\ge2$ be an integer. Suppose $\mathcal V$ has at most $t$ segments.
Assume its three-dimensional segments together contain at most $2^{2^t}$
SCCs, each of size at most $2^t$, with at most $t$ distinct cycle cones.
For some fixed increasing polynomial $p(t)\ge t$, both bounds hold with
\[
 F_t=\max\Bigl\{\|D_1^-\|,\|D_s^+\|,\max_i\LocSize(\mathcal V^{(i)})\Bigr\}^{2^{p(t)}}.
\]
\begin{enumerate}[nosep]
\item If a positive flow exists, some compression retaining $g'$ SCCs
admits a positive integral flow bounded by $(g'+r_0)F_t$.
\item If no positive flow exists and every segment has access from both ends,
some nonempty interval of whole segments admits an ordered sequence of
mixed integral dual vectors of norm at most $F_t$, one per original SCC.
\end{enumerate}
\end{corollary}
\begin{proof}
Let $B$ be the maximum in $F_t$. A simple cycle in an SCC
$\mathcal V_\ast=(Q,T)$ has effect of norm at most $|T|\|T\|\le\Size(\mathcal V_\ast)$.
Three independent rigidity or coordinate equations define the span
of each extreme ray of $K_i$ or $G_i$. Their minors give $\|D\|\le6B^3$.

For~\eqref{eq:flow-bounds} take $k=t$, $a_0=2^t+1$,
$\mathcal E=\varnothing$ and matrix norm bound $6B^3$.
Indeed $2^{2^t}\le2^{a_0}-2$ and each increment column in a
three-dimensional segment has norm at most $2^t$. Take common
constants $C,c$ in Proposition~\ref{prop:rates69} and
Theorem~\ref{thm:coupled-price}, increasing them if necessary.
Then $\log_2(s_0^c)\le c(t+1)^C(t+2)$.
Choose an increasing integer polynomial
$p(t)\ge c(t+1)^C(t+2)+4$. Since $B+4\le B^3$ and $12B^3\le B^7$,
$(B+4)(12B^3)^{s_0^c}\le B^{3+7s_0^c}\le F_t$.

For \textup{(1)}, Lemma~\ref{lem:uniform-cut-support} preserves positivity,
the direction bases and all three-dimensional segments.
Each retained SCC contributes at most $B$ edge tests and each internal
cut at most four coordinate tests. Thus $|\mathcal L'|\le r_0+(B+4)g'$,
and Proposition~\ref{prop:rates69} with zero endpoint forms gives
the bound on the compressed system.

For \textup{(2)}, every internal edge lies on a simple cycle, each
tested coordinate occurs in a generator of its cone and each tested
coefficient has its own variable. Thus Lemma~\ref{lem:flow-separation}
gives a nonzero dual sequence. Access gives~\eqref{eq:segment-access}
by~\eqref{eq:relative-support}. Apply Theorem~\ref{thm:coupled-price}
to the full system with $G_i=K_i\cap K_{i+1}$.
\end{proof}

%% file: contents/7-Preparation.tex
\Needspace{5\baselineskip}
\section{Linear reductions with coefficient constraints}\label{sec:main-preparation}

Fix a three-dimensional segment $\mathcal U$ of a sequential $4$-VASS.
Let $W$ be its direction space and $K=W\cap\QQ_{\ge0}^4$. Assume $W=\Span K$.
We work on an interval of $\mathcal U$ traversed by a reference run,
using the reversed VASS at the right end.

If the periods at each end have full support, their sum at each end
lies in $\operatorname{relint}K$ by~\eqref{eq:relative-support}.
Thus~\eqref{eq:segment-access} holds.
To enlarge the support we insert cycles in one or more SCCs.
We use the resulting linear set for the positivity test. Since
restoring the removed prefix may restrict the new coefficients,
we also keep a hybrid set containing the reference vector.

\Needspace{12\baselineskip}
\begin{definition*}[Independent endpoints]
An endpoint is \emph{independent} if, before imposing the run
equations, every admissible local coefficient vector can be combined
with every jointly admissible tuple of coefficient vectors at the other endpoints.
At such an endpoint $q(\Vec{x}^*)$ of the reference run we keep
\[
 \mathcal X=\Vec{a}+P^*,\qquad
 \mathcal H=\Vec{\beta}+Q^{\le\Vec{\omega},\budgetcap}.
\]
The underlying linear set of $\mathcal H$ is $\Vec{\beta}+Q^*$,
which need not equal $\mathcal X$. Both bases lie in $A_q$.
The $m_P$ periods of $P$ and the $m_Q$
periods of $Q$ belong to $(W\cap\NN^4)\setminus\{\Vec{0}\}$, with
\[
 \Cone(Q)\subseteq\Cone(P),\qquad
 \Vec{x}^*\in\mathcal H\cap(\Vec{a}+P\ZZ^{m_P}).
\]
The representation of $\Vec{x}^*$ in $P$ may require negative
coefficients. Every point of a new hybrid set must lift through
the removed prefix from some point of the preceding hybrid set
respecting all earlier weight bounds.
\end{definition*}

\paragraph{Coefficient constraints.}
Linear reductions use the lifts of Section~\ref{sec:both-ends}
with linear inequalities on the coefficients. Each end has one of two forms.
\begin{itemize}[nosep]
\item At an \emph{ordinary endpoint}, $\Vec{a}=\Vec{\beta}$ and
$Q$ is a designated sublist of $P$. Extend $\Vec{\omega}$ by zeros
on the remaining columns.
\item At an endpoint of the second type, pumping in
Section~\ref{sec:ordered-pumping} supplies four designated columns
$P_{\rm pump}$ of $P$, each positive on $\Supp(K)$. To lift, the sum
$T$ of their coefficients must satisfy $Z\le T\le MZ$ for integers $Z,M\ge1$.
\end{itemize}
Start with $\Vec{a}=\Vec{\beta}$, $P=Q$, the identity lift and the original
weight bound. Retain preimages under the rigidity equations and distinguish
equal columns of different origins. At each lift check the full returned
coefficient vector, including auxiliary copies and zeros for unused columns.

\paragraph{Size assumptions.}
Fix an integer $t\ge2$. Assume $\Size(\mathcal U)$ and the norm of
each rigidity constraint are at most $2^{2^t}$. Each SCC has size
at most $2^t$ and there are at most $t$ distinct cycle cones.

Fix $X\ge1$. A bound independent of $X$ is \emph{structural}.
A norm bound $C(1+X)$ with structural $C$ is \emph{affine in $X$}
and is at most $2CX$. Allow an error $e\ge0$ at each end, zero at
ordinary endpoints. Set $E=e_{\rm L}+e_{\rm R}$. For a structural
$H\le\hbound$ require
\[
 \|\Vec{a}\|\le HX,\qquad \|\Vec{\beta}\|\le H(X+e),\qquad
 \max\{\|P\|,\|Q\|,\|\Vec{\omega}\|\}\le H,
 \qquad Z\le HX\ \text{when prescribed}.
\]

\Needspace{9\baselineskip}
\begin{restatable}[Bounds at two independent endpoints]{proposition}{independentEndPreparation}\label{prop:independent-prep}
\samepage
Consider a nonempty interval of $\mathcal U$ with two independent
endpoints under the \hyperref[sec:main-preparation]{size assumptions}.
Write $\mathcal X,\mathcal Y$ for the left and right linear sets.
Suppose a reference run joins $\mathcal H_{\rm L}$ to $\mathcal H_{\rm R}$.
For some $C\le\hbound$ independent of $X,E$, the reference indices
and the weight caps, at least one of the following holds.
\begin{enumerate}[nosep]
\item \emph{Linear case.} A run joins $\mathcal X$ to $\mathcal Y$ with both
endpoint norms at most $CX$ and representations satisfying $T\ge Z$
wherever prescribed.
The bound is uniform in $M$ for fixed bounds on
the linear data and $Z/X$.
\item \emph{Hybrid case.} A run joins $\mathcal H_{\rm L}$ to
$\mathcal H_{\rm R}$ with both endpoint norms at most $C(X+E)$.
\end{enumerate}
\end{restatable}

In the linear case we check the upper bounds on $T$ and on weights
when lifting. Since the periods are nonzero and nonnegative, every
representation $\Vec{x}=\Vec{a}+P\Vec{\lambda}$ with
$\Vec{\lambda}\in\NN^{m_P}$ satisfies
$\|\Vec{\lambda}\|_1\le\|\Vec{x}\|_1\le4\|\Vec{x}\|$.
Thus the coefficient sum at the current cut is at most $4CX$.
We next bound the additional copies needed to restore a prefix.

\subsection{Pumping by a single cycle}\label{sec:prefix-lifting}

At an ordinary endpoint with incomplete support, put
$I=I(\mathcal X)$ and $J=\Supp(K)\setminus I$.
While looking for a $J$-increasing cycle, we fix the readings
on $J$ at selected cuts. This can leave a single direction
along which the endpoint may vary.

\Needspace{6\baselineskip}
\begin{definition*}[Private ray]
At a cut, fix the coordinates in $J$ to their reference values,
called the \emph{transverse readings}. Suppose
$\ker(\pi_J|_W)=\QQ\Vec{g}$ for a primitive $\Vec{g}\ge\Vec{0}$.
A \emph{private ray} is a ray $\Vec{a}+\NN\Vec{g}$ in the
resulting slice of $A_q\cap\NN^4$ at the cut control $q$.
It contains the reference vector and is used within one segment.
\end{definition*}

Suppose first that $I\ne\varnothing$.
At a cut with affinely bounded readings
on $J$, suppose a $J$-increasing cycle is available at the
reference configuration. On $J$ we can repeat this cycle as
often as we wish. On $I$ we use the old periods to cover its
drop.

Let $P$ be the old linear periods. Transfer the hybrid set
through the prefix to this cut, fixing the reference readings
on $J$. Write $\Vec{\beta}+Q^{\le\Vec{\omega},\budgetcap}$ for
the resulting set. Projection onto $J$ kills a nonzero column
of $P$, so $\dim\pi_J W\le2$. Since $W=\Span K$, the sum of
generators of $K$ projects to a strictly positive vector. Hence
Lemma~\ref{gain66} gives a short $J$-increasing cycle $\gamma$.
Choose $\Vec{p}\in\NN^{m_P}$ such that
\[
 (P\Vec{p})_I\ge\Drop(\gamma)_I,\qquad
 \Vec{d}=P\Vec{p}+\Eff(\gamma),\qquad \Vec{d}_I\gg\Vec{0}.
\]
Such a coefficient vector exists because the old periods support $I$.
Since $\Vec{d}_J=\Eff(\gamma)_J$ is nonnegative and nonzero,
the new linear set
\[
 \mathcal X_{\rm new}=\{\Vec{\beta}+Q\Vec{z}+P\Vec{u}+t\Vec{d}:
                    \Vec{z},\Vec{u}\ge\Vec{0},\ t\ge0\},
\]
with integral coefficients, satisfies
$I(\mathcal X)\subsetneq I(\mathcal X_{\rm new})$.
Keep the transferred hybrid set unchanged. Extend its weight
vector by zeros on the additional columns of the linear set. For
$\Inner{\Vec{\omega},\Vec{z}}\le\budgetcap$, lift $\Vec{\beta}+Q\Vec{z}$
through the prefix. Translate this lift by $P(\Vec{u}+t\Vec{p})$
and append $\gamma^t$.
Before each copy the reserve on $I$ covers its drop. On $J$
the preceding copies only increase the available readings.

If $I=\varnothing$, the old endpoint is a point. In this case
use only $\Vec{\beta}+Q\Vec{z}$ from the transfer. A nonzero
column of $Q$ already increases the pumping index.

\paragraph{Dropping a weight constraint.}
At an ordinary endpoint, $Q$ is a sublist of $P$ and the bases
agree. Thus the underlying linear set $\mathcal X^+$ of $\mathcal H$
satisfies
\[
 \mathcal H=\Vec{\beta}+Q^{\le\Vec{\omega},\budgetcap}
 \ \subseteq\ \mathcal X^+=\Vec{\beta}+Q^*
 \ \subseteq\ \mathcal X.
\]
Only the linear case uses this relaxation. In a hybrid lift we
always retain the original cap.
For example, the hybrid set
$\{(s,t,t,0)^\top:s,t\in\NN,\ t\le B\}$ with $B\in\NN$
has only one unbounded coordinate. Dropping $t\le B$ gives
a linear set of pumping index three. The coefficient $t$ must
be checked when lifting.

Following~\cite[Lemma~7.6]{LEP}, first bound the returned
endpoint in $\mathcal X$ independently of $\budgetcap$. This also
bounds its part in $\mathcal X^+$, by nonnegativity. If this
does not ensure the weight constraint, the cap itself is small
enough to fix the restricted coefficients.
Write $Q=(Q_0,Q_1)$ for the free and restricted periods, with
$\Vec{\omega}\in\NN^{m_Q}$ and
$\budgetcap\in\NN\cup\{\infty\}$. Put
$W_0=\max(1,\|\Vec{\omega}\|_\infty)$.

\Needspace{4\baselineskip}
\begin{lemma}[Testing a weight constraint]\label{lem:cap71}
Fix a reference point of $\mathcal H$ and an admissible coefficient
vector $(\Vec{z}_0^*,\Vec{z}_1^*)$ representing it.
Let $X\ge1$ and
$\|\Vec{\beta}\|_\infty\le C_\beta X$ with structural $C_\beta$.
Fix $A\ge1$ independently of $\budgetcap$.
If $\budgetcap\ge4W_0 AX$, then for every $\Vec{y}\in\mathcal X^+$
with $\|\Vec{y}\|_\infty\le AX$ and every representation
$\Vec{y}=\Vec{\beta}+Q\Vec{z}$ with $\Vec{z}\in\NN^{m_Q}$,
we have $\Inner{\Vec{\omega},\Vec{z}}\le\budgetcap$.
Otherwise the linear set
\[
  \mathcal X'=\Vec{\beta}'+Q_0^*\subseteq\mathcal H,\qquad
  \Vec{\beta}'=\Vec{\beta}+Q_1\Vec{z}_1^*
\]
contains the reference point and satisfies
$\|\Vec{\beta}'\|_\infty\le
\|\Vec{\beta}\|_\infty+4\|Q\|_\infty W_0 AX$.
\end{lemma}
\begin{proof}[Proof of Lemma~\ref{lem:cap71}]
The columns of $Q$ are nonnegative integers of one-norm at least one.
Thus every representation $\Vec{y}=\Vec{\beta}+Q\Vec{z}$ in
$\mathcal X^+$ satisfies
\[
 \Inner{\Vec{\omega},\Vec{z}}\le W_0\|\Vec{z}\|_1\le W_0\|Q\Vec{z}\|_1
       \le4W_0\|\Vec{y}\|_\infty.
\]
For $\budgetcap\ge4W_0 AX$ this proves the assertion even for
a coefficient vector chosen during lifting. Otherwise
$\|\Vec{z}_1^*\|_1\le\budgetcap<4W_0 AX$, giving the bound on the
new base. Fixing these restricted coefficients and varying only the
free ones preserves the weight bound and includes the reference coefficient vector.
\end{proof}

Apply the lemma with a structural $A$ bounding the returned
endpoint per unit of $X$ in the linear case. A continuation using
the retained hybrid sets or strips already has a representation
respecting the caps. Other representations of the same point
need no bound.

\paragraph{Returning the coefficients.}
To test the preceding weight constraint, we must also count the
old periods used to enable the cycle. In the linear case write
\[
 \Vec{y}=\Vec{v}+P\Vec{u}+t\Vec{d},\qquad
 \Vec{v}=\Vec{\beta}+Q\Vec{z},\qquad
 \Inner{\Vec{\omega},\Vec{z}}\le\budgetcap .
\]
For a transfer from a point, $\Vec{y}=\Vec{v}$ and all terms
involving $P$ or $t$ are omitted.

\Needspace{6\baselineskip}
\begin{lemma}[Lifting after a support increase]\label{lem:lift-support}
Let $C\ge1$ bound $\|P\Vec{p}\|$ in the cycle case.
If $\Vec{v}$ lifts from
$\Vec{x}_0$ with $\|\Vec{x}_0\|\le C(X+\|\Vec{v}\|)$, then
$\Vec{y}$ lifts from an endpoint $\Vec{x}$ satisfying
\[
                   \|\Vec{x}\|\le C(X+2\|\Vec{y}\|).
\]
\end{lemma}
\begin{proof}[Proof of Lemma~\ref{lem:lift-support}]
At a point take $\Vec{x}=\Vec{x}_0$. Otherwise $P\Vec{p}$ vanishes
outside $I$ and $d_i\ge1$ for $i\in I$ by integrality. Hence
$P\Vec{p}\le C\Vec{d}$. Translating the lift and appending
$\gamma^t$ as above gives
\[
 \Vec{x}=\Vec{x}_0+P(\Vec{u}+t\Vec{p})
 \le \Vec{x}_0+C(\Vec{y}-\Vec{v}).
\]
The bound follows since $\Vec{0}\le\Vec{v}\le\Vec{y}$.
\end{proof}

For the cycle transfer let $\Vec{\xi}$ be the coefficient vector returned by
the lift of $\Vec{v}$, extended by zeros to the old list $P$.
Test the preceding constraint on $\Vec{\xi}+\Vec{u}+t\Vec{p}$,
keeping equal columns of different origins distinct.
Appendix~\ref{sec:two-weights} applies this bound at both ends.

\subsection{Obtaining full support by pumping across SCCs}\label{sec:ordered-pumping}

Let $J=\Supp(K)\setminus I$ at an independent ordinary endpoint
with incomplete support. Even if no SCC admits a $J$-increasing
cycle, cycles in successive SCCs may together increase every
coordinate in $J$. We use them to obtain four periods of full
support. The order of the SCCs limits how often we can repeat them.

For example, take two one-state SCCs joined by a zero bridge,
each with one loop. Let their effects on $J$ be $(2,-1)^\top$
and $(-1,2)^\top$, respectively, and zero elsewhere. Taking
$t$ copies of each loop gives
\[
 (0,N)^\top\longrightarrow(2t,N-t)^\top
          \longrightarrow(t,N+t)^\top .
\]
This works exactly for $0\le t\le N$. With successive pairs
of such SCCs we can double the second coordinate at each pair.

Fix a starting cut and a stopping cut. Count a partial visit
as one SCC even if its internal path is empty.

\Needspace{7\baselineskip}
\begin{definition*}[Pumping interval]
For an integer $L\ge1$, repeatedly take the shortest nonempty prefix
$\mathcal S$ of the remaining SCCs satisfying
\begin{equation}\tag{P}\label{eq:pump-prefix}
 \pi_J\CycleSpace(\mathcal S)=\pi_J W,\qquad
 \exists\,\Vec{v}\in\Cone(\mathcal S)\quad \Vec{v}_J\gg\Vec{0}.
\end{equation}
If we obtain $L$ such prefixes, the \emph{pumping interval} ends
with the last of them and is \emph{complete}. Otherwise it extends
to the stopping cut and is \emph{incomplete}.
\end{definition*}

Each pair in the example satisfies~\eqref{eq:pump-prefix}.
The cone condition supplies growth, while the span condition
provides independent cycles to correct the final displacement.

\paragraph{Starting the interval.}
Write $\Vec{x}^*$ for the reference vector at the starting cut.
Take $X$ integral, rounding up if needed. Given $R,H_0$ from the
next lemma, assume one of the following conditions with a structural
$H_{\rm in}\le\hbound$ independent of the multiplier $M$.

\begin{itemize}
\item \emph{From a point.} Here $I=\varnothing$, $h=1$ and $Z=X$.
For each $1\le\Delta\le H_0$ separately, a prefix from the point
reaches the cut at a vector congruent to $\Vec{x}^*$ modulo $\Delta$,
of norm at most $H_{\rm in}X$ and at least $RX$ on $J$.
Since $W=\Span K$, $\pi_J$ is injective on $W$ in this case.

\item \emph{In projection.} Here $\dim\pi_J W=2$ and a column
$h\Vec{g}$ of $P$ spans $\ker(\pi_J|_W)$, with $h\ge1$ integral,
$\Vec{g}$ primitive and $\Supp(\Vec{g})=I$. Two coordinates defining the facets of
$\pi_J W\cap\QQ_{\ge0}^J$ have readings at least $Z$ and $R$,
respectively, for an integer $\max\{R,X\}\le Z\le H_{\rm in}X$.
An arithmetic interval containing $\Vec{x}^*$ has base
$\Vec{a}_{\rm cut}$ of norm at most $H_{\rm in}X$ and step $e\Vec{g}$
with $1\le e\le H_{\rm in}$ integral. Each member $\Vec{u}$ lifts from the
preceding hybrid set with coefficient sum at most
$H_{\rm in}(X+\|\Vec{u}\|)$.
\end{itemize}

With $p$ from Corollary~\ref{cor:flow-vass} put $s_0=2^{p(t)}$.
Since $p(t)\ge t$, this bounds the SCC sizes and the $1$-norms
of their internal updates. Choose an integer
$0\le b_{\rm dir}\le\sbound$ so that $2^{b_{\rm dir}}$ bounds the
norms of the defining vectors of the rigidity constraints and of
all periods and weights. Since $W=\Span K$, we can choose a basis
of $W$ from the primitive generators of the extreme rays of $K$.
By fixed-dimensional minors its norm is at most $2^{O(1+b_{\rm dir})}$.
For integers $N_0,M\ge1$ put
\[
             L=3+N_0\lceil\log_2(2+hM)\rceil .
\]

\Needspace{14\baselineskip}
\begin{restatable}[Pumping to full support]{lemma}{fullSupportPumping}\label{lem:full-support-pumping}
There are structural integers $R,H_0,N_0\ge1$ with $R\le\hbound$,
$H_0\le\sbound$ and, for an absolute $c$,
\[
 N_0\le s_0^c\ \text{from a point},\qquad
 N_0\le s_0^c(1+b_{\rm dir})\ \text{in projection}.
\]
Under the \hyperref[sec:ordered-pumping]{starting conditions},
for each integer $1\le M\le\hbound$ every complete interval ending at $q$
admits a base $\Vec{w}\in A_q\cap\NN^4$ and four periods
$P_{\rm pump}=(\Vec{p}_0,\ldots,\Vec{p}_3)$ in $W\cap\NN^4$
with the following properties.
\begin{enumerate}[nosep]
\item Each period is positive on $\Supp(K)$ and the differences
$\Vec{p}_i-\Vec{p}_0$ for $1\le i\le3$ span $W$.
\item The reference output belongs to $\Vec{w}+P_{\rm pump}\ZZ^4$.
\item Let $\Vec{\lambda}\in\NN^4$ with $Z\le T=\|\Vec{\lambda}\|_1\le MZ$.
A run from the preceding linear set reaches
$\Vec{w}+P_{\rm pump}\Vec{\lambda}$, with an additional summand
$sh\Vec{g}$ for any $s\in\NN$ in projection.
\end{enumerate}
For a structural $H\le\hbound$ independent of $M$ and the interval,
$\|\Vec{w}\|\le HX$, $\|P_{\rm pump}\|\le H$ and the input coefficient
sum is at most $H(X+T+s)$, taking $s=0$ from a point.
Check all preceding constraints on the full input coefficient vector.
\end{restatable}

\begin{proof}[Proof sketch of Lemma~\ref{lem:full-support-pumping}]
Use the last two prefixes in projection, or the last three from
a point, to choose independent simple cycles for correction. Their determinant
selects the required residue at the starting cut. Earlier prefixes
supply repeated copies of one positive effect. In SCC order we
increase the reserve by a fixed factor at each batch until it
covers the desired correction.

One period supplies the common growth. Adding a suitable multiple
of each of three lattice basis vectors gives the other periods.
In projection the old period supplies the third direction.
The residue choice puts the reference output in the signed
translate of the four periods. Appendix~\ref{sec:full-support-proof}
gives the construction and bounds.
\end{proof}

This gives the linear set at an endpoint of the second type.
To retain the hybrid set we must also follow the reference run.
Deleting the last SCC of any shortest prefix leaves an empty
portion or one failing~\eqref{eq:pump-prefix}. The same test
fails on the remaining nonempty suffix of an incomplete interval.
Section~\ref{sec:independent-proof} uses this fact to bound the
cost of following the reference.

\subsection{Proof of Proposition~\ref{prop:independent-prep}}\label{sec:independent-proof}

\begin{proof}[Proof of Proposition~\ref{prop:independent-prep}, main steps]
Since $W=\Span K$, the varying coordinates form
$\Supp(K)$. As in~\cite[Section~7]{LEP}, induct on the total
number of missing coordinates
\[
           r=2|\Supp(K)|-\iota(\mathcal X)-\iota(\mathcal Y)\le8 .
\]
Appendix~\ref{sec:one71} proves the local estimates and their
uniformity. If the cuts meet, intersect the two hybrid sets
by solving the four matching equations. By Lemma~\ref{lem:fixedrows}(2)
the concatenation of the two reference coefficient vectors dominates
a componentwise minimal solution of norm at most $\hbound(X+E)$.
Neither total weight increases, so both caps are respected.

\paragraph{Case 1. Full pumping index ($r=0$).}
At both ends use the same sublist of the respective $P$ in
the homogeneous and signed systems. At an ordinary end select
one column per (period, weight) pair in $Q$ and one per period
among the extra columns. At an end of the second type keep the
four designated columns and any separate translation individually,
and one copy of every other period. With entry bound $H$ this
uses at most $2(1+H)^5+5$ columns per end. The details in
Appendix~\ref{sec:one71} explain why this preserves the required
representations and lifts.

Apply Corollary~\ref{cor:flow-vass} to this single three-dimensional
segment. Its $g\le 2^{2^t}$ SCCs have size at most $2^t$ and at most
$t$ distinct cycle cones. Compression retains all $g$ SCCs.
No cycle coefficient is prescribed individually, so
$r_0\le4(1+H)^5+10$. Thus
\[
 F_t\le\max\{\LocSize(\mathcal U),H\}^{s_0},\qquad
 (g+r_0)F_t\le\hbound
\]
since $\LocSize(\mathcal U),H\le\hbound$ and $s_0\le\sbound$.

If~\eqref{eq:vass-positivity} holds for some flow,
Corollary~\ref{cor:flow-vass}(1) gives a positive integral flow bounded by $\hbound$.
The reference endpoints lie in their signed lattice translates.
Fixing simple paths and bridges leaves four displacement equations.
Lemma~\ref{lem:fixedrows}(2) after splitting signs gives a signed
solution bounded by $\hbound X$. Adding at most $\hbound X$
copies of the flow pays all Euler traversal debts, makes the end
coefficients nonnegative and meets every lower bound $T\ge Z$
(Appendix~\ref{sec:one71}). This gives the linear case
independently of $E$.

If the test fails, full support gives access from both ends.
By Corollary~\ref{cor:flow-vass}(2) there is an ordered sequence of
mixed integral dual vectors bounded by $F_t\le\hbound$.
The system has only one block, so the sequence covers the entire interval.
Return to the hybrid sets. At each end $\Cone(Q)\subseteq\Cone(P)$
preserves the exterior dual inequality. Reduce the sequence as in
Section~\ref{sec:matching-chain}. On each constant interval with
dual vector $\Vec{p}$, Lemma~\ref{lem:dual-restriction} bounds
$|\Inner{\Vec{p},\Vec{x}}|$ by $\hbound(X+E)$.
Fix the coefficients of end periods of strictly positive charge to
their reference values. Since $\Vec{p}\in W\setminus\{\Vec{0}\}$,
encoding $\Inner{\Vec{p},\Vec{x}}$ in the control states gives
the plane $W\cap\Vec{p}^\perp$ (Lemma~\ref{lem:rigidity}). This plane may
change between intervals. Use Lemmas~\ref{band66} and~\ref{lem:compose-planes},
the bounds for hybrid inlets in Appendix~\ref{transfer66} and
Lemma~\ref{lem:match-restricted} to match the genuine endpoint
sets at scale $X+E$, giving the hybrid case.

\paragraph{Case 2. Increasing the pumping index ($r>0$).}
Orient an incomplete endpoint as the entrance. It is ordinary,
since pumping along a complete interval gives full support.
Write $I=I(\mathcal X)$ and $J=\Supp(K)\setminus I$.
We scan towards the opposite cut. We can stop at that cut,
increase the pumping index using Section~\ref{sec:prefix-lifting},
or pump across SCCs as in Section~\ref{sec:ordered-pumping}.

\emph{Testing a weight constraint.}
For a transferred hybrid set $\Vec{\beta}+Q^{\le\Vec{\omega},\budgetcap}$,
use induction when adding a cycle increases the pumping index,
or when a point transfer introduces a nonzero period. Retain the
cap in the hybrid case. In the linear case the bound on the new
endpoint also bounds $\|\Vec{\beta}+Q\Vec{z}\|$. Apply
Lemma~\ref{lem:cap71}. For a large cap use the returned coefficient vector.
For a small cap freeze the restricted coefficients at their
reference values, increasing the allowance by the base surcharge.
When $I\ne\varnothing$, the old periods and $\Vec{d}$ remain,
so induction still applies. At a point we need at least one
surviving period. If none remains, including when $Q$ was
empty, the new inlet is a singleton. We count these transfers
separately.

\emph{Nonempty support.}
If $I\ne\varnothing$, projection onto $J$ kills an old period
and has rank at most two on $W$. Stop at the first configuration
admitting a $J$-increasing cycle or at the exit. In rank one, restrict
the safe prefix to a subgraph with nonpositive cycle effects on
$J$ and encode one coordinate of $J$ in the control states. In rank two the
kernel in $W$ is spanned by a primitive $\Vec{g}\ge\Vec{0}$ with
support $I$, since it contains the sum of the old periods. Use
the diagonal strips of Section~\ref{sec:between-rays}
up to the first crossing of Lemma~\ref{lem:cross70}. Without
a crossing use the single cycle at the stop or, at the exit,
fix the actual values on $J$ and intersect the hybrid sets.
At a crossing, the resulting arithmetic interval and an old
period $h\Vec{g}$ give the projected starting condition of
Lemma~\ref{lem:full-support-pumping}, with $Z=\lceil C(1+X)\rceil$
for the structural crossing constant $C\ge1$. Use only the rest
of the safe prefix for pumping.

\emph{A point.}
If $I=\varnothing$, apply Theorem~\ref{thm:prefix71} with
$R,H_0$ from Lemma~\ref{lem:full-support-pumping}. It gives a hybrid
set up to the first affirmative cut or up to the exit.
At the exit intersect the two hybrid sets. An affirmative cut
meets the point condition, so start there with $Z=X$.

\emph{Choosing the multiplier before testing the interval.}
Lemma~\ref{lem:full-support-pumping} gives a linear set of full
pumping index for every complete interval. The bounds on its
linear data and on $Z/X$ are independent of $M$. In the linear
case induction therefore bounds $T$ by $AX$, where $A$ is four
times a common bound on the individual coefficients per unit
of $X$, independent of $M$ and $E$. Choose
$M=\max\{1,\lceil A\rceil\}$ before testing for $L$ successive
prefixes. Since $Z\ge X$, the prescribed lower bound gives
\[
                      Z\le T\le AX\le MZ.
\]
Thus the lift of Lemma~\ref{lem:full-support-pumping} applies.
The reference output need only have a signed representation.
In the hybrid case we follow the original run without imposing
a lower bound on $T$.

\emph{Following the reference.}
At a crossing the transverse growth factor is at most
$B_*^{O(L+1)}$, where $\log B_*\le\sbound$. An incomplete
interval thus reaches a $J$-increasing cycle or the exit at
affine cost. A complete interval gives a genuine arithmetic
member by Lemma~\ref{lem:axial70}. From a point split each
shortest prefix satisfying~\eqref{eq:pump-prefix} before
its last visit. Including the initial prefix and a possible
remaining suffix gives at most $2L+2$ transfers. Each either
increases the pumping index or gives a singleton. At the exit
intersect the hybrid sets. If the interval is complete and no
increase occurred along the reference, keep the final singleton.
In both complete constructions include the new hybrid base\nopagebreak{} in
$E_{\rm new}\le\hbound X$. The linear case still uses the
original scale $X$.

\paragraph{Accumulation of affine factors.}
Only an increase in the pumping index invokes induction, so
there are at most eight such steps. At fixed $r$, any $N$
consecutive singleton transfers have a common unit-scale factor
$F$ because a singleton passes no period or weight to the next transfer. For
$N\le2L+2$ from a point,
\[
 \log_2(F^N)
 \le s_0^{O(1)}\bigl(1+\log_2(2+M)\bigr)\log_2 F.
\]
Both logarithms on the right are at most $\PolyF{\sigma}$ by
\eqref{eq:prep-costs}, where $\sigma$ bounds $s_0$, $b_{\mathrm{dir}}$
and the logarithms of the supplied factors and modulus bound. A complete
interval used in the linear case bypasses these transfers.
Their cost enters the hybrid case or the cost of an earlier
increase. This yields the respective bounds $CX$ and $C(X+E)$.
\end{proof}

\paragraph{From independent to shared endpoints.}
At a shared endpoint the lift must recover the ray index required
for matching with the adjacent segment. For a complete pumping
interval in projection, Lemma~\ref{lem:obs71} retains the relation
\[
 u=c_D+\Inner{\Vec{\rho},\Vec{n}},\qquad
 \Vec{y}=\Vec{w}_D+P\Vec{n}.
\]
Here $u$ is the original input ray index, $\Vec{y}$ is the new
output vector and $\Vec{n}$ records the four coefficients on $P_{\rm pump}$
and the separate translation coefficient. The latter contributes
to $u$ but is excluded from $T$. If $\Vec{\eta}$ lists the five
exterior coefficients of the flow, the rate of $u$ is
$\Inner{\Vec{\rho},\Vec{\eta}}>0$ by~\eqref{eq:vass-positivity}
and $\Vec{\rho}\gg\Vec{0}$. At a direct shared endpoint
$\Vec{a}+u\Vec{g}$ it is simply the positive coefficient of
$\Vec{g}$. Section~\ref{sec:recursive-construction}
uses this relation to match the two sides of the gate.

%% file: contents/8-Synchronization.tex
\Needspace{5\baselineskip}
\section{Matching runs at one-dimensional gates}\label{sec:synchronization}

At a one-dimensional gate both incident segments constrain the
choice of a ray index. For instance, if one allows $2+2\NN$ and the other
$3+3\NN$, the least common choice is $6$. Along a sequence of gates
we cannot choose these indices independently. If the middle segment
allows precisely the pairs $(2k,3k)$, either index determines the other.

Fix a reference run. As in Appendix~\ref{sec:sched-access-details},
write the two vectors at a gate
on the rays through the reference pair as
$\Vec{a}+u\Vec{g}$ and $\Vec{b}+v\Vec{g}$, with integral origins,
primitive $\Vec{g}\ge\Vec{0}$ and $u,v\in\NN$.
For the bridge word $\pi$, Lemma~\ref{lem:fixed-path} gives
\[
 \Vec{a}+\Eff(\pi)-\Vec{b}=(v-u)\Vec{g},\qquad
 \Vec{a}+u\Vec{g}\ge\Drop(\pi).
\]
The reference pair fixes the integer shift $\delta=v-u$.
Thus it suffices to impose $v=u+\delta$ and $u\ge r$, where
$r\ge\max(0,-\delta)$ is the least integer satisfying the guard.
For aligned origins $\Vec{b}=\Vec{a}+\Eff(\pi)$ we have $v=u$.

We first solve the matching equations for prescribed rates.
We then obtain the rates for one segment and for a long chain
of segments. Finally we bound all indices simultaneously, including
those inside the chains.

\subsection{The matching equations}\label{sec:matching-equations}

Consider $m$ successive local problems, each representing a segment
or a chain. Suppose that in problem $i$ the two indices can vary as
\[
                 a_i+k_i p_i,\qquad b_i+k_i q_i .
\]
The positive integers $p_i,q_i$ are the \emph{rates}. The same
multiplier $k_i$ occurs at both ends. Omit an absent exterior index
and give it rate one. We choose the rates first and put
$D=\prod_{i=1}^m p_iq_i$.

A \emph{residue solution modulo $D$} solves the local affine equations
over the integers, with each shared ray index congruent to its
reference value modulo $D$. We require a witnessing run unless
we specify a \emph{signed residue solution}, which allows signed
counts, indices and counter vectors. Only these initial solutions
need satisfy the congruences.

Choose residue solutions with indices $a_i,b_i$. At gate $i$ impose
\[
         a_{i+1}+k_{i+1}p_{i+1}=b_i+k_iq_i+\delta_i .
\]
Since the reference indices differ by $\delta_i$, the integer
$c_i=a_{i+1}-b_i-\delta_i$ is divisible by $D$.
Include $\lceil(r_i-b_i)/q_i\rceil$ among the lower bounds on $k_i$
and let $\ell_i$ be their maximum together with zero. Sections~\ref{sec:all-ray-matching} and~\ref{sec:recursive-construction}
check the upper bounds for runs and signed solutions, respectively.

\Needspace{6\baselineskip}
\begin{lemma}[Matching the ray indices]\label{lem:match-indices}
Let $m\ge1$, $p_i,q_i\in\NN_{>0}$ and $\ell_i\in\NN$ for $1\le i\le m$.
Put
$D=\prod_{i=1}^m p_iq_i$. For any $c_1,\ldots,c_{m-1}\in D\ZZ$ the system
\[
 q_i k_i-p_{i+1}k_{i+1}=c_i\quad(1\le i<m),\qquad
 k_i\ge\ell_i\quad(1\le i\le m)
\]
has an integer solution with
$\max_i k_i\le D\bigl(\max_i\ell_i+\sum_{i<m}|c_i|\bigr)$.
\end{lemma}
\begin{proof}[Proof of Lemma~\ref{lem:match-indices}]
Put
\[
 \kappa_i=\prod_{j<i}q_j\prod_{j>i}p_j\quad(1\le i\le m),\qquad
 d_i=q_i\kappa_i=p_{i+1}\kappa_{i+1}\quad(i<m).
\]
Then $d_i\mid D$. Substituting $k_i=\kappa_i x_i$ gives
$x_i-x_{i+1}=c_i/d_i\in\ZZ$. Set
\[
 z_i=\sum_{j<i}c_j/d_j,\qquad
 z=\max_j\bigl(z_j+\lceil\ell_j/\kappa_j\rceil\bigr).
\]
Now $x_i=z-z_i$ solves the difference equations and
$\kappa_i x_i\ge\ell_i$. The bound follows from $\kappa_i\le D$ and
$\max_i z_i-\min_i z_i\le\sum_{i<m}|c_i|$.
\end{proof}

\subsection{Reachability between two rays}\label{sec:between-rays}

We now obtain the two rates needed in Lemma~\ref{lem:match-indices}
from a single segment. If the run can instead be split at a small
configuration, its two ends can be treated independently.

\paragraph{Two prescribed rays.}\phantomsection\label{par:two-scalar-ends}
Let $\mathcal U$ be a sequential $4$-VASS segment with entrance
$p$, exit $q$ and direction space $V$ of dimension at most two. For
$\Vec{x}_*\in A_p\cap\NN^4$, $\Vec{y}_*\in A_q\cap\NN^4$ and
primitive $\Vec{u},\Vec{v}\in V\cap\NN^4$ put
\[
 \mathcal R=\{(a,b)^\top\in\NN^2:
 p(\Vec{x}_*+a\Vec{u})\xrightarrow{*}q(\Vec{y}_*+b\Vec{v})\}.
\]
Call the pairs in $\mathcal R$ \emph{attainable}.
Let $B$ bound $\LocSize(\mathcal U)$ and both direction norms.
Let $Y$ bound the two base norms, the SCC count and the total
bridge variation. In Lemma~\ref{lem:compose-planes} we use the
\hyperref[par:bridge-estimate]{bridge estimate} of
Section~\ref{sec:compose-planes} for the last two quantities.
Throughout this section $c$ denotes an absolute constant that
may increase from one statement to the next.

\Needspace{10\baselineskip}
\begin{restatable}[Positive rates or a bounded cut]{lemma}{twoInsertionsOrCut}\label{lem:tworay71}
For every $\Vec{r}\in\mathcal R$ at least one of the following holds.
\begin{enumerate}[nosep]
\item There exists $\Vec{h}\in\NN_{>0}^2$ with $\|\Vec{h}\|\le B^c$
such that for every integer $D\ge1$ some $\Vec{a}\in\NN^2$ satisfies
\[
 \Vec{a}\equiv\Vec{r}\pmod D,\qquad
 \|\Vec{a}\|\le(BD)^cY,\qquad
 \Vec{a}+\NN\Vec{h}\subseteq\mathcal R .
\]
\item A run witnessing $\Vec{r}$ visits a configuration $s(\Vec{z})$
with $\|\Vec{z}\|\le B^cY$.
\end{enumerate}
\end{restatable}
\begin{proof}[Proof sketch of Lemma~\ref{lem:tworay71}]
Equal directions allow common translation with rates $(1,1)$.
Otherwise write displacements in the basis $(\Vec{u},\Vec{v})$.
By the ordered-increment argument of
Appendix~\ref{sec:ordered-increments}, the repeated words either allow us to
convert $h_1\Vec{u}$ into $h_2\Vec{v}$ by inserting copies at
one or two positions, or force both coordinates to be small at
one cut. In the first case keep one copy at each chosen position
when selecting a small pair in the prescribed residues.
The choice of positions and rates is independent of the modulus.
Appendix~\ref{sec:tworay71} proves the alternative and verifies
the guards for every insertion.
\end{proof}

In the second case apply Lemma~\ref{lem:compose-planes} from
$s(\Vec{z})$ backwards and forwards. Choose arithmetic intervals
$I,J$ containing the respective reference indices. Their bases
are at most $B^cY$ and their steps at most $B^c$. Every pair in
$I\times J$ lies in $\mathcal R$ since the two runs meet at the
same configuration. If one endpoint is already fixed, the same
argument gives an interval at the other end, adding the fixed
vector's norm to $Y$.

\paragraph{Rays with a common direction.}
Between private rays in Section~\ref{sec:main-preparation}, a later
step may fix either endpoint. We therefore keep a relation containing
the reference pair itself, even when that pair is large.

\Needspace{6\baselineskip}
\begin{definition*}[Diagonal strip]
A \emph{diagonal strip} through $\Vec{r}$ in a relation
$\mathcal R\subseteq\NN^2$ is a set
\[
 S=\{\Vec{b}+t\Vec{1}+sd\Vec{e}_i:t,s\in\NN,\ s\le K_{\rm ax}\},
 \qquad \Vec{r}\in S\subseteq\mathcal R,
\]
where $\Vec{b}\in\NN^2$, $d\in\NN_{>0}$, $i\in\{1,2\}$ and
$K_{\rm ax}\in\NN\cup\{\infty\}$ is the \emph{axial cap}.
\end{definition*}

For the next lemma the rays have a common generator $\Vec{g}$.
Put $J=[n]\setminus\Supp(\Vec{g})$ for $n$ counters.
Assume $J\ne\varnothing$. In each segment the directions
vanishing on $J$ form exactly the line $\QQ\Vec{g}$, and the
direction space has dimension at most two. We use the
\hyperref[par:strip-assumptions]{local assumptions of Appendix~\ref*{sec:ray70}}
with a common bound $B$ and scales $Y_j\ge1$ that also bound
the norms of the $J$-vectors along the reference run.
Adjacent segments use the same ray index.

\Needspace{7\baselineskip}
\begin{restatable}[Diagonal strips along a chain]{lemma}{diagonalStrips}\label{lem:diagonal-strips}
For $m\ge1$ such segments let $Y=\sum_{j=1}^m Y_j$.
The composite relation contains a diagonal strip through the
reference pair with $\|\Vec{b}\|\le B^cY$ and $d\le B^c$.
Every $(u,v)^\top$ in the strip admits a traversal with all
intermediate ray indices at most $\max(u,v)+B^cY$.
\end{restatable}

Appendix~\ref{sec:ray70} constructs one strip per segment and
composes them while keeping the step bounded independently of $m$.
To obtain a residue solution, reduce the reference counts $s,t$
modulo $D$. This cannot increase $s$. We can then increase $t$
freely, giving rates $(1,1)$ while preserving the cap. Only the two
exterior indices are shared with adjoining segments.

\subsection{Compatible rates along positive chains}\label{sec:matching-chain}

Encoding the linear forms defined by mixed integral dual vectors in the
control states can split one three-dimensional segment into
a long sequence of planes.
With $m$ local problems and rates at most $H$, the product in
Lemma~\ref{lem:match-indices} can be as large as $H^{2m}$.
We will match long chains internally so that only the two exterior
rates of each chain enter this product.

\paragraph{From dual vectors to rays.}
Fix a segment $\mathcal U$ with direction space $W=\Span K$ of dimension three,
where $K=W\cap\QQ_{\ge0}^4$. Fix an ordered sequence of mixed
integral dual vectors on this segment. A \emph{constant interval}
is a maximal sequence of consecutive SCCs with the same dual vector.
The sequence is \emph{reduced} if on each interior constant interval
the next dual vector violates some cycle inequality. Otherwise
replace the vector on that interval by the next one. This preserves
order, mixedness, integrality and the two exterior vectors.
The maximum norm does not increase and the number of intervals
decreases. Reduce the sequence before charging the reference run.

On each constant interval with dual vector $\Vec{p}$, encode
$\Inner{\Vec{p},\Vec{x}}$ in the control states.
By Lemma~\ref{lem:rigidity} the new direction is the plane
$W\cap\Vec{p}^\perp$. Keep the sequential sub-VASS
traversed by the reference run, fixing the copies of the two
controls at each bridge. At each change the two planes
intersect in a line. The relation across the bridge, called a
\emph{joint}, is bounded or lies on a translated ray
(Appendix~\ref{sec:audit71}). Fix the reference pair at each
bounded joint. The consecutive constant intervals between these
cuts or the segment ends form a \emph{string}.

\paragraph{Growth of adjacent indices.}
Each interior constant interval of a string gives a \emph{link}
between two rays. Let $\Vec{u}_i,\Vec{u}_{i+1}$ be their primitive
directions, $t_i,t_{i+1}$ the reference indices, and $V_i$ the
cycle space of the resulting link. Erasing cycles
from the reference run gives
\[
 t_{i+1}\Vec{u}_{i+1}-t_i\Vec{u}_i\in\Vec{w}_i+V_i,
\]
where $\Vec{w}_i$ accounts for the bases, simple paths and bridges.
For simultaneous growth the two additional displacements must
therefore agree modulo $V_i$.

\Needspace{5\baselineskip}
\begin{definition*}[Positive chain]
A link is \emph{positive} if there is a unique $\rho_i\in\QQ_{>0}$ with
\[
                  \rho_i\Vec{u}_{i+1}-\Vec{u}_i\in V_i .
\]
A \emph{positive chain} is a nonempty sequence of consecutive
positive links in one string.
\end{definition*}

Let $N\ge2$ bound the original SCC sizes, simple-cycle effect norms
and local scheme lengths. Let $B\ge N$ bound $\LocSize(\mathcal U)$
and the norms of the primitive joint directions and dual vectors.
For runs on the links use the two-ray bounds $B,Y$ of
Section~\ref{sec:between-rays} on each link. At each joint let
$Y$ also bound the absolute values of the original rigidity readings
and the encoded values, and the variation of the joining word.
The fixed and simple-path variation is at most $B^{O(1)}Y$,
so $\|\Vec{w}_i\|\le B^{O(1)}Y$. By the proof of Lemma~\ref{lem:encoded-cones}(1),
each retained SCC projects injectively on controls
(Appendix~\ref{sec:audit71}).

\Needspace{5\baselineskip}
\begin{restatable}[Decomposition into positive chains]{lemma}{positiveDecomposition}\label{lem:positive-decomposition}
All but at most $N^c$ links in each string are positive or
satisfy $\max(t_i,t_{i+1})\le B^cY$.
Every positive link satisfies $|t_{i+1}-\rho_i t_i|\le B^cY$.
\end{restatable}

Treat the two end intervals separately. On links that are not
positive and satisfy the bound, fix both reference indices. Apply Lemma~\ref{lem:tworay71} to the
remaining individual links outside positive chains.
Between fixed cuts this leaves at most $N^c+1$ maximal positive
chains. Appendix~\ref{sec:audit71} proves the count by using
the cycle inequalities that fail at the changes of dual vector.

\paragraph{A common rate at each joint.}
On a positive chain we need $h_{i+1}=\rho_i h_i$.
Clearing the denominators of the ratios one by one could cost
a factor for every link. The order of the dual vectors gives
a bound independent of the length of the chain.

\Needspace{6\baselineskip}
\begin{restatable}[Compatible rates]{theorem}{varyingChainRates}\label{thm:rates71}
For every positive chain of $m$ links in a reduced sequence there
are positive integers $h_1,\ldots,h_{m+1}$ satisfying
\[
       h_{i+1}=\rho_i h_i\quad(1\le i\le m),\qquad
       \max_i h_i\le B^{N^c}.
\]
\end{restatable}
\begin{proof}[Proof sketch of Theorem~\ref{thm:rates71}]
Intersect $K$ with the hyperplane of coordinate sum one.
The signs of the dual vectors at the vertices of this polygon
change only constantly often. Between changes, distinct successive
rays alternate between two edges. On either edge their positions
are monotone. A pair of successive steps acts on a coordinate
along the edge by one of $N^{O(1)}$ rational affine maps.
For a map of slope different from one, each use multiplies the
distance to its fixed point by that slope. Monotonicity and the
coefficient bounds limit the total number of such steps to
$N^{O(1)}(1+\log B)$. For the remaining pairs one common
denominator suffices. Appendix~\ref{sec:audit71} gives the details.
\end{proof}

\paragraph{Treating the chain as one local problem.}
Let $\mathcal R\subseteq\NN^{m+1}$ consist of the index tuples
realizable simultaneously on the $m$ links, and write
$\Vec{t}\in\mathcal R$ for the reference tuple. A small index
bounds the entire tuple. If every index is large, we can
increase all indices at the compatible rates.

\Needspace{10\baselineskip}
\begin{restatable}[Matching along a positive chain]{corollary}{positiveChainMatching}\label{cor:positive-chain}
For a positive chain of $m$ links let $C=B^{N^c}$. Then
\[
                   \|\Vec{t}\|\le C(\min_i t_i+mY).
\]
If $\min_i t_i>B^cY$, there are compatible positive integer rates
$\Vec{h}$ with $\|\Vec{h}\|\le C$ such that for every integer
$D\ge1$ some $\Vec{a}\in\NN^{m+1}$ satisfies
\[
 \Vec{a}\equiv\Vec{t}\pmod D,\qquad
 \|\Vec{a}\|\le mCD^cY,\qquad
 \Vec{a}+\NN\Vec{h}\subseteq\mathcal R .
\]
\end{restatable}

\begin{proof}[Proof sketch of Corollary~\ref{cor:positive-chain}]
The normalized indices $t_i/h_i$ differ by at most $B^cY$
on adjacent rays. For large indices, Appendix~\ref{sec:marked-pilots}
scales all rates by a common factor before $D$ is chosen. At joint
$i+1$ the two local indices then agree modulo $Dh_{i+1}$.
Dividing their difference by $Dh_{i+1}$ reduces internal matching
to Lemma~\ref{lem:match-indices} with unit rates. The chain now
contributes just $h_1$ and $h_{m+1}$ to the exterior product.
The initial tuple can still grow linearly with $m$.
\end{proof}

\subsection{Matching along rays}\label{sec:all-ray-matching}

A solution assigns one nonnegative integer to each ray,
using the same index in both adjacent relations. Only the two
exterior indices of a chain are shared. A bridge with
shift $\delta$ and guard $u\ge r$ can itself be included as the
diagonal strip $(r,r+\delta)^\top+\NN\Vec{1}$ with axial cap zero.

\Needspace{14\baselineskip}
Fix $2\le N\le B$ and $Y\ge1$. Use the following bounds,
counting each positive chain once.
\begin{center}
\begin{tabular}{@{}p{.37\linewidth}p{.57\linewidth}@{}}
\toprule
Local relation & Assumptions \\
\midrule
Arithmetic interval at an end & Base at most $BY$, step at most $B$ \\
Diagonal strip & $\|\Vec{b}\|\le BY$, $d\le B$ \\
Reachability between two rays & The bounds $B,Y$ of Section~\ref{sec:between-rays} \\
Positive chain & The bounds $N,B,Y$ of Section~\ref{sec:matching-chain},
with at most $B$ links \\
\bottomrule
\end{tabular}
\end{center}

\begin{restatable}[Matching along rays]{lemma}{matchRestrictedSegment}\label{lem:match-restricted}
If a sequence of at most $N$ such relations has a common solution,
it has one with every index at most $B^{N^c}Y$, including the indices
inside positive chains. The bound is independent of all caps.
\end{restatable}
\begin{proof}[Proof sketch of Lemma~\ref{lem:match-restricted}]
First split at the bounded cuts of Lemma~\ref{lem:tworay71}.
Record the remaining endpoint indices of a reference solution
and the minimum index on each chain. By Corollary~\ref{cor:positive-chain}
a small minimum lets us fix a whole chain. For the remaining chains
only the exterior rates enter $D$. Thus Lemma~\ref{lem:match-indices}
uses a product of only $O(N)$ rates.

To respect the caps, choose a scale $Y'\ge Y$ with no recorded
index in $(Y',AY']$, where $A$ bounds the cost of matching per
unit of $Y'$. Fix small indices and match the others below their
reference values. On an arithmetic interval start at the least
term in the reference residue class. On a strip keep the reduced
axial count. Appendix~\ref{sec:all-ray-proof} shows that
$A\le B^{N^{O(1)}}$ suffices and finds such a gap among
$O(N)$ consecutive scales.
\end{proof}

Lemma~\ref{lem:match-restricted} gives the hybrid bound in
Proposition~\ref{prop:independent-prep}. In Section~\ref{sec:scheduling}
we also match signed residue solutions subject to lower bounds.

%% file: contents/9-Scheduling.tex
\Needspace{6\baselineskip}
\section{Short runs in low-dimensional segments}\label{sec:scheduling}

Fix an instance $\mathcal I$ as in Theorem~\ref{thm:assembly71},
with $m\le t$ segments, and fix a witnessing run, called the
\emph{reference run}. We call the graph of $\mathcal I$ the
\emph{native graph}. We use the reference run to choose cuts and
residue classes. Its length and its intermediate counter values
must disappear from the bound.

\subsection{Decomposition along gates}\label{sec:gate-decomposition}

Which segments need a joint positivity test? A gate of rank zero
allows us to fix both configurations. At rank one the two parts
still share a ray index, which we can match by
Section~\ref{sec:synchronization}. At rank two we keep the full
vector of rates in a single homogeneous system.

In each segment put $K=W\cap\QQ_{\ge0}^4$. Encode the varying
coordinates outside $\Supp K$ in the control states and merge
adjacent segments of equal direction, keeping the bridge guards. Call a segment of
dimension one a \emph{line} and one of dimension two a \emph{plane}.
Split at gates of rank at most one, retaining their bridge equations.
Each resulting interval containing a three-dimensional segment is
a \emph{coupled sequence}. It may consist of a single segment.
Choose a basis of each remaining $W$ from the primitive generators
of the extreme rays of $K$. At each gate use the primitive generators
of all its extreme rays.

\Needspace{9\baselineskip}
\begin{restatable}[Decomposition along gates]{lemma}{schedGates}\label{lem:sched-gates}
The above operations preserve the reference run and give at most
$m$ segments with $W=\Span K$. We may fix the reference pairs at
gates of rank zero. At each gate of rank one we may restrict the
endpoints to two rays with a common index so that the reference
pair is retained and the guard holds for every index.
Every joint run, including the connecting bridges, projects to a
run of $\mathcal I$ of the same length. Each surviving three-dimensional
segment retains its SCCs and their internal edges.
The instance size, norms of the constraints and chosen bases, total fixed
length and variation, fixed configurations, ray origins and
primitive generators are bounded by
$H_{\rm init}\le(2^{2^t})^{O(1)}$.

A coupled sequence containing $r$ three-dimensional segments has
at most $2r+1$ segments. All remaining segments have dimension
at most two.
\end{restatable}

\begin{proof}[Proof sketch of Lemma~\ref{lem:sched-gates}]
Lemma~\ref{lem:bounded-coordinates} bounds the coordinates to
encode and gives the remaining direction space $\Span K$.
At a gate of rank one subtract as many copies of the primitive
generator as the bridge guard allows. The residual pair lies in
a bounded polyhedron and serves as the pair of origins.
At rank two the gate spans the intersection of the two direction
spaces. Two consecutive planes in a coupled sequence would therefore
have been merged. This leaves at most $r+1$ planes.
Appendix~\ref{sec:sched-access-details} proves the bounds and the
projection property.
\end{proof}

Use one block per segment of a coupled sequence in
Section~\ref{sec:flows-vass}. For a remaining segment use the
endpoint descriptions of Sections~\ref{sec:hybrid-segments} and~\ref{sec:compose-planes} and match
the ray indices at its shared endpoints. With both configurations
fixed, point reachability suffices. In particular this covers a
partition consisting of a single segment of dimension at most two.

\subsection{Recursive construction}\label{sec:recursive-construction}

We consider only subproblems obtained from this decomposition
by the operations below. Each consists of an interval of visits, its rigidity
constraints, guarded bridges and endpoint relations, and a
reference run satisfying them. A solution gives such a run and
all witnessing coefficients and ray indices, including the internal
indices of chains. At an independent endpoint
we retain a hybrid set, initially a singleton, and a lift through
the removed prefix or reversed suffix. At a shared endpoint we
retain the equation for the ray index, including any shift of
origin, until the index is fixed.

One \emph{step} prepares the boundaries of the coupled sequences
and, where preparation succeeds, tests for positive homogeneous
flows. We fix small indices simultaneously. These cuts, changes of
scale or modulus and trials at larger pumping indices all belong
to the same step. To see when a recursive call is justified, we
measure the changes retained at the ends of the surviving
three-dimensional segments.

\paragraph{Access at an end.}
Work inward, reversing at the right end. Let $I$ be the support
of the incoming gate cone or ray and $J$ the varying coordinates
outside $I$. The bridge equations at a two-dimensional gate or the
ray origin fix the readings on $J$. We have \emph{access} at
the current root if $J=\varnothing$ or there is a $J$-positive cycle there respecting
the rigid guards. The access word is empty in the first case.
A sufficiently large multiple of an incoming direction positive on $I$
covers the drop on $I$. Adding the effect of the word then gives
a direction in $\operatorname{relint}K$ by~\eqref{eq:relative-support},
as required in~\eqref{eq:segment-access}. A pumping interval
found farther along the run need not give access at this root.

\paragraph{Measuring progress.}
Let $r$ count the surviving three-dimensional segments. At each
of their $2r$ ends $e$, put $\eta_e=1$ if the immediate gate
has rank two and the segment lacks access there, and $\eta_e=0$
otherwise. Follow the two-dimensional gates outwards from $e$, crossing
at most one plane. If we reach another three-dimensional segment,
put $\sigma_e=0$. Otherwise use the following values at the
outer endpoint.
\[
\begin{array}{c|l}
 \sigma_e & \text{outer endpoint}\\ \hline
 4 & \text{shared, on a plane, without access}\\
 3 & \text{shared, on the three-dimensional segment, without access}\\
 2 & \text{shared, with access in either position}\\
 1 & \text{independent, on a plane}\\
 0 & \text{independent, on the three-dimensional segment}
\end{array}
\]
Evaluate these quantities after undoing all temporary preparations.
Order the pairs
\[
       (r,\beta_{\rm end})\quad\text{lexicographically, where}\quad
       \beta_{\rm end}=\sum_e(\eta_e+\sigma_e)\le10r .
\]
For instance, obtaining access at a two-dimensional gate can leave the
outer endpoint unchanged. In this case $\eta_e$ detects the progress.

\Needspace{8\baselineskip}
\begin{restatable}[One recursive step]{lemma}{schedStep}\label{lem:sched-step}
For each subproblem the parameters can be chosen so that one
step either constructs a solution or produces finitely many
child subproblems with reference runs, separated at fixed
configurations. Every child has a strictly smaller pair
$(r,\beta_{\rm end})$. Any choice of solutions to the children
lifts jointly to a solution of the parent.
\end{restatable}

\begin{proof}[Proof sketch of Lemma~\ref{lem:sched-step}]
First prepare the two-dimensional gates. Between fixed configurations
record the exposed reference indices and, for each maximal positive
chain, its two exterior indices and its minimum. Choose a scale $Y$
with no recorded number in $(Y,AY]$, where $A$ bounds the cost
of matching per unit of scale. Fix all recorded indices at most
$Y$ and all chains with minimum at most $Y$.
An interval without a coupled sequence is solved by matching along
rays (Lemma~\ref{lem:match-restricted}) or by point reachability.
In every other interval prepare the independent ends before the
shared ends.

\smallskip
\noindent\emph{Failure of boundary preparation.}
If the scans meet in a three-dimensional segment or exhaust it,
$r$ decreases. Otherwise a scan can leave a lower-dimensional
prefix or a diagonal strip and provide access at the new root.
We keep the relation needed to lift across the cut. Continue
in the same step until the pair decreases or preparation succeeds.

\smallskip
\noindent\emph{Positive flows on all coupled sequences.}
If every full system passes~\eqref{eq:vass-positivity},
Corollary~\ref{cor:flow-vass}(1) gives a positive integral flow
on a compression of each coupled sequence.
Use their rates and those of the intervening relations to choose
a common modulus. Match the signed residue solutions on the
coupled sequences with the runs on the other parts by
Lemma~\ref{lem:match-indices}. The lower bounds allow us to reserve
the access words and traverse the remaining edges by Euler trails.
The gap keeps the large exposed indices below their reference
values. Check all weight constraints and the inequalities
$Z\le T\le MZ$ of Section~\ref{sec:main-preparation} on the
returned coefficients before lifting through the removed parts.

\smallskip
\noindent\emph{Failure of a positivity test.}
Every segment now has access from both ends.
On a coupled sequence failing~\eqref{eq:vass-positivity},
Corollary~\ref{cor:flow-vass}(2) gives an ordered sequence of mixed
integral dual vectors on consecutive whole segments. These include a three-dimensional
segment, since a plane alone would have a boundary gate equal to
its entire nonnegative cone, contradicting mixedness.
Reduce the sequence in each three-dimensional segment as in
Section~\ref{sec:matching-chain}. For each dual vector $\Vec{p}$,
Lemma~\ref{lem:dual-restriction} bounds
$|\Inner{\Vec{p},\Vec{x}}|$ along its part of the reference run.
Since $\Vec{p}\in W\setminus\{\Vec{0}\}$, encoding this value
in the control states lowers the dimension by one (Lemma~\ref{lem:rigidity}).
Thus $r$ decreases.

Recurse separately across fixed configurations, keeping all
unsolved ray equations. The lifts and the intervening bridges
then concatenate. Appendix~\ref{sec:sched-outcome-details} verifies
the construction and the strict decrease. The estimates below
justify the parameter choices.
\end{proof}

\subsection{Proof of Theorem~\ref{thm:assembly71}}\label{sec:short-run-proof}

We first bound the number of steps on one branch. We then bound
the data passed down that branch and the coefficients returned
when lifting the solutions. The latter bound also controls the
length contributed at each step.

\Needspace{6\baselineskip}
\begin{lemma}[Depth of the recursion]\label{lem:sched-depth}
Every branch has at most $J=1+m+5m(m+1)$ steps, including its last step.
\end{lemma}
\begin{proof}[Proof of Lemma~\ref{lem:sched-depth}]
Consider any finite branch prefix. Initially $r\le m$ by
Lemma~\ref{lem:sched-gates}. By Lemma~\ref{lem:sched-step},
$r$ decreases at most $m$ times.
For each fixed $r$, the integer $\beta_{\rm end}$ strictly decreases
on transitions preserving $r$. There are at most $10r$ such
transitions. Summing over $r$ and counting the current step gives
$1+m+\sum_{r=1}^m10r=J$.
\end{proof}

\paragraph{Parameters of a step.}
Each coupled sequence has at most $2t+1$ segments by
Lemma~\ref{lem:sched-gates}. Its three-dimensional segments retain
their native SCCs. Thus a single integer $t'=O(t)$ suffices in
Corollary~\ref{cor:flow-vass} throughout the recursion. With the
polynomial $p$ of that corollary put $s_0=2^{p(t')}\le\sbound$.
Appendix~\ref{sec:sched-growth-details} fixes $t'$ at the root
and counts the SCCs retained after compression.

Use integers $b\ge1$ and $X\ge H_{\rm init}$ at the current step.
The integral direction bases, defining vectors of rigidity constraints,
periods, weights, primitive ray generators and arithmetic steps
have norm at most $2^b$. The bases of endpoint sets and strips,
readings, ray origins and affine offsets have norm at
most $X$. The number of visits, total fixed length and fixed
variation are also at most $X$. We start with
$X_0=H_{\rm init}$ and $b_0=\lceil\log_2 X_0\rceil\le s_0$.

\Needspace{10\baselineskip}
\begin{restatable}[Bounds for one step]{lemma}{schedGrowth}\label{lem:sched-growth}
There are absolute integers $c,c'\ge1$ and a fixed increasing
polynomial $\Phi$ with nonnegative integer coefficients such that
the following bounds hold for the construction of Lemma~\ref{lem:sched-step}
starting at $(b_0,X_0)$, uniformly in the reference indices and caps.
Put $F=2^{\Phi(s_0,b)}$.
\begin{enumerate}[nosep]
\item Each child has bounds $b'\le s_0^c(1+b)$ and $X'\le FX$.
\item Let $U_{\rm ret}$ bound the norms of all endpoints, coefficient
vectors and ray indices returned by the children, including the
internal indices of chains. Take $U_{\rm ret}=0$ at a leaf. Put $P_1=F(X+U_{\rm ret})$. The lifted endpoints,
coefficient vectors and all recovered ray indices have norm at most $P_1$.
\item The step has at most $P_1^{c'}$ children and contributes at
most $P_1^{c'}$ native transitions in addition to their runs.
Each child run is used at most once.
\end{enumerate}
\end{restatable}

Appendix~\ref{sec:sched-growth-details} proves these estimates for
each finite prefix of the construction. The linear dependence on
$1+b$ in part~\textup{(1)} lets us bound $\log_2 b$ by adding
$O(\log_2 s_0)$ at each step.

\begin{proof}[Proof of Theorem~\ref{thm:assembly71}]
Apply Lemma~\ref{lem:sched-gates} and use the steps of
Lemmas~\ref{lem:sched-step} and~\ref{lem:sched-growth}.
By Lemma~\ref{lem:sched-depth} we may use depths $0\le j\le J$.
Take common bounds $b_j,X_j$ at each depth. Since
$1+b_{j+1}\le(1+s_0^c)(1+b_j)$, we have
\[
  1+b_j\le b_*:=(1+b_0)(1+s_0^c)^J,\qquad
  \log_2 b_*=O((J+1)\log_2(2+s_0))\le\PolyF{t}.
\]
Put $F_*=2^{\Phi(s_0,b_*)}$. Then $X_j\le F_*^jX_0$ and
$\log_2 F_*\le 2^{\PolyF{t}}$.

Starting with $U_{J+1}=0$, we may therefore bound the norms
returned at depth $j$ by
\[
 U_j=F_*(F_*^J X_0+U_{j+1})
     = F_*^J X_0\sum_{i=1}^{J+1-j}F_*^i
     \le X_0(1+F_*)^{2J+1}.
\]
This also bounds $P_1$ at every node, including leaves. Thus
$H=(X_0(1+F_*)^{2J+1})^{c'}$ bounds both the number of children
and the local length. The runs lift jointly and each is used at
most once. There are at most $H^j$ nodes at depth $j$, so the
resulting run of $\mathcal I$ has length at most
\[
           H\sum_{j=0}^J H^j\le(1+H)^{J+2}\le2^{2^{g(t)}}
\]
for a fixed polynomial $g$, since $J=O(t^2)$ and
$\log_2(1+H)\le2^{\PolyF{t}}$.
\end{proof}

%% file: contents/Timeline-and-AI-Usage.tex
\Needspace{9\baselineskip}
\section*{Timeline and AI Usage}
\addcontentsline{toc}{section}{Timeline and AI Usage}

The first version of the four-dimensional proof was committed to a private GitHub repository
on 8~December~2026 at 22:08:16~(UTC+8).

ChatGPT and Codex were used to assist with mathematical exploration,
candidate proof generation, proof checking, and manuscript preparation.
Qizhe Yang takes full responsibility for the mathematical content and
correctness of this work.

%% file: appendices/A-Preliminaries.tex
\section{Proof for Section~\ref{sec:preliminaries}}\label{app:preliminaries}

\subsection{Runs and rigidity constraints}\label{app:rigid-proofs}
\fixedPathGuard*
\begin{proof}[Proof of Lemma~\ref{lem:fixed-path}]
After a prefix $\sigma$ of $\pi$ the counter vector is
$\Vec{x}+\Eff(\sigma)$. These vectors are all nonnegative exactly
when $\Vec{x}\ge\Drop(\pi)$, and adding a nonnegative vector
preserves the inequalities. Reversal visits the same vectors
in reverse order. The prefix effects of $\pi^{\mathrm{rev}}$ are
$\Eff(\sigma)-\Eff(\pi)$ over the prefixes $\sigma$ of $\pi$.
Taking coordinatewise maxima of their negatives gives the reverse
guard. If a fireable cycle has nonnegative effect, translation
enables every successive copy. If any component of its effect is
negative, sufficiently many repetitions would make that counter
negative.
\end{proof}

A run leaving an SCC cannot return, since otherwise all intermediate
controls would belong to the same SCC. Thus all cycles are internal
to single SCCs and the cycle space of a segment is the sum of their
cycle spaces.

\rigidityFromCycles*
\begin{proof}[Proof of Lemma~\ref{lem:propagation}]
Summing the edge equations around any cycle $\pi$ gives
$\Inner{\Vec{\alpha},\Eff(\pi)}=0$.
Along a path $\pi$ from $p$ to $q$ the same equations force
\[
 h_{\Vec{\alpha}}(q)=c+\Inner{\Vec{\alpha},\Eff(\pi)}.
\]
Every control is reachable from $p$ in the graph, so this proves
necessity and uniqueness.

Conversely, suppose $\Vec{\alpha}\in\CycleSpace(\mathcal U)^\perp$.
Within one SCC, close two paths with the same endpoints by a common
return path. Both closed walks decompose into simple cycles. Thus
their effects are orthogonal to $\Vec{\alpha}$ and the two paths
give the same inner product. All paths from $p$ to $q$ use the same
bridges, so the formula is independent of $\pi$. It gives an
integer since $\Vec{\alpha},\Eff(\pi)$ and $c$ are integral.
The empty path gives the prescribed reading at $p$, and appending
one edge gives its constraint equation. A simple path has at most $|Q|-1$ edges,
so $|\Inner{\Vec{\alpha},\Eff(\pi)}|\le
\|\Vec{\alpha}\|_1\|\Eff(\pi)\|\le\|\Vec{\alpha}\|_1(|Q|-1)\|T\|$
for such a path.

For several constraints, independence of the defining vectors
gives a rational solution
$\Vec{a}_q$ for every list of readings, even if there is no solution
in $\NN^d$. Two solutions differ by a vector in $W$. Thus translation
by $\Vec{u}$ preserves $A_q$ exactly when $\Vec{u}\in W$, and
$\Inner{\Vec{\alpha},\Vec{x}}$ is constant on $A_q$ exactly when
$\Vec{\alpha}\in W^\perp$. The edge equations give
$A_{q'}=A_q+\Vec{v}$ for each $(q,\Vec{v},q')\in T$.

If $\CycleSpace(\mathcal U)\subseteq W$, choose a rational basis
of $W^\perp$. For each basis vector $\Vec{\beta}$ clear the
denominators of $\Vec{\beta}$ and $c=\Inner{\Vec{\beta},\Vec{a}_p}$
by the same positive integer. Apply the lemma to the resulting
integer pair. Scaling preserves the equation, so every path $\pi$
from $p$ to $q$ gives $A_q=\Vec{a}_p+\Eff(\pi)+W$.
In particular, an integer point in $A_p$ translates to an integer
point in $A_q$, giving integral readings for every nonzero integer
vector in $W^\perp$. Taking simple paths gives representatives with
$\|\Vec{a}_q-\Vec{a}_p\|\le (|Q|-1)\|T\|$.

More generally, a rational equation propagated along the segment
needs only one such scaling. If its vector and entrance reading
have coefficient bound $B$, the product of their $d+1$ denominators
is at most $B^{d+1}$. Each scaled entry has absolute value at most
$B^{d+1}$, since its own denominator cancels. The path formula
then bounds the norm of the integer constraint by
$B^{d+1}(1+d(|Q|-1)\|T\|)$.
\end{proof}

To use the preceding estimates after changing the basis of $W^\perp$,
we need bounds for converting between readings and representatives
of the affine spaces $A_q$.

\begin{lemma}\label{lem:rigid-bases}
Fix $d$ and a subspace $W\subseteq\QQ^d$. If either $W$ or $W^\perp$
has a basis of coefficient bound $B\ge1$, both have bases of
integer vectors of norm at most $\PolyF{B}$.
For any basis $\Vec{\alpha}_1,\ldots,\Vec{\alpha}_r$ of $W^\perp$
of coefficient bound $B$, the reading map
$\Vec{a}\mapsto(\Inner{\Vec{\alpha}_i,\Vec{a}})_{i=1}^r$
has a linear right inverse. Both maps take inputs of norm
at most $X$ and coefficient bound $D$ to outputs of norm at most
$\PolyF{B}X$ and coefficient bound $\PolyF{B,D}$.
The bases and maps are independent of the readings.
\end{lemma}
\begin{proof}[Proof of Lemma~\ref{lem:rigid-bases}]
Clear denominators in each basis vector separately. Its entries
now have absolute value at most $B^d$. Put these $t$ independent
vectors in the columns of $U$ and choose a nonsingular minor of
order $t$ in $U^\top$. To obtain a basis of the orthogonal complement,
solve $U^\top\Vec{x}=\Vec{0}$ with one free coordinate set to the
determinant of the minor, the others to zero, in turn.
Cramer's rule gives integer solutions of norm at most $t!B^{dt}$.
Their free coordinates certify independence. This works in either
direction, with the empty minor equal to one.

Given the readings, set all free coordinates of $\Vec{a}$ to
zero and solve for the remaining coordinates using a fixed nonsingular minor. This gives a linear
right inverse, choosing zero for an empty list. Clearing the
denominators of the fixed minor and using Cramer's rule gives
a coefficient bound $\PolyF{B}$ also for a rational basis. Each output coordinate
of either map is a sum of at most $d$ products. The triangle
inequality gives the norm bound, and clearing the denominators
in each sum gives the coefficient bound. Composing the right
inverse with a second reading map gives the same estimates for
a change of basis with coefficient bound $\PolyF{B}$.
\end{proof}

\encodeLinearForm*
\begin{proof}[Proof of Lemma~\ref{lem:rigidity} and the assertions following Definition~\ref{def:encoding}]
Each transition has at most one copy from each $q_h$ over its
source $q$. A run with all values in $H$ lifts uniquely by
replacing $q(\Vec{x})$ by $q_h(\Vec{x})$ with
$h=\Inner{\Vec{\alpha},\Vec{x}}$. This choice is forced at the
entrance and preserved by every transition. Projection keeps
all counter vectors and updates.

At $q_h$ the new equation is $\Inner{\Vec{\alpha},\Vec{x}}=h$.
If $\Vec{\alpha}\in W^\perp$, it is redundant or inconsistent
according as $h=h_{\Vec{\alpha}}(q)$ or not. Otherwise the form
maps $W$ onto $\QQ$, so the equation cuts $A_q$ in a nonempty
affine subspace of codimension one. In either consistent case
its direction is $W\cap\Vec{\alpha}^\perp$. Taking orthogonal
complements gives the asserted sum.
\end{proof}

\subsection{Rational cones and bounded coordinates}\label{app:prelim-cones}
For a finite $F\subseteq\QQ^d$ and $C=\Cone(F)$ let
$C_{\RR}=\Cone_{\RR}(F)$. For a subspace $W$ let
$W_{\RR}=\Span_{\RR} W$. We take sections, distances and limits
in these real extensions.

We use separation over $\RR$ and need rational solutions of the
resulting systems. The following observation justifies this
passage between the two fields.

\begin{lemma}\label{lem:rational}
A finite rational linear system with weak or strict inequalities
that has a real solution also has a rational one, even when
some coordinates are fixed to prescribed rational values.
For finitely generated rational cones, $C=C_{\RR}\cap\QQ^d$
and real extension commutes with linear images under rational
maps, sums, intersections and duality.
\end{lemma}
\begin{proof}[Proof of Lemma~\ref{lem:rational}]
Fix the prescribed coordinates by equations. At a real solution
turn each tight inequality into an equality. Gaussian elimination
parametrizes the resulting affine space over $\QQ$. Rational
parameters sufficiently close to those of the given point preserve
all remaining strict slacks, of which there are finitely many.

Apply this assertion to nonnegative combinations of generators
representing a rational vector. This gives $C=C_{\RR}\cap\QQ^d$.
A rational linear image is generated by the images of the
generators, and a sum by the union of the lists. Eliminating the generator coefficients by Fourier--Motzkin
elimination gives the same homogeneous weak inequalities over
either field. Conversely a system of homogeneous weak inequalities
with rational coefficients defines a cone with rational generators by the polyhedral cone theorem, and every
rational point has a rational representation by the first
assertion. Intersections combine the two systems of inequalities. For a dual cone it suffices to test
each generator. These descriptions give all the claimed identities.
\end{proof}

\begin{proof}[Proof of~\eqref{eq:relative-support}]
By Lemma~\ref{lem:rational}, $K_{\RR}=W_{\RR}\cap\RR_{\ge0}^d$.
Every coordinate outside $\Supp K$ vanishes on $\Span_{\RR}(K)$.
Thus if $\Vec{x}\in K$ is positive on $\Supp K$, a sufficiently
small neighbourhood of $\Vec{x}$ in this span lies in $K_{\RR}$.
Conversely, if $\Vec{x}(h)=0$ for some $h\in\Supp K$, take
$\Vec{y}\in K$ with $\Vec{y}(h)>0$. For every $\epsilon>0$,
$\Vec{x}-\epsilon\Vec{y}$ belongs to the span but lies outside
$K_{\RR}$.
\end{proof}

\boundedCoordinates*
\begin{proof}[Proof of Lemma~\ref{lem:bounded-coordinates}]
The claim is vacuous in dimension zero. For $d\ge1$,
if $\Vec{a}+W$ meets the nonnegative orthant, the intersection
is pointed and has recession cone $K$. Every recession direction
vanishes on $J$. For the bound on $J$ it suffices to consider
vertices. At a vertex extend the given integer vectors forming
a basis of $W^\perp$ to a basis of $\QQ^d$ by unit vectors for
tight coordinate constraints. For each original basis vector $\Vec{\alpha}$ the equation is
$\Inner{\Vec{\alpha},\Vec{x}}=\Inner{\Vec{\alpha},\Vec{a}}$.
The right-hand sides have absolute value at most $dB\|\Vec{a}\|$,
all cofactors have magnitude at most $(d-1)!B^{d-1}$ and the
determinant has magnitude at least one. Thus every vertex has norm at
most $d\cdot d!B^d\|\Vec{a}\|$. Taking convex combinations
and adding recession directions proves the bound on $J$.

Choose $\Vec{u}\in K$ positive outside $J$ by summing a finite
generating list. For any $\Vec{v}\in W$ vanishing on $J$, both
$\Vec{u}$ and $\Vec{u}+\epsilon\Vec{v}$ belong to $K$ for small
rational $\epsilon>0$. Hence $\Vec{v}\in\Span K$. Every generator
of $K$ belongs to $W$ and vanishes on $J$, giving the reverse
inclusion. If $W=\Span K$, then $\Vec{e}_j\in W^\perp$ exactly
when every vector of $K$ has zero $j$th coordinate, equivalently
$j\notin\Supp(K)$.
\end{proof}

\subsection{Integer programming, coverability and diagonality}\label{app:prelim-estimates}
\integerSystemsFewRows*
\begin{proof}[Proof of Lemma~\ref{lem:fixedrows}]
If $S_{\Vec{b}}=\varnothing$, take $X_0=P=\varnothing$.
Otherwise $m=0$ gives just the empty tuple, and for $r=0$
we use base zero and unit periods ($\Delta_A=U=1$).
Assume $r,m\ge1$.

\emph{(1)} In the pointed polyhedron
$\{\Vec{x}\in\RR_{\ge0}^m:A\Vec{x}=\Vec{b}\}$,
the columns on the support of a vertex are independent, and on
the support of an extreme recession ray they have nullity one.
Otherwise a further kernel direction would allow perturbations
in both signs. Expanding Cramer's rule along the right-hand side
bounds each vertex by $\Delta_A\|\Vec{b}\|_1$.
For a ray on $t\le r+1$ columns, the signed maximal minors of
$t-1$ independent rows on these columns give a kernel vector.
Orient it and divide by the gcd of its entries to obtain a
primitive integral generator of norm at most $\Delta_A$.

Let $P$ consist of these generators. By Minkowski--Weyl and conic
Carath\'eodory, each $\Vec{z}\in S_{\Vec{b}}$ is a convex combination
$\Vec{v}$ of vertices plus $\sum_{i=1}^h t_i\Vec{g}_i$, where
$h\le m$, $t_i\ge0$ and $\Vec{g}_i\in P$. Hence
\[
 \Vec{z}_0=\Vec{z}-\sum_{i=1}^h\lfloor t_i\rfloor\Vec{g}_i
 \in S_{\Vec{b}},\qquad
 \|\Vec{z}_0\|\le\|\Vec{v}\|+m\Delta_A .
\]
All such remainders form a finite set $X_0$.
Conversely, adding any element of $P^*$ preserves membership.

\emph{(2)} Every zero-sum multiset of integer columns of norm at
most $B$ splits by induction into \emph{indecomposable} parts,
that is, nonempty zero sums with no proper nonempty zero sum.
Group equal columns in one part. Its multiplicity vector lies in
the nonnegative kernel of a matrix with $n\le(2B+1)^r$ columns.
By the ray decomposition above it is a sum of at most $n$ primitive
generators with nonnegative real coefficients. Each generator has
$1$-norm at most $(r+1)r!B^r$ by the minor bound. If a coefficient
is at least one, the corresponding generator accounts for the entire
part by indecomposability. Otherwise all coefficients are below one.
Thus each part has at most $U$ columns.

Choose $\Vec{z}_0$ minimal in $S_{\Vec{b}}\cap[\Vec{0},\Vec{z}]$,
hence also in $S_{\Vec{b}}$. To the columns counted by $\Vec{z}_0$
append $\|\Vec{b}\|_1$ signed unit columns summing to $-\Vec{b}$.
Each indecomposable part contains an appended column, since removing
a part of original columns would contradict minimality. This gives
$\|\Vec{z}_0\|_1\le U\|\Vec{b}\|_1$. Split the zero sum counted by
$\Vec{z}-\Vec{z}_0$ in the same way. Counting the original column
indices in each part gives the required $\Vec{p}_i$.
\end{proof}

\shortCoveringRuns*
\begin{proof}[Proof of Lemma~\ref{lem:sim-cover}]
For $d=0$ take $B=\max\{1,|Q|\}$ by deleting cycles. For $d\ge1$,
\cite[Theorem~14]{SU} gives the length bound in (1).
\cite[Theorem~20]{SU} gives a threshold in (2) ensuring
coverability of $q(\|\Vec{t}\|\Vec{1})$, hence of $q(\Vec{t})$.
Since the geometric dimension is at most $d$, for fixed $d$ both
bounds are polynomial in $|Q|,\|T\|,\|\Vec{t}\|$, independently
of $\Vec{s}$. Take $B$ to be the maximum of one and the ceilings
of these bounds. Increasing $B$ preserves both implications.
\end{proof}

\augmentedDiagonality*
\begin{proof}[Proof of Lemma~\ref{lem:augmented}]
For (1), extend a run from $p(\Vec{b}+P\Vec{\lambda})$ to
$q(\Vec{c}+R\Vec{\mu})$ by the indicated loops at its two ends.
The final loops are fireable since their total consumption is
$R\Vec{\mu}$. Conversely, move every added source loop to the
beginning of an augmented run and every added target loop to the end.
At each original transition this adds the source periods still to
come and restores the target periods already consumed. Thus all
original transitions remain fireable. Removing the two groups of
loops now gives the required run with the same coefficients, even
when $p=q$.

For (2), suppose $J\ne\varnothing$. Project a run witnessing
diagonality of $p(\Vec{b})$ onto $J$ and delete the added loops. The source loops
vanish in projection and deleting the target loops can only increase
the counters. The remaining run returns to $p$ with strict growth
on $J$.

Conversely, let $\gamma$ be the original path of a witnessing run
in the projection, or the empty path at $p$ if $J=\varnothing$.
Put $\Vec{g}=\sum_{\Vec{v}\in P}\Vec{v}$. Before $\gamma$, take
each added source loop $m=1+\|\Drop(\gamma)\|+\|\Eff(\gamma)\|$
times. For $i\notin J$ we have $g_i\ge1$, so these loops cover
the drop of $\gamma$ and $m g_i+\Eff(\gamma)_i>0$. On $J$ the
projected run already gives strict growth. Thus $p(\Vec{b})$ is diagonal
even in $\mathcal V[+P]$. Reversal exchanges the
roles of the two lists.
\end{proof}

%% file: appendices/B-Geometry.tex
\Needspace{8\baselineskip}
\section{Proof for Section~\ref{sec:geometry}}\label{app:geometry}

Appendices~\ref{app:single-plane} and~\ref{transfer66} treat actual runs.
Appendices~\ref{sec:angles59} and~\ref{sec:trace-matching} concern the
directions obtained by adding increments subject to nonnegative
prefix sums. Lemma~\ref{lem:encoded-cones} and
Corollary~\ref{lem:cap60} are proved in the main text.

\subsection{Reachability in geometric dimension two}\label{app:single-plane}

\subsubsection{Two auxiliary bounds}
For a set of inputs we use
the following three-counter bounds. Part~\textup{(1)} gives the
cover needed in Lemma~\ref{band66}. Part~\textup{(2)} restricts the
outputs to a line, as required in Lemma~\ref{lem:compose-planes}.

\begin{lemma}[{\cite[Lemmas~5.2 and~D.8]{LEP}}]\label{lem:mixed-repair}
Let $\mathcal W$ be a sequential $3$-VASS with $h$ SCCs,
entrance $p$, exit $q$ and no imposed rigidity constraints.
Let $S=\Vec{s}+P^{\le\Vec{w},\budgetcap}$ be a hybrid set.
Suppose all cycle effects and columns of $P$ lie
in $\Vec{\nu}^\perp$ for some nonzero $\Vec{\nu}\in\ZZ^3$.
Let $U\ge2$ bound SCC sizes, bridge update norms and
$\|\Vec{\nu}\|$. Put $D=\max\{1,\|P\|\}$, $L=h+\|\Vec{s}\|$
and $F=(UD)^c$ for an absolute constant $c$.
\begin{enumerate}[nosep]
\item $\operatorname{Reach}_{\mathcal W}^{q}(p(S))$ has an exact cover by
hybrid sets $\Vec{b}+R^{\le\Vec{w}',\budgetcap'}$ with columns in
$\Vec{\nu}^{\perp}$ and
\[
 \|\Vec{b}\|\le FL,\qquad \|R\|\le F,\qquad
 \|\Vec{w}'\|\le F(1+\|\Vec{w}\|).
\]
\item For $\Vec{\eta}\in\ZZ^3$ independent of $\Vec{\nu}$ with
$\|\Vec{\eta}\|\le U$ and $e\in\ZZ$, the outputs satisfying
$\Inner{\Vec{\eta},\Vec{y}}=e$ form a finite union of arithmetic
intervals with base norm at most $F(L+|e|)$ and step norm at most $F$.
\end{enumerate}
If $\Rank P\le1$, the period bound in \textup{(1)} and the step
bound in \textup{(2)} improve to $U^cD$.
\end{lemma}

\begin{proof}[Proof of Lemma~\ref{lem:mixed-repair}]
Apply \cite[Lemmas~5.2 and~D.8]{LEP} for \textup{(1)} and
\textup{(2)}, respectively. To pass from period lists to sets,
discard zero columns and keep a copy of minimum weight for each
distinct column. For an infinite cap take all weights and the cap
to be zero. These operations preserve the input set and cannot
increase the rank or the norms of the periods and weights.
When recovering coefficients we use the original list and weights.

The parameter in~\cite[Eq.~(10)]{LEP} is at most $1+2U$.
Since $h+\|\Vec{s}\|+1\le 2L$ and $1+\|P\|\le2D$, increasing $c$
absorbs the constant factors in both bounds, including those for
$\Rank P\le1$.
\end{proof}

For fixed endpoints we also need a short witness. The coordinates
in the following reduction to two counters will be used again in
the proof of Lemma~\ref{band66}.

\begin{lemma}\label{lem:point-two}
Let $\mathcal V$ be a $d$-VASS, $d\le4$, with direction space $V$
of dimension at most two. Let $N\ge2$ bound $\Size(\mathcal V)$
and the norm of each rigidity constraint. Reachability between
admissible configurations reduces to reachability in a $2$-VASS
of size at most $\PolyF{N}$. If $p(\Vec{x})\reach q(\Vec{y})$,
there is a witnessing run of length at most
$\PolyF{N,\|\Vec{x}\|,\|\Vec{y}\|}$.
\end{lemma}

\begin{proof}[Proof of Lemma~\ref{lem:point-two}]
Let $K=V\cap\QQ_{\ge0}^d$ and
$J=[d]\setminus\Supp(K)$. Lemma~\ref{lem:rigid-bases} gives
$A_q=\Vec{a}_q+V$ with $\|\Vec{a}_q\|\le\PolyF{N}$. Thus each
coordinate in $J$ takes at most $\PolyF{N}$ values by
Lemma~\ref{lem:bounded-coordinates}. Encode them in the control
states, using at most $\PolyF{N}$ copies per control since
$|J|\le4$. This leaves direction $\Span K$.
Discard copies with inconsistent equations and retain a maximal
independent list of the resulting constraints. If $K=\{\Vec{0}\}$ the remaining
system is finite.

Write $h=\dim\Span K$. For $h=1$ choose any coordinate
positive on the generating ray. For $h=2$ choose one coordinate
defining each of the two distinct facets of $K$ in its span.
These $h$ coordinates give an invertible projection onto $\QQ^h$
taking $K$ onto $\QQ_{\ge0}^h$. Hence at control $q$ the physical
readout is $D\Vec{y}+\Vec{c}_q$ with $D\ge0$. Fixed-dimensional
minors give $\ndsize{D},\ndsize{\Vec{c}_q}\le\PolyF{N}$.
When $K=\{\Vec{0}\}$ use the same readout with no variables.

For each edge apply its projected update on a private path, then
test each coordinate of its target readout before entering the
target control.
After clearing denominators a guard is $\Inner{\Vec{a},\Vec{y}}\ge t$,
where $\Vec{a}\in\NN^h$. For $t>0$ every minimal
solution lies in $[0,t]^h$, since replacing any entry by its
minimum with $t$ preserves the inequality. Guess such a solution,
subtract it and refund it along private edges. An empty list
disables the edge, and $t\le0$ needs no test. This gives polynomial
size, since $t\le\PolyF{N}$ and each nontrivial test has at most $(t+1)^h$ choices.
From an integral physical inlet, the edge equations for the
rigidity constraints force each reconstructed difference to be the original
update. Thus all reconstructed vectors are integral. The guard tests
give precisely the nonnegative ones and each successful test can be
contracted.

Pad unused counters by zeros. The two projected endpoints have
norms at most $\|\Vec{x}\|$ and $\|\Vec{y}\|$. The short witness
bound for $2$-VASS~\cite[Theorem~3.2]{B} now gives the asserted
length bound, since contracting the tests cannot increase length.
\end{proof}

\Needspace{12\baselineskip}
\subsubsection{Proof of Lemma~\ref{band66}}

\planarBands*
\begin{proof}[Proof of Lemma~\ref{band66}]
The two-counter tests in Lemma~\ref{lem:point-two} depend on the
readings, which may grow with the number of SCCs. We use a third
counter to keep the size of each SCC polynomial in
$B=\LocSize(\mathcal U)$. We then apply Lemma~\ref{lem:mixed-repair}(1)
and recover the original vectors.

\smallskip\noindent\textit{Step 1. Bounds at each control.}
For use in Appendix~\ref{transfer66}, allow any coherent hybrid inlet
$\Vec{a}+P_{\rm in}^{\le\Vec{w}_{\rm in},K_{\rm in}}$
with $\Vec{a}\in A_p$. Let $k$ count the SCCs and $M$ be the total
bridge variation. Put
\[
 D=\max\{1,\|P_{\rm in}\|\},\qquad L=k+M+\|\Vec{a}\|.
\]
We will bound bases linearly in $L$, keeping period and weight
bounds independent of $L$. Write $C=B^{O(1)}$, allowing the constant
exponent to increase between estimates.

For each control $r$ choose a simple graph path $\pi_r$ from $p$ to $r$.
By rigidity,
\[
 A_r=\Vec{a}_r+V,\qquad
 \Vec{a}_r=\Vec{a}+\Eff(\pi_r),\qquad
 \|\Vec{a}_r\|\le\|\Vec{a}\|+kB+M\le BL .
\]
Indeed, each SCC contributes variation at most its size. The path
need not be fireable. The defining vectors of norm at most $B$ span
$V^\perp$, so Lemma~\ref{lem:rigid-bases} gives an integer basis of
$V$ of norm at most $C$.

Choose $I\subseteq[d]$ so that $\pi_I$ maps $V$ isomorphically onto
$\QQ^{|I|}$. Each other coordinate on $A_r$ has the form
$\Inner{\Vec{\rho},\Vec{x}_I}+\beta_r$, where
$\ndsize{\Vec{\rho}}\le C$ and $|\beta_r|\le CL$ by minors.
For an edge $r\xrightarrow{\Vec{v}}r'$ with update $\delta$ in this
coordinate,
\[
 \beta_{r'}-\beta_r=\delta-\Inner{\Vec{\rho},\Vec{v}_I}.
\]
Thus on an edge of norm $w$, the offset changes by at most $Cw$.
Solving a one-variable guard divides by a fixed nonzero slope of
magnitude at least $1/C$. Rounding then changes the resulting
endpoint by less than one. Hence each rounded endpoint, and any
maximum or minimum of a fixed list of them, changes by at most
$C(1+w)$ along the edge.

\smallskip\noindent\textit{Step 2. Representation by three counters.}
We set aside a region in which every admissible vector has norm at
most $CL$. Outside it, three nonnegative counters will test all
the guards. Put $K=V\cap\QQ_{\ge0}^d$. If $K=\{\Vec{0}\}$,
Lemma~\ref{lem:bounded-coordinates} bounds every admissible vector by
$CL$. The reachable outputs then give a finite cover by singletons.
Henceforth assume $K\ne\{\Vec{0}\}$.

If $\dim V=1$ and $K$ is a ray, choose a coordinate increasing on
the ray. Subtract the maximum of zero and the rounded lower bounds
on this coordinate, and append two zeros. The bounded region is
empty and the normal is $\Vec{\nu}=\Vec{e}_3$.

For $\dim V=2$ there are two cases.
\begin{enumerate}[nosep]
\item If $\Span K=V$, take the two facet coordinates of
Lemma~\ref{lem:point-two}. On each axis subtract the maximum of
zero and the rounded lower bounds involving only that coordinate.
Write $x,y$ for the results. Rigid coordinates are nonnegative by
preprocessing. Since the facet coordinates map $K$ onto
$\QQ_{\ge0}^2$, every remaining guard has the form
$a x+b y\ge t_r$ with $a,b\ge1/C$ and $|t_r|\le CL$.
Choose an integer $0\le H\le CL$ with $H\min(a,b)\ge t_r$
for all these guards at all controls. For $x,y\ge0$, set aside
$x+y\le H$, where all physical coordinates are bounded by $CL$.
If $x+y>H$, then $ax+by\ge\min(a,b)(x+y)\ge t_r$, so use
\[
 (x,y,x+y-H-1)^\top
 \qquad\text{with normal }\Vec{\nu}=(1,1,-1)^\top.
\]
\item If $\dim\Span K=1$, take a coordinate $z$ vanishing on $K$
but varying on $V$, and a coordinate $t$ increasing on $K$.
Such a $z$ exists by Lemma~\ref{lem:bounded-coordinates}.
The coordinates vanishing on $K$ depend only on $z$ at each $r$.
Their guards give a bounded interval $l_r\le z\le u_r$ after
rounding. Indeed, any unbounded direction in these guards could
be made nonnegative in the other coordinates by adding enough
of the ray, giving a direction in $K$ with nonzero $z$.
The endpoints have magnitude at most $CL$. All other guards give
lower bounds on $t$ of at most $CL$ throughout these intervals.
Choose an integer $0\le H\le CL$ above all these bounds.
Set aside $t\le H$, where every admissible vector has norm at most
$CL$. For $t>H$ use
\[
 (z-l_r,u_r-z,t-H-1)^\top
 \qquad\text{with normal }\Vec{\nu}=(1,1,0)^\top.
\]
\end{enumerate}

In each representation the map at $r$ is
$\Phi_r(\Vec{x})=\Phi\Vec{x}+\Vec{c}_r$, with a common integral
matrix of norm at most $C$ and integral offsets of norm at most $CL$.
The map $\Phi$ is injective on $V$, with
$\Phi K\subseteq\QQ_{\ge0}^3$ and $\Phi V\subseteq\Vec{\nu}^\perp$.
For $\Vec{x}\in A_r\cap\ZZ^d$, the image is nonnegative exactly
when $\Vec{x}$ is nonnegative and outside the bounded region.
Give each edge $r\xrightarrow{\Vec{v}}r'$ the update
\[
 \Phi_{r'}(\Vec{x}+\Vec{v})-\Phi_r(\Vec{x})
     =\Phi\Vec{v}+\Vec{c}_{r'}-\Vec{c}_r .
\]
Since $A_{r'}=A_r+\Vec{v}$, induction from an encoded input gives
exactly the runs staying outside, with integral original vectors at
each step. Offsets cancel on cycles, so their effects lie in
$\Vec{\nu}^\perp$.

\smallskip\noindent\textit{Step 3. Applying Lemma~\ref{lem:mixed-repair}(1).}
By Step~1, an edge of norm $w$ now has norm at most $C(1+w)$.
Each SCC therefore has size at most $C$. Split each transformed
bridge into unit decrements followed by unit increments along a
private path, retaining one zero edge for a zero update. This
preserves the guard and effect and creates no cycles. Each original
bridge $\tau$ adds at most $C(1+\|\Eff(\tau)\|_1)$ controls.
Thus the parameters of Lemma~\ref{lem:mixed-repair} satisfy
$h\le C(k+M)$ and $U\le C$.

Each reachable output in the bounded region contributes a singleton
of norm at most $CL$. For runs ending outside, we distinguish two
ways to start the part represented by three counters.
\begin{enumerate}[nosep]
\item If the run visits the bounded region, take the first configuration
after its last visit. Its norm is at most $CL$ since the crossing edge
has norm at most $B+M$. Use the images of all such reachable
configurations as separate point inputs to their respective suffixes.
\item If the run stays outside, the input periods $\Phi P_{\rm in}$
belong to $\Vec{\nu}^\perp\cap\NN^3$ and have norm at most $CD$,
but $\Phi_p(\Vec{a})$ may have negative entries. Fix an admissible
coefficient vector representing an input with nonnegative image. While a base entry is negative, move
a remaining period copy increasing this entry into the base and
subtract its weight from the cap. Such a copy exists, and each move
decreases the total deficit by at least one. Thus at most $CL$
copies suffice, giving a base of norm at most $CDL$. The union
over these finitely many choices is exact since any completion
within the remaining cap gives a valid outside input.
\end{enumerate}

In both cases $h$ plus the inlet base norm is at most $CDL$.
The inlet period norms are at most $CD$ and the weights have not
increased. By Lemma~\ref{lem:mixed-repair}(1) the outputs have an
exact cover by hybrid sets $\Vec{b}'+R^{\le\Vec{w}',K'}$ with
\[
 \|\Vec{b}'\|\le (BD)^{O(1)}L,\qquad
 \|R\|\le (BD)^{O(1)},\qquad
 \|\Vec{w}'\|\le (BD)^{O(1)}(1+\|\Vec{w}_{\rm in}\|).
\]
If $\Rank P_{\rm in}\le1$, each transformed inlet has rank at most
one, so $\|R\|\le CD$.

\smallskip\noindent\textit{Step 4. Returning to the original coordinates.}
On $\Phi_q(A_q)$ the inverse is affine with linear part of norm at
most $C$ and offset of norm at most $CL$, by minors.
Discard periods whose first copy exceeds the cap. Both the base and
its sum with each remaining period are reachable. Their inverse
images are therefore integral, and their difference belongs to $K$.
Indeed, the facet increments are nonnegative in the first planar case.
In the second, a nonnegative period orthogonal to $(1,1,0)^\top$
fixes $z$ and can only increase $t$. In dimension one a nonnegative
increment of the chosen coordinate gives a nonnegative multiple
of the ray generator. The inverse offset cancels in all differences.
Applying the inverse to the base and its linear part to the periods
therefore gives an exact cover with the same bounds, weights and cap.

These estimates also hold for parameters taken before preprocessing.
In each remaining sequential sub-VASS from $p$ to $q$, the SCCs have
size at most $B$ and their number $k'$ is at most $kB$.
The bridge variation $M'$ is at most $M+kB$, since each new bridge
was an internal edge. Thus $k'+M'+\|\Vec{a}\|\le 2BL$. The union of
the covers preserves these bounds.

Finally, take the single period $\Vec{u}$ with unit weight and the
cap of $S$. Then $D\le1+\|\Vec{u}\|$ and the period bound is $CD$.
For $\mathcal U=(Q,T)$ we have
$k+M\le |Q|+d(k-1)\|T\|\le\Size(\mathcal U)$, giving all three bounds.
\end{proof}

\Needspace{10\baselineskip}
\subsection{Composition with prescribed exit intervals}\label{transfer66}

We first restrict the outputs of one segment to an arithmetic interval.
For Section~\ref{sec:main-preparation} we also bound the inlet coefficients.

Fix a sequential $d$-VASS $\mathcal W$, $d\le4$, with entrance $p$,
exit $q$ and direction space $V$ of dimension at most two.
For a coherent inlet $S=\Vec{a}+P^{\le\Vec{w},\budgetcap}$ with
$\Vec{a}\in A_p$, put $R=\operatorname{Reach}_{\mathcal W}^{q}(p(S))$.
Fix an arithmetic interval $T$.
Let $B$ bound $\LocSize(\mathcal W)$ and the step norm of $T$,
and $Y$ bound its base norm and $k+M$, where $k$ counts the SCCs
and $M$ is the total bridge variation. Put $D=\max\{1,\|P\|\}$
and $L'=Y+\|\Vec{a}\|$.

\begin{claim*}[Uniform bounds for hybrid inlets]
Set $F=(BD(1+\|\Vec{w}\|))^c$ for a suitable absolute $c$.
\begin{enumerate}[nosep]
\item $R$ is a finite union of hybrid sets, and $R\cap T$ is a finite
union of arithmetic intervals. Bases have norm at most $FL'$ and
weights at most $F$. Period and step norms are at most $F$, or
$B^cD$ if $\Rank P\le1$.
\item For each $\Vec{y}\in R$ there exists an admissible coefficient
vector $\Vec{\lambda}$ for $S$ such that
\[
 p(\Vec{a}+P\Vec{\lambda})\reach q(\Vec{y}),\qquad
 \|\Vec{\lambda}\|_1\le F(L'+\|\Vec{y}\|).
\]
\end{enumerate}
\end{claim*}
\begin{proof}
Since $k+M+\|\Vec{a}\|\le L'$, the proof of Lemma~\ref{band66}
gives the stated bounds for $R$. To complete \textup{(1)}, we
describe $R\cap T$. For nonsingleton $T$ we first intersect $R$
with the line through $T$, then impose the step and cap of $T$.

Write $C=B^{O(1)}$. If $T$ is a singleton, its base has norm at
most $Y$, so it suffices to test membership in $R$. Each output
in the bounded region of Appendix~\ref{app:single-plane} that lies
in $T$ contributes a singleton of norm at most $CL'$. This settles
the case $V\cap\QQ_{\ge0}^d=\{\Vec{0}\}$.

For the remaining outputs, write
$T=\{\Vec{r}+jm\Vec{g}:j\in\NN,\ j\le J\}$ with $\Vec{g}$ primitive,
$m\ge1$, $m\|\Vec{g}\|\le B$ and $J\in\NN\cup\{\infty\}$.
Intersect $\Vec{r}+\QQ\Vec{g}$ with $A_q$. An empty intersection
gives no output. A unique intersection point has norm at most
$CL'$ by the representative bound in Appendix~\ref{app:single-plane}
and fixed-dimensional minors. Test its membership in both sets.

Otherwise the line lies in $A_q$. As in the change of normal
vector in~\cite[Lemma~5.5]{LEP}, impose one more equation in the
three-counter representation of Appendix~\ref{app:single-plane}. If $\dim V=2$, the affine formula for $\Phi_q$
maps $A_q$ bijectively onto a plane with normal $\Vec{\nu}$.
As $\Phi\Vec{g}\ne\Vec{0}$ lies in $\Vec{\nu}^\perp$, the integer vector
$\Vec{\eta}=\Vec{\nu}\times(\Phi\Vec{g})$ is independent of $\Vec{\nu}$
and has norm at most $C$. Within the plane the equation
\[
 \Inner{\Vec{\eta},\Vec{y}'}=e,\qquad
 e=\Inner{\Vec{\eta},\Phi_q(\Vec{r})}\in\ZZ,\qquad |e|\le CL'
\]
selects exactly the image of the line. In dimension one this line
is all of $A_q$, so take $\Vec{\eta}=\Vec{e}_2$ and $e=0$
in the padded representation with normal $\Vec{e}_3$.
Lemma~\ref{lem:mixed-repair}(2) and the same inverse maps give
intervals on the original line with base norms at most $(BD)^{O(1)}L'$
and step norms at most $(BD)^{O(1)}$, or $CD$ for $\Rank P\le1$.

It remains to enforce the step and cap of the prescribed interval.
Test singletons directly. Since $\Vec{g}$ is primitive and steps
are nonnegative, each other interval
has the form $\Vec{r}+(j_0+na)\Vec{g}$ for $0\le n\le N$, where
$j_0\in\ZZ$, $a\in\NN_{>0}$ and $N$ may be infinite. Keep the
indices $j_0+na$ in $[0,mJ]$ divisible by $m$. If any remain,
they start below $\max(0,j_0)+\operatorname{lcm}(a,m)$ and have
step $\operatorname{lcm}(a,m)$. The new vector step has norm at
most $m\|a\Vec{g}\|$. The new base norm is at most the larger
of the old base norm and $\|\Vec{r}\|$ plus this step norm.
Since $m\le B$, these estimates prove \textup{(1)}.

For \textup{(2)}, fix any $\Vec{y}\in R$. We seek a point of $S$
that reaches $\Vec{y}$ with small inlet coefficients. As in the
proof of~\cite[Lemma~5.10]{LEP}, intersect $S$ with the set
reachable from $q(\Vec{y})$ in reverse, using the $k+M$ bound of
Appendix~\ref{app:single-plane}.
Reversal preserves local size, SCC count and bridge variation.
Choose a reverse hybrid set with base $\Vec{b}$ and periods $Q$
containing an admissible input.
Then $\|Q\|\le C$ and $\|\Vec{b}\|\le C(Y+\|\Vec{y}\|)$.
This input has admissible coefficient vectors $\Vec{\lambda}$ and
$\Vec{\mu}$ for the two hybrid sets, satisfying
\[
 [P\mid -Q]\binom{\Vec{\lambda}}{\Vec{\mu}}=\Vec{b}-\Vec{a}.
\]
Ignoring the caps, apply Lemma~\ref{lem:fixedrows}(2) to these
at most four equations. It gives coefficient vectors
$\Vec{\lambda}'\le\Vec{\lambda}$ and $\Vec{\mu}'\le\Vec{\mu}$
solving the same system, with
$\|\Vec{\lambda}'\|_1+\|\Vec{\mu}'\|_1\le
 (BD)^{O(1)}\|\Vec{b}-\Vec{a}\|_1$.
Neither weight increases. Hence $\Vec{\lambda}'$ is admissible for
$S$ and still yields a run to $\Vec{y}$.
Since $\|\Vec{b}-\Vec{a}\|_1\le4C(L'+\|\Vec{y}\|)$, this proves \textup{(2)}.
\end{proof}

\Needspace{6\baselineskip}
We return to~\eqref{eq:interval-run} in Section~\ref{sec:compose-planes}.
Each segment $\mathcal U_i$ takes $p_i(\Vec{x}_i)$ to $q_i(\Vec{y}_i)$,
with $\Vec{x}_1\in S$ and $\Vec{y}_i\in T_i$. For $i<s$, the word
$\pi_i$ takes $q_i(\Vec{y}_i)$ to $p_{i+1}(\Vec{x}_{i+1})$.
\exitIntervalBounds

\composePlanes*
\begin{proof}[\normalfont\bfseries Proof of Lemma~\ref{lem:compose-planes}]
Put $S_1=S$. Following the induction in~\cite[Appendix~D.3]{LEP},
compute the possible exits $R_i$ and the next entrances $S_{i+1}$
in order. By Lemma~\ref{lem:fixed-path},
\[
\begin{aligned}
 R_i &= \operatorname{Reach}_{\mathcal U_i}^{q_i}(p_i(S_i))\cap T_i
     &&(1\le i\le s),\\
 S_{i+1} &= A_{p_{i+1}}\cap
 \{\Vec{y}+\Eff(\pi_i):\Vec{y}\in R_i,\ \Vec{y}\ge\Drop(\pi_i)\}
     &&(1\le i<s).
\end{aligned}
\]
Thus $R_i$ consists exactly of the $\Vec{y}_i$ reached by prefixes
through segment $i$ satisfying the first $i$ exit restrictions.
In particular $R_s$ is the required set.

Let $k$ count the SCCs in the segments and $M$ the total variation
of their bridges and the joining words. Each update counted in $M$
uses a distinct edge of the expanded graph $(Q,T)$, so
$k+M\le |Q|+d|T|\|T\|\le\Size(\mathcal U)$. We prove the bounds with
\[
 L_*=k+M+\max_{i\in[s]}\{\|\Vec{a}_i\|,\|\Vec{r}_i\|\}\le L .
\]
The claim applies to each segment with $B=\ell$ and $Y=L_*$.

\paragraph*{Forward bounds.}
We represent each $R_i$ as a finite union of arithmetic intervals
with step norms at most $D_i$ and base norms at most $Z_i$.
Start with $D_0=1+\|\Vec{u}\|$ and $Z_0=L_*$ for $S_1$.
Applying the claim to $S_1$ with one unit-weight period and
its given cap gives the representation of $R_1$.

For $1\le i<s$, consider one interval in $R_i$ with step $\Vec{d}$
and cap $J$. The guard of $\pi_i$ retains an empty set or a tail
$j_0\le j\le J$. In the latter case $j_0\le L_*$ since the drop is
at most $L_*$ and positive step entries are at least one.
Reindex from zero and add $\Eff(\pi_i)$. The new base $\Vec{b}$
has norm at most $Z_i+(1+D_i)L_*$.

The equations of $A_{p_{i+1}}$ are $\Inner{\Vec{\alpha},\Vec{x}}=h$
with $\|\Vec{\alpha}\|\le\ell$ and
$|h|=|\Inner{\Vec{\alpha},\Vec{a}_{i+1}}|\le4\ell L_*$.
If $\Vec{d}$ is orthogonal to every defining vector, keep the
whole interval or discard it according as $\Vec{b}\in A_{p_{i+1}}$
or not. Otherwise one equation forces
\[
 j=\frac{h-\Inner{\Vec{\alpha},\Vec{b}}}
          {\Inner{\Vec{\alpha},\Vec{d}}},
 \qquad |j|\le |h|+4\|\Vec{\alpha}\|\|\Vec{b}\|.
\]
Keep the point only if $j$ is an integer in $[0,J-j_0]$ and
satisfies every equation. Give singletons step zero.
Thus $S_{i+1}$ is a finite union of intervals with base norms
at most $(\ell D_i)^{O(1)}Z_i$ and step norms at most $D_i$.

Apply the claim to each of these intervals with one unit-weight
period and the remaining cap. Since the rank is at most one,
we may take, for an absolute $a$,
\[
 D_{i+1}=\ell^aD_i,\qquad Z_{i+1}=(\ell D_i)^aZ_i
 \qquad(0\le i<s).
\]
Hence $D_s=\ell^{as}D_0$ and
$Z_s=(\ell D_0)^{as}\ell^{a^2s(s-1)/2}L_*$, proving \textup{(1)}.

\paragraph*{Choosing compatible endpoints.}
Fix $\Vec{y}_s\in R_s$. Let $Z_*=(\ell D_0)^{O(s^2)}L_*$
bound all bases in the descriptions of $S_i$ and $R_i$.
For $i=s,\ldots,1$, choose an interval in $S_i$ from which
$q_i(\Vec{y}_i)$ is reachable. Its step norm is at most $D_{i-1}$.
The coefficient bound in the claim gives an input $\Vec{x}_i$
in this interval reaching the same $\Vec{y}_i$ with
\[
 \|\Vec{x}_i\|\le(\ell D_{i-1})^{O(1)}(Z_*+\|\Vec{y}_i\|).
\]
For $i>1$, the definition of $S_i$ forces
$\Vec{y}_{i-1}=\Vec{x}_i-\Eff(\pi_{i-1})\in R_{i-1}$ and
$q_{i-1}(\Vec{y}_{i-1})\xrightarrow{\pi_{i-1}}p_i(\Vec{x}_i)$.
In particular $\|\Vec{y}_{i-1}\|\le\|\Vec{x}_i\|+L_*$.
The chosen runs therefore concatenate to a run of
the form~\eqref{eq:interval-run}. Since $D_{i-1}=\ell^{a(i-1)}D_0$,
the product of the factors is $(\ell D_0)^{O(\sum_{i=1}^s i)}
=(\ell D_0)^{O(s^2)}$. This proves \textup{(2)}.
\end{proof}

\Needspace{7\baselineskip}
\subsection{Approximating angular endpoints}\label{sec:angles59}

We prove Lemma~\ref{lem:alphabet65} in two steps. Here we construct
the approximations, temporarily allowing a coordinate axis as an
input once it is available. Appendix~\ref{sec:trace-matching}
replaces these inputs by integer solutions of~\eqref{eq:cone-recurrence}.

\paragraph*{Why approximate an endpoint?}
Start with the single period $(1,0,1)^\top$ and alternate the
columns $(-1,1,0)^\top$ and $(2,-1,0)^\top$ for $n$ rounds.
In one round the first column transfers at most $x_1$ to the
second coordinate, and the second column can at most double the
transferred amount together with the original $x_2$. Thus
$x_1+x_2\le 2^n x_3$ after $n$ rounds, with equality by iterating
\[
 (s,0,1)^\top\longmapsto(0,s,1)^\top\longmapsto(2s,0,1)^\top.
\]
Thus on $x_2=0$ the endpoint maximizing the normalized first
coordinate has primitive generator $(2^n,0,1)^\top$, even with
only two distinct cones. For $r\le n$ stop after $r$ rounds
and take zero increments thereafter. This gives an inner direction at
one-norm distance $2/(2^r+1)$ from the outer direction $\Vec{e}_1$.
For error $H^{-L}$ it suffices to keep
$\lceil\log_2(2H^L)\rceil$ rounds if that many are available.

In general we decompose an endpoint into changes of face
(Lemma~\ref{lem:trace-geometry}), bound the cost of keeping these
changes (Lemma~\ref{lem:trace-budget}) and count the groups that
may require truncation (Lemma~\ref{lem:trace-types}).
Lemma~\ref{lem:trace-formal} then chooses one precision for all
the requested endpoints.

Use the notation and bounds of Lemma~\ref{lem:alphabet65}.
Since
\[
 F_0=\Cone(P),\qquad F_i=(F_{i-1}+C_i)\cap\QQ_{\ge0}^3,
\]
the cones are nested. A \emph{formal axis input} adds a nonnegative
multiple of $\Vec{e}_j$ to $\Vec{x}_i$ when $\Vec{e}_j\in F_i$.
This leaves $F_i$ unchanged. We take extrema on real extensions.
Rational polyhedral sections have rational vertices and rational
points in projected cones admit rational lifts.

\Needspace{8\baselineskip}
\subsubsection{Decomposition of an angular endpoint}\label{sec:trace-faces}

\begin{lemma}\label{lem:trace-geometry}
Let $\Vec{v}$ generate an extreme ray of $F_i$, $i\ge1$, and
let $r$ be the number of its zero coordinates.
\begin{enumerate}[nosep]
\item $\Vec{v}$ is a nonnegative combination of at most $r+1$
linearly independent vectors, each an extreme ray generator of
$F_{i-1}$ or a column of $D_i$.
\item If $r=1$, $v_j=0$ and $\Vec{v}\notin F_{i-1}\cup C_i$, then
for some extreme ray generator $\Vec{u}$ of $F_{i-1}$ and column
$\Vec{d}$ of $D_i$,
\[
 \Vec{v}=\Vec{u}-\frac{u_j}{d_j}\Vec{d},\qquad u_j>0>d_j .
\]
\end{enumerate}
\end{lemma}
\begin{proof}
Choose a representation by independent generators of
$F_{i-1}+C_i$ with positive coefficients. With more than $r+1$
generators the $r$ equations imposing the zeros admit a perturbation
independent of the coefficient vector. Small perturbations of both
signs preserve nonnegativity, contradicting extremality.
In \textup{(2)} both cones must contribute. The two $j$-entries
cannot both vanish by the same perturbation argument, so they
have opposite signs. Rescale $\Vec{u}$ accordingly.
\end{proof}

An angular endpoint generates an extreme ray of a face of $F_i$,
hence of $F_i$ itself. Decompose it backwards.
If its ray already belongs to $F_{i-1}$, it is extreme there and
we use zero increment. Stop at an axis, using a formal input, or
at $F_0$, using one column of $P$. By part~\textup{(1)} a strictly
positive extreme ray likewise comes from one column of $P$ or some
$D_i$. For a nonaxis endpoint in $C_i$, apply the same argument
to $C_i\cap\QQ_{\ge0}^3$ to use at most two columns of $D_i$.
Otherwise part~\textup{(2)} leaves just one earlier ray to decompose.

Read the decomposition forwards. A cancellation between two
columns, or the first cancellation from an axis or a strictly
positive ray, uses a single division by a nonzero column entry.
After normalization these initial vectors and coefficients have
coefficient bound $(AN)^{O(1)}$. Each later nonzero step exhausts a positive coordinate and so
changes the face.

\paragraph*{Preserving the two sides of an endpoint.}
Call $\Vec{p}$ a supporting vector at $\Vec{v}$ in $F$ if
$\Inner{\Vec{p},F}\ge0$ and $\Inner{\Vec{p},\Vec{v}}=0$.
We need to know which side of the new ray contains the inner approximation.

\begin{claim*}
In Lemma~\ref{lem:trace-geometry}\textup{(2)} put
$T=I-\Vec{d}\Vec{e}_j^\top/d_j$.
If $\Vec{p}'$ supports $F_i$ at $\Vec{v}$, then
$\Vec{p}=T^\top\Vec{p}'\le\Vec{p}'$ supports $F_{i-1}+C_i$ at $\Vec{u}$.
\end{claim*}
\begin{proof}
By polyhedral duality $\Vec{p}'=\Vec{k}+\Vec{q}$ with
$\Inner{\Vec{k},F_{i-1}+C_i}\ge0$ and $\Vec{q}\ge\Vec{0}$.
Both summands vanish on $\Vec{v}$, so $\Vec{q}$ is supported on
$\{j\}$ and $\Vec{k}$ vanishes on both $\Vec{u}$ and $\Vec{d}$.
Thus $T^\top\Vec{p}'=\Vec{k}$.
\end{proof}

Consequently, even for a signed input $\Vec{y}$,
\begin{equation}\tag{T}\label{eq:face-order}
 \Inner{\Vec{p}',T\Vec{y}}=\Inner{\Vec{p},\Vec{y}}.
\end{equation}
At a nonaxis endpoint minimizing $t$ in the definition of
Section~\ref{sec:cone-approximation}, put $t_0=\min I$.
Take supporting entries $1-t_0,-t_0$ on $r,s$, so that the
evaluation at $\Vec{v}(t)$ is $t-t_0$ even for a singleton section.
A sufficiently large third entry gives nonnegativity on the other
finitely many extreme rays.
Apply the claim backwards between two-coordinate faces.
Keep the vector at skipped positions. The entry on the shared positive coordinate is unchanged,
so the preceding face also has opposite signs. Thus~\eqref{eq:face-order}
preserves the inner and outer sides under normalization by positive sums.

\paragraph*{Ratios on the faces.}
In forward order each supporting entry is nondecreasing, so the
sign pattern changes at most six times. Set aside the crossing steps.
Within one pattern at most two pairs of coordinates have opposite
signs. Whenever the face changes, the two faces alternate and share
a coordinate $z$.
For a change from $\{j,z\}$ to $\{j',z\}$ the ratio $t=x_z/x_j$
becomes
\[
 t'=\frac{-d_j}{d_{j'}}t+\frac{d_z}{d_{j'}},\qquad d_j<0<d_{j'}.
\]
On each face the chosen ratio is the minimum if $p_z>0$ and the
maximum if $p_z<0$. By nesting it is monotone on returns to that face.

Pair consecutive changes within each sign pattern, leaving at most
one unpaired. A pair returns to the same face and acts by
\[
 t\longmapsto at+b,\qquad
 \begin{pmatrix}x_j\\x_z\end{pmatrix}\longmapsto
 \begin{pmatrix}1/a&0\\ b/a&1\end{pmatrix}\begin{pmatrix}x_j\\x_z\end{pmatrix},
 \qquad a>0 .
\]
Omit any pair fixing the true ratio by setting both coefficients to
zero. This preserves the ray and its two sides, since the supporting
vectors on the common face then have the same zero line and orientation.
All subsequent increments scale with the input.

\Needspace{7\baselineskip}
\subsubsection{Bounds on the coefficients}\label{sec:trace-products}

A translation ($a=1$) adds a multiple of the first coordinate to
the second, leaving the first unchanged. The bound below is linear
in the total number of pairs and exponential only in the number
of nontranslations for fixed $B$.

\begin{lemma}\label{lem:trace-budget}
Let $B\ge2$ be an integer. For $i\in[m]$ let
\[
 M_i=\begin{pmatrix}\alpha_i&0\\ \beta_i&1\end{pmatrix}\in\QQ^{2\times2},
 \qquad \alpha_i>0,\qquad \ndsize{M_i}\le B .
\]
Put $R_0=I$, $R_i=M_i\cdots M_1$ and $u=|\{i:\alpha_i\ne1\}|$.
For some integer $q\ge1$ and all $0\le i\le m$,
\[
 qR_i,\ qR_i^{-1}\in\ZZ^{2\times2},\qquad
 \max\{\|qR_i\|,\|qR_i^{-1}\|\}\le(m+1)B!\,B^{3u+1}.
\]
\end{lemma}
\begin{proof}
Write $\alpha_j=a_j/b_j$ in lowest terms and take
\[
 q=\operatorname{lcm}(1,\ldots,B)\prod_{\alpha_j\ne1}a_jb_j
 \le B!\,B^{2u}.
\]
The diagonal entries of $R_i$ are $\prod_{j\le i}\alpha_j$ and $1$.
The lower-left entries of $R_i$ and $R_i^{-1}$ are respectively
\[
 \sum_{j=1}^i\beta_j\prod_{\ell<j}\alpha_\ell,\qquad
 -\sum_{j=1}^i\beta_j\prod_{\ell=j}^i\alpha_\ell^{-1}.
\]
Each term uses at most one $\beta_j$ and at most $u$ nonunit
factors $\alpha_\ell^{\pm1}$. Hence $q$ clears every prefix and inverse, and both
matrix norms are at most $(m+1)B^{u+1}$ before scaling.
\end{proof}

\paragraph*{Including the intermediate cuts.}
Fix an integer $A\le B\le A^{O(1)}$ bounding the coefficients of
all single changes and pairs, in both ratio and matrix form,
and their inverses. Include all possible choices of columns of
norm at most $A$ and the linear forms giving the increment
coefficients. The displayed formulas use only constantly many
rational operations.

With $u$ nontranslation pairs retained, all prefixes have a common bound
\begin{equation}\tag{B}\label{eq:cone-prefix}
 2^{\PolyF{B}(u+\log_2(2N))}.
\end{equation}
It bounds the induced one-norms of the prefix maps between the
two-coordinate planes and their inverses, and a common denominator
and absolute numerators for all their entries, cut vectors and
increment coefficients.
Here we start at the exact initial vector above or a normalized
direction of coefficient bound $B^{O(1)}$.

Indeed, apply Lemma~\ref{lem:trace-budget} within each sign pattern.
A prefix ending halfway through a pair appends just one map.
A fixed power of $\operatorname{lcm}(1,\ldots,B)$ therefore
clears the extra denominators for \emph{all} half-steps, their
inverses and the increment coefficients $-x_j/d_j$.
Multiply the resulting denominators across the constantly many
sign patterns, unpaired steps and coordinate changes, including
the initial denominator once. Matrix norms change by at most a
constant factor when passing to induced one-norms.
This proves~\eqref{eq:cone-prefix}, also when complete pairs are
skipped by using zero increments.

\Needspace{8\baselineskip}
\subsubsection{Counting groups by cone type}\label{sec:alphabet65}

To use~\eqref{eq:cone-prefix} we must limit the number of
nontranslations we keep. A monotone sequence can make many small
changes near a fixed point or at large ratios. We group such pairs
and count the groups using the number of distinct cones.

Consider all positive-slope affine maps of coefficient bound $B$,
including the identity. Mark their zeros and the abscissae of all
intersections of distinct graphs. This includes every finite
fixed point of a nontranslation. Also mark $0$ and $R=4B^2+4$.
The number and coefficient bound of the marks are $B^{O(1)}$.
Let $\sigma$ be their minimum positive separation, including
negative marks, and put
\[
 \rho=\min\{1/(8B),\sigma/(16B(B+1))\}\ge B^{-O(1)}.
\]
In a monotone list of pairs, a \emph{group} is a maximal consecutive
sequence with all input and output ratios in one of the intervals
\[
 [\tau-\rho,\tau+\rho]\cap[0,R]\quad(\tau\text{ a mark}),\qquad
 (R,\infty).
\]
Call the former groups bounded and the latter upper. Count all
other moves individually.

Call $C_i$ the type of position $i$. For Appendix~\ref{sec:ratesX}
we allow exceptional positions whose types are unrestricted.

\begin{lemma}\label{lem:trace-types}
Fix a constant number of endpoint decompositions with at most $k$
types outside $a_{\rm exc}$ exceptional positions. Counting some groups
individually, we obtain $s$ groups and $v$ individual moves with
\[
 s\le c\min\{B^c,1+k^2\},\qquad v\le c(a_{\rm exc}+B^c)
\]
for a constant $c$ depending only on the number of decompositions.
\end{lemma}
\begin{proof}
A pair staying in a bounded group fixes its centre $\tau$.
A nonzero translation moves by at least $1/B$, and a map fixing
a different point moves by at least $(\sigma-\rho)/B>2\rho$.
Since the slopes are positive and the ratios monotone, the group
consists entirely of contractions towards $\tau$ or expansions
away from it. Above $R$, every nontranslation changes $t$ by at
least $t/(2B)$, since its fixed point has magnitude at most $B^2$.

Each neighbourhood and the upper range are visited at most once
per monotone list. Each boundary accounts for at most two crossings.
Other pairs outside the groups move by at least $\rho/B$ in
$[0,R]$. Thus both counts are $B^{O(1)}$ before any regrouping,
including unpaired changes and changes of sign pattern.

\paragraph*{Counting centres by types.}
Fix a sign pattern, the coordinates $j,j',z$ and the ordered
types of a pair. Suppose the ratio is minimized. For input $t$ and
intermediate ratio $u$, the supporting vector before the
first move, scaled to have $z$-entry one, is $(-t,-u,1)^\top$ in these
coordinates. By the supporting-vector claim, every column
$(-a',c,b)^\top$ of that type with $a',c>0$ satisfies
\[
 u\le f(t)=(a't+b)/c
\]
with equality for the chosen column. We may use the union of all
column lists of the type since the inequality holds on the entire
cone. Apply the same argument to the second move. All slopes are
positive, so the output is $E(t)=\min_{f,g}g(f(t))$, even when
some competing maps give points outside the face. For a maximum
use the upper envelope instead.

Suppose the chosen branch $h$ fixes the centre $\tau$ of a bounded
group. Then $E(\tau)=\tau$. Otherwise a better branch at $\tau$
would intersect $h$ between $\tau$ and $t$, possibly at $t$,
contradicting the separation of the marks. In the minimum case
$E-\mathrm{id}$ is concave, so $\{x:E(x)\ge x\}$ is an interval.
The centre is an endpoint of this interval since
$E(x)\le h(x)<x$ strictly between $t$ and $\tau$.
For the maximum use $\{x:E(x)\le x\}$.
Thus each ordered pair of types gives at most two centres
per choice of coordinates and sign pattern.

Count individually those bounded groups in which every pair uses
an exceptional position. This costs $O(a_{\rm exc})$ moves since each
position occurs at most once per decomposition. All other bounded
groups have one of the $O(k^2)$ centres just counted. There is
at most one upper group per list.
\end{proof}

\Needspace{7\baselineskip}
\subsubsection{Inner and outer approximations}\label{sec:trace-precision}

We now choose a common threshold. Short groups are kept in full.
In a long group we stop the inner solution early and put the outer
direction at the limiting point. The gap must be small enough to
survive all changes up to the next long group.

\Needspace{8\baselineskip}
\begin{lemma}[Approximation with formal axis inputs]\label{lem:trace-formal}
Fix an integer $L\ge10$ and at most twelve angular endpoints.
There is a common integer $H_{\rm out}$ such that each $\Vec{a}$
admits outer and inner approximations $\Vec{a}^-,\Vec{a}^+$ with
\[
 \ndsize{\Vec{a}^-}\le H_{\rm out},\qquad
 \|\Vec{a}^--\Vec{a}^+\|_1\le H_{\rm out}^{-L},\qquad
 N+B\le H_{\rm out}\le N^{(2+A+L)^{O(1+k^2)}}.
\]
Each $\Vec{a}^+$ is the final vector of a solution
of~\eqref{eq:cone-recurrence} allowing at most one formal axis input.
A common denominator and all absolute numerators of these solutions,
including the inputs, are bounded by $N^{(2+A+L)^{O(1+k^2)}}$.
Axes are exact, and $\Vec{a}^-=\Vec{a}$ implies $\Vec{a}^+=\Vec{a}$.
\end{lemma}

\begin{proof}[Proof of Lemma~\ref{lem:trace-formal}]
Decompose the chosen endpoints as in Appendix~\ref{sec:trace-faces},
using the unit vector at any axis. Apply Lemma~\ref{lem:trace-types}
with $a_{\rm exc}=0$.

\paragraph*{One threshold for all endpoints.}
For any integer $D\ge D_0=\lceil\log_2(2N)\rceil$ put
\[
 M=2^{Q(B)D},\qquad H_{\rm out}=4M,\qquad
 q_0=\lceil 8B(L+12)\log_2(2H_{\rm out})\rceil .
\]
By~\eqref{eq:cone-prefix} one fixed polynomial $Q$ with positive
integer coefficients makes $M$ a prefix bound whenever at most $D$
nontranslations in groups are used. Indeed there are only
$B^{O(1)}$ further moves. Include in $M$ also $N+B$, the coefficient
bounds of all marks, $1/\rho$ and $(R+1)^2$. Start an outer prefix
at the exact initial direction, a nonnegative mark or an axis.
Whenever its coordinate sum is positive, normalization gives
coefficient bound $H_{\rm out}$ since the new denominator is
the sum of at most three numerators.

Take $\Pi=40B(L+12)Q(B)$, so $q_0\le\Pi D$ for every such $D$.
Sort the $s$ groups by nondecreasing counts of nontranslations.
Starting at $D_0$, add the next count to $D$ while it is at most
$\Pi D$. Call these groups short and the rest long. At termination
\[
 D\le(1+\Pi)^s D_0,\qquad
 \text{each long group has more than }\Pi D\text{ nontranslations}.
\]
Fix $M,H_{\rm out},q_0$ at this $D$. The parts before, between
and after long groups, including individual moves, are called
short strings.

\paragraph*{Error and order on a short string.}
Start with the exact direction. After each long group we will have
inner and outer directions enclosing the true endpoint at one-norm
distance at most $\epsilon_0=H_{\rm out}^{-L-12}$ from each other.
After any exact initial cancellation consider a prefix map $U$
of a short string between two-coordinate planes, including prefixes
ending halfway through a pair. Both $U$ and $U^{-1}$ have
induced one-norm at most $M$. Write $S(\Vec{x})=\Inner{\Vec{1},U\Vec{x}}$
and $f(\Vec{x})=U\Vec{x}/S(\Vec{x})$. At the true normalized input
$\Vec{v}$, $S(\Vec{v})=\|U\Vec{v}\|_1\ge1/M$.
For $\|\Vec{v}'-\Vec{v}\|_1\le\epsilon\le1/(2M^2)$ we obtain
$S(\Vec{v}')\ge1/(2M)$ and
\[
 \|f(\Vec{v}')-f(\Vec{v})\|_1
 =\frac{\|(I-f(\Vec{v})\Vec{1}^\top)U(\Vec{v}'-\Vec{v})\|_1}
             {S(\Vec{v}')}\le4M^2\epsilon .
\]
This requires no sign assumption on $U\Vec{v}'$.
Applying it to both approximations once per whole prefix gives width
\[
 8M^2\epsilon_0\le\epsilon_1=H_{\rm out}^{-L-10},\qquad
 (R+1)^2\epsilon_1\le H_{\rm out}^{-4}<\rho .
\]

Positive normalization sums preserve the order by~\eqref{eq:face-order}.
A nonzero coordinate of the normalized outer image has absolute
value at least $1/H_{\rm out}$. Since the true image is nonnegative
and the width is smaller, both approximations are positive there.
If the outer coordinate vanishes on the active face, the true
nonaxis endpoint is on its positive side and the inner point is
at least as far on that side. Thus every half-step is nonnegative,
including the coefficient $-x_j/d_j$ of the selected increment.

\paragraph*{Which groups can be long?}
In a bounded group with true input $t\le R$, a direction at
distance $\epsilon\le\epsilon_1$ has finite ratio $t'$ and
\[
 |t'-t|=(1+t)(1+t')\epsilon/2\le(R+1)^2\epsilon ,
\]
since $1/(1+t')\ge1/(1+t)-\epsilon/2$.
In an expansion group the true ratio differs from the centre
and the outer ratio lies at least as far on the same side.
Its coefficient bound is $H_{\rm out}^2$ and the centre's is
$H_{\rm out}$. Separation therefore places the true input at
distance at least $H_{\rm out}^{-3}-H_{\rm out}^{-4}$ from the
centre. A factor at least $1+1/B$ per pair takes it outside
the neighbourhood within $q_0$ pairs.

In a decreasing upper group, $t_{\rm out}\le t<\infty$, so
$1/(1+t)\ge1/H_{\rm out}-\epsilon_1\ge1/(2H_{\rm out})$.
Translations decrease $t$ and each nontranslation multiplies it
by at most $1-1/(2B)$. Starting below $2H_{\rm out}$ it cannot
stay above $R$ for $q_0$ nontranslations. Neither kind of group
can therefore be long.

\paragraph*{Truncating a long group.}
Keep pairs through the $q_0$-th nontranslation, then set all
remaining coefficients in the group to zero.

In a bounded contraction group take the centre as the new outer
direction. By order the inner ratio starts on the same approach
side as the true one and within $2\rho$ of the centre.
The zero of the first half-step is a mark, so it either coincides
with the centre or lies outside this enlarged neighbourhood.
Thus the intermediate ratio stays nonnegative. The second half-step
ends between the input and the centre. The resulting normalized
width is at most $4\rho(1-1/B)^{q_0}\le\epsilon_0$.

In an increasing upper group take the axis at $t=\infty$ as the
new outer direction. The inner ratio starts above $3B^2$ since
the true ratio exceeds $R$ and the width is at most $\epsilon_1$.
The first half-step has positive slope and its zero is at most
$B^2$. Translations increase the ratio.
Each nontranslation has a fixed point of magnitude at most $B^2$
and slope at least $1+1/B$, hence increases the ratio by a factor
at least $1+1/(3B)$. Thus the distance to the axis,
$2/(1+t)$ at the retained inner ratio, is at most $\epsilon_0$.
All four estimates follow from
$(1+1/(3B))^{4B}\ge2$ and hence
$(1+1/(3B))^{q_0}\ge(2H_{\rm out})^{2(L+12)}$.

In both cases the omitted pairs return to the same face.
The true endpoint continues towards the new outer direction and
remains between it and the stopped inner direction. This restores
$\epsilon_0$ at every long group. Each such replacement moves the
outer point strictly beyond the true endpoint, and subsequent
short strings are injective on rays. Hence a final exact outer
point implies that no truncation occurred and both points are exact.

\paragraph*{One denominator for all cuts.}
The retained number of nontranslations is at most
$D+s q_0+B^{O(1)}\le\PolyF{B,L}D$, using $s=B^{O(1)}$.
Apply~\eqref{eq:cone-prefix} once to the entire retained solution.
The common denominator and absolute numerators are at most
$K=2^{\PolyF{B,L}D}$. Normalizing only at the terminal cut replaces
the denominator by the sum of at most three terminal numerators.
Taking the product for at most twelve solutions bounds the common
denominator and all new numerators by $K(3K)^{12}$.
Finally $s=O(1+k^2)$ gives
\[
 \log_2(H_{\rm out}K)\le\PolyF{B,L}(1+\Pi)^s D_0
 \le (2+A+L)^{O(1+k^2)}\log_2 N . \qedhere
\]
\end{proof}

\Needspace{8\baselineskip}
\subsection{Integer solutions for the inner approximations}\label{sec:trace-matching}

Lemma~\ref{lem:trace-formal} allows a formal input on an axis
once it belongs to the cone. To remove this input we construct
a small integer solution reaching the axis when it first appears
(Lemma~\ref{lem:trace-match}). We first prove the interpolation
lemma used in that construction.

\interpolateConeEndpoints*
\begin{proof}[Proof of Lemma~\ref{lem:trace-interpolation}]
The point $\Vec{z}=(\lambda\Vec{a}+\mu\Vec{b})/(\lambda+\mu)$
has distances $\mu\|\Vec{a}-\Vec{b}\|_1/(\lambda+\mu)$ and
$\lambda\|\Vec{a}-\Vec{b}\|_1/(\lambda+\mu)$ from the two endpoints.
Thus $\Vec{a}'$ lies strictly before $\Vec{z}$ and $\Vec{b}'$
strictly after it along the segment from $\Vec{a}$ to $\Vec{b}$.
Multiply the barycentric coordinates of $\Vec{z}$ on the new
segment by $\lambda+\mu$.
\end{proof}

\paragraph*{Rational coefficients.}\phantomsection\label{par:interpolation-cost}
For distinct $\Vec{a},\Vec{b}$ of coefficient bound $H$,
$\|\Vec{a}-\Vec{b}\|_1\ge H^{-2}$ by separation in a coordinate
where they differ. If all four points and the original weights
have coefficient bound $J\ge2$, the new weights have coefficient
bound $J^{O(1)}$. Indeed, for any $h$ with $a'_h\ne b'_h$,
\[
 \lambda'=\frac{\lambda(a_h-b'_h)+\mu(b_h-b'_h)}{a'_h-b'_h},
 \qquad \mu'=\lambda+\mu-\lambda'.
\]

\Needspace{7\baselineskip}
\begin{lemma}\label{lem:trace-match}
Let $0\le j\le m$ and $h\in[3]$. If $\Vec{e}_h\in F_j$, then
\eqref{eq:cone-recurrence} has a nonnegative integer solution with
\[
 \Vec{x}_j=q\Vec{e}_h,\qquad q\ge1,\qquad
 \max_{0\le t\le j}\{\|\Vec{x}_t\|,\|\Vec{\lambda}_t\|\}
 \le N^{(2+A)^{O(1+k^2)}}.
\]
\end{lemma}
\begin{proof}
Process the axes in order of first appearance. It suffices to
reach a positive multiple at the first cut $i$ containing
$\Vec{e}_h$, then take zero increments through cut $j$.
If $i=0$, take a nonzero column of $P$ on this axis.

\emph{Matching at the first cut.}
For $i>0$, the ray of $\Vec{e}_h$ is extreme in $F_i$.
Lemma~\ref{lem:trace-geometry}\textup{(1)} gives
\[
 \Vec{x}+D_i\Vec{\lambda}_i=\Vec{e}_h,\qquad
 \Vec{x}\in F_{i-1},\quad \Vec{\lambda}_i\ge\Vec{0},
\]
using at most three generators in total from the extreme rays of
$F_{i-1}$ and the columns of $D_i$. Each strictly positive old ray
is generated by a column of $P$ or of an earlier $D_t$, by the
same lemma. Use that column directly.

Apply Lemma~\ref{lem:trace-formal} with $L=17$ to all angular
endpoints of $F_{i-1}$ (at most six) and put $H=H_{\rm out}$.
For each remaining old ray choose a coordinate face containing it.
Write its normalized point as a convex combination of the two outer
endpoints on that face. Keep each pair separate and discard only
zero weights.
Use primitive integer columns on these outer rays. Their one-norms
are at most $H$, since the two coordinates on the face sum to one
and have the same reduced denominator. Appending $-\Vec{e}_h$ gives
an integer matrix $M$ with three rows, at most seven columns and
$\|M\|\le H$.

By construction $M\Vec{u}=\Vec{0}$ has a strictly positive rational
solution. Scaling to integers and subtracting $\Vec{1}$ gives a
nonnegative solution of $M\Vec{z}=-M\Vec{1}$. Since $\Delta_M\le6H^3$
and $\|M\Vec{1}\|_1\le21H$, Lemma~\ref{lem:fixedrows}\textup{(1)}
gives, after adding $\Vec{1}$ back, an integer solution with
\[
 M\Vec{u}=\Vec{0},\qquad \Vec{u}\ge\Vec{1},\qquad
 \|\Vec{u}\|\le1+6H^3(21H+7)\le H^{12}.
\]

\emph{Returning to the inner directions.}
Normalizing a face column $\Vec{y}$ multiplies its weight by
$\|\Vec{y}\|_1$, so the resulting weights lie in $[1,H^{13}]$.
If only one endpoint of a pair is retained, it equals the true
endpoint. The same holds if the two outer endpoints coincide.
In both cases Lemma~\ref{lem:trace-formal} makes the inner endpoint
exact. If both endpoints of a pair are retained and distinct, their
distance is at least $H^{-2}$. Since
\[
 H^{-17}<\frac{H^{-2}}{2H^{13}},
\]
Lemma~\ref{lem:trace-interpolation} gives positive weights on the
inner endpoints with the same contribution. The final vector is
still a positive multiple of $\Vec{e}_h$.

Use the solutions from Lemma~\ref{lem:trace-formal} for the inner
directions. By the \hyperref[par:interpolation-cost]{rational
coefficient estimate}, the new weights have coefficient bound
$N^{(2+A)^{O(1+k^2)}}$. Clear their denominators and the common
denominator of the solutions. There are at most six weights,
so every entry, including the at most six formal inputs, is
bounded by a uniform $S=N^{(2+A)^{O(1+k^2)}}\ge N$.

\emph{Removing the formal inputs.}
Each required axis $\Vec{e}_g$ already occurs by cut $i-1$.
Let $U\ge1$ bound all entries of the earlier integer solutions,
ending at $r_g\Vec{e}_g$ with $r_g\ge1$. Multiply the whole
solution by $R=\prod_g r_g$, taking one factor per required axis.
For an input $p\Vec{e}_g$ at cut $t$ before scaling, supply
$pR/r_g$ copies of the earlier solution extended by zero increments
to $t$. This adds only nonnegative vectors before $t$ and reproduces
the scaled input at $t$, leaving all later cut vectors unchanged.

There are at most two earlier axes, so $R\le U^2$ and the resulting
entries are at most $SR(1+6U)\le7SU^3$. Starting at $U=1$, at most
three applications of this bound give $(7S)^{13}$, as required.
\end{proof}

\Needspace{9\baselineskip}
\approximateSequentialCones*

\begin{proof}[Proof of Lemma~\ref{lem:alphabet65}]
Apply Lemma~\ref{lem:trace-formal} to all chosen endpoints and set
$H=H_{\rm out}$. As in the proof of Lemma~\ref{lem:trace-match},
each outer point $\Vec{a}^-$ has a primitive generator $\Vec{y}$
with $\|\Vec{y}\|_1\le H$.

Let $\Delta$ be the common denominator of the inner solutions and
$K=N^{(2+A+L)^{O(1+k^2)}}$ bound $\Delta$ and all absolute numerators.
For each required axis in each sequence use Lemma~\ref{lem:trace-match}
at its first appearance. Let $U=N^{(2+A)^{O(1+k^2)}}$ bound the
entries of these integer solutions and let $R$ be the product
of their terminal multiplicities, one per axis per sequence.
Thus $R\le U^6$.

Multiply every inner solution by $q=\Delta R$ and replace its formal input,
if present, as in the proof of Lemma~\ref{lem:trace-match}.
The final vector is $\Vec{w}=q\Vec{a}^+$, so $\|\Vec{w}\|_1=q$
and the normalized approximations are unchanged.
All entries are at most $KR(1+U)\le2KU^7$. Increasing the absolute
constant in $d(L)$ bounds this quantity, $H$ and $q$ by $N^{d(L)}$.
\end{proof}

%% file: appendices/C-Restoration.tex
\Needspace{8\baselineskip}
\section{Proof for Section~\ref{sec:restoration}}\label{app:restoration}

We prove Lemma~\ref{lem:stop60} following the outline in
Section~\ref{sec:both-ends}. Fix a witnessing run as the reference.
We process prefixes from the left and suffixes from the right,
using the reverse VASS for the latter. We first construct a linear
reduction in the geometrically two-dimensional case.

\subsection{Linear reductions and lifts}\label{sec:prefix-four}

Fix a reference prefix $r(\Vec{x}_{\rm ref})\xrightarrow{\sigma}
r'(\Vec{y}_{\rm ref})$ in a $d$-VASS with $d\le4$.
Let $\mathcal U$ be the sequential sub-VASS selected by $\sigma$.
The entrance hybrid set $\mathcal H$ has underlying linear set
$\mathcal X=\Vec{b}+P^*$ with $\Vec{x}_{\rm ref}\in\mathcal X$,
possibly outside $\mathcal H$.
Assume $\Vec{b}$ satisfies the entrance constraints and $P$ preserves
them. Let $S\ge2$ bound $\Size(\mathcal U[+P])$ including the marked
loops, the constraint norms and $\|\Vec{b}\|$.

\begin{lemma}\label{lem:prefix-plane}
Suppose $\mathcal U[+P]$ is geometrically $2$-dimensional.
There is an integer $1\le A\le\PolyF{S}$ such that for every integer
$B\ge1$ there is a hybrid set $\Vec{a}+R^{\le\budgetcap}$ with
$\|R\|\le A$ and $\Vec{y}_{\rm ref}\in\Vec{a}+R^*$. Moreover,
\begin{enumerate}[nosep]
\item $\budgetcap=\infty$ and $\|\Vec{a}\|\le A(B+1)$, or
\item $\budgetcap=B$ and $\|\Vec{a}\|\le A$.
\end{enumerate}
Each admissible coefficient vector $\Vec{\mu}$ has a lift in $\mathcal U[+P]$
of length at most $\PolyF{S,\|\Vec{a}+R\Vec{\mu}\|}$.
\end{lemma}

\begin{proof}[Proof of Lemma~\ref{lem:prefix-plane}]
Since $\Vec{x}_{\rm ref}\in\mathcal X$, taking the corresponding
marked loops at $r$ and then following $\sigma$ reaches
$r'(\Vec{y}_{\rm ref})$ from $r(\Vec{b})$ in $\mathcal U[+P]$.
Simple-cycle effects have norm at most $S$.
By Lemmas~\ref{lem:rigid-bases} and~\ref{lem:propagation},
propagating a small integral basis of
$\CycleSpace(\mathcal U[+P])^\perp$ from $\Vec{b}$ gives constraints
of norm $\PolyF{S}$ with direction space $\CycleSpace(\mathcal U[+P])$,
valid on all such runs. Apply Corollary~\ref{lem:cap60} to
$\mathcal U[+P]$ with $L=B$. Take $\budgetcap=\infty$ in
\textup{(1)} and $\budgetcap=B$ in \textup{(2)}.
Since $B\ge1$, the base and each one-period extension are reachable,
so the periods preserve the constraints. For each admissible coefficient vector,
Lemma~\ref{lem:point-two} bounds the length of a run to its output,
including all marked loops.
\end{proof}

By monotonicity we may append the old periods $P$ to $R$ as
translations. At this cut give $R$ unit weights and $P$ zero weights,
keeping equal columns of different origins separate. Add the
translation counts to the marked loop counts before testing
admissibility for $\mathcal H$ at the preceding cut.

\paragraph*{Crossing the next bridge.}
Let $\Vec{b}+P^*$ be the underlying linear set just before a fixed
bridge $\pi$. Write the reference vector as $\Vec{b}+P\Vec{n}\ge
\Vec{d}=\Drop(\pi)$ with $\Vec{n}\in\NN^{|P|}$.
For each $i$, at most $(d_i-b_i)^+$ copies from $\Vec{n}$ suffice
to cover its deficit by integrality. Their union gives $\Vec{m}\le\Vec{n}$
with $\|\Vec{m}\|_1\le\|(\Vec{d}-\Vec{b})^+\|_1$ and
$\Vec{b}+P\Vec{m}\ge\Vec{d}$. Use base $\Vec{b}+P\Vec{m}+\Eff(\pi)$
and reference coefficient vector $\Vec{n}-\Vec{m}$. On lifting, add $\Vec{m}$
to the returned coefficient vector before checking the cap at the preceding cut.
This works for a whole bridge word since $\Drop(\pi)$ accounts
for every prefix. When retaining $\mathcal U$ and the bridge,
omit the auxiliary loops.

\Needspace{8\baselineskip}
\subsection{Testing diagonality}\label{sec:access-four}

As in~\cite[Lemma~7.1 and Claim~7.5]{LEP}, we count the source
loops needed to repeat the access word. We use the test also
after projecting away a rigid coordinate.

\begin{lemma}[Cost of an access word]\label{lem:access-four}
Let $\mathcal V_\ast=(Q,T)$ be a $d$-dimensional SCC, $d\le4$, with entrance
$r$, linear set $\mathcal X=\Vec{b}+P^*$ and
$J=[d]\setminus I(\mathcal X)$. Put $n=|Q|$ and $U=\max\{1,\|T\|\}$.
If $r(\Vec{b})$ is diagonal in $\mathcal V_\ast[+P]$, an access word $\gamma$
of length at most $\PolyF{n,U,\|\Vec{b}_J\|}$ yields a period
$\Vec{h}\gg\Vec{0}$ using at most $1+U|\gamma|$ copies of each
inlet period. For $J=\varnothing$ take the empty word.
\end{lemma}
\begin{proof}[Proof of Lemma~\ref{lem:access-four}]
For nonempty $J$ use Lemmas~\ref{lem:augmented}(2)
and~\ref{lem:sim-cover}(1) with target $r(\Vec{b}_J+\Vec{1})$
in the projection. The length bound follows from
$|T|\le n^2(2U+1)^4$. In either case put
\[
 m_\gamma=1+\|\Drop(\gamma)\|,\qquad
 \Vec{g}=\sum_{\Vec{p}\in P}\Vec{p},\qquad
 \Vec{h}=m_\gamma\Vec{g}+\Eff(\gamma).
\]
Since $\Eff(\gamma)\ge-\Drop(\gamma)$, these copies enable
$\gamma$ and give strict growth on $I(\mathcal X)$. On $J$
the projected cycle already gives strict growth. Repeat the
augmented cycle $t$ times and move its marked loops first.
For every $\Vec{\lambda}\in\NN^{|P|}$, the coefficient vector
$\Vec{\lambda}+tm_\gamma\Vec{1}$ represents a point from which
$\gamma^t$ reaches $\Vec{b}+P\Vec{\lambda}+t\Vec{h}$.
For a $J$-increasing cycle it suffices to target a unit gain on
one increased coordinate. The same argument gives a nonnegative
period preserving $I(\mathcal X)$ and increasing the support.
\end{proof}

On success leave this SCC in the remaining interval. Discard the
proposed word if the opposite end consumes its SCC.

\subsection{Failure of diagonality}\label{sec:failure-four}

Suppose the test fails at $\mathcal X=\Vec{b}+P^*$.
We seek two bounded coordinates in $J=[4]\setminus I(\mathcal X)$
to encode before applying Lemma~\ref{lem:prefix-plane}.
If we can bound only one coordinate $j$, we seek a subgraph
with no cycle of positive $j$-effect for Appendix~\ref{sec:59-direction}.

\subsubsection{Two missing coordinates}\label{sec:missing-pair}

When $|J|=2$, we can handle several visits at once by applying
the argument of~\cite[Section~6.1]{CF26} to each SCC separately.

\Needspace{6\baselineskip}
\begin{lemma}\label{lem:two-supported}
Fix a pair $J$ of coordinates. Consider a run from $p(\Vec{x})$ through $m\ge1$
successive SCCs with at most $n$ controls each and update norm
at most $U\ge1$, including bridges. Up to and including the first
configuration admitting a $J$-increasing cycle, or the end if none
exists, every counter vector $\Vec{y}$ satisfies
\[
 \|\Vec{y}_J\|\le C^m(1+\|\Vec{x}_J\|),\qquad C\le\PolyF{n,U}.
\]
\end{lemma}

\begin{proof}[Proof of Lemma~\ref{lem:two-supported}]
Projection onto $J$ leaves at most $n^2(2U+1)^2$ distinct transitions
per SCC. Apply~\cite[Lemma~6.4]{CF26} with one component.
For entering pair norm $a$, the pair norm stays below $C_0(1+a)$
strictly before the stop, for $C_0\le\PolyF{n,U}$. Otherwise an
earlier configuration admits a $J$-increasing cycle. An immediate
stop uses just $a$. Including the step to the stop and a possible
bridge, one plus the pair norm grows by a factor at most
$C=2+C_0+2U$ per visit. Iteration gives the bound.
\end{proof}

\paragraph*{Increasing the support.}
For the input SCCs $m,n=O(|\mathcal I|)$ and
$\log_2(1+U)=O(|\mathcal I|)$, so $C^m\le\sbound$.
Encode the pair up to the stop with bound $\sbound(1+\|\Vec{b}_J\|)$.
All inlet periods vanish on $J$, so Lemma~\ref{lem:prefix-plane}
applies once. If no increasing cycle occurs, retain the prefix at a
meeting or take the resulting hybrid set at the exit.

At the first increase the encoded exit fixes $\Vec{y}_J$.
Apply the proof of Lemma~\ref{lem:access-four} before encoding
the pair, targeting a unit gain on one increased coordinate.
Include this gain in the same reduction and drop the pair
constraints. Appendix~\ref{sec:degree65} counts the extra copies.

\subsubsection{The projected cycle cone}

We now consider a single SCC $\mathcal V_\ast=(Q,T)$ of a $d$-VASS, $d\le4$.
Put $n=|Q|$, $U=\max\{1,\|T\|\}$ and
$C_J=\pi_J\Cone(\mathcal V_\ast)$ for $\varnothing\ne J\subseteq[d]$.
Fix $r\in Q$ and $\Vec{b}\in\NN^d$. Lemma~\ref{lem:augmented}(2)
lets us test diagonality directly in the projection.

\Needspace{7\baselineskip}
\begin{lemma}\label{lem:access-or-bounds}
Suppose $r(\Vec{b}_J)$ is not diagonal in $\mathcal V_\ast\upharpoonright_J$.
\begin{enumerate}[nosep]
\item If $C_J$ contains a strictly positive vector, there is an
integer $1\le H\le\PolyF{n,U}$ such that on every run from
$r(\Vec{b}_J)$ in $\mathcal V_\ast\upharpoonright_J$ some coordinate stays below $H$.
\item Otherwise some nonzero $\Vec{\nu}\in\NN^d$ supported on $J$
satisfies $\|\Vec{\nu}\|\le |J|!(1+nU)^{|J|}$ and
$\Inner{\Vec{\nu},\Eff(\theta)}\le0$ for every cycle $\theta$ of $\mathcal V_\ast$.
\end{enumerate}
\end{lemma}

\begin{proof}[Proof of Lemma~\ref{lem:access-or-bounds}]
Put $h=|J|$ and let $D$ list the projected simple-cycle effects.
As in~\cite[Claim~7.7]{LEP}, take in~\textup{(1)} a basic solution of
$D\Vec{z}\ge\Vec{1}$, $\Vec{z}\ge\Vec{0}$. In~\textup{(2)} separation
and Lemma~\ref{lem:rational} give a vertex of
$D^\top\Vec{u}\le\Vec{0}$, $\Vec{u}\ge\Vec{0}$, $\|\Vec{u}\|_1=1$.
Clearing a basis determinant in either case gives integral entries
at most $h!(1+nU)^h$ by minors of order at most $h$.

In~\textup{(1)} join the at most $h$ selected cycles by simple
paths from and back to $r$. Multiplying the integral counts by
$1+(h+1)nU$ offsets all connecting losses and gives a tour $\tau$
of length $\PolyF{n,U}$ strictly positive on $J$.
Covering $U(n+|\tau|)\Vec{1}$ at any control in the projection
would allow a simple return to $r$ followed by
$\tau^{1+\|\Vec{b}_J\|}$, contradicting failure of diagonality.
Lemma~\ref{lem:sim-cover}(2) gives a common $H$ for all runs.

In~\textup{(2)} extend the scaled $\Vec{u}$ by zero outside $J$
to obtain $\Vec{\nu}$. On any visit starting with projection
$\Vec{b}_J$, erasing cycles in each prefix gives
\[
 \Inner{\Vec{\nu},\Vec{x}}\le
 \Inner{\Vec{\nu},\Vec{b}}+n\|\Vec{\nu}\|_1U .
\]
This bounds each coordinate in $\Supp(\Vec{\nu})$.
\end{proof}

All vectors in $\mathcal X$ agree on $J=[4]\setminus I(\mathcal X)$.
Thus Lemma~\ref{lem:access-or-bounds} gives the cases in
Section~\ref{sec:both-ends}. In \textup{(B2)} encode two coordinates
of $\Supp(\Vec{\nu})$. In \textup{(B3)} every cycle already has
nonpositive $j$-effect. In \textup{(B1)} choose $j\in J$ staying
below $H$ on the reference visit. The next lemma reduces this case
to the preceding two treatments.

\Needspace{6\baselineskip}
\begin{lemma}\label{lem:band65}
In \textup{(B1)} the reference visit factors as $\pi_1 e\pi_2$
with $|e|\le1$ as follows.
\begin{enumerate}[nosep]
\item If $\pi_1$ is nonempty, $x_j$ and another coordinate in
$J$ stay bounded by $\PolyF{n,U}$ throughout $\pi_1$.
\item $\pi_2$ lies in a subgraph of $\mathcal V_\ast$ in which every cycle has
nonpositive $j$-effect.
\end{enumerate}
\end{lemma}

\begin{proof}[Proof of Lemma~\ref{lem:band65}]
By Lemma~\ref{lem:access-or-bounds}(1), $H\Vec{1}$ is not
coverable at any control from $r(\Vec{b}_J)$ in the projection.
Mark each position admitting a $\{j\}$-positive cycle in $\mathcal V_\ast$.
End $\pi_1$ at the last mark and take $e$ to be the next edge
if present. If there is no mark, take $\pi_1$ and $e$ empty.

At the last mark, if any, target the current $j$-value plus one
at the same control. Lemma~\ref{lem:sim-cover}(1) gives a witnessing
cycle $\gamma$ of length at most $\PolyF{n,U,H}$. For $J=\{j\}$,
$\gamma^H$ would cover $H$, so there are no marks and $\pi_2$
is the whole visit. Otherwise encode $x_j$ below $H$ on $\pi_1$
and project onto $J\setminus\{j\}$. At the marked control with
its stored reading, $H(1+U|\gamma|)\Vec{1}$ cannot be covered.
Indeed, forgetting the encoding and appending $\gamma^H$ would
cover $H\Vec{1}$ on $J$. With at most $nH$ controls,
Lemma~\ref{lem:sim-cover}(2) bounds another coordinate throughout
$\pi_1$ by $\PolyF{n,U}$.

A nonempty $\pi_2$ starts at an unmarked position. Project $\mathcal V_\ast$
onto $\{j\}$ from that position. Each reachable control $q$ has a
finite maximum reading $M_q$, since unbounded readings would
allow a return increasing $j$. For each edge
$q\xrightarrow{\Vec{u}}q'$ of $\pi_2$, monotonicity gives
$M_{q'}\ge M_q+u_j$. Summing around cycles in the subgraph of
these edges proves~\textup{(2)}. Its SCCs have disjoint control
sets, so the suffix visits at most $n$ of them.
\end{proof}

In \textup{(B1)} encode both bounded coordinates on a nonempty
$\pi_1$. As in \textup{(B2)}, both cycle effects and inlet periods
vanish on these coordinates, so Lemma~\ref{lem:prefix-plane} applies.
The encoded exit fixes $x_j$, so the output periods still vanish
on $j$. This also holds for empty $\pi_1$ since $j\in J$.
Keep $e$ as a guarded bridge when present. Crossing it changes only
the base of the underlying linear set. Take the sequential
sub-VASS of $\pi_2$ in the subgraph of Lemma~\ref{lem:band65}(2). Its SCCs satisfy the
same sign condition as in \textup{(B3)}.

\subsection{Continuing with one rigid coordinate}\label{sec:59-direction}

Call an SCC before encoding, without auxiliary loops, a \emph{native}
SCC. Both the suffix in \textup{(B1)} and the visit in \textup{(B3)}
give native SCCs that are \emph{one-sided} for $j\notin I(\mathcal X)$,
meaning every cycle has nonpositive $j$-effect in the processing
direction. For such a $\mathcal V_\ast=(Q,T)$ put $n=|Q|$ and $U=\max\{1,\|T\|\}$.
With entering value $h_0$, cycle erasure gives $0\le x_j\le h_0+nU$.
Encoding $x_j$ in this interval leaves three live coordinates.
We seek either a second bounded coordinate or periods supporting
all three live coordinates.

\paragraph*{Lifting and the reference run.}
In Lemma~\ref{lem:prefix-plane} a hybrid set specifies the coefficient vectors
that must lift. Its underlying linear set $\mathcal X=\Vec{b}+P^*$
contains the reference vector. We allow the following exception
only when all three live coordinates are supported.

\Needspace{7\baselineskip}
\emph{Which coefficients lift?}
When cycle effects and inlet periods together span three dimensions,
the gains from selected periods must cover fixed paths and corrections.
Copies of an old period on a single axis may not suffice.
For a nonempty set $I_{\rm rep}\subseteq[|P|]$ we require lifts
for every coefficient vector satisfying
\begin{equation}\tag{L}\label{eq:repetition-bounds}
 \Vec{\lambda}\in\NN^{|P|},\qquad
 \sum_{i\in I_{\rm rep}}\lambda_i\ge L_{\rm rep},\qquad
 \|\Vec{\lambda}\|_1\le U_{\rm rep}.
\end{equation}
The upper bound is the unit-weight cap of $\Vec{b}+P^{\le U_{\rm rep}}$.
Only coefficient vectors meeting the additional lower bound must lift.
Proposition~\ref{prop:wide-centre} supplies the lower bound and
Appendix~\ref{sec:degree65} verifies the cap.

\emph{What is preserved on the reference run?}
Under~\eqref{eq:repetition-bounds} we allow a signed representation
$\Vec{x}_{\rm ref}=\Vec{b}+P\Vec{\lambda}_{\rm ref}$
with $\Vec{\lambda}_{\rm ref}\in\ZZ^{|P|}$.
This suffices for the affine equations in the proof of
Proposition~\ref{prop:wide-centre}. In the non-wide case
(Proposition~\ref{prop:nonwide-centre}), $P^\top\Vec{p}\ge\Vec{0}$ gives
no lower bound on $\Inner{\Vec{p},P\Vec{\lambda}_{\rm ref}}$
when coefficients may be negative. We therefore also give an
\emph{error bound} $E\ge0$ satisfying
\begin{equation}\tag{E}\label{eq:source-error}
 \Inner{\Vec{p},\Vec{x}_{\rm ref}}\ge-E\|\Vec{p}\|
 \quad\text{whenever }P^\top\Vec{p}\ge\Vec{0}.
\end{equation}
For nonnegative coefficients $E=\|\Vec{b}\|_1$ suffices.
Even for signed coefficients, a period $c\Vec{e}_i$ with $c>0$
forces $p_i\ge0$, so we may take the sum of the other reference
readings. We use this representation only at a meeting or in the
central calculation, leaving the first bridge in the remaining
interval. Reserving copies for it as in Appendix~\ref{sec:prefix-four}
requires a nonnegative coefficient vector.

\emph{How long is the lift?}
A \emph{structural} bound depends only on the input and is at most
$\sbound=2^{p(|\mathcal I|)}$ for a sufficiently large fixed polynomial
$p$. Let $N$ bound the current encoding, bases, period lists,
weights, fixed paths, local schemes and prescribed endpoints.
Intermediate reference vectors and pending caps may exceed $N$.
For a coefficient vector $\Vec{\lambda}$ of total count
$M=\|\Vec{\lambda}\|_1$, the cost of a
lift is its length in original transitions plus the sum of the
returned coefficients.
Whenever we use~\eqref{eq:repetition-bounds}, we require cost at
most $N^q(1+M)^q$ for a structural $q$ independent of the chosen cap,
together with the signed representation and~\eqref{eq:source-error}.

We allow the empty prefix. When choosing a reference visit we
preserve the configurations at all previously fixed cuts.

\Needspace{12\baselineskip}
\begin{proposition}\label{prop:rigid-extension}
Fix the endpoint configurations of a reference visit to a native
SCC $\mathcal V_\ast$. Let $\mathcal X$ be the underlying linear set of the
hybrid set at its entrance. Suppose $\mathcal V_\ast$ is one-sided for
$j\notin I(\mathcal X)$.
Either the reductions from both ends leave no unprocessed SCC,
or some visit $\rho$ with these endpoints has a prefix $\sigma$
from $r$ to $r'$ with successive linear reductions from $r(\mathcal X)$
to $r'(\mathcal X')$ satisfying at least one of the following.
\begin{enumerate}[nosep]
\item $\sigma=\rho$.
\item $I(\mathcal X)\subsetneq I(\mathcal X')$.
\item $I(\mathcal X')=[4]\setminus\{j\}$.
\end{enumerate}
Condition~\eqref{eq:repetition-bounds} is permitted only at the
final cut in \textup{(3)}.
\end{proposition}

\paragraph*{Proof outline.}
The key parameter is the rank of the cycle effects that survive
encoding. In rank at most two the only additional difficulty is
an inlet period outside the plane. In rank three we reach three
independent cycle bases either in a prescribed order or in the
reference order. The same correction works in both cases.
Appendices~\ref{sec:window65} and~\ref{sec:end-rigid} select the
order and complete the proof.

\subsubsection{Reduction to neutral cycles}\label{sec:plane59}

If all cycles preserve $x_j$, Lemma~\ref{lem:propagation} fixes
it from the entrance reading. We can repeat the diagonality test
on the live coordinates. When a cycle decreases $x_j$, a single
visit may instead traverse many SCCs after encoding. We identify
the cycles that remain available at a fixed reading.

Let $\phi(q)$ be the maximum $j$-effect of a path from a fixed
root to $q$, shifting all values so that $\min\phi=0$.
For $e:q\xrightarrow{\Vec{u}}q'$ define its \emph{fee} by
\[
 c(e)=\phi(q')-\phi(q)-u_j,\qquad
 F=\max\phi,\qquad U_{\rm nat}=\max\{1,U,\max_e c(e)\}.
\]
An edge is \emph{neutral} if its fee is zero and \emph{paid}
otherwise. A \emph{neutral SCC} is an SCC of the neutral subgraph.

\Needspace{6\baselineskip}
\begin{claim*}
We have $F\le2nU$. Each edge decreases $\widetilde h=x_j-\phi(q)$
by its nonnegative fee. A cycle returns to the same $j$-reading
if and only if all its edges are neutral.
\end{claim*}
\begin{proof}
Deleting cycles cannot decrease the $j$-effect, so simple paths
attain the maxima and give the bound on $F$. Extending a maximizing
path by $e$ gives $\phi(q')\ge\phi(q)+u_j$. The change of
$\widetilde h$ is $-c(e)$, and the fees around a cycle sum to
the negative of its $j$-effect.
\end{proof}

Let $V\subseteq\QQ^3$ be the span of the live effects of neutral
cycles. We treat $\dim V\le2$ first. For rank three we need
to control the order in which the cycle bases are reached.

To decide how many insertions to prepare in either rank, fix
integers $D\ge d_0\ge1$ before the tests and take
$U_{\rm rep}=\lfloor N^{d_0}\rfloor-1\le N^D$.
Round lower bounds up. The cost exponent $q$ is independent of
$D,d_0$. We take $N\ge N_0\ge2^{\sbound}$ and $N\ge D+2$,
allowing a fixed power increase for a fixed number of polynomial
operations. In $O_{\sbound}(\cdot)$ the implicit constant is structural.
Appendix~\ref{sec:degree65} chooses $d_0$ at least one above the
exponents in the lower bounds and fixes $N_0$.

\subsubsection{Neutral cycles of rank at most two}\label{sec:neutral-rank-two}

Suppose $\dim V\le2$. With two supported axes use
Appendix~\ref{sec:missing-pair}. With at most one, the encoded
VASS with inlet loops has geometric dimension at most two
unless the supported axis $z$ lies outside a neutral plane.
Write $x,y$ for the other live coordinates in this last case.

\Needspace{6\baselineskip}
\begin{lemma}\label{lem:neutral-plane}
Suppose $I(\mathcal X)=\{z\}$ and $V\oplus\QQ\Vec{e}_z=\QQ^3$.
If any SCC remains unprocessed, successive linear reductions
reach the exit or strictly increase the support with at most one
application of Lemma~\ref{lem:prefix-plane}.
Only a final cut with full live support permits~\eqref{eq:repetition-bounds}.
\end{lemma}

The proof uses a bound on the number of batches.
We then either bound both missing readings or find enough pairs
of cycles to realize the required growth.

\paragraph*{Grouping repetitions.}
The order in which we visit the cycle bases may constrain how
we repeat a combination of cycles. We set aside the variation
of the fixed paths. A reserve of $s$ on $J$ means that at least
$s$ remains on each coordinate in $J$.

\begin{lemma}\label{lem:group-repetitions}
Let $\mathcal C_1,\ldots,\mathcal C_t$ be multisets of cycles,
each of total variation at most $B\ge1$ and total gain at least
one on each coordinate in $J$. From a reserve $s_0\ge4B$ on $J$,
we can partition the multisets into at most $1+8B\ln(1+t/s_0)$
successive batches. The coordinates in $J$ stay nonnegative in
any order of the cycles within each batch.
\end{lemma}
\begin{proof}[Proof of Lemma~\ref{lem:group-repetitions}]
With reserve $s$ and $b$ multisets left, group the next
$u=\min\{b,\lfloor s/(2B)\rfloor\}$ together. Any prefix loses
at most $uB\le s/2$. Update the reserve to $s+u$. In each
nonfinal batch this multiplies it by at least $1+1/(4B)$.
It ends at $s_0+t$, so $\ln(1+1/(4B))\ge1/(8B)$ gives the bound.
\end{proof}

\paragraph*{The two missing coordinates.}
For the next two lemmas assume $I(\mathcal X)=\{z\}$ and
$V\oplus\QQ\Vec{e}_z=\QQ^3$. Consider a linear path scheme in
the graph encoding $x_j$, with live cycle effects in $V$.
Fix a run from $\mathcal X$ using every star. Split fixed paths
into letters, counting each as a slot, and assume at most $N$ slots.
Projection onto $x,y$ is injective on $V$, so stars of zero
projection have zero effect. Delete them before measuring lengths.
Consider the prefix ending just before the first star with nonzero
nonnegative projection, or at the exit if none exists.
Every earlier star is nonpositive
on the pair or has one of the two forms
\[
                  (-a,b)^\top,\qquad(c,-d)^\top,\qquad a,b,c,d>0 .
\]
An \emph{exchange pair} of these forms is \emph{profitable} if
$bc>ad$. In this case a positive combination increases both coordinates.

Let the structural integer $A\ge2$ bound the length and variation
of a single cycle word and each fixed letter. Write $F_{\rm fix}$
for the fixed variation. Put
\[
 B=A\bigl(4A(2A+1)+1\bigr),\qquad
 F_*=F_{\rm fix}+NA^4,\qquad H=F_*+4B.
\]
The cycles for one copy of each new period have variation at
most $B$. Once $x,y\ge H$, the reserve $F_*$ covers the remaining
fixed letters and the copies retained for residues.

Test $x,y\ge H$ at the start and after each fixed letter or
complete cycle copy. At the first such boundary split a star
between copies if necessary. From there take the shortest interval
containing a profitable pair of stars and restart after it.
Call each such interval \emph{profitable}. Stop at the end of the
prefix or upon completing
\[
 L=A^4\bigl(1+8B(D+1)\lceil\log_2(2N)\rceil\bigr)
\]
profitable intervals, whichever comes first.

\Needspace{6\baselineskip}
\begin{lemma}\label{lem:plane-count}
Up to the stop both $x,y$ are at most
$N^{S(1+D)}$ for a structural $S$ independent of $D$.
Up to the first boundary with $x,y\ge H$, or throughout if none
exists, the length and the two readings are $N^{O(1)}$ independently of $D$.
\end{lemma}
\begin{proof}[Proof of Lemma~\ref{lem:plane-count}]
At a boundary before both readings reach $H$ together, say
$x<H$, consider the start of the current stretch with $x<H$.
There $y\le\max\{N,H+A\}$, since at a preceding boundary with
$x\ge H$ we had $y<H$. Each star increasing $y$ consumes at least
one unit of $x$ per copy, hence adds at most $AH$ on this stretch.
Interchange $x,y$ for the other case. Allowing for the crossing
copy and an excursion within a copy gives the bound
\[
 P_0=\max\{N,H+A\}+NAH+F_{\rm fix}+2A .
\]
Each star in this part consumes a coordinate, hence has
at most $P_0$ copies. The length is at most $N(1+AP_0)$.

In a list without a profitable pair, choose $\theta\in[1/A,A]$
between the largest $b/a$ and the smallest $d/c$, using the
corresponding endpoint when a type is absent. Then $\theta x+y$
never increases over a complete copy. Thus the norm at copy
boundaries is at most $A(1+A)$ times the sum of the entering norm
and the fixed variation.
Deleting the last star of a profitable interval gives such a list.
That star consumes one coordinate, so it increases the norm by
a factor at most $1+A$. Iterating over at most $L$ intervals and
one incomplete interval, and including excursions, gives
\[
 \bigl(2A(1+A)^2\bigr)^{L+1}(P_0+F_{\rm fix}+2A+1).
\]
Since $B=O(A^3)$ and $L=O(A^7(1+D)\log(2N))$, this is at most
$N^{S(1+D)}$ for $S=A^{O(1)}$.
\end{proof}

\paragraph*{Growth from a repeated exchange pair.}
If there are $L$ intervals, at most $A^4$ choices of $(a,b,c,d)$
occur. We can use a single pair in at least $L/A^4$ intervals,
even when its two stars occur in different orders.

\Needspace{6\baselineskip}
\begin{lemma}\label{lem:plane-lift}
At the end of the $L$th profitable interval one can obtain full
live support under~\eqref{eq:repetition-bounds} with $L_{\rm rep}=1$
and $E\le2N^{S(1+D)}+h_0+nU$ in~\eqref{eq:source-error},
with $S$ as in Lemma~\ref{lem:plane-count}.
The new base and periods have norm $N^{O(1)}$, and the lift costs
$N^{O(1)}(1+M)$, with exponents independent of $D$.
\end{lemma}
\begin{proof}[Proof of Lemma~\ref{lem:plane-lift}]
\emph{Representing the reference vector.}
Let $\Vec{r},\Vec{s}\in V$ be the live effects of the repeated pair.
They are determined by their projections. Set $\delta=bc-ad>0$.
Keep the prefix to the first simultaneous high reading.
From there reduce each star count modulo $\delta$, retaining
the insertion positions even at zero residues. For a split star
reduce only the count after the split. The resulting suffix has
variation at most $F_*$ since each of at most $N$ stars retains
fewer than $\delta\le A^2$ copies.

Write $\pi$ for the resulting walk including the prefix and
$V_\pi$ for its variation. With $\mathcal X=\Vec{b}+P^*$ choose
$P\Vec{e}_i=p_z\Vec{e}_z$ with $p_z>0$. Starting from
$\Vec{b}+V_\pi p_z\Vec{e}_z$ execute $\pi$ to a base $\Vec{b}'$.
This covers the $z$-debt. Both $x,y$ follow the reference up to
the split and then lose at most $F_*$ each. Every retained boundary
has its original stored $j$-reading.

Extend live effects by zero on $j$ and put
\[
 \Vec{g}=(2A+1)\bigl((d+c)\Vec{r}+(b+a)\Vec{s}\bigr)
          +(B+1)p_z\Vec{e}_z,\qquad
 P'=(P,\Vec{g},\Vec{g}+\Vec{r},\Vec{g}+\Vec{s}).
\]
The combination in parentheses projects to $\delta(1,1)^\top$.
Thus each new period gains at least $(2A+1)\delta-A>0$ on
$x,y$. Its cycle part uses at most $4A(2A+1)+1$ copies with
variation at most $B$, so it also gains on $z$.

The removed effect lies in $V$ and projects into $\delta\ZZ^2$.
The projected determinant is $-\delta$, so the adjugate formula
and injectivity express this effect as $u\Vec{r}+v\Vec{s}$ with
$u,v\in\ZZ$. For reference inlet $\Vec{b}+P\Vec{n}$ this gives
\[
 \Vec{x}_{\rm ref}=\Vec{b}'+P'\Vec{\lambda}_{\rm ref},\qquad
 \Vec{\lambda}_{\rm ref}^{\top}
   =\bigl((\Vec{n}-V_\pi\Vec{e}_i)^\top,-u-v,u,v\bigr).
\]
The pure $z$-period allows us to omit the $z$-reading
in~\eqref{eq:source-error}. The bounds on $x,y,j$ give the stated $E$.

\emph{Executing the periods.}
Take the three new indices for $I_{\rm rep}$. For a coefficient vector
satisfying~\eqref{eq:repetition-bounds}, write $\Vec{\mu}$ for
its old coefficients and $\alpha,\beta,\gamma$ for its new ones.
Put $T=\alpha+\beta+\gamma$.
Return $\Vec{\mu}+(V_\pi+(B+1)T)\Vec{e}_i$ to the preceding
weight test. This covers every $z$-debt, including at most $BT$
from the inserted cycles.

For $x,y$ the reserve at the split is at least $H-F_*=4B$.
Apply Lemma~\ref{lem:group-repetitions} to the $T$ multisets
of cycles, one for each copy of a new period.
Since $T\le N^D$, the number of batches is at most
$1+8B\ln(1+N^D)\le L/A^4$. Use a fresh interval with the chosen
pair for each batch. Insert the two totals at their respective
stars in the actual order, keeping all residue copies. Both stars
are closed in the encoded graph, so the $j$-guard is preserved.
Together with the inlet copies this gives exactly
$\Vec{b}'+P\Vec{\mu}+T\Vec{g}+\beta\Vec{r}+\gamma\Vec{s}$.

By Lemma~\ref{lem:plane-count} the prefix has polynomial length.
The suffix has at most $N(1+A^3)$ transitions before insertion.
Thus $|\pi|,V_\pi\le N^{O(1)}$ independently of $D$, and
$\|\Vec{b}'\|\le\|\Vec{b}\|+(1+p_z)V_\pi$. The periods have
polynomial norm by construction. Each copy inserts a structurally
bounded number of transitions, proving the cost bound.
\end{proof}

\begin{proof}[Proof of Lemma~\ref{lem:neutral-plane}]
After encoding $x_j$, take the sequential sub-VASS selected by the reference visit.
Each SCC has structural size by Lemma~\ref{lem:encoded-cones}(1)
applied to $-x_j$. Its cycles are neutral and have live effects
in $V$. Split each visit at previously fixed cuts.
For each part, \cite[Theorem~3.4]{FYZ} gives a linear path scheme
of structural length joining its actual endpoint configurations.
Choose a witness in each scheme, delete unused stars and split
fixed paths into letters. The local scale covers all slots. A split star uses the same loop on each
side of a one-way zero edge, with counts fixed only on the reference.
No power of unbounded length becomes a loop.

If the $L$th interval is reached, apply Lemma~\ref{lem:plane-lift}.
Otherwise Lemma~\ref{lem:plane-count} bounds $x,y$ up to the exit
or the first star with nonzero nonnegative projection. Encode both
coordinates and apply Lemma~\ref{lem:prefix-plane} once.
At the exit this gives the required hybrid set. Otherwise both
readings are fixed at the cut, so the first copy of the star is
still enabled on $x,y$.
An old period covers the $z$-debt, giving a support increase.
Resume at the actual cut without the auxiliary encodings or
private stars, as in Appendix~\ref{sec:degree65}.
\end{proof}

\subsubsection{Neutral cycles of rank three}\label{sec:prepare-four}

Suppose that a cycle decreases $x_j$ and the live effects of the
neutral cycles span $\QQ^3$. Write $S_0$ for the linear set at
the incoming cut. At most one live coordinate is supported.
Write $J$ for the missing live coordinates and, when one coordinate
$z$ is supported, fix an inlet period $p_z\Vec{e}_z$ with $p_z>0$.
We display only the three live coordinates.

Both orders use a common entrance $a_0$ and the correction of
Appendix~\ref{sec:59-main}. With enough fee we can prescribe the
order of the cycle bases (Appendix~\ref{sec:four59-tours}).
With empty support the reference order may supply enough growth
earlier (Appendix~\ref{sec:59-boost}).

\paragraph*{Uniform bounds.}
Let $\Delta$ range over the absolute determinants of triples
of independent live effects of neutral simple cycles.

\begin{lemma}\label{lem:native-bounds}
Simple-cycle effects, normalized potentials, fees and the moduli
$\Delta$ are structurally bounded. Any closed walk in a native SCC can be
replaced by one of structural length preserving its edge support
and the signs of all effect coordinates.
\end{lemma}
\begin{proof}[Proof of Lemma~\ref{lem:native-bounds}]
Put $M=|Q|(1+\|T\|)\le2^{O(|\mathcal I|)}$ for the input graph.
Simple-cycle effects, potentials, fees and triple determinants
are bounded by $M,2M,3M,6M^3$, respectively. For a nonempty closed walk keep
its edge support, impose circulation balance, lower bounds of one
on the counts and the prescribed equalities and strict signs on
effects. With integral slacks this gives $r=O(|\mathcal I|+1)$
rows with entries and right-hand sides bounded by
$B\le 2^{\PolyF{|\mathcal I|}}$. By Lemma~\ref{lem:fixedrows}(2)
a solution of $1$-norm at most
$2^{O((r+1)\log_2((r+1)B))}\le\sbound$ suffices. The support is
connected, so an Euler tour realizes the counts. The same argument
applies in any neutral subgraph at fixed $\widetilde h$.
\end{proof}

\paragraph*{When the support stays unchanged.}
Whenever Lemma~\ref{lem:prefix-plane} leaves a support of size at
most one unchanged, we can eliminate the new weight bound before
crossing the next bridge. Empty support gives a singleton. For support
$\{z\}$ fix an old period $p_z\Vec{e}_z$ with $p_z>0$ and take
$B\ge p_z$. Write the reference output as the new base plus a sum
of new periods, all on axis $z$. Among any $p_z$ consecutive terms,
two of the $p_z+1$ partial sums, including zero, agree modulo $p_z$.
Replace the intervening terms by copies of the old period and
repeat on the remaining new terms. Fewer than $p_z$ new copies
remain, so the residual point lifts. Translating it by the old
period gives a ray containing the reference output. Each translation
is still counted at the preceding cut.

\paragraph*{A common entrance.}
The reference prefix bounds the error in~\eqref{eq:source-error}.
For each $\Delta$ we lift via a short prefix with a large reserve
ending at the same control.

\begin{lemma}\label{lem:neutral-entrance}
Fix an integer $a\ge1$ independently of $D$. Either linear
reductions reach the exit or strictly increase the support,
or there is a cut $a_0$ with the following properties.
\begin{enumerate}[nosep]
\item After encoding one missing live coordinate,
Lemma~\ref{lem:prefix-plane} applies to the sequential sub-VASS
selected by the reference prefix ending at $a_0$.
\item For every $\Delta$ as above a prefix from $S_0$ of length
$\PolyF{N}$ reaches the same control and stored $j$-value with
the reference live residues modulo $\Delta$ and at least $4N^a$
on each live coordinate.
\end{enumerate}
\end{lemma}
\begin{proof}[Proof of Lemma~\ref{lem:neutral-entrance}]
Put $P_0=4N^a$. With $x_j$ encoded, project onto $J$ and store
all three live displacement residues modulo $\Delta$, including
the displacement on $z$ when that coordinate is omitted.
Encoding residues multiplies the number of controls by at most
$\Delta^3$. For target $P_0\Vec{1}$ take the maximum of the bounds
in Lemma~\ref{lem:sim-cover} over all possible basis determinants
$\Delta$. Increase this maximum if necessary to exceed the entering
base norm. The resulting $H$ is polynomial in $N$ uniformly in $D$.

Stop at the first point $a_0$ by which every missing coordinate
has reached at least $H$, or at the exit if no such point exists.
Some missing coordinate stays below $H$ until the last step,
so it is bounded by $H$ plus one update norm. Encode it and let
$\mathcal U$ be the sequential sub-VASS selected by this prefix.
The inlet loops preserve both encoded coordinates, so
Lemma~\ref{lem:prefix-plane} applies in $\mathcal U$.
If $a_0$ does not exist, this gives a reduction to the exit.

For each $\Delta$, the projected reference prefix satisfies
Lemma~\ref{lem:sim-cover}(2) in the VASS with these residues. Hence
$P_0\Vec{1}$ is coverable at the control of $a_0$ with the same
value of $x_j$ and three displacement residues. Part (1) gives
such a prefix of length $\PolyF{N}$ uniformly in $D$.
In the one-supported case retain each initial period coefficient
modulo $\Delta$ and then increase the coefficient of $p_z$ in multiples
of $\Delta$. These additional copies preserve all residues and cover
the prefix's $z$-debts and reserve. The total inlet count and
the resulting counter norm are $\PolyF{N}$.

Apply Lemma~\ref{lem:prefix-plane} in $\mathcal U$,
choosing $B$ for the higher-support continuation and at least
$p_z$ when present. Keep the old periods. If support does not
increase, the selected base bounds the missing readings at $a_0$.
Keep the singleton or ray above for the reference and use the
alternative prefix from $S_0$ for the lift.
\end{proof}

\subsubsection{Exact correction by three cycles}\label{sec:59-main}

Fix three neutral simple cycles with independent live effects
$R=(\Vec{r}_1,\Vec{r}_2,\Vec{r}_3)$ and put $\Delta=|\det R|$.
At the proposed cut take the base
$\Vec{b}=\Vec{w}_{\rm ref}\bmod\Delta$ in $[0,\Delta)^3$,
where $\Vec{w}_{\rm ref}$ is the reference live vector.
Both orders will produce a large gain in a rational direction
$\Vec{v}\gg\Vec{0}$ with $\ndsize{\Vec{v}}\le\sbound$.
We allow an error in this gain and correct it at the last three
cycle bases.

We seek positive multiples $R_{\rm g},h$ of $\Delta$ for which
$\Vec{g}=R_{\rm g}\Vec{v}+hR\Vec{1}$ and $\Vec{g}+\Delta\Vec{e}_i$
for $i\in[3]$ serve as periods. Their outputs have the form
\[
 \Vec{y}=\Vec{b}+T\Vec{g}+\Delta\Vec{z},\qquad
 T\in\NN,\quad\Vec{z}\in\NN^3,\quad\|\Vec{z}\|_1\le T,
\]
where $T$ counts all copies and $z_i$ counts those of
$\Vec{g}+\Delta\Vec{e}_i$.

\begin{lemma}\label{lem:three-cycle-correction}
For some structurally bounded $R_{\rm g},h$ the four periods belong to
$\Delta\ZZ^3$, are strictly positive and represent
$\Vec{w}_{\rm ref}-\Vec{b}$ over $\ZZ$.
Suppose $T\ge1$ and a suffix of live variation $V_0$ visits
the three bases in order and ends at $\Vec{w}$ before insertion.
If
\[
  \Vec{w}\equiv\Vec{b}\pmod\Delta,\qquad
  \|\Vec{w}-\Vec{b}-R_{\rm g}T\Vec{v}\|+V_0\le T,
\]
then for some integers $hT/2\le c_i\le2hT$, inserting $c_i$ copies
of cycle $i$ at its base yields $\Vec{y}$ and preserves all live guards.
\end{lemma}
\begin{proof}[Proof of Lemma~\ref{lem:three-cycle-correction}]
Let $d_i$ be the norm of the live debt of the $i$th cycle. Take $h$ to be
the least positive multiple of $\Delta$ exceeding
$2(1+\Delta)\max_i\sum_l |(R^{-1})_{il}|$.
Choose $R_{\rm g}$ a multiple of $\Delta$ times the product of the three
denominators, large enough that
\begin{equation}\tag{M}\label{eq:three-cycle-margin}
 \min_i R_{\rm g}v_i> 20(h+1)\sum_i(1+\|\Vec{r}_i\|+d_i).
\end{equation}
The adjugate formula and Lemma~\ref{lem:native-bounds} give
structural choices. They ensure $\Vec{g}\in\Delta\ZZ^3$ and
$\Vec{g}\gg\Vec{0}$. Differences of the four periods generate
$\Delta\ZZ^3$, which contains $\Vec{w}_{\rm ref}-\Vec{b}$.
Since $\Delta\ZZ^3\subseteq R\ZZ^3$,
$\Vec{c}=R^{-1}(\Vec{y}-\Vec{w})$ is integral. Moreover,
\[
 \Vec{c}-hT\Vec{1}
     =R^{-1}(\Delta\Vec{z}+\Vec{b}+R_{\rm g}T\Vec{v}-\Vec{w})
\]
has norm at most $hT/2$ by the choice of $h$.

Along the suffix without insertions each live coordinate is at
least $T(\min_i R_{\rm g}v_i-1)$. The cumulative debt of the batches
is at most $2hT\sum_i\|\Vec{r}_i\|+\sum_i d_i$. Thus
\eqref{eq:three-cycle-margin} covers every live guard.
\end{proof}

Each construction below checks the guard on $j$ separately.
Use the four indices for $I_{\rm rep}$ in~\eqref{eq:repetition-bounds}.
A separate pure period, when needed, counts only towards the
upper bound. Proposition~\ref{prop:wide-centre} enforces the
lower bound by a positive homogeneous flow. In the non-wide case
we use only~\eqref{eq:source-error} to bound the inlet contribution.

\subsubsection{Growth in a prescribed order}\label{sec:four59-tours}

Enough fee allows us to arrange the cycle bases in any required
order. We first construct a walk respecting the guard on $j$ and
then insert the cycles to obtain the desired live effect. Call the
walk before insertion the \emph{skeleton}. A \emph{mark} specifies
a position for inserting a neutral closed walk at the indicated
control. One SCC visit can contain several marks.

\begin{lemma}\label{lem:ordered-visits}
For every integer $\Delta\ge1$ there is a $C_*\le\PolyF{n,U_{\rm nat},\Delta}$
with the following property. Fix $k$ controls and a walk in the native
SCC respecting the guard on $j$. If its fee $L$ is at least $C_*(k+1)$,
there is a skeleton of length at most $C_*(L+1)$ with the same
endpoints, fee and live displacement modulo $\Delta$. It has
distinct marks at the given controls in order and respects the
guard on $j$ under all neutral insertions there.
\end{lemma}
\begin{proof}[Proof of Lemma~\ref{lem:ordered-visits}]
Write $p$ for the starting control and $u_1,\ldots,u_k$ for the
given controls. Take the shortest suffix of fee at least $F$,
possibly empty. Its fee is at most $F+U_{\rm nat}$. Since the
final $\widetilde h$ is at least $-F$, the prefix ends with
$\widetilde h\ge0$. Shorten the suffix by erasing factors
between equal controls, live residues and \emph{exact} cumulative
fees. Each deletion preserves the remaining $j$-values. The
length is now at most $n\Delta^3(F+U_{\rm nat}+1)$.

At $p$ take a closed walk $\beta$ of length at most $2n$ through
a paid edge. Then $\gamma=\beta^\Delta$ has zero live residue and
fee $1\le P\le P_*=2nU_{\rm nat}\Delta$. Shorten the prefix
as above, now keeping fees modulo $P$, to a walk $\sigma$ of
length less than $n\Delta^3P$. Its fee is congruent to the
original prefix fee $L'$ modulo $P$.

For each mark take a round trip of length at most $2n$ from $p$
through $u_i$, using $\beta$ if $u_i=p$. Repeat their
concatenation $\Delta P$ times, marking only the first pass.
The result $\eta$ has zero live residue and fee divisible by $P$.
The combined length and, separately, the fee of $\eta,\sigma$
are bounded by $U_{\rm nat}(2nk\Delta P_*+n\Delta^3P_*)$.
Take $C_*$ large enough that this bound plus $F+U_{\rm nat}$ is
at most $C_*(k+1)$. Then $\eta\gamma^t\sigma$ has fee $L'$ for
some integer $0\le t\le L/P$. Its adjusted value $\widetilde h$
never falls below its final value, even with neutral insertions.
Append the shortened suffix. The upper bound on $x_j$ still
follows by cycle erasure from the original entrance.
Enlarging $C_*$ to dominate
$1+2n\Delta+n\Delta^3(F+U_{\rm nat}+1)$ gives the length bound.
\end{proof}

\paragraph*{Choosing the marks.}
We choose one list of marks for all allowed coefficient vectors.

Let $K$ be the cone of live effects of the native neutral cycles.
Assume that $\pi_J K$ contains a strictly positive vector.
As in Lemma~\ref{lem:access-or-bounds}, a basic solution and
clearing denominators give a combination of at most three neutral
simple cycles with positive gain on $J$. Let $B_0\ge1$ bound its
total variation. Both the multiplicities and $B_0$ are structural.
For Lemma~\ref{lem:three-cycle-correction} use any independent
triple of neutral simple cycles and take
\[
 \Vec{v}=\sum_\nu a_\nu\Vec{r}'_\nu+\tau\Vec{e}_z,\qquad
 \tau=B_0+1,
\]
where the sum is the chosen combination with $a_\nu\in\NN\setminus\{0\}$. Omit the last term for
empty support. Thus $\Vec{v}\gg\Vec{0}$ in either case.

Fix a cut $b_0$ after $a_0$. The reference interval determines
the fee, final residues and stored $j$-value. Its fee is at most
$2N$ since $\widetilde h$ decreases from at most $N$ to at least
$-F\ge-N$. Choose the reserve exponent $a$ in
Lemma~\ref{lem:neutral-entrance} large enough that $N^a\ge4B_0$
and that $N^a$ covers the variation of a skeleton of length
$C_*(2N+1)$. This is possible independently of $D$ by
Lemmas~\ref{lem:native-bounds} and~\ref{lem:ordered-visits}.
If $z$ is supported, let $m_{\rm pure}$ count copies of the
additional period $\Delta p_z\Vec{e}_z$. Otherwise set $m_{\rm pure}=0$.

\begin{lemma}\label{lem:neutral-correction}
For some fixed $a'$ independent of $D$, a list of
$O_{\sbound}((1+D)\log(2N))$ marks suffices for all coefficient vectors with
$T\ge N^{a'}$ and $T+m_{\rm pure}\le N^D$. If the fee meets
the bound in Lemma~\ref{lem:ordered-visits} for this list, every
such coefficient vector lifts from $S_0$ to its exact output at $b_0$.
\end{lemma}
\begin{proof}[Proof of Lemma~\ref{lem:neutral-correction}]
Apply Lemma~\ref{lem:three-cycle-correction} to $\Vec{v}$.
Set $L_{\rm rep}=N^{a'}$ with the exponent chosen below.
First omit the separate pure period.

\paragraph*{Reaching the required direction.}
Plan exactly $R_{\rm g}T$ copies of the combination
$\sum_\nu a_\nu\Vec{r}'_\nu$. When $z$ is supported, first supply
$R_{\rm g}T\tau$ units on $z$ at $S_0$ by rounding up to a multiple of
$\Delta p_z$. The excess is less than $\Delta p_z\le\Delta N$.
These copies translate the high prefix by monotonicity and cover
the entire possible loss $R_{\rm g}TB_0$ on $z$ during these batches.

Set aside the skeleton's variation to cover all its live prefix losses. Start with a
common reserve $s_0=N^a$ on the missing axes. Apply
Lemma~\ref{lem:group-repetitions} with $B=B_0$ and $t=R_{\rm g}T$. Each batch
needs at most three marks, grouping the copies of each simple
cycle at its base. Thus $3(1+8B_0\ln(1+R_{\rm g}T/s_0))$ marks suffice
before correction. Since $R_{\rm g}\le N$ after structural enlargement,
this is $O_{\sbound}((1+D)\log(2N))$. Fix the list of marks for $T\le N^D$ in advance and leave unused
marks empty. Include three final marks for the basis cycles.

\paragraph*{One mark per basis cycle.}
Lemma~\ref{lem:ordered-visits} gives the
skeleton. Its length bound uses the actual fee, at most $2N$.
The fixed prefix, initial residues, rounding excess and skeleton
have total cost $N^{O(1)}$ independently of $D$. Let $\Vec{w}$ be the
formal final vector before the three basis insertions. Since
$\Delta\mid R_{\rm g}$, all main batches together preserve the residue,
even though a single batch need not. Thus
\[
 \Vec{w}\equiv\Vec{b}\pmod\Delta,\qquad
 \|\Vec{w}-\Vec{b}-R_{\rm g}T\Vec{v}\|+V_0\le N^{O(1)}\le T
\]
for large enough $a'$, where $V_0$ is the fixed
variation after the main batches. Lemma~\ref{lem:three-cycle-correction}
now applies. Finally use $\Delta m_{\rm pure}$ additional copies
of the old period at $S_0$ when present. This translates the entire
run by the pure gain, preserving the residue and all guards.
\end{proof}

\subsubsection{Growth in the reference order}\label{sec:59-boost}

We may need the reference order before the accumulated fee permits
the marks of Lemma~\ref{lem:neutral-correction}. In each part with
fixed $\widetilde h$, delete controls violating the guard on $j$
and take the SCCs of the remaining neutral graph. All cycle tests
and return paths below refer to the SCC actually visited in this
graph. We first bound the coordinates when growth fails, then
show how three suitable visits yield simultaneous growth.

Number the visited neutral SCCs from one. For each $\mathcal V_i$
let $C_i$ be its cone of live cycle effects and put
$S_i=\Supp(C_i\cap\QQ_{\ge0}^3)$. Let $K_*$ be the cone generated
by the union of the $C_i$. We can \emph{convert}
a coordinate $k$ if some closed walk in one of these SCCs has
nonnegative, nonzero effect on the complementary pair. Its effect
on $k$ is unrestricted. We supply the required counter values
separately.

For a reference traversal write $l$ for its number of paid edges
and $P$ for an upper bound on the entering coordinates under consideration.

\Needspace{5\baselineskip}
\begin{lemma}[Bounds from neutral cycle projections]\label{lem:neutral-projections}
For some structural $A_*\ge2$ the following estimates hold.
\begin{enumerate}[nosep]
\item Let $\varnothing\ne J\subseteq[3]$. If $\pi_J K_*$ contains
no strictly positive vector, some nonzero
$\Vec{p}\in\NN^3$ of structural norm supported on $J$ is
nonpositive on $K_*$ and satisfies
at every live vector $\Vec{x}$ of the traversal
\[
 \Inner{\Vec{p},\Vec{x}}\le
 \Inner{\Vec{p},\Vec{x}_{\rm in}}+\|\Vec{p}\|_1(l+1)nU .
\]
In particular, if $P$ bounds the entering $J$-coordinates,
some coordinate in $J$ stays at most $A_*(P+l+1)$.
\item If $k$ cannot be converted, both complementary coordinates
stay at most $B=A_*^{l+1}(P+1)$, with $P$ bounding the entering pair.
\item If every $S_i$ is empty, the bound $A_*^{l+1}(P+1)$ holds on all
three coordinates for $P$ bounding the entering live vector.
\end{enumerate}
\end{lemma}
\begin{proof}[Proof of Lemma~\ref{lem:neutral-projections}]
For \textup{(1)} apply the separation and minor argument of
Lemma~\ref{lem:access-or-bounds}(2) to the union of the projected
neutral simple-cycle effects, using Lemma~\ref{lem:rational}.
Erasing cycles in each zero-fee part of a prefix
leaves at most $(l+1)(n-1)+l$ edges, including the paid edges.
This gives the inequality, hence the bound on any coordinate
with $p_i>0$.

For \textup{(2)} no position in any such visit admits an
increasing cycle on the complementary pair. Thus
Lemma~\ref{lem:two-supported} applies to the entire
sequence. Between paid edges at most $n$ neutral SCCs occur,
so $C^{n(l+1)}(1+P)$ suffices. Here $C^n$ is structural since
$C\le\PolyF{n,U}$ and $n$ is the native control count.

In \textup{(3)} each $C_i$ misses the nonnegative orthant off zero. This remains
true over the reals by Lemma~\ref{lem:rational} with coordinate
sum one. Strict separation from the unit simplex gives a strictly
positive vector nonpositive on all these cycle effects. We can
choose it integral of structural norm by minors. Within this SCC
cycle erasure bounds the projected norm by $C_0(P'+1)$ for entering
norm $P'$. The separator may change at the next SCC. Each zero-fee
part visits at most $n$ neutral SCCs, so composing at most $n$
such factors and accounting for connecting edges and one paid
edge costs at most $(2+C_0+U)^{O(n)}$ per part. This is structural
since $n$ is the native control count. Enlarge $A_*$ accordingly.
\end{proof}

\paragraph*{Growth in three visits.}
Choose three visits in order. The first is to $\mathcal V_i$ with
$x\in S_i$. The second admits a word converting $x$ with positive
gain on $y$ and nonnegative gain on $z$. The third admits a
simple cycle gaining on $z$. Fix a structural integer $\Delta\ge1$
and reserve the fixed path costs separately.

\begin{lemma}\label{lem:neutral-growth}
There exist $\Vec{u}_*\in\NN^3$ and $C_{\rm g}\ge1$ with
$\Vec{u}_*\gg\Vec{0}$ and $\|\Vec{u}_*\|,C_{\rm g}\le\sbound$.
For each real $\xi\ge1$ a reserve of $C_{\rm g}\sqrt{\xi}$ suffices for
insertions of total length $O_{\sbound}(\xi)$ with gain
\[
 \Vec{w}\in\Delta\ZZ^3,\qquad
 \Vec{w}\ge \xi\Vec{1},\qquad
 \|\Vec{w}-\xi\Vec{u}_*\|\le C_{\rm g}\sqrt{\xi}.
\]
\end{lemma}
\begin{proof}[Proof of Lemma~\ref{lem:neutral-growth}]
In the first SCC choose a nonnegative integral combination $\Vec{u}\ge\Vec{0}$
with $u_x\ge1$. Conic Carath\'eodory and Lemma~\ref{lem:fixedrows}(2)
give at most three simple cycles with structurally bounded counts.
Let $\Vec{f}$ be the effect of the converting word, shortened by
Lemma~\ref{lem:native-bounds}, and $\Vec{q}$ the third cycle effect.
All connections are in the visited SCCs respecting the $j$-guard.
Include detours to the required bases in the fixed walk, repeating
each detour $\Delta$ times and marking the first pass.

For a structural integer $B\ge1$ bounding the two word variations set
\[
 d_*=4(1+B),\qquad
 \Vec{u}_0=\Vec{u}+d_*^{-1}\Vec{f}+d_*^{-2}\Vec{q}.
\]
Since $f_y,q_z\ge1$ and $f_z\ge0$, we have
$\Vec{u}_0\ge d_*^{-2}\Vec{1}$.
For any positive multiple $m$ of $d_*\Delta$ repeat the same
closed tour of the first bases $m$ times, using simple connecting
paths. On each tour insert $m$ copies of the combination, grouped
by base. Repeat the next two words $m^2/d_*$ and $m^2/d_*^2$ times.
The tour count and both subsequent counts are multiples of
$\Delta$, so $\Vec{w}\in\Delta\ZZ^3$.

The connecting paths of the tours have total variation $O_{\sbound}(m)$.
Each tour needs $O_{\sbound}(m)$ reserve and only its connections
can incur a net loss. Ignoring these connections, the gains at
copy boundaries in the last two visits interpolate between
$m^2\Vec{u}$, $m^2(\Vec{u}+\Vec{f}/d_*)$ and $m^2\Vec{u}_0$, all
nonnegative. Allowing for one copy's debt, a structural $A$ bounds
both the required reserve and $\|\Vec{w}-m^2\Vec{u}_0\|$ by $Am$.

Take $A_1=2A d_*^2$ with $A$ integral and at least one, and $m$
the least multiple of $d_*\Delta$ at least $A_1\sqrt{\xi}$.
Then $\Vec{w}\ge(m^2/d_*^2-Am)\Vec{1}\ge \xi\Vec{1}$.
Take $\Vec{u}_*=A_1^2\Vec{u}_0$, integral since $d_*\mid A_1$.
Now $m^2=A_1^2\xi+O_{\sbound}(\sqrt{\xi})$ and the length is
$O_{\sbound}(m^2)$. All constants are uniform over the chosen
walks and moduli, so one structural $C_{\rm g}$ suffices.
\end{proof}

\subsubsection{Choosing the cut}\label{sec:window65}

We test for a support increase or a lift in the reference order
up to a fee threshold. If neither occurs, the threshold permits
the prescribed order, and an earlier exit permits removal.

\paragraph*{Fixing the entrance.}
Recall the native cone $K$ in Appendix~\ref{sec:four59-tours}.
If $\pi_J K$ misses the open orthant, so does $\pi_J K_*$ since
$K_*\subseteq K$. There are at most $2N$ paid edges, so
Lemma~\ref{lem:neutral-projections}(1) bounds a missing coordinate
by $\PolyF{N}$. Encode it and apply Lemma~\ref{lem:prefix-plane}.

Otherwise choose $a$ as in Appendix~\ref{sec:four59-tours}.
Increase it so $N^a$ also covers the fixed variation in the reference
order, with at most $N$ visits of $O(n\Delta^3)$ fixed steps each.
For $C_{\rm g}$ in Lemma~\ref{lem:neutral-growth} put
$c=C_{\rm g}^{-2}$. Require $cN^a\ge N$, which is possible independently
of $D$ and $\Delta$. Apply
Lemma~\ref{lem:neutral-entrance} and suppose it gives $a_0$
without increasing the support.

\begin{lemma}[Cost for either order]\label{lem:neutral-cost}
In either construction, if the fixed walk has length $\PolyF{N}$
and the insertions take $O_{\sbound}(T)$ steps, the lift has
length, counter norms and total inlet count at most $N^q(1+M)^q$
for a structural $q$ independent of $D$. Here $M$ is the $1$-norm of the
full output coefficient vector, including pure periods and copies
for the access word.
\end{lemma}
\begin{proof}[Proof of Lemma~\ref{lem:neutral-cost}]
The prefix uses $\PolyF{N}$ inlet copies. In the prescribed order
the main and correction batches take $O_{\sbound}(T)$ steps and
the additional $z$ supply uses at most $R_{\rm g}T\tau+\Delta(1+m_{\rm pure})$
copies. The reference order below has no old period to supply.
Since $T,m_{\rm pure}\le M$, this bounds the length and counts.
Add to the initial base norm the count times the maximum period norm
and the length times the update norm to bound every counter.
\end{proof}

\paragraph*{The fee threshold.}
Starting at $a_0$, stop at the first position $b_0$ where the fee
since $a_0$ reaches $L=C_{\rm fee}(1+D)\lceil\log_2(2N)\rceil$,
or at the exit if earlier.

Choose the structural constant $C_{\rm fee}$ uniformly for all
basis determinants and directions. By Lemma~\ref{lem:neutral-correction}
the prescribed order needs at most
$k=O_{\sbound}((1+D)\log(2N))$ marks. Take $C_{\rm fee}$ large
enough for $L\ge C_*(k+1)$ in
Lemma~\ref{lem:ordered-visits}. The fee to $b_0$ is at most
$L+U_{\rm nat}$ and also at most $2N$.

The visit count applies to both support sizes. With one supported
axis we can already bound the missing pair or increase support.

\Needspace{5\baselineskip}
\begin{lemma}[Visits up to the fee threshold]\label{lem:short-fee}
Let $m$ be the number of neutral visits after $a_0$ through the
stop. Then $m\le n(L+U_{\rm nat}+1)$. For each structural
$C\ge1$ there is a structural $S$ independent of $D,N$ with
\begin{equation}\label{eq:factor65}
               C^{m+1}\le N^{S(1+D)} .
\end{equation}
If only $z$ is supported, one calculation on the missing pair
increases support or bounds both coordinates throughout by
$N^{S(1+D)}(1+P_{\rm in})$, with $P_{\rm in}$ bounding the entering
pair and $S$ chosen for Lemma~\ref{lem:two-supported}.
\end{lemma}
\begin{proof}[Proof of Lemma~\ref{lem:short-fee}]
The fee is at most $L+U_{\rm nat}$. Between paid edges
$\widetilde h$ is fixed. Delete controls violating the guard on
$j$ there. Count a visit even for an empty walk between
paid edges. Each remaining neutral SCC is visited at most once
before the next paid edge. This gives the bound on $m$.
Since $L=C_{\rm fee}(1+D)\lceil\log_2(2N)\rceil$,
\eqref{eq:factor65} follows with
$S=(3nC_{\rm fee}+n(U_{\rm nat}+1)+1)(1+\log_2 C)$.

If only $z$ is supported, $x_j$ is already encoded. Apply
Lemma~\ref{lem:two-supported} to the two missing live coordinates
along these $m$ visits, retaining the $j$-guard and requiring
the cycle to return to the same stored reading. The factor $C$
is structural, so~\eqref{eq:factor65} bounds $C^m$ as required. Keep the old $z$ period to pay the cycle debt.
As only $z$ varies after encoding the pair, apply
Lemma~\ref{lem:prefix-plane} with accuracy at least $p_z$.
The residue argument in Appendix~\ref{sec:prepare-four} gives a
ray with the old period.
Without an increase, insufficient fee gives a reduction to the exit.
With sufficient fee use the prescribed tours. The separate pure
$z$ period gives a nonnegative dual contribution, so the pair
bound suffices for the live error.
\end{proof}

\paragraph*{Empty support.}
Set $\ell=\lceil\log_2(D+2)\rceil+2$. We group the visits up to
$b_0$ to bound the number of applications of Lemma~\ref{lem:prefix-plane}.
Enough groups also allow a lift in the reference order.

\Needspace{5\baselineskip}
\begin{lemma}\label{lem:empty-fee}
Suppose the support at $a_0$ is empty. At most $2(3\ell+6)+1$
applications of Lemma~\ref{lem:prefix-plane} after $a_0$ suffice
to reach the exit, strictly increase the support, or obtain full
live support under~\eqref{eq:repetition-bounds} with the cost bound
of Lemma~\ref{lem:neutral-cost}.
\end{lemma}

Consider the visits from $a_0$ to $b_0$ in the neutral SCCs at
their actual $\widetilde h$, as in Appendix~\ref{sec:59-boost}.
Take as one group the shortest prefix satisfying four conditions.
Its combined cycle cone spans $\QQ^3$ and contains a strictly
positive vector. Every coordinate can be converted within the
group, and some $S_i$ is nonempty. Repeat on the remaining visits.
Stop after $3\ell+6$ groups or when no such prefix exists.
In the latter case include the remaining visits as a tail.
Let $r$ count the groups, excluding the tail.

\Needspace{5\baselineskip}
\begin{claim*}[Bounding the reference vector]
At most $2r+1$ applications of Lemma~\ref{lem:prefix-plane} suffice
to increase support or obtain the reference singleton at the end
of the selected visits, including any tail.
\end{claim*}
\begin{proof}
Separate the last visit of each group. By minimality, each
nonempty preceding part fails one of the four conditions.
The same holds for a nonempty tail.
If the span has dimension at most two, the inlet is a point and
the intervening edges are fixed, so Lemma~\ref{lem:prefix-plane}
applies directly. Otherwise Lemma~\ref{lem:neutral-projections}
bounds one coordinate if strict positivity fails, the complementary
pair if a coordinate cannot be converted, or all three if every
$S_i$ is empty. The factors over these visits, including the
connecting edges, satisfy~\eqref{eq:factor65}.
Encode one more bounded coordinate and apply Lemma~\ref{lem:prefix-plane}.

At the last visit of each group test diagonality on the live coordinates
with the $j$-guard enforced. Success increases support by
Lemma~\ref{lem:access-four}. On failure Lemma~\ref{lem:access-or-bounds}
and cycle erasure bound a live coordinate, again allowing
Lemma~\ref{lem:prefix-plane}. Stop at any increase. Otherwise each
application gives a singleton of norm at most $A(B+1)$ for
accuracy $B$. Crossing a fixed edge preserves the singleton.
This costs at most two applications per group and one for the tail.
\end{proof}

\Needspace{5\baselineskip}
\begin{claim*}[Lifting in the reference order]
If $r=3\ell+6$, we can obtain full live support at the end of
the last group, lifting from $S_0$ under~\eqref{eq:repetition-bounds}
with the cost bound of Lemma~\ref{lem:neutral-cost}.
\end{claim*}
\begin{proof}
\emph{Choosing the cycles.}
Use the first $\ell$ triples of groups to build a reserve and
the next triple for the direction $\Vec{v}=\Vec{u}_*$.
Each triple supplies the three visits of Lemma~\ref{lem:neutral-growth}.
Choose $\mathcal V_i$ in the first group with $x\in S_i$. In the second choose a word
converting $x$. Name the other axes $y,z$ so that the word
increases $y$. In the third
choose a simple cycle gaining on the remaining $z$, which exists
by strict positivity of the combined cone.

In each of the last three groups choose a simple cycle whose
effect lies outside the span of the earlier basis choices.
Full rank allows each choice. Their effects
form $R$ in order. Use $\Delta=|\det R|$ throughout, including
the short prefix to $a_0$. Both $a_0$ and the groups were
chosen independently of $\Delta$.

\emph{Preserving the residues.}
Keep all edges between visits. Within each visit erase factors
between equal controls with equal live residues modulo $\Delta$.
Repeat a detour through the chosen bases and back $\Delta$ times,
marking the first pass. It stays in the same neutral SCC at the
actual $\widetilde h$, preserving the $j$-guard. The shortened
walk uses at most $n\Delta^3$ edges per visit before detours and
only a constant number of bases per visit. Thus the fixed skeleton
has length $O(mn\Delta^3)$ with $m\le N$ since each visit uses a
distinct SCC after encoding $x_j$.

\emph{Building the reserve.}
Take the four periods of Lemma~\ref{lem:three-cycle-correction}
for $\Vec{v}$ and $R$. They give a signed representation at the cut.
Take all four indices for $I_{\rm rep}$, so both sums
in~\eqref{eq:repetition-bounds} equal $T$. Set
$L_{\rm rep}=N^{a'}$ and keep $U_{\rm rep}\le N^D$.
For any such $T$ we first build a reserve $R_0=C_0\sqrt T$,
where $1\le C_0\le\sbound$ is chosen below and $a'\ge4a$ ensures
$N^{2a}\le R_0\le N^{D+1}$.

After reserving the fixed variation, start with $s_0=N^a$.
While $s_i<R_0$, apply Lemma~\ref{lem:neutral-growth} to the
next triple with
\[
 \xi=s_{i+1}=\min\{R_0,cs_i^2\}.
\]
This needs $C_{\rm g}\sqrt{\xi}\le s_i$ and leaves at least
$s_{i+1}$ on every axis. Before the last step $cs_{i+1}=(cs_i)^2$.
If $\ell$ triples did not suffice, we would have
$cs_\ell\ge N^{2^\ell}\ge N^{D+1}\ge R_0$, a contradiction.
The reserves at least double before the last step, so the targets
sum to at most $3R_0$. Hence both gain and length are
$O_{\sbound}(R_0)$. Leave unused marks empty.

\emph{Exact correction.}
In triple $\ell+1$ use the same lemma with $\xi=R_{\rm g}T$ and take
$C_0\ge C_{\rm g}\sqrt{R_{\rm g}}$. The reserve suffices and the gain is
$R_{\rm g}T\Vec{v}+O_{\sbound}(\sqrt T)$.
Let $\Vec{w}$ be the final vector including the whole skeleton
before the three basis insertions. For structural $C_{\rm err}$ and a fixed
$a_1$ independent of $D$,
\[
 \Vec{w}\equiv\Vec{b}\pmod\Delta,\qquad
 \|\Vec{w}-\Vec{b}-R_{\rm g}T\Vec{v}\|+V_0\le C_{\rm err}\sqrt T+2N^{a_1}\le T.
\]
Indeed each triple adds a vector in $\Delta\ZZ^3$, and $N^{a_1}$ bounds
the fixed prefix, residues and skeleton variation. The last
inequality follows by increasing $a'$ independently of $D$.
The three basis insertions now give the exact output by
Lemma~\ref{lem:three-cycle-correction}. The final gain and
correction use $O_{\sbound}(T)$ steps, so Lemma~\ref{lem:neutral-cost}
applies. All constants are uniform by taking maxima over triples
and bases.
\end{proof}

\Needspace{4\baselineskip}
\begin{proof}[Proof of Lemma~\ref{lem:empty-fee}]
Apply the first claim and stop at any support increase.
If $r=3\ell+6$, use the second claim at the resulting cut.
Otherwise we have reached $b_0$. If the fee is below $L$, the
removals reach the exit. If it reaches $L$, apply
Lemma~\ref{lem:neutral-correction} in the prescribed order at $b_0$.
In either order we have a signed representation, and the
reference singleton $\{\Vec{b}'\}$ gives
$E=\|\Vec{b}'\|_1$ in~\eqref{eq:source-error}, including the stored
$j$-reading. Its size does not enter the lift from $S_0$.
\end{proof}

\subsubsection{Proof of Proposition~\ref{prop:rigid-extension}}\label{sec:end-rigid}

We combine the cases by support and rank. Once all three live
coordinates are supported, it remains to obtain growth on $j$
or reach the other end.

\begin{proof}
If all three live coordinates are supported, take the empty prefix
and $\mathcal X'=\mathcal X$ in \textup{(3)}.
If two are supported, apply Appendix~\ref{sec:missing-pair} to $j$ and
the remaining live coordinate before encoding $x_j$.
Stop at the first increase, meeting or exit.

Suppose at most one live coordinate is supported. If every cycle
preserves $x_j$, fix it by Lemma~\ref{lem:propagation} and
preprocess. Test diagonality on the three live coordinates in the
first surviving SCC. On success Lemma~\ref{lem:access-four} gives
a period positive on all three and zero on $j$, with its inlet
counts. On failure Lemma~\ref{lem:access-or-bounds} and its
cycle-erasure estimate bound a missing live coordinate by
$\PolyF{N}$. Encode it and apply Lemma~\ref{lem:prefix-plane}.
Continue on the next surviving SCC unless the support increases.

Now suppose some cycle decreases $x_j$. Encode $x_j$.
Every cycle in the encoding has live effect in $V$ by
Appendix~\ref{sec:plane59}. For $\dim V\le2$ there are two cases.
If adjoining the inlet periods leaves dimension at most two,
apply Lemma~\ref{lem:prefix-plane}. Otherwise the inlet supports
one coordinate $z$ and $V\oplus\QQ\Vec{e}_z=\QQ^3$, so
Lemma~\ref{lem:neutral-plane} applies.

For rank three choose the entrance as in Appendix~\ref{sec:window65}.
If Lemma~\ref{lem:neutral-entrance} gives $a_0$ without a support
increase, use Lemma~\ref{lem:short-fee} with one supported coordinate
and Lemma~\ref{lem:empty-fee} with none. Stop at any support increase
or whenever the reference order suffices, even at $b_0$. Otherwise
reduce to the exit if the fee is below $L$, and apply
Lemma~\ref{lem:neutral-correction} if it reaches $L$.
In both orders the lift starts
at $S_0$ and satisfies Lemma~\ref{lem:neutral-cost}. The bypassed
removals bound the reference error only. Under~\eqref{eq:repetition-bounds}
keep the first bridge for the remaining interval.

For a negative $j$-cycle put $\ell=\lceil\log_2(D+2)\rceil+2$.
At most $1+2(3\ell+6)+1=6\ell+14$ applications of
Lemma~\ref{lem:prefix-plane} suffice. The common-plane and
two-coordinate cases need at most one. In rank three count the
prefix to $a_0$ once, then one calculation on the missing pair
or at most $2(3\ell+6)+1$ with empty support, including removals
used only to estimate the error.

Once the live support is full, adding the sum of the periods
preserves $x_j$ and translates the segment by monotonicity.
At the next native entrance test the projection onto $\{j\}$
from its actual reading after the bridge. Success gives the access
word. Failure gives \textup{(B3)} or \textup{(B1)}. In the latter
case $J=\{j\}$, so $\pi_2$ is the whole visit by the proof of
Lemma~\ref{lem:band65}. In either case extend the encoding through the
whole one-sided visit, adding simple-path and bridge variation
to the bound on $x_j$. At a meeting retain both endpoint constraints
and the guarded bridge, omitting any word requiring a further SCC.
\end{proof}

\subsection{Matching the growth at both ends}\label{sec:central-interval}

If the ends meet, retain the two segments and the guarded bridge,
imposing both sets of rigidity constraints at any shared cut. Discard any proposed
access word whose SCC has been consumed.

Suppose that $k\ge1$ central SCCs $\mathcal V_1,\ldots,\mathcal V_k$ remain.
Both diagonality tests have succeeded. To match the two strictly
positive gains, we replace the ends by loops on the central VASS.
If the resulting VASS is wide, we construct a short run
(Proposition~\ref{prop:wide-centre}). Otherwise we find a bounded
linear form in each central SCC (Proposition~\ref{prop:nonwide-centre}).

\paragraph*{The two ends.}
Orient both ends towards the centre, reversing the right end.
At either end the inlet $\Vec{b}+P^*$ may be followed by a
$j$-rigid segment, with $j$ chosen separately on each side.
In this segment discard auxiliary constraints, encode only
$x_j$ and retain whole SCCs. On each one-sided native SCC use
a single interval $[0,H_j]\cap\ZZ$ covering the reference
readings. The sum $\Vec{g}$ of the inlet periods is positive
on the three live coordinates and zero on $j$. If~\eqref{eq:repetition-bounds}
holds at the centre itself, take a one-control segment with the
stored reading. An inlet is \emph{direct} if no segment intervenes
and its hybrid set alone specifies the admissible coefficient vectors.

Write $\Vec{w}$ for the segment output after the joining bridge,
including the stored coordinate. Its $j$-reading enables the
access word $\gamma$ on $\{j\}$. Translating the inlet by
$tm_\gamma\Vec{g}$ and executing $\gamma^t$ gives
$\Vec{w}+t\Vec{h}$ with $\Vec{h}\gg\Vec{0}$ by
Lemma~\ref{lem:access-four}. At a direct inlet take $\Vec{w}=\Vec{b}+P\Vec{\lambda}$ and use the same
formula for the full missing set $J$. In both cases the extra
inlet copies count towards the lift. The reference takes $t=0$.

The \emph{cost} of a run is its length in original transitions
plus the sum of the two returned coefficient counts. Each caller
checks its upper bound on the whole coefficient vector. For $\sigma\in\{L,R\}$
let $E_\sigma$ be the error in~\eqref{eq:source-error} at that end,
or zero without~\eqref{eq:repetition-bounds}. Put $E=E_L+E_R$.
Let the integer $N\ge2$ bound $\Size(\mathcal I)$, the sizes of the segments,
the stored values, bases, lengths and norms of the period lists,
access words and their gains, bridges and prescribed lower bounds.

\paragraph*{The sequential cones of the end segments.}
At end $\sigma\in\{L,R\}$ let $\mathcal V_{\sigma,1},\ldots,
\mathcal V_{\sigma,m}$ be the SCCs of the segment, in order.
Project $P$ and $\Vec{g}$ onto the three live coordinates and let
$C_i$ be the cone of the projected cycle effects in $\mathcal V_{\sigma,i}$. The possible homogeneous outputs through
$\mathcal V_{\sigma,i}$, ignoring fixed shifts, form
\[
 F_i=\SeqCone(P,C_1,\ldots,C_i),\qquad F_0=\Cone(P).
\]
We replace $F_m$ by an outer approximation $\widehat F$. At a
direct inlet we simply keep $P$.

For the approximation take one position per SCC and one simple
cycle per distinct effect on the live coordinates. This preserves
every $C_i$ and $F_i$. We will ensure positive counts on all edges
separately in the original SCCs.

Write $n$ for the number of input controls. Relabelling the stored
values by their negatives gives an encoding of $-x_j$ with nonnegative
cycle effects on this form. By Lemma~\ref{lem:encoded-cones}(1)
the simple-cycle effects have a structural bound $2\le A\le N$.
At fixed support the native SCCs at one end have disjoint controls,
including those of the suffix in Lemma~\ref{lem:band65}(2).
Restarting in the original SCC requires a support increase, of
which there are at most four per end. Thus the control counts
$n_i$ of the one-sided graphs sum to $O(n)$ over both ends.
We keep whole SCCs and project away a fixed coordinate per graph.
By Lemma~\ref{lem:encoded-cones}(2) the number of projected cycle
cones is at most $\kappa=1+\sum_i n_i(2n_i+1)=O(n^2)$.

\paragraph*{Choosing the precision.}
Let $r=\sum_{i=1}^k(|Q_i|+4)$ for the control sets $Q_i$ of
the central SCCs. This counts one incidence equation per control
and four balances per SCC, so $r=O(|\mathcal I|+1)$.
Fix $D_2=4(r+2)^2+12$ and $L=D_2+12$.
For each end with a segment, select both angular endpoints of
$F_m$ on every nonempty coordinate face. Apply Lemma~\ref{lem:alphabet65}
once to all selected endpoints, at most twelve in total.
Write $q_*$ for the common one-norm of
the inner vectors. The outer vectors have one-norm at most $H$,
and the paired directions after normalization differ by at most
$H^{-L}$ in one-norm, with
\[
 N\le H\le N^{d(L)},\qquad 1\le q_*\le N^{d(L)},\qquad
 d(L)=(2+A+L)^{c(1+\kappa^2)}\le\sbound .
\]
Indeed $\log_2 d(L)=c(1+\kappa^2)\log_2(2+A+L)$ is polynomially
bounded in $|\mathcal I|$. If both inlets are direct, take $H=N$ and $q_*=1$.

Use both outer integer vectors on each face as columns, even at
a tie. Keep the strictly positive extreme rays of $F_m$ exactly.
At its first appearance each comes from a single column of $P$
or a simple cycle by Lemma~\ref{lem:trace-geometry}\textup{(1)}.
There are at most $|P|+(2A+1)^3$ such columns.
Together these columns generate $\widehat F\supseteq F_m$.

\paragraph*{The augmented central VASS.}
At each end let $U$ list the outer columns with zero restored
on $j$, or the original periods at a direct inlet. Append the
access period $\Vec{h}$ to form $P'=(U,\Vec{h})$.
For the central VASS $\mathcal V_c$ put
\[
 \mathcal W=\mathcal V_c[+P'_L,-P'_R].
\]
The added loops are used only for the homogeneous equations.
Keep their indices distinct, including when $k=1$.

\paragraph*{The central equations.}
The number of equations depends only on the central SCCs.
For $\Vec{z}\in\QQ_{\ge0}^4$ let $\Vec{\eta}(\Vec{z})$ be zero
except for $\Vec{z}$ in the last four balance rows. Then
\[
 \Vec{z}\in\SeqCone(\mathcal W)
 \quad\Longleftrightarrow\quad
 M\Vec{u}=\Vec{\eta}(\Vec{z})\quad\text{for some }\Vec{u}\in\QQ_{\ge0}^s.
\]
Here $\Vec{u}$ consists of the original internal edge counts
$\Vec{f}_i$, the loop coefficients $\Vec{\mu}_L,\Vec{\mu}_R$
and the internal cut vectors $\Vec{x}_1,\ldots,\Vec{x}_{k-1}$.
Impose flow conservation on $\Vec{f}_i$ and the balances
\[
 \Vec{x}_{i-1}+\sum_e f_i(e)\Vec{\delta}(e)-\Vec{x}_i
  =\begin{cases}\Vec{0}&i<k,\\ \Vec{z}&i=k,\end{cases}
 \qquad
 \Vec{x}_0=P'_L\Vec{\mu}_L,\quad \Vec{x}_k=P'_R\Vec{\mu}_R,
\]
substituting the two end expressions. The equivalence follows
by decomposing nonnegative circulations into cycles.
The matrix $M$ has $r$ rows, norm at most $H$ and $s$ columns,
where
\[
 s\le N+4(k-1)+2\bigl(N+(2A+1)^3+7\bigr)\le H^{12}.
\]

\Needspace{7\baselineskip}
\subsubsection{The wide case}

Wideness lets us balance the two gains in $\mathcal W$.
To obtain a run between the original inlets, we must also
replace the added loops by runs through the two end segments.

\begin{proposition}\label{prop:wide-centre}
If $\mathcal W$ is wide, the two linear sets at the ends are joined
by a run of cost at most $N^q$ for some structural integer $q\ge1$.
Both endpoint coefficient vectors have nonnegative integer entries and satisfy
the prescribed lower bounds in~\eqref{eq:repetition-bounds}.
\end{proposition}

\begin{proof}[Proof of Proposition~\ref{prop:wide-centre}]
\emph{A small positive solution.}
Take a circulation positive on every internal edge of each $\mathcal V_i$ by summing cycles through
the edges. Use each added loop once. Increase the coefficient
of $\Vec{h}_L$ until all internal partial sums are strictly
positive. Write $\Vec{d}$ for the total effect.
Choose $t$ with $t\Vec{h}_R-\Vec{d}\ge\Vec{0}$. By wideness
this vector belongs to $\SeqCone(\mathcal W)$. Add its witnessing
circulations and then $t$ copies of $-\Vec{h}_R$ in the last
SCC. The internal sums remain strictly positive and the total
effect is zero. Thus $M\Vec{u}=\Vec{0}$ has a strictly positive
rational solution.

Scale to integers, subtract $\Vec{1}$ and apply
Lemma~\ref{lem:fixedrows}(1) to $M\Vec{v}=-M\Vec{1}$.
Adding $\Vec{1}$ back yields a positive integral solution with
\[
 \|\Vec{u}\|\le 1+r!H^r(rsH+s)\le H^{D_2}.
\]

\paragraph*{Recovering the two segments.}
At each end with a segment, let $\Vec{z}$ be the contribution
of the outer columns on the three live coordinates. An outer face
column $\Vec{y}_h$ with coefficient $u_h$ gives the normalized endpoint
$\widehat{\Vec{y}_h}$ weight $u_h\|\Vec{y}_h\|_1\in[1,H^{D_2+1}]$.
Distinct normalized endpoints on a face have distance at least
$H^{-2}$ since their denominators are at most $H$. For their
weights $\lambda,\mu$ we have
\[
 H^{-L}<\frac{H^{-2}}{2H^{D_2+1}}
 \le\frac{\min\{\lambda,\mu\}}{\lambda+\mu}H^{-2}.
\]
The inner endpoints lie on the outer segment. By
Lemma~\ref{lem:trace-interpolation} they are still distinct and
admit positive weights preserving the contribution of the pair.
If the outer endpoints coincide, both true endpoints coincide
with them and Lemma~\ref{lem:alphabet65} gives exact inner endpoints.

Divide the new weights by $q_*$ to use the inner integer vectors
as columns. Let $U_{\rm in}$ list these columns and the unchanged
strictly positive rays. Each inner column comes with an integer
solution of~\eqref{eq:cone-recurrence}. Each strictly positive ray
uses one inlet period or one cycle. At the entrance there are at
most $N$ coefficients and at each later position at most $(2A+1)^3$.
Thus the coefficient sum per position for each column is at most
$(N+(2A+1)^3)N^{d(L)}$.

Each distinct pair still spans its coordinate plane. Hence
$F_m\subseteq\Span(U_{\rm in})$ and
$\Vec{z}=U_{\rm in}\Vec{\alpha}$ for some $\Vec{\alpha}\gg\Vec{0}$.
Since $F_m$ contains the positive period sum $\Vec{g}$ on the live
coordinates, no row of $U_{\rm in}$ vanishes. Thus $\Vec{z}\gg\Vec{0}$.
In the original SCCs choose one simple cycle through each internal
edge. With $1+\lceil NA\rceil$ copies of every indexed inlet period,
all live cuts are strictly positive, since $\Vec{g}\gg\Vec{0}$ and
at most $N$ cycles contribute at most $A$ each in norm.
The output $\Vec{y}\in F_m$ has norm $N^{O(1)}$.

Write $\Vec{y}=U_{\rm in}\Vec{\beta}$. For large $t$,
$t\Vec{z}-\Vec{y}=U_{\rm in}(t\Vec{\alpha}-\Vec{\beta})\in\Cone(U_{\rm in})$.
Thus $\Vec{y}$ is a nonnegative combination of at most three independent
columns of $[\Vec{z}\mid -U_{\rm in}]$, necessarily using $\Vec{z}$.
Apply Cramer's rule to a nonsingular minor of these columns
of order equal to their number. Clearing its absolute determinant gives
\[
 v\Vec{z}=U_{\rm in}\Vec{\mu}+w\Vec{y},\qquad
 v,w\ge1,\quad \Vec{\mu}\ge\Vec{0},\qquad
 \max\{v,w,\|\Vec{\mu}\|\}\le6R^3
\]
with integral coefficients, where
$R=\max\{2,\|U_{\rm in}\|,\|\Vec{y}\|,\|\Vec{z}\|\}$.
Since $\Vec{\mu}$ has at most two nonzero entries,
$\|U_{\rm in}\|\le N^{d(L)}$ and
$\|\Vec{z}\|\le sH^{D_2+1}\le H^{D_2+13}$, the combined flow is
bounded by $N^{O((D_2+13)d(L))}$. The $w$ copies ensure positivity on every
edge, inlet coefficient and live cut.

Use $v=1$ at a direct inlet. Multiply the central solution by
$v_Lv_R$ and the two segment solutions by $v_R,v_L$,
respectively. This matches both ends, with all entries bounded
by $N^q$ for a structural $q$.

\paragraph*{A small affine solution.}
Return to the original edges and inlet periods. Restore the
fixed shifts and the prescribed entry and exit controls in
each SCC. In particular retain the first bridge at a cut
under~\eqref{eq:repetition-bounds}. The reference gives an integral solution of these affine
equations, with access counts zero and possibly signed inlet
coefficients under~\eqref{eq:repetition-bounds}.

In each end SCC choose a spanning tree of the underlying undirected
graph. Keep the other edge counts as free signed variables.
Summing incidence balances on one side of each tree cut determines
the tree counts integrally, with coefficients and constants in
$\{0,\pm1\}$. The stored coordinate is fixed at each control.
Eliminating the intermediate vectors therefore leaves only three
displacement rows per end in addition to the $r$ central rows.
All data have norm $N^{O(1)}$. Splitting signs and applying
Lemma~\ref{lem:fixedrows}(2) gives a solution of norm
$N^{O((r+1)^2)}$, also after back substitution since the end
graphs have size at most $N$.

\paragraph*{Executing the flow.}
Let $B$ bound the absolute entries of this affine solution and
let $B'$ bound the prescribed lower bounds and fixed-word debts.
Add $1+B+B'$ copies of the positive integral flow. Every internal
edge count is now positive, and the inlet coefficient vectors meet the lower
bounds. Each live boundary coordinate has rate at least one,
so its corrected value is at least $B'+1$, enough for every
fixed bridge. The stored coordinate keeps its reference value.

In each SCC take an Euler circuit of the homogeneous counts at
the entrance and an Euler trail of the corrected affine counts
from entry to exit. Balance and full edge support suffice, with
empty walks at isolated vertices. Add $\nu$ copies of the
homogeneous flow and execute the $\nu$ circuits before the trail.
For corrected entrance $\Vec{b}_{\rm in}$ and boundary rates
$\Vec{u}_{\rm in},\Vec{u}_{\rm out}$, after $a$ circuits the vector is
\[
 \Vec{b}_{\rm in}+(\nu-a)\Vec{u}_{\rm in}+a\Vec{u}_{\rm out}.
\]
It is at least $\nu$ on every live coordinate, including all four
in the centre by positivity at the internal cuts and of both access
periods. Take $\nu$ one greater than the maximum variation of a
circuit, trail or bridge. The stored readings enforce the guard on $j$.
For $t$ copies of $\gamma$ return $tm_\gamma$ additional copies
of each inlet period. Translate the segment and its bridge by
their sum, then execute $\gamma^t$. Reverse the right run.
The common multiplier preserves all joins. Each variation is
bounded by four times the length times the update norm. Summing
over $O(N)$ SCCs and including the extra inlet copies gives
cost at most $N^q$ after increasing $q$.
\end{proof}

\Needspace{10\baselineskip}
\subsubsection{The non-wide case}

When $\mathcal W$ is non-wide, separating a single missing unit
vector gives a dual vector for each central SCC. To encode the
resulting linear forms, we need bounds along the reference run.

\begin{proposition}\label{prop:nonwide-centre}
If $\mathcal W$ is non-wide, there is a structural integer $q\ge1$
such that each central SCC $\mathcal V_i$ admits a nonzero $\Vec{p}_i\in\ZZ^4$
of norm at most $N^q$ satisfying
\[
 \Inner{\Vec{p}_i,\Eff(\theta)}\ge0,\qquad
 |\Inner{\Vec{p}_i,\Vec{x}}|\le N^q(1+E)
\]
for every cycle $\theta$ of $\mathcal V_i$ and every reference configuration
in $\mathcal V_i$ with vector $\Vec{x}$.
\end{proposition}

\begin{proof}[Proof of Proposition~\ref{prop:nonwide-centre}]
\emph{Separating a missing unit vector.}
Since the unit vectors generate $\QQ_{\ge0}^4$, some $\Vec{e}_a$
lies outside $\SeqCone(\mathcal W)$.
By Farkas' lemma applied to $M\Vec{u}=\Vec{\eta}(\Vec{e}_a)$,
$\Vec{u}\ge\Vec{0}$, there is a vector $\Vec{y}$ with
\[
 M^\top\Vec{y}\ge\Vec{0},\qquad
 \Inner{\Vec{y},\Vec{\eta}(\Vec{e}_a)}<0 .
\]
Normalize the last inner product to $-1$, split free variables
and multiply a vertex by its absolute basis determinant. Minors
of order at most $2r$ give an integral witness of norm at most
$2(2r)!\,H^{2r}\le N^q$ for a structural $q$.

Let $\Vec{p}_i$ be the four multipliers of balance $i$. The cut
columns give $\Vec{p}_i\le\Vec{p}_{i+1}$. Thus all are nonzero since
\[
 \Vec{p}_1(a)\le\cdots\le\Vec{p}_k(a)
 =\Inner{\Vec{y},\Vec{\eta}(\Vec{e}_a)}<0.
\]
Summing the edge inequalities around a cycle cancels the incidence
terms and gives $\Inner{\Vec{p}_i,\Eff(\theta)}\ge0$.

\paragraph*{Bounding the inner products.}
Consider a reference subpath with one vector per SCC, nondecreasing
along the subpath and nonnegative on the respective cycle cones.
If their norms are at most $P_*$, the final inner product is at
least the initial one minus $RP_*$. Here $R\le N^{O(1)}$ bounds
the total $\ell_1$-variation of the bridges and one simple path
per visited SCC. Indeed, switching vectors at a nonnegative cut
cannot decrease the value. Erasing cycles from each visit can
only decrease its contribution, leaving the simple paths.

At an end $\sigma$ with a segment take $\Vec{p}_1$ on the left
and $-\Vec{p}_k$ on the right. The live part $\Vec{\ell}$ of
this vector is nonnegative on
$\widehat F$ by the loop columns, hence on $F_m$. Writing $C^*$
for the nonnegative dual cone, we have
$F_i^*=(F_{i-1}^*\cap C_i^*)+\QQ_{\ge0}^3$.
Working backwards gives
\[
 \Vec{\ell}\ge\Vec{\ell}_m\ge\cdots\ge\Vec{\ell}_0,\qquad
 \Vec{\ell}_i\in C_i^*\ (1\le i\le m),\qquad
 P^\top\Vec{\ell}_0\ge\Vec{0}.
\]
Since $\Inner{\Vec{\ell}_0,\Vec{g}}\ge0$ and $\Vec{g}\ge\Vec{1}$,
we have $\|\Vec{\ell}_i\|\le\|\Vec{\ell}\|\|\Vec{g}\|_1$
without clearing denominators. Extend $\Vec{\ell}_0$ by zero on $j$.
Under~\eqref{eq:repetition-bounds} apply~\eqref{eq:source-error}
before the first bridge. Otherwise $\Vec{\ell}_0$ is nonnegative
on all periods and the reference lies in the underlying linear set,
so the base suffices.
The subpath estimate now gives for the live output $\Vec{z}$
\[
 \Inner{\Vec{\ell},\Vec{z}}\ge
 -(E_\sigma+\|\Vec{b}\|_1+R)\|\Vec{\ell}\|\|\Vec{g}\|_1.
\]
The stored readings and joining shifts cost only $N^{O(1)}$
times the dual norm. At a direct inlet the loop columns give
nonnegativity on the periods, so the base suffices. Since the reference uses no access
copies, applying the same estimate to the central prefix and
suffix at $\Vec{x}$ gives
\[
 \Inner{\Vec{p}_1,\Vec{w}_L}-RP_*
 \le\Inner{\Vec{p}_i,\Vec{x}}
 \le\Inner{\Vec{p}_k,\Vec{w}_R}+RP_*,
 \qquad P_*=\max_i\|\Vec{p}_i\|.
\]
The two oriented endpoint bounds give the claim after increasing $q$.
\end{proof}

\subsection{Completing the proof of Lemma~\ref{lem:stop60}}\label{sec:link60}

The run of Proposition~\ref{prop:wide-centre} still has to lift
through the removed prefixes and suffixes. The difficulty is to choose the coefficient bounds
\emph{before} seeing that run. We first count the reductions between
support increases, then use induction to choose the bounds. If the
ends meet or the centre is non-wide, we encode the bounded forms
along the reference run once, at the end.

\subsubsection{Counting reductions at fixed support}\label{sec:recursive-bounds}

Let $n$ count the input controls and $r$ count missing coordinates
at the two inlets separately, so $0\le r\le8$. In reductions
without~\eqref{eq:repetition-bounds}, retain the old periods
as translations. Only a retained support increase decreases $r$.

Split each native visit into portions as specified below. Count a
removal together with its bridge and any immediate increasing cycle
as one calculation, including removals used only to bound an error.
Count the remaining tests and the choice of a cut once per portion.

\begin{lemma}\label{lem:local-calculations}
For fixed supports and exponent $D$ in Appendix~\ref{sec:59-direction},
the two scans together process $O(n)$ portions of native visits
and perform $O(n\log_2(D+2))$ calculations before an increase
or termination.
\end{lemma}
\begin{proof}[Proof of Lemma~\ref{lem:local-calculations}]
Count a visit in \textup{(B2)} once. In \textup{(B1)} count $\pi_1 e$
once and treat the SCCs of $\pi_2$ as in \textup{(B3)}.
Their control sets are disjoint by Lemma~\ref{lem:band65}.
In a one-sided SCC with a negative $j$-cycle, count the whole visit
as one portion, regardless of the number of SCCs after encoding.
If all cycles preserve $x_j$, each control has at most one copy
at the given entrance reading. Count each surviving SCC separately.
Restarting in the original SCC requires an increase. Thus an input
SCC $\mathcal V_\ast$ contributes at most $1+|Q_\ast|$ portions per end, including
partial visits, where $Q_\ast$ is its control set. Summing gives
at most $2n$ per end.

With two supported coordinates count the direct scan of
Appendix~\ref{sec:missing-pair} once up to an increase or a meeting.
With full live support we extend the $j$-rigid segment by whole
visits. A stopped end waits. If its proposed access word loses its
SCC, discard the word at the meeting. Otherwise test the nonempty
centre once. By Appendix~\ref{sec:end-rigid} a negative $j$-cycle
requires at most $6(\lceil\log_2(D+2)\rceil+2)+14$ removals per
portion. All other portions require at most one. This proves both
bounds.
\end{proof}

\subsubsection{Choosing the coefficient bounds}\label{sec:degree65}

A call starts with the remaining interval and its two inlets,
including any $j$-rigid segments and access words as in
Appendix~\ref{sec:central-interval}. Internal replacements preserve
both endpoint configurations. The scale $N$ bounds $\Size(\mathcal I)$,
graphs, encoded coordinate ranges, constraints, bases, period lists,
weights, residues, guards, access words, gains, prescribed lower bounds
and the number and total length of bridges. It excludes intermediate
reference vectors, pending upper bounds
and errors in~\eqref{eq:source-error}. After a support increase
keep the actual cut and discard auxiliary constraints on the
unprocessed side. Under~\eqref{eq:repetition-bounds} all three
live coordinates are supported. Keep the signed representation
and error until a meeting or the central test. Neither the error
nor the pending cap enters any later scale.

\Needspace{7\baselineskip}
\begin{proposition}\label{prop:recursive-bound}
There exist a polynomial $p_0$ and structural integers
$2\le\delta_0\le\cdots\le\delta_8$ such that every call with $r$
missing coordinates at scale $N\ge N_0=2^{2^{p_0(|\mathcal I|)}}$
returns a run or stops at a meeting or a non-wide centre.
All scales and new errors in the call and its continuations,
and the cost of a returned run, are at most $N^{\delta_r}$.
Each lift meets its coefficient conditions.
\end{proposition}
\begin{proof}[Proof of Proposition~\ref{prop:recursive-bound}]
Induct on $r$. Fix a structural integer $Q\ge2$ dominating
the local cost and small-base exponents, both lower-threshold
exponents $a'$, the constant $S$ in the forward estimate below
and the exponents in Propositions~\ref{prop:wide-centre}
and~\ref{prop:nonwide-centre}. These bounds are independent of $D$.
At $r=0$ the ends meet or we apply one of these propositions.
Take $\delta_0=Q$.

\paragraph*{Choosing the caps.}
For $r>0$ put $d=\delta_{r-1}$, $d_0=1+Qd$ and $D=Q(1+d_0)$.
Before each test choose the applicable cap at its local scale $X$,
\[
 U_{\rm rep}=\lfloor X^{d_0}\rfloor-1,\qquad B=\lfloor X^D\rfloor .
\]
For~\eqref{eq:repetition-bounds} take $X$ at the start of the
portion. For Lemma~\ref{lem:prefix-plane} take it at removal, after
encoding the bounded coordinates and allowing for any immediate
increasing cycle, before choosing the approximation. Include
earlier retained changes on both sides.

In the first case the data passed to the continuation have scale
at most $X^Q$ independently of $D$. This follows from
Lemma~\ref{lem:plane-lift} in rank two and the constructions of
Lemmas~\ref{lem:neutral-correction}, \ref{lem:empty-fee}
and~\ref{lem:neutral-cost} in rank three. In the latter case the
lift starts at $S_0$. Its cost includes the reserves, residue
copies, rounding and correction. Any bypassed removals supply only
the reference error. In the second case the same scale bound holds
for the small base, including the bridge and any immediate gain.
Keep old and designated columns separate and merge other equal
new columns of unit weight. There are at most $(1+\|R\|)^4$
distinct new vectors, and a merged count can be returned to one index.

For either capped construction, an increase leaves at most $r-1$
missing coordinates. If the continuation returns a run, its
lower bounds under~\eqref{eq:repetition-bounds} hold by
Proposition~\ref{prop:wide-centre}, since that inlet was retained.
For the upper bounds, induction gives $M\le(X^Q)^d$ for the total
returned count. Thus
\[
  1+M\le X^{d_0},\qquad X^Q(1+M)^Q\le X^D.
\]
The first bound includes pure periods and access copies. Both
lower thresholds fit since $d_0\ge a'+1$. The second bound covers
the lift and, for a small base, the copies for the bridge and
increasing cycle by Appendices~\ref{sec:prefix-four}
and~\ref{sec:access-four}. A large base imposes no new cap.
Without an increase, eliminate the new weight bound by the
singleton or ray construction of Appendix~\ref{sec:prepare-four}
($B\ge p_z$), or use Appendix~\ref{sec:missing-pair} for two
supported axes. Count all old translations at the preceding cut.

\paragraph*{Forward estimates.}
Let $R_r$ be the bound of Lemma~\ref{lem:local-calculations} on the
number of calculations, including the terminal one. Put
$K=2Q(1+D)^2$. At scale $X$ the next scale and each new error
are bounded by $X^K$.
Indeed~\eqref{eq:factor65} and Lemma~\ref{lem:plane-count} bound
the growth over a whole group of visits by $X^{S(1+D)}$,
with $S$ enlarged by a fixed power to include encoding and
the immediate cycle. At the resulting scale $Z\le X^{S(1+D)}$
even the large base is bounded by
\[
 Z^Q(\lfloor Z^D\rfloor+1)
 \le X^{S(1+D)(Q+D+1)}\le X^K .
\]
Here $S\le Q\le D$. The same estimates bound the reference coordinates used
in~\eqref{eq:source-error}, omitting the axis with a retained pure
period when present. Count the entire encoding before selecting
its SCCs, including restarts and fixed bridges. A genuine removal passes on the resulting
scale. An alternative lift uses the original scale of its portion.

Hence $Y=N^{K^{R_r}}$ bounds all these data up to the next increase
or termination. This estimate is made after choosing the caps.
The scans terminate by Lemma~\ref{lem:local-calculations} and the
strict decrease of $r$ at a retained increase.

\paragraph*{Lifting back.}
Induction or the terminal estimate now gives $Y^d$ for all further
scales, new errors and any returned run cost. Each actual lift is
performed once, at the reduction that introduced its coefficients.
By Lemmas~\ref{lem:prefix-plane}, \ref{lem:plane-lift}
and~\ref{lem:neutral-cost}, if the current cost is at most $Y^e$,
the cost after lifting is at most
\[
 Y^e+2Y^Q(1+Y^e)^Q\le Y^{1+Q(2+e)}\qquad(Y\ge3).
\]
Since $1+Q(2+e)\le(1+3Q)e\le Ke$ for $e\ge1$, at most $R_r$ lifts
give $Y^{dK^{R_r}}\le N^{\delta_r}$, where $d\le K$ and
\begin{equation}\label{eq:call-bound}
 \delta_r=K^{2R_r+1}.
\end{equation}
The same bound covers the scales and errors even when no run is
returned. If $\log_2 d$ is polynomial in $|\mathcal I|$, so are
$\log_2 D$, $\log_2 K$, $R_r$ and hence $\log_2\delta_r$.
There are at most eight increases. Choose $p_0$ last so that $N_0$
dominates every $D+2$ and the thresholds in
Appendix~\ref{sec:59-direction}, including $2^{\sbound}$.
No exponent above depends on $N_0$.
\end{proof}

\Needspace{13\baselineskip}
\subsubsection{The reduced instance}\label{sec:finish-reduction}

\reductionFromBothEnds*

\begin{proof}[Proof of Lemma~\ref{lem:stop60}]
Apply Proposition~\ref{prop:recursive-bound} at the prescribed
endpoints with $N_0\ge\Size(\mathcal I)$ and put $Z=N_0^{\delta_8}$.
Any returned run has length at most $Z$. It remains to construct
$\mathcal I'$ when the ends meet or the centre is non-wide.
Let $a\ge1$ be the structural exponent of Proposition~\ref{prop:nonwide-centre}
and put $H=Z^a(1+2Z)$.

\paragraph*{Encoding the bounded forms.}
By Lemma~\ref{lem:local-calculations}, the at most nine successive
pairs of supports give $O(n)$ portions in total. Make a fresh copy
for each portion, including after a restart. Discard the auxiliary
loops, residues and coefficient conditions.
\begin{itemize}[nosep]
\item In the direct scan with two supported coordinates, in \textup{(B2)}
and on the nonempty initial prefix of \textup{(B1)}, encode both
bounded coordinates. This leaves dimension at most two.
\item In \textup{(B3)} and on the suffix of \textup{(B1)}, encode
$-x_j$ in the negated interval. All cycles have nonpositive
$j$-effect. For the suffix use the subgraph of Lemma~\ref{lem:band65}(2)
even if a later cut restarts in the original SCC.
\item In each central SCC encode the form of Proposition~\ref{prop:nonwide-centre}
in $[-H,H]\cap\ZZ$. At the central scale $X_c\le Z$ the absolute
readings are at most $X_c^a(1+E_L+E_R)\le H$, since the prescribed
endpoints have no incoming errors and both new errors are at most $Z$.
\end{itemize}

In the last two cases the encoded form is nonnegative on all
cycle effects. Reversing the right end replaces
$\Vec{\alpha},[l,u]$ by $-\Vec{\alpha},[-u,-l]$ via
$q_h\mapsto q_{-h}$, preserving this property. A coordinate becomes
rigid only if $\Vec{\alpha}=c\Vec{e}_i$ with $c\ne0$. Its value is
$h/c$, so preprocessing intersects the interval with $\{h:ch\ge0\}$,
again an interval.

From each encoding take the sequential sub-VASS selected by the
reference run, retaining all internal transitions of each selected
SCC even on partial visits. Each encoding of a single form thus
gives one three-dimensional segment. Including the at most $n$
central SCCs gives $O(n)$ segments.

\paragraph*{Joining the segments.}
Keep each bridge and its guard, including $e$ in
Lemma~\ref{lem:band65} when present. At a shared cut connect the
two copies by a zero edge and retain both sets of constraints.
Assign the private controls of each fixed path to the segment on
its left, or to the right if there is none on the left. Propagate
the readings along the path, backwards in the latter case.
These controls lie on the reference and on no cycle. For a lone
fixed path propagate all four coordinate readings from the initial
vector, giving dimension zero. One control suffices for the empty
path. The reference is a witness. Forgetting copies and erasing
auxiliary zero edges gives the projection in \textup{(3)}.

\paragraph*{Size.}
The coordinate bounds are at most $Z$. Each original control or
transition has at most $\max\{(2Z+1)^2,2\lfloor H\rfloor+1\}
=O(Z^{a+1})$ copies per encoding. Since $\Size(\mathcal V)\le Z$
and updates are unchanged, the $O(n)$ encodings contribute
$O(nZ^{a+2})$ to $\Size(\mathcal I')$. Each of the $O(n)$ joining
paths has at most $Z+1$ edges of update norm at most $Z$ and
contributes $O(Z^2)$.
Along its at most $Z$ original transitions a reading changes by
at most $4Z^{a+2}$ since the defining vector has norm at most $Z^a$.
Thus $n\le Z$ gives a common bound $Z^{a+4}$ on the instance size
and constraint norms for sufficiently large $N_0$.

Choose a polynomial $f$ with nonnegative integer coefficients so
that $f(|\mathcal I|)$ bounds the number of segments and
\[
 \log_2\log_2(Z^{a+4})=p_0(|\mathcal I|)+\log_2\delta_8+\log_2(a+4).
\]
This is possible since $\delta_8$ and $a$ are structural.
The hypothesis now excludes a returned run.
\end{proof}

%% file: appendices/D-Flows.tex
\Needspace{8\baselineskip}
\section{Proof for Section~\ref{sec:homogeneous}}\label{app:homogeneous}

Appendix~\ref{sec:ratesX} proves Proposition~\ref{prop:rates69}.
Its estimate for a single strict inequality also bounds the
separating certificates in the proof of Theorem~\ref{thm:coupled-price}
in Appendix~\ref{sec:priceX}. Appendix~\ref{sec:flow-traversal}
proves the compression used in Corollary~\ref{cor:flow-vass} and
bounds the accumulated dual values along a run.
The proofs of Lemma~\ref{lem:flow-separation} and
Corollary~\ref{cor:flow-vass} appear in Sections~\ref{sec:ordered-duals}
and~\ref{sec:flows-vass}, respectively.

In Appendices~\ref{sec:ratesX} and~\ref{sec:priceX} we assume
the bounds~\eqref{eq:flow-bounds} on the matrix $D$.
Here $\mathcal P_3$ consists of all positions in blocks of rank three
and $\mathcal E\subseteq\mathcal P_3$.
\[
 \uniformFlowAssumptions
\]
Put $b=\lceil\log_2 B\rceil$ and
\[
 L_\nu=(2+a_0+k)^{(k+1)^\nu}(1+b),\qquad
 s_0=(2+a_0+k)^{(k+1)^C}.
\]
The index $\nu$ denotes an absolute constant. Multiplying $L_\nu$
by $(2+a_0+k)^{(k+1)^{O(1)}}$ only requires increasing $\nu$ by
an absolute constant. This keeps the dependence on $1+b$ linear.

\subsection{Small integral solutions}\label{sec:ratesX}

By additivity it suffices to satisfy one strict inequality at a
time. We propagate the possible prefixes from the left and the
possible suffixes from the right up to the position of this inequality.
Lemma~\ref{lem:facet-traces} controls the changes of direction within
a block and Lemma~\ref{lem:gate69} the intersection at a common cut.
Lemma~\ref{lem:uniform-single-mark} then matches the two sides.

Omit the block index. Within a block the equations are
\begin{equation}\tag{H}\label{eq:within-block}
 \Vec{x}_j=\Vec{x}_{j-1}+\Vec{c}_j,\qquad
 \Vec{c}_j\in C_j,\qquad \Vec{x}_{j-1},\Vec{x}_j\in K
 \quad(1\le j\le m).
\end{equation}
Starting from a cone $F_0\subseteq E^-$, the possible prefixes form
$F_j=(F_{j-1}+C_j)\cap K$. At the \emph{gate} between blocks $i$
and $i+1$ intersect the last cone with $G_i=E_i^+=E_{i+1}^-$,
using the same gate coefficients on both sides. For suffixes reverse
the order and negate the increments. Write
$\widehat F=\{\Vec{x}\in F_{\RR}:\|\Vec{x}\|_1=1\}$.

\Needspace{8\baselineskip}
\subsubsection{Endpoint decompositions in three-dimensional cones}\label{sec:facets}

Fix $D_i$ of rank three and write $W=\Span(D_i)$ and
$K=W\cap\QQ_{\ge0}^4$. Since $\Span K=W$, the section $\widehat K$
is a polygon with at most four edges. For an edge $E$ consider an
endpoint $\Vec{v}$ of $\widehat F_j\cap E$ in the open segment
$\operatorname{relint}E$. As in Appendix~\ref{sec:trace-faces},
decompose its ray backwards until reaching a vertex of $\widehat K$,
an entrance ray or a direction supplied by increment columns alone.

The basis of $W$ can have norm $B$. To keep the exponent linear
in $b$, we compute successive changes of facet in the original
coordinates. We group pairs of changes as in
Appendix~\ref{sec:alphabet65}, shrinking the ranges below to
respect the endpoints of $E$.

\Needspace{7\baselineskip}
\begin{lemma}\label{lem:facet-traces}
Each such decomposition has at most $c(1+k^2)$ groups and at most
$a_0^c(1+b)$ nontranslation pairs outside them. For a string of changes between
facets with $q$ nontranslation pairs, the prefix bound~\eqref{eq:cone-prefix}
on the maps, their inverses and the increment coefficient forms is
\[
                 2^{a_0^c(1+b+q)}
\]
for an absolute constant $c$.
\end{lemma}
\begin{proof}
\emph{Changes of facet.}
At a point in $\operatorname{relint}E$ only one independent
facet equation is tight in $W$. The perturbation in
Lemma~\ref{lem:trace-geometry} thus needs at most two generators.
Skip an inherited ray. Two new columns suffice for an exact cancellation.
Otherwise an old ray and a column $\Vec{r}$ exhaust a positive
coordinate. An old ray in $\operatorname{relint}K$ comes from
$F_0$ or one earlier column by the same perturbation with no tight
equation. It remains to consider changes between distinct edges.

For a change from $x_i=0$ to $x_j=0$ we have $r_j<0<r_i$ and
$T\Vec{y}=\Vec{y}-\Vec{r}y_j/r_j$. This maps the first edge plane
isomorphically onto the second, since its kernel is $\QQ\Vec{r}$.
Start at the final endpoint and proceed backwards. Take a supporting
vector $\Vec{p}^+$ vanishing at the output
endpoint with opposite signs at the two vertices of its edge.
Orient it to be nonnegative on the interval and add a sufficiently
large multiple of the inward normal to cover all other generating rays.
As in~\eqref{eq:face-order}, polyhedral duality gives
\[
 \Vec{p}^-=T^\top\Vec{p}^+,\qquad
 \Inner{\Vec{p}^-,F_{\ell-1}+C_\ell}\ge0,\qquad
 \Inner{\Vec{p}^+-\Vec{p}^-,K}\ge0
\]
at position $\ell$. Indeed the facet term vanishes on the output
plane and the other summand annihilates $\Vec{r}$.
The restriction of $\Vec{p}^-$ to the input plane is nonzero and
vanishes at the input ray, so its edge also has opposite signs.
This identity preserves the two sides of an endpoint under
positive normalization.

Propagate $\Vec{p}^-$ backwards, leaving it unchanged at skipped
positions. In forward order vertex evaluations are nondecreasing
and change sign class at most eight times in total. For fixed signs at most two
edges have opposite signs at their ends, since a line can cross the
relative interiors of at most two edges of a convex polygon. These edges
therefore alternate. Choose a coordinate $f$ independent of $x_i,x_j$
on $W$. On $x_i=0$ put $\xi=x_j$, $t=f/\xi$, interchanging $i,j$
on the other facet. Then
\[
 \xi'=(-r_i/r_j)\xi,\qquad
 t'=\frac{t-f(\Vec{r})/r_j}{-r_i/r_j}.
\]
The coefficient of $f$ in the supporting form is nonzero and
unchanged. Every competing column with the same two strict signs
gives a formal output of nonnegative evaluation under $\Vec{p}^+$,
since $\Vec{p}^-$ is nonnegative on the entire increment cone.
Thus the chosen ratio minimizes or maximizes according to the sign
of that coefficient, even among formal outputs outside the edge.
Nesting gives monotonicity on returns to one edge.

\paragraph*{Counting the groups.}
Pair successive changes within each sign pattern, omitting pairs
fixing the true ratio. Let $2\le A_*\le a_0^{O(1)}$ bound the
coefficients of the half-steps, pairs and inverses, both as affine
maps and as matrices. The preceding extremum property gives exactly
the envelopes of Lemma~\ref{lem:trace-types}. With $A_*$ in place
of $B$ there are $O(1+k^2)$ groups and $a_0^{O(1)}$ individual
moves, including the exceptional positions.

We must also respect the ends of each edge. For each half-step
intersect the input ratio interval with the inverse image of the
output interval. Use $z(t)=t/(1+t)$, $z(\infty)=1$, so normalized
distance in $(\xi,f)$ is $2|\Delta z|$. In this coordinate distinct
endpoints of these domains, nonnegative centres, $0$ and $1$ are
separated by $(Ba_0)^{-O(1)}$ by minors. Choose
$\gamma=(Ba_0)^{-O(1)}$ below one sixteenth of this separation,
the old radius and $1/(16(4A_*^2+5))$.
In the $t$ coordinate shrink the bounded groups to radius $\gamma$
and start the upper range at $R=1/\gamma$.
This does not split a group by monotonicity. It discards at most
$O(A_*\log(1/\gamma))$ nontranslations per group by the geometric
factors in Lemma~\ref{lem:trace-types}, plus at most two crossings.
Keep translations in the intervening strings. There are also at most
$A_*^{O(1)}$ original groups, giving the stated count.

For a contraction towards $\tau$, an inner input within $\gamma/4$
in $z$ lies within $2\gamma$ of $z(\tau)$ and on the approach side
by order. Every first half-step is legal there, even if a boundary
equals the centre. The pair ends between its input and $\tau$.
For increasing ratios above $R$ the same error gives an inner
ratio at least $R/2$. All relevant domains extend to infinity
and the pairs increase there. Thus the truncations in
Lemma~\ref{lem:trace-formal} remain valid.

\paragraph*{Prefix bounds.}
A pair $t\mapsto\alpha t+\beta$ acts on $(\xi,f)$ by
$\bigl(\begin{smallmatrix}1/\alpha&0\\ \beta/\alpha&1\end{smallmatrix}\bigr)$.
Apply Lemma~\ref{lem:trace-budget} and the half-step calculation
of~\eqref{eq:cone-prefix}. In particular a fixed power of
$\operatorname{lcm}(1,\ldots,a_0)$ clears the additional divisors in $-\xi/r_j$
or $-\xi/r_i$. The fixed maps to the original coordinates and
to the two extreme-ray coordinates on each facet have coefficient
bound $(Ba_0)^{O(1)}$ by minors. Include each denominator once
per sign pattern. There are constantly many unpaired changes and
$\log_2(2+m)\le a_0$, proving the bound including a common
denominator for all prefixes.

As in Lemma~\ref{lem:trace-formal}, apply the normalized error
estimate once per whole prefix, testing both extreme-ray coordinates
even at half-steps. If an outer coordinate is zero, the true point
is on the positive side and the inner point is on that same side by order.
For nonzero coordinates the basis changes, separation and the
tolerance $\gamma/4$ cost only an extra factor $(Ba_0)^{O(1)}$
in the reciprocal precision.
\end{proof}

\Needspace{8\baselineskip}
\subsubsection{Transferring a cone through a gate}\label{sec:rate-transfer}

At a gate we approximate $\widehat{F\cap G}=\widehat F\cap\widehat G$.
A solution up to a cut includes all preceding coefficients and cut
vectors. Its bound includes the coefficient sum at each position
as in Section~\ref{sec:ordered-systems}.

\begin{definition*}
For $\epsilon\ge0$ and integers $2\le H\le J$, an
\emph{$(\epsilon,H,J)$-approximation} of $\widehat F$ consists of
a finite set $X$ of rational points and closed intervals with rational
endpoints, all in the unit simplex, such that
\[
 \widehat F=\operatorname{conv}\Bigl(X\cup\bigcup_{i=1}^n I_i\Bigr),
 \qquad I_i^{\rm in}\subseteq I_i\subseteq I_i^{\rm out}.
\]
\begin{enumerate}[nosep,label=\textup{(\roman*)}]
\item Corresponding inner and outer endpoints are at one-norm
distance at most $\epsilon$. They coincide if the outer endpoint lies in $I_i$.
\item The points of $X$ and the outer endpoints have coefficient bound $H$.
\item For each point $\Vec{v}$ of $X$ or endpoint of an inner interval,
there is an integral solution bounded by $J$ ending at $q\Vec{v}$
for some $q\in[J]$.
\end{enumerate}
Singletons are allowed. For the empty section take $X=\varnothing$ and $n=0$.
\end{definition*}

\Needspace{7\baselineskip}
\begin{lemma}\label{lem:gate69}
Let $\dim\Span G\le2$ and let the gate columns have coefficient
bound $H$. For some integer $c$ depending only on the dimension,
if $\epsilon<H^{-2c}$, an $(\epsilon,H,J)$-approximation of $\widehat F$
yields an $(H^c\epsilon,H^c,J^c)$-approximation of $\widehat{F\cap G}$.
If nonempty, this section is represented by one interval with
$I^{\rm out}\subseteq\widehat G$.
\end{lemma}
\begin{proof}
Let $I=\widehat F\cap\widehat G\ne\varnothing$.
In dimension $d$, each endpoint of $I$ is a convex combination
of at most $d$ points of $X$ or true endpoints by Carath\'eodory.
Expand the latter in their outer pairs. Let $Y$ be the union of
the two positive supports, keeping the labels of each pair.
A lone retained endpoint is exact, as are coincident endpoints.
Then $|Y|\le4d$ and
\[
        I\subseteq I^{\rm out}=\operatorname{conv}(Y)\cap\widehat G.
\]
Use the at most two endpoints of $\widehat G$, each a normalized
gate column. Fixed-order minors give representations of both outer
endpoints on both sides with coefficient bound $H^{O(1)}$.
Choose $\Vec{w}\in I^{\rm out}$ maximizing the minimum weight on $Y$.
Averaging the original representations gives a positive minimum.
A basic optimum thus has all these weights at least $H^{-a}$ for
an integer $a=a(d)$.

\emph{Replacing outer endpoints.}
Let $\delta\le\epsilon$ be the largest one-norm gap between retained
outer endpoints and their inner counterparts, zero if none remain.
By \textup{(ii)--(iii)}, $\ndsize{\delta}\le J^{O(1)}$.
For both endpoints $\Vec{v}$ of $I^{\rm out}$ take
\[
 \eta=H^{a+3}\delta,\qquad
 \Vec{v}'=(1-\eta)\Vec{v}+\eta\Vec{w}.
\]
For $c\ge a+4$ this map preserves order and moves each end by at most
$2\eta\le H^c\epsilon$. If $\delta>0$, each retained weight is at least
$H^3\delta$. Hence for every distinct pair with weights $\lambda,\mu$,
\[
 \min\{\lambda,\mu\}>H^2\delta(\lambda+\mu)
\]
since $\lambda+\mu\le1$. The separation is at least $H^{-2}$, so
Lemma~\ref{lem:trace-interpolation} replaces each pair by its inner
endpoints without changing $\Vec{v}'$. For $\delta=0$ no replacement
is needed. These images delimit the inner interval.
If $\Vec{v}\in I$, repeat using only the support from its original
representation in $I$, fixing $\Vec{w}=\Vec{v}$ in the maximization.
Taking $\Vec{v}$ itself as inner endpoint can only enlarge the interval.

\emph{Clearing denominators.}
Use the same convex combination on the gate side, dividing each
weight by the one-norm of its original column. Both blocks use
these coefficients. By minors and the
\hyperref[par:interpolation-cost]{interpolation formula}, all
weights $w_i=a_i/b_i$ in lowest terms have coefficient bound $J^{O(1)}$.
Take $q_i$ from \textup{(iii)}, using $q_i=1$ for explicit columns.
There are constantly many terms, so $Q=\prod_i b_iq_i\le J^{O(1)}$.
Taking $Qw_i/q_i$ copies of each integral solution gives the required
multiple with bound $\sum_i(Qw_i/q_i)J\le J^{O(1)}$, including every
position sum. Increasing $c$ proves the result.
\end{proof}

\Needspace{8\baselineskip}
\subsubsection{A single strict inequality}\label{sec:large-space}

We now match the two sides for just one strict condition, possibly at an exterior end.

\begin{lemma}\label{lem:uniform-single-mark}
Consider~\eqref{eq:ordered-rate-matrix} under~\eqref{eq:flow-bounds}
with the exterior conditions of Proposition~\ref{prop:rates69}.
If $|\mathcal L|+r=1$ and a rational solution exists, there is an
integral solution with
\[
 \max\Bigl\{\|\Vec{\lambda}\|,\ \max_{i,j}\|\Vec{x}_{i,j}\|,\
                 \max_{i,j}\|\Vec{\lambda}_{i,j}\|_1\Bigr\}
       \le 2^{L_\nu}
\]
for an absolute $\nu$.
\end{lemma}
\begin{proof}
Fix a rational solution and, for a positive subset sum, choose
one positive summand. We propagate~\eqref{eq:within-block} from
both ends with the strict inequality weakened to nonnegativity.

\paragraph*{Matching the two cones.}
At either exterior end write the vector as $\sum_h\mu_h\Vec{v}_h$
in the given columns. The condition becomes
$\sum_h\mu_h\Inner{\Vec{u},\Vec{v}_h}=z$, with $z=0$ for equality
and $z\ge0$ otherwise. By minors the cone of nonnegative solutions
of this one equation has primitive generators of support at most
two and norm $B^{O(1)}$. Their images generate the initial cones.

Let $F_{\rm L},F_{\rm R}$ be the cones obtained from the left
and right, respectively. For a selected increment column $\Vec{v}$
at $(i,j)$ stop immediately before and after it and solve
\[
 \Vec{x}_{\rm L}+\lambda\Vec{v}+D'_{i,j}\Vec{\mu}
       =\Vec{x}_{\rm R},\qquad
 \Vec{x}_{\rm L}\in F_{\rm L},\quad \Vec{x}_{\rm R}\in F_{\rm R},
 \quad \lambda>0,\quad\Vec{\mu}\ge\Vec{0},
\]
where $D'_{i,j}$ omits only the selected index.
For a cut coordinate equate the vectors and require that coordinate
positive. At a gate match both vectors to the same combination of
gate columns before intersection, requiring the selected gate weight
to be positive if specified. For an exterior coefficient or
slack select one generator contributing positively to it and require
its weight to be positive. Keep any selected column explicit,
even if zero. Let $H$ bound all explicit columns, including the
exterior generators and their images, in coefficient size.

\begin{claim*}
Suppose $\widehat F_{\rm L}$ and $\widehat F_{\rm R}$ admit
$(\epsilon,H,J)$-approximations. For some absolute integer $c$, if
$\epsilon<H^{-c}$, a rational match implies an integral one bounded by $J^c$.
\end{claim*}
\begin{claimproof}
Set aside the selected column, if any. Each remaining vector uses
at most four generators by conic Carath\'eodory, none for zero.
Expand true endpoints in outer pairs as in Lemma~\ref{lem:gate69}.
Scale all retained positive weights and the required quantity to
at least one. Fixed-order minors give a solution on this support
with the same lower bounds and coefficient bound $H^{O(1)}$.
Thus $\min\{\lambda,\mu\}>H^2\epsilon(\lambda+\mu)$ for each
retained pair if $c$ is large enough. Lemma~\ref{lem:trace-interpolation}
preserves the matched vectors and the selected coefficient.
The denominator product in the proof of Lemma~\ref{lem:gate69}
gives the integral solution.
\end{claimproof}

\paragraph*{Constructing the approximations.}
It remains to construct both approximations with $\epsilon<H^{-c}$
and $c\log_2 J\le L_\nu$.
In either orientation $\widehat F_j$ is the convex hull of the
incoming section, the normalized nonzero nonnegative increment
columns so far and the sections on the facets of $K$.
Indeed a new extreme ray in $\operatorname{relint}K$ uses one
column by the perturbation of Lemma~\ref{lem:trace-geometry}.
At each gate use the interval supplied by Lemma~\ref{lem:gate69}.

At the first appearance of an extreme ray of $K$, match the
preceding cone and current increments to this exact ray, requiring
a positive coefficient on its primitive generator. The claim
applies with this generator as the only exit column. Normalize
and extend by zero increments as in Lemma~\ref{lem:trace-match}.
This uses only earlier appearances. An extreme ray present at entry
is exact since the outer gate interval lies in $\widehat K$.
In dimension at most two this accounts for the entire boundary.

In dimension three apply Lemma~\ref{lem:facet-traces}.
A first cancellation from exact columns uses one division.
For a gate endpoint on a facet, either the gate line lies in its
plane or the endpoint is exact by the same containment. A gate
consisting of one ray is exact as well.

For the first move from a gate to a facet with inward normal
$\Vec{h}$ along $\Vec{r}$, put
\[
 \Pi\Vec{y}=\Vec{y}-\Vec{r}\,
    \Inner{\Vec{h},\Vec{y}}/\Inner{\Vec{h},\Vec{r}},
 \qquad \Inner{\Vec{h},\Vec{r}}<0 .
\]
If $\Pi$ is injective on the two-dimensional gate span,
both it and its inverse on the image have coefficient bound
$(Ba_0)^{O(1)}$ by minors. Identity~\eqref{eq:face-order} preserves
the two sides since the output supporting form is nonzero on
the image plane. The normalized prefix estimate in
Lemma~\ref{lem:trace-formal} applies. If the image is a line,
a nonzero projected gate column determines it. Choose a coordinate
positive on the true output. Its maximum after projection over
the outer interval is positive, hence at least $(Ba_0H)^{-O(1)}$
by evaluation at an outer endpoint of coefficient bound $H$.
For sufficiently small error the corresponding inner image
therefore lies on the same positive ray. Its increment coefficient
is nonnegative since the inner input lies in $K$. This gives an exact
solution after normalization.

\paragraph*{Choosing the precision.}
In each orientation a block of rank three needs at most $8(1+4)$
endpoint decompositions, two per facet at the final cut and just
before each first appearance of an extreme ray. In smaller ranks
constantly many operations suffice per block. By Lemma~\ref{lem:facet-traces}
we may fix $u=C_1k(1+k^2)$ bounding both the total number $h$ of
groups and the depth of any chain of gate intersections, matches,
coordinate changes, truncations and intervening strings.

Put $A=2+a_0+k$. Fix an absolute integer $\kappa\ge2$ covering
the fixed-order estimates below, then choose $P=A^{C_0(u+1)}$
with $C_0$ large enough that $P\ge(2\kappa)^{u+1}A^\kappa$.
Starting at $\Delta=1+b$, add the group counts of nontranslations
in increasing order while the next count is at most $P^3\Delta$.
As in Lemma~\ref{lem:trace-formal},
\[
 \Delta\le(1+P^3)^h(1+b),\qquad H=2^{P\Delta},
\]
where $H$ will bound all outer coefficients.

Between remaining groups, Lemma~\ref{lem:facet-traces} gives the
prefix bound $2^{A^\kappa\Delta}$, including the individual moves.
This also covers the initial directions, gate columns and centres.
From an outer bound $2^z$ take $2^{\max\{z,A^\kappa\Delta\}}$
as local input bound. By minors and Lemma~\ref{lem:gate69} the next
logarithmic bound is at most $\kappa(z+A^\kappa\Delta)$.
Thus starting anew at each centre or direction at infinity gives
$z\le(2\kappa)^u A^\kappa\Delta\le P\Delta$ throughout.

Apply the normalized estimate of Lemma~\ref{lem:trace-formal}
once per whole prefix. Each operation amplifies errors by at most
$H^\kappa$, and error below $H^{-\kappa}$ suffices for the domain
tests, Lemma~\ref{lem:gate69} and the claim. Hence a width of $H^{-P}$
after each truncation suffices since
$H^{-P}H^{\kappa u}<H^{-\kappa}$.

To verify this width, process the remaining groups in order.
A bounded expansion starts at distance at least $H^{-O(1)}$ from
its centre by separation of the outer ratio and the error bound.
In a decreasing upper group the finite outer ratio similarly bounds
the true input by $H^{O(1)}$. As in Lemma~\ref{lem:trace-formal},
both cases end within $A^\kappa\log_2 H<P^3\Delta$ nontranslations,
so neither occurs here. In a contraction or an increasing upper
group, keep the prefix through the $P^3\Delta$-th nontranslation
and use zero increments thereafter. Take the centre or infinity
as outer direction. The proof of Lemma~\ref{lem:facet-traces}
ensures legality. Contraction by at most $1-1/A_*$ or growth by at
least $1+1/(3A_*)$ per nontranslation, with $A_*$ as there, gives
width at most $H^{-P}$ within $A^\kappa P\log_2 H\le P^3\Delta$
nontranslations.
Only the inner solution uses the retained steps.

Each truncation moves the outer point strictly beyond the true
endpoint. Injective maps preserve this order and a collapse to
a line gives the exact solution above. Thus exact outer endpoints
remain exact on the inside. Distinct outer endpoints are separated
by at least $H^{-2}$, so the inner endpoints remain ordered.

\paragraph*{Bounding the common denominator.}
Including retained steps,
Lemma~\ref{lem:facet-traces} bounds the logarithmic cost of a string
by $A^\kappa(1+hP^3)\Delta\le P^5\Delta$. This includes the sums
at each position since at most two columns occur there.
Use $J_0=P^5\Delta$ and $J_{i+1}=\kappa(J_i+J_0)$.
At depth $i$, $2^{J_i}\ge H$ bounds both the denominator and the
scaled solution. Indeed each operation combines constantly many
inputs using the product in the proof of Lemma~\ref{lem:gate69}.
Normalization replaces the denominator by the sum of at most four
terminal numerators, leaving the scaled solution unchanged.
Thus $J_u\le(2\kappa)^u J_0\le P^6\Delta$.

\paragraph*{Obtaining an integral solution.}
The original rational solution witnesses the match.
Applying the claim with $J=2^{J_u}$ now yields
\[
 \max\Bigl\{\|\Vec{\lambda}\|,\ \max_{i,j}\|\Vec{x}_{i,j}\|,\
            \max_{i,j}\|\Vec{\lambda}_{i,j}\|_1\Bigr\}
 \le J^c\le 2^{cP^6(1+P^3)^h(1+b)}\le 2^{L_\nu}
\]
for some absolute $\nu$, since $cP^6(1+P^3)^h\le cP^{6+4h}
=A^{O((u+1)^2)}$ and $u=O(k(1+k^2))$.
\end{proof}

\Needspace{8\baselineskip}
\paragraph*{One additional column.}\phantomsection\label{par:one-extra-column}
The bound in Lemma~\ref{lem:uniform-single-mark} still holds
when one position has an additional column $\sigma\Vec{k}$,
where $\sigma\in\{-1,1\}$ and $\Vec{k}$ is the primitive generator
of an extreme ray of $K$. Impose~\eqref{eq:flow-bounds} before the
addition. The extra coefficient may itself be required positive.

\begin{proof}[Proof of the extension]
For a subset sum first choose one positive summand.
Give the new column a separate position immediately before the
original one for $\sigma=1$, and immediately after it for $\sigma=-1$.
The intermediate vector is the original input or output, respectively,
plus $\lambda\Vec{k}$, hence nonnegative. The split is reversible
and merging costs at most a factor two in the coefficient sum.

The extra position cannot change between relative interiors of
distinct facets, since this requires entries of both signs.
It therefore enters no repeated pair, envelope or common multiple
in Lemma~\ref{lem:facet-traces}. Its only uses are an initial
direction, a first cancellation or a match, including a first
appearance of an extreme ray. By minors $\|\Vec{k}\|\le B^{O(1)}$,
already covered by $2^{A^\kappa\Delta}$. The same update
$z\mapsto\kappa(z+A^\kappa\Delta)$ applies. The split adds
constantly many operations per decomposition and increases
$\log_2(2+|\mathcal P_3|)$ by at most one. The same bounds follow
after increasing the absolute constants.
\end{proof}

\Needspace{11\baselineskip}
\subsubsection{Combining the integral solutions}\label{sec:rate-combination}
\coupledSmallRates*

\begin{proof}[Proof of Proposition~\ref{prop:rates69}]
For each of the $|\mathcal L|+r$ strict requirements apply
Lemma~\ref{lem:uniform-single-mark} with the others weakened to
nonnegativity. Each quantity is positive in its own solution and
nonnegative in all others. Their sum satisfies the equations,
including equality of the gate coefficients, and has bound
$(|\mathcal L|+r)2^{L_\nu}$. Use zero for an empty list.
For $C\ge\nu$ we have $L_\nu\le s_0(1+b)\le s_0^c\log_2(2B)$
for an absolute $c$.
\end{proof}

\subsection{Mixed integral dual vectors on consecutive blocks}\label{sec:priceX}

We prove Theorem~\ref{thm:coupled-price} under~\eqref{eq:flow-bounds}.
We first choose an interval on
which mixedness is automatic. In rank two we retain only the endpoint
evaluations. In rank three we bound the denominators of the
substitutions needed to eliminate interior positions. The key is a
uniform lower bound on the distance to finitely many directions,
obtained from the \hyperref[par:one-extra-column]{extension} of Lemma~\ref{lem:uniform-single-mark}.

\Needspace{6\baselineskip}
\subsubsection{Choosing the interval of blocks}
Assume access from both ends and $G_i=K_i\cap K_{i+1}$ at every gate.

\Needspace{5\baselineskip}
\begin{lemma}[A shortest interval]\label{lem:mixed-minimal}
Suppose a nonzero ordered sequence of dual vectors exists.
Choose a shortest nonempty interval of whole blocks admitting
one, using the gate cones as independent exterior cones at
newly exposed cuts. Every dual vector in every nonzero ordered
sequence on this interval is mixed. Each of its blocks has
rank two or three.
\end{lemma}

\begin{proof}[Proof of Lemma~\ref{lem:mixed-minimal}]
The full system is a candidate. The exterior signs at the
new cuts are precisely the conditions for extension by zero.
Fix a nonzero sequence on a shortest interval, and omit the
block index within a block of length $m$.
Suppose $\Inner{\Vec{p}_j,K}\ge0$ at some position of a block.
By order, $\Inner{\Vec{p}_m,K}\ge0$. If there are later blocks,
the first dual vector of this suffix is nonnegative on the
intervening gate cone. Thus both exterior conditions hold on
the suffix and minimality forces all its dual vectors to be zero.
Consequently $\Inner{\Vec{p}_m,E^+}\le0$, by the gate comparison
or by the final exterior condition. Since $\Inner{\Vec{p}_m,C_m}\ge0$,
we have $\Inner{\Vec{p}_m,E^+-C_m}\le0$.
By~\eqref{eq:segment-access}, $\Vec{p}_m$ is orthogonal to a
relative interior point of $K$, hence to $\Span K=W$. Thus
$\Vec{p}_m=\Vec{0}$ and $\Inner{\Vec{p}_1,K}\le0$.
Apply the same argument in reverse order, negating increments
and dual vectors. All earlier blocks and $\Vec{p}_1$ vanish.
Order between the two zero vectors forces every dual vector
in this block to be zero, since $\Span K=W$. This contradicts
the choice of a nonzero sequence. The reversed argument also
excludes a nonpositive vector. Mixedness requires rank at
least two.
\end{proof}

\Needspace{6\baselineskip}
\subsubsection{Eliminating the interior positions in rank two}
Fix the interval of Lemma~\ref{lem:mixed-minimal}. On a plane
the primitive generators of the two extreme rays of $K$ form
a basis of $W$. We eliminate the interior variables for a fixed
choice of signs and recover integral dual vectors without clearing
a separate denominator at each position.

\Needspace{5\baselineskip}
\begin{lemma}[Elimination in a plane]\label{lem:plane-elimination}
In a block of rank two with $m$ positions, write
$A_i=\Inner{\Vec{p}_i,\Vec{g}}$ and $T_i=-\Inner{\Vec{p}_i,\Vec{h}}$
for the two primitive extreme generators $\Vec{g},\Vec{h}$ of $K$.
In an ordered sequence of mixed dual vectors, $A_1,T_1>0$
implies $A_i,T_i>0$ throughout. The possible positive endpoint
evaluations $(A_1,T_1),(A_m,T_m)$ are described by linear
inequalities and equalities using ratios from individual
increment columns. Interior ratios $A_i/T_i$ can be chosen
from the initial ratio and these column ratios. Only the
endpoint evaluations enter the gate comparisons.
\end{lemma}

\begin{proof}[Proof of Lemma~\ref{lem:plane-elimination}]
By order and mixedness the same two signs hold throughout, with
$A_i$ nondecreasing and $T_i$ nonincreasing. Write each increment
generator at $i$ in the chosen basis as $(a,b)$. Its constraint is
$a\chi_i\ge b$ for $\chi_i=A_i/T_i$. For $a=0$ check $b\le0$.
Intersect the other half-lines with $[0,\infty)$ to give
$[l_i,u_i]$, allowing $u_i=\infty$. Reject an empty interval.
Each finite nonzero bound is a quotient from a single generator.

Identify the two endpoint vectors if $m=1$. Impose the local bounds
at both endpoints, $A_1\le A_m$, $T_1\ge T_m$ and
\[
 A_1\le u_iT_1,\qquad A_m\ge l_iT_m\quad(1\le i\le m),
 \qquad l_j\le u_i\quad(1\le j\le i\le m),
\]
omitting tests against infinity. These conditions are necessary
because $\chi_i$ is nondecreasing. Conversely, for $1<i<m$ set
\[
 \chi_i=\max\{\chi_1,l_1,\ldots,l_i\},\quad
 T_i=\max\{T_m,A_1/\chi_i\},\quad
 A_i=\max\{A_1,\chi_iT_m\}.
\]
The tests give $l_i\le\chi_i\le u_i$ and
$0<\chi_1\le\chi_i\le\chi_m$. We have $A_i=\chi_iT_i$,
$T_m\le T_i\le T_1$ and $A_1\le A_i\le A_m$. The two maxima
give the required orders also between successive interior vectors.
Each interior ratio is either $\chi_1$ or a single lower bound, so the
reconstruction costs only a fixed power of the coefficient bound
on an endpoint and an individual generator in the chosen basis.
\end{proof}

In each block $i$ choose a matrix $V_i$ whose $d_i$ columns are
linearly independent primitive generators of extreme rays of $K_i$.
We recover a dual vector from its evaluations
$\Vec{y}_{i,j}=V_i^\top\Vec{p}_{i,j}$. In a plane order the
columns as in Lemma~\ref{lem:plane-elimination}, with $A_1,T_1>0$.
Thus, omitting the block index, $\Vec{y}_j=(A_j,-T_j)^\top$.

\Needspace{7\baselineskip}
\begin{lemma}[Integral reconstruction]\label{lem:plane-integrality}
Consider an ordered sequence of mixed dual vectors on $s$ blocks
of ranks two and three. Let $H\ge2$ be an integer with $\|V_i\|\le H$
for all $i$. Suppose one integer $1\le q\le H$ satisfies
$q\Vec{y}_{i,j}\in\ZZ^3$ and $\|q\Vec{y}_{i,j}\|\le H$ at every
position in a block of rank three. In each plane suppose the endpoint evaluations and all ratios
$\chi_j=A_j/T_j$ have coefficient bound $H$.
Then the same blocks admit an ordered sequence of mixed integral
dual vectors of norm at most $H^{O(s+1)}$.
\end{lemma}

\begin{proof}[Proof of Lemma~\ref{lem:plane-integrality}]
Keep all evaluations in blocks of rank three. In each plane write
$\chi_i=a_i/b_i$ in lowest terms. Put $Q=8H^3$ and replace
$\Vec{y}_i$ by
\[
 n_i(a_i,-b_i)^\top,\qquad n_i=\left\lfloor\frac{Q}{a_i+b_i}\right\rfloor .
\]
This multiplies each vector by a positive factor, preserving
mixedness and the increment inequalities. For two distinct successive ratios
$\chi_i<\chi_{i+1}$ the unrounded evaluations
$Q(a_i,-b_i)/(a_i+b_i)$ increase in \emph{both} entries by
\[
  \frac{Q(a_{i+1}b_i-a_i b_{i+1})}
       {(a_i+b_i)(a_{i+1}+b_{i+1})}\ \ge\ 2H .
\]
Rounding changes either entry by less than $H$. Equal ratios
give identical evaluations. Thus order holds on both extreme
rays and hence on all of $K$. The new evaluations
are integral and have norm at most $Q$.

Let $d_{j,-},d_{j,+}$ be the positive factors applied at the
ends of block $j$, both one in rank three. In a plane each factor
is the ratio of a new first entry to the corresponding original
$A_i>0$, so its numerator is at most $QH$ and its denominator
at most $H$. Write $d_{j,+}/d_{j+1,-}=u_j/v_j$ in lowest terms
and multiply all evaluations of block $h$ by
\[
 c_h=\prod_{j<h}u_j\prod_{h\le j<s}v_j\le (QH^2)^{s-1}.
\]
Since $c_jd_{j,+}=c_{j+1}d_{j+1,-}$, each gate comparison is
preserved. Multiply all evaluations by $q$, taking $q=1$ if
there is no block of rank three. They are now integral of norm at most
$HQ(QH^2)^{s-1}$.

Finally, for a block with basis matrix $V$ of rank $d$, a vector
$\Vec{p}\in W$ with evaluations $\Vec{y}=V^\top\Vec{p}$ satisfies
\[
 \Vec{p}=V(V^\top V)^{-1}\Vec{y},\qquad
 1\le\Delta_V:=\det(V^\top V)\le(4H^2)^d .
\]
The formula follows by writing $\Vec{p}$ in the columns of $V$,
and the determinant bound follows from Hadamard's inequality.
The matrix $\Delta_V V(V^\top V)^{-1}$ is integral of norm
$H^{O(1)}$ by minors. Thus multiplying the entire sequence by
$\prod_{i=1}^s\Delta_{V_i}\le(4H^2)^{3s}$ gives integral
vectors in their respective spaces, still ordered and mixed,
of norm $H^{O(s+1)}$.
\end{proof}

\Needspace{6\baselineskip}
\subsubsection{Separation in rank three}

In a block of rank three, represent each vertex of $\widehat K$
by the primitive generator of its ray. If there are four vertices,
a normal to $W$ has two entries of each sign. Indeed, a single
entry of one sign makes one inequality redundant, and a one-signed
normal forces a coordinate to vanish. After permuting and positively
rescaling coordinates the equation is $x_1+x_2=x_3+x_4$.
The section $x_1+x_2=1$ is a square. Its vertices give rescaled
generators $\Vec{a},\Vec{b},\Vec{c},\Vec{d}$ in cyclic order with
$\Vec{a}+\Vec{c}=\Vec{b}+\Vec{d}$. In the original coordinates
both families have coefficient bound $B^{O(1)}$ by minors.

Identify proportional nonzero vectors in $W$ with a projective
direction. In each block of rank three take the projective lines
$\Inner{\Vec{p},\Vec{r}}=0$ for nonzero increment columns, primitive extreme ray generators
and differences of adjacent rescaled generators in the four-ray case.
Intersections of distinct lines are the \emph{marked directions}.
There are at most $(2a_0+1)^4$ distinct increment columns per block.
Hence there are at most $a_0^{O(1)}$ marked directions per block,
each spanned by a primitive integer vector in $W$ of norm
$(Ba_0)^{O(1)}$ by minors.

A \emph{prescription} at position $l$ requires
$\Vec{p}_l\in\QQ\Vec{v}_l$ for such a vector $\Vec{v}_l$.
In an ordered sequence of mixed vectors any two multiples of the
same vector in one block coincide, since a nonzero difference
would take both signs. Order then forces every intervening vector
to coincide with them. We call these intervals, including singleton
prescriptions, \emph{fixed} and the remaining positions \emph{free}.

In every block let $\|\Vec{p}\|_K$ be the maximum absolute evaluation
on the primitive generators of the extreme rays of $K$. They span
$W$, so this defines a norm there. In rank three put
\[
 \operatorname{dist}_{\rm proj}(\Vec{p},\QQ\Vec{v})
   =\inf_{\mu\in\RR}
    \left\|\frac{\Vec{p}}{\|\Vec{p}\|_K}-\mu\Vec{v}\right\|_K
 \quad(\Vec{p}\ne\Vec{0})
\]
using the real extension.

\Needspace{6\baselineskip}
\begin{lemma}[Separation from marked directions]\label{lem:prescription-gap}
On the chosen interval one can impose at most two prescriptions
per marked direction per block while retaining a nonzero ordered sequence.
For some absolute $\nu$ and $\delta>0$ with
$\log_2(1/\delta)\le L_\nu$, every remaining nonzero ordered
sequence satisfies
\[
 \operatorname{dist}_{\rm proj}(\Vec{p}_i,\QQ\Vec{v})\ge\delta
\]
at every free position $i$ of a block of rank three and for each
marked direction $\QQ\Vec{v}$ of that block.
\end{lemma}

\begin{proof}[Proof of Lemma~\ref{lem:prescription-gap}]
Choose a maximal set of prescriptions admitting a nonzero ordered
sequence. There are finitely many choices. Retain only the first
and last prescriptions of each direction in each block. By
Lemma~\ref{lem:mixed-minimal} and the preceding observation this
preserves the solution cone and the fixed intervals.
Number the positions consecutively from $1$ to $m$. Fix any
nonzero remaining sequence and normalize it so that $\max_j\|\Vec{p}_j\|_{K}=1$
using the cone of each position. For some $j$, primitive extreme generator $\Vec{k}$ of
the corresponding $K$ and $\sigma\in\{-1,1\}$ we have
$\sigma\Inner{\Vec{p}_j,\Vec{k}}=1$.

\paragraph*{A certificate for an additional prescription.}
At any free position $i$ in a block of rank three add any marked direction
$\QQ\Vec{v}_i$ of its block. By maximality, the resulting system
admits only the zero sequence. By Farkas' lemma the negative of
$\sigma\Inner{\Vec{p}_j,\Vec{k}}$ is a nonnegative combination of the
dual inequalities plus a linear combination of the prescription
equations. Equating coefficients at each position $l$ and allowing
a common positive dilation gives
\[
 \Vec{x}_l=\Vec{x}_{l-1}+\Vec{c}_l+\lambda\delta_{lj}\sigma \Vec{k}+\Vec{z}_l,\qquad
 \Vec{c}_l\in C_l,\quad \lambda>0 .
\]
Here $\delta_{lj}$ is the Kronecker delta. At a prescription
$\Vec{z}_l\in W\cap\Vec{v}_l^\perp$ for the local block space $W$,
and elsewhere $\Vec{z}_l=\Vec{0}$.
Indeed the multipliers of the order inequalities give $\Vec{x}_l$ in
the intervening cone, with a single common vector in $G$ at a gate.
The exterior inequalities give $\Vec{x}_0$ and $\Vec{x}_m$
in the two end cones.
The condition $\Vec{p}_l\in\QQ\Vec{v}_l$ within $W$
is equivalent to $\Inner{\Vec{p}_l,\Vec{z}}=0$ for all
$\Vec{z}\in W\cap\Vec{v}_l^\perp$, giving exactly the stated
freedom in $\Vec{z}_l$.

\paragraph*{Bounding the certificate.}
Cut at the prescribed positions. For each nonempty intervening
subsystem retain the original direction bases. At a new boundary
inside a block use the primitive integer generators of the extreme
rays of $K$, and at a gate use its given columns. At an end
adjacent to prescription $l$, let $\Vec{x}$ be the incident vector.
If its reading has sign $\varepsilon\in\{-1,1\}$, impose
$\Inner{\varepsilon\Vec{v}_l,\Vec{x}}>0$.
For a zero reading impose $\Inner{\Vec{v}_l,\Vec{x}}=0$.
If the subsystem contains $j$, append the integer column
$\sigma\Vec{k}$ at $j$ and require its coefficient to be positive.
This column lies in the block space and introduces no new cut.

After restriction the original positions still satisfy the bounds
on $k,a_0$ in~\eqref{eq:flow-bounds}. The new exterior columns and
forms only replace $B$ by $B'=(Ba_0)^{O(1)}$ by minors.
Each piece has at most three strict inequalities, two boundary
signs and positivity of the added coefficient. Apply
Lemma~\ref{lem:uniform-single-mark}, with its
\hyperref[par:one-extra-column]{one-column extension} if needed,
to each inequality in turn, weakening the others to nonnegativity.
Add the resulting solutions, using zero if none is strict.
Since $\log_2 B'=O(b+\log_2 a_0)$, the coefficients, increments,
cut vectors and readings are bounded by $2^{L_\nu}$ after
increasing $\nu$.

For adjacent prescriptions choose both readings
on the same intervening vector by a fixed-dimensional cone intersection.
At an exterior prescription use the original exterior cone.
In either case retain at most four generators of the old vector
and impose the signs on their common combination.
At a prescribed position introduce two scalar variables
$u_l,w_l$ for the readings of $\Vec{x}_{l-1},\Vec{x}_l$
under $\Vec{v}_l$. The only local equation left is
\[
 w_l=u_l+\Inner{\Vec{v}_l,\Vec{c}_l}+
             \lambda\delta_{lj}\sigma\Inner{\Vec{v}_l,\Vec{k}},
\]
where the last summand is omitted for $l\ne j$. Indeed the
remaining vector discrepancy may be any vector of
$\Vec{v}_l^\perp$ in the block space. For a nonzero value of
$\Inner{\Vec{v}_l,\Vec{c}_l}$ use one increment column whose evaluation
has that sign, and for zero use the empty sum. Thus this scalar equation with the specified signs
is a separate fixed-size rational problem. Include
$\lambda>0$ in the unique piece containing the added column.
Choose basic solutions after scaling the strict quantities to be at
least one. By minors we can clear each such local solution as a
whole with entries and readings bounded by $(Ba_0)^{O(1)}$.

There are $O(1+k a_0^{O(1)})$ prescriptions including the new one,
hence as many scalar equations and at most one more intervening piece.
Zero readings separate their scales. In a chain of $r$ pieces joined
at nonzero readings, write $a_t/b_t>0$ in lowest terms for the
ratio of the right reading of piece $t$ to the left reading of
piece $t+1$. Multiply piece $h$ by the integer
\[
        c_h=\prod_{t<h}a_t\prod_{h\le t<r}b_t .
\]
Then $c_{h+1}/c_h=a_h/b_h$, so the readings agree. The factors
$a_t,b_t$ are at most $2^{L_\nu}$. Recover each $\Vec{z}_l$ by
subtraction. We have obtained an integral certificate with
$\lambda\ge1$ and norm at most
$2^{O((1+k a_0^{O(1)})L_\nu)}\le2^{L_{\nu_1}}$,
for a suitably enlarged absolute $\nu_1$.

\paragraph*{The distance estimate.}
Take inner products with the original normalized dual vectors
and telescope. At every old prescription the corresponding
$\Vec{z}_l$ is orthogonal to $\Vec{p}_l$, so
\begin{align*}
 0={}&\lambda\sigma\Inner{\Vec{p}_j,\Vec{k}}+\Inner{\Vec{p}_i,\Vec{z}_i}
 +\Inner{\Vec{p}_1,\Vec{x}_0}-\Inner{\Vec{p}_m,\Vec{x}_m}\\
 &+\sum_l\Inner{\Vec{p}_l,\Vec{c}_l}
 +\sum_{l<m}\Inner{\Vec{p}_{l+1}-\Vec{p}_l,\Vec{x}_l}.
\end{align*}
All terms except $\Inner{\Vec{p}_i,\Vec{z}_i}$ are nonnegative and the first is at least
one.
Write $\Vec{z}_i$ in a basis of primitive extreme ray generators. By minors the sum
of absolute coefficients is at most $Z=2^{L_{\nu'}}$ for an
absolute $\nu'$, uniformly over the choices of sequence, position
and direction. Since $\Inner{\Vec{v}_i,\Vec{z}_i}=0$ and
$0<\|\Vec{p}_i\|_K\le1$, we obtain
\[
  1\le|\Inner{\Vec{p}_i,\Vec{z}_i}|
  \le Z\,\operatorname{dist}_{\rm proj}(\Vec{p}_i,\QQ\Vec{v}_i).
\]
Take $\delta=1/Z$.
\end{proof}

\Needspace{6\baselineskip}
\subsubsection{Substitutions in rank three}

\paragraph*{Sign intervals and scales.}
Fix a nonzero sequence as in Lemma~\ref{lem:prescription-gap}.
In each block of rank three partition the positions by the signs
of the vertex evaluations. There are at most nine consecutive
intervals, since each of at most four evaluations is nondecreasing
and changes sign class at most twice. On each interval use a
positive scale and two variable evaluations as follows.
\begin{itemize}[nosep]
\item With one exceptional strict sign, assign zeros to the
opposite weak sign. Take the exceptional vertex as $\Vec{z}$ and
$|\Inner{\Vec{p},\Vec{z}}|$ as scale. Use the evaluations at its
two neighbours as variables. For the square use the rescaled generators.
The fourth evaluation is the sum of the two variables minus
the exceptional evaluation.
\item Otherwise we have four strict signs, two of each kind.
Equal signs are adjacent since $\Vec{a}+\Vec{c}=\Vec{b}+\Vec{d}$. Name the
rescaled generators so that $\Vec{a},\Vec{d}$ are negative.
Take $\Vec{z}=\Vec{b}-\Vec{a}=\Vec{c}-\Vec{d}$, the positive
scale $\Inner{\Vec{p},\Vec{z}}$ and the evaluations at
$\Vec{a},\Vec{d}$ as variables.
\end{itemize}
These cases exhaust mixed vectors, choosing either exceptional
sign when both are unique.

\paragraph*{Coordinates of the dual vectors.}
Use the two edges through the exceptional vertex in the first
case, and the edges $(\Vec{a},\Vec{b}),(\Vec{d},\Vec{c})$ in the
second. They lie on facets defined by physical coordinates
$x_h=0$ and $x_{h'}=0$. Their common kernel in $W$ is
$\QQ\Vec{z}$. Complete these two coordinates to a basis of
linear forms on $W$ by another coordinate $f$. Write
\[
 \Inner{\Vec{p},\Vec{x}}=\alpha f(\Vec{x})+\beta_h x_h+\beta_{h'}x_{h'},
 \qquad
 \alpha=\Inner{\Vec{p},\Vec{z}}/f(\Vec{z}).
\]
At a common positive scale the signed coefficient $\alpha$
is constant and nonzero. Put $U=\beta_h/\alpha$ and
$V=\beta_{h'}/\alpha$.
Of the two variable vertices, let $\Vec{y}$ satisfy
$y_h>0$ and $y_{h'}=0$. Then
\[
 U=\frac{\Inner{\Vec{p},\Vec{y}}/\alpha-f(\Vec{y})}{y_h}
\]
and the other vertex gives $V$ analogously. At a common scale
these two coordinates are monotone in the same sense.
A tight increment inequality at column $\Vec{r}$ reads
\[
                    r_h U+r_{h'}V=-f(\Vec{r}).
\]
Thus the coefficients of these lines are bounded by $a_0$,
even for large generators. The line at infinity of the
chart is $\Inner{\Vec{p},\Vec{z}}=0$, one of the lines defining
marked directions.

\paragraph*{The reduced system.}
Augment the ordered dual inequalities by the prescriptions and
the chosen signs at the vertices in blocks of rank three, weakening strict signs and
retaining zeros. Within each
sign interval equate successive scales, using the chosen signs
to write these as linear equalities. In each plane choose the
orientation with $A_1,T_1>0$, eliminate the interior vectors by
Lemma~\ref{lem:plane-elimination} and require $A_j,T_j\ge1$ at
each retained endpoint. If there is no plane, normalize one vertex
evaluation nonzero in our sequence to $1$ or $-1$ with its original sign.

\Needspace{6\baselineskip}
\begin{lemma}[Substitution in rank three]\label{lem:uniform-forest}
The reduced system admits a basic solution lifting to an ordered
sequence of mixed vectors. In each sign interval at its given
scale, the tight order, sign, prescription and increment constraints
internal to the interval express all $U,V$ as affine functions
of a subset of these coordinates. For some absolute $\nu$, the
coefficients, including constant terms, have one common denominator
across all intervals, with it and the absolute numerators at most
$2^{L_\nu}$.
\end{lemma}
\begin{proof}[Proof of Lemma~\ref{lem:uniform-forest}]
Within each interval equalize successive scales from left to right
by multiplying the entire suffix, including later blocks, by a
positive factor. With an exceptional sign each opposite evaluation
divided by the scale is nondecreasing. In the other case
$u/(v-u)$ is nondecreasing as $u$ and $v$ increase with $u<0<v$. Hence order
holds at the changed adjacency. All later comparisons scale together
and all prescriptions persist.

After plane elimination one common positive dilation meets the
endpoint lower bounds or the single normalization. The resulting
polyhedron is pointed, since the weak signs are fixed and vertex
evaluations separate dual vectors. Choose a basic solution.
It lifts to a nonzero ordered sequence on the chosen interval,
hence to mixed vectors by Lemma~\ref{lem:mixed-minimal}.
In particular all scales are positive, since a zero scale with
the chosen weak signs would leave a one-signed vector.

\paragraph*{Elimination by forests.}
In each sign interval in a block of rank three, contract
consecutive equal values of $U$ and likewise of $V$. The bipartite
graph joining overlapping constant intervals is a forest, since
each new overlap introduces at least one new interval. All tight
order constraints within a sign interval hold after these
contractions. On a square with one exceptional sign, equality
of the fourth evaluation forces equality of both variables.
On a square with two signs of each kind, the positive evaluations
change by exactly the changes of the respective negative ones.

Tight sign bounds in a chart fix individual vertices. A
prescription fixes both vertices at its overlap, as do two
independent tight increment equations. Omit identities and use
single-variable equations to fix the corresponding vertices.
Keep an edge only for a tight equation relating both variables,
retaining one equation if several coincide.
It gives an affine map of nonzero slope in either direction.
Remove fixed vertices. In each remaining tree adjacent to a
fixed vertex restore one such edge and propagate its value
through the tree. Every discarded equation now compares fixed values
and holds by the choice of the solution. In a tree with no such
neighbour start from a free root coordinate. Each resulting
substitution path has free internal vertices. An overlap with
neither vertex fixed at contraction can occur only at a free
position, since all positions between two prescriptions of the
same direction have the prescribed values.

\paragraph*{Initial values.}
Write $g_3$ for the number of positions in blocks of rank three on this interval,
so $\log_2(2+g_3)\le a_0$.

All nonconstant maps and inverses from tight increment equations,
and pairs of these maps, have coefficient bound $a_0^{O(1)}$.
The fixed values from signs, single-variable equations, intersections
and prescriptions have coefficient bound $(Ba_0)^{O(1)}$ by
minors. There are at most $k a_0^{O(1)}$ distinct ones,
counting charts separately. The product $d_0$ of their distinct
denominators therefore satisfies
$\log_2 d_0\le k a_0^{O(1)}(b+\log_2 a_0)$.

\paragraph*{Counting nonunit slopes.}
Along a simple path the overlaps occur in time order or its
reverse. Indeed, entering and leaving an interval uses disjoint
intervals of the other partition, so the next overlap must
continue on the same side. A line of negative slope meets the
ordered pairs in at most one distinct pair. Set aside all such
edges and the at most two edges incident to fixed endpoints.
On each remaining stretch, pair consecutive edges and set
aside a possible last edge. Thus at most $a_0^{O(1)}$ steps
are set aside. Each stretch of paired steps visits successive
distinct values of one monotone coordinate.

Consider a recurring map $t\mapsto at+c$ of two paired edges
with $a>0$ and $a\ne1$. Its fixed point $\tau=c/(1-a)$ and
the intermediate coordinate give the intersection of the two
active lines, a marked direction. Since $(a-1)(t-\tau)$ has
constant strict sign at every use, all inputs and outputs lie on
one side of $\tau$. Their distances to $\tau$ change by a factor
$a$ at each use and monotonically in the same sense between uses.

For both input and output these distances lie in
$[\delta/H_*,H_*/\delta]$ for some $H_*=(Ba_0)^{O(1)}$.
Indeed, on either active line set $\alpha=1$ and write the
corresponding vector in $W$ as $\Vec{p}(t)=\Vec{p}_0+t\Vec{p}_1$.
Here $\Vec{p}_0,\Vec{p}_1,\tau$ have coefficient bound
$(Ba_0)^{O(1)}$ by minors, and $\Vec{p}_1\ne\Vec{0}$.
The norm $\|\Vec{p}(t)\|_K$ is at least $(Ba_0)^{-O(1)}$
because $\alpha=1$, and at least $|t|(Ba_0)^{-O(1)}$ for large
$|t|$ since $\Vec{p}_1$ has a nonzero vertex evaluation.
In the projective distance compare $\Vec{p}(t)$ with
$\Vec{p}(\tau)$ and with $t\Vec{p}_1$, respectively, dividing
in each case by $\|\Vec{p}(t)\|_K$. Both comparison directions
are marked, the latter at infinity. Lemma~\ref{lem:prescription-gap}
therefore gives the claimed bounds.

Each such pair type occurs at most
$2\log_2(H_*/\delta)/|\log_2 a|$ times on the stretch, with
$|\log_2 a|\ge a_0^{-O(1)}$ by the coefficient bound.
There are $a_0^{O(1)}$ pair types and stretches. Thus the total
number $q$ of nonunit pairs and steps set aside on any one path
satisfies
\[
 q\le a_0^{O(1)}(b+\log_2 a_0+\log_2(1/\delta))\le L_{\nu_0}
\]
for some absolute $\nu_0$.

\paragraph*{A common denominator.}
Choose an integer $A=a_0^{O(1)}$ bounding the numerators and
denominators of the individual and paired maps and put
$d_*=\operatorname{lcm}(1,\ldots,A)\le A!$. Each term in a
composed intercept is one intercept times a product of later
slopes. Unit-slope pairs are translations. Hence
taking $q$ maximal over paths, $d_0d_*^{q+2}$ clears all
path coefficients and substituted
fixed values simultaneously. Each path coefficient is a sum of
$O(1+g_3)$ terms
of magnitude at most $(Ba_0)^{O(1)}A^{q+2}$. Thus the logarithms
of the common denominator and of one plus each absolute
numerator are at most
\[
 \log_2 d_0+O\bigl((q+2)A\log_2 A+b+\log_2(2+g_3)\bigr)
 \le L_\nu
\]
for some absolute $\nu$. Only $d_0$ uses denominators of
large fixed values, and it occurs just once.
\end{proof}

\Needspace{8\baselineskip}
\subsubsection{Constructing mixed integral dual vectors}\label{sec:dual-construction}
\coupledPricing*

\begin{proof}[\normalfont\bfseries Proof of Theorem~\ref{thm:coupled-price}]
\leavevmode\par\nobreak
\noindent
Choose a shortest interval by Lemma~\ref{lem:mixed-minimal},
impose the prescriptions of Lemma~\ref{lem:prescription-gap}
and take the basic solution of Lemma~\ref{lem:uniform-forest}.
We bound the remaining parameters and then reconstruct all
eliminated positions.

\paragraph*{The remaining equations.}
Retain the endpoint evaluations in each plane.
For each sign interval in a block of rank three use one signed coefficient
$\alpha$ and one unnormalized parameter per free tree. If
$at+c$ is a substituted coordinate in the chart, the corresponding
absolute coefficient is $a(\alpha t)+c\alpha$, linear in the
parameters $\alpha t$ and $\alpha$. Thus all homogeneous tight equations
internal to the chart hold identically after substitution.
All other active equations involve only endpoint evaluations
of planes and sign intervals, except possibly one normalization.
There are $O(k+1)$ such scalar readings since each block has
at most nine sign intervals.

The parametrization is injective. We recover each $\alpha$ and
each unnormalized root coefficient from its own vector.
If there were more parameters than readings, some nonzero
variation would preserve all the readings and hence all tight
constraints. Small perturbations in both directions would preserve all
remaining inequalities, contradicting extremality. The same argument gives full column
rank of the remaining tight equations. Thus there are
$m=O(k+1)$ parameters.

The plane inequalities of Lemma~\ref{lem:plane-elimination}
have coefficient bound $B^{O(1)}$ by minors. Each remaining
equation uses $O(k+1)$ readings. Lemma~\ref{lem:uniform-forest}
and the fixed-dimensional changes of basis give coefficient
bound $2^L$ for the resulting equations, including the
right-hand sides, with $L=L_{\nu_1}$ for some absolute
$\nu_1$. Indeed even a product of $O(k+1)$ such denominators
increases the logarithmic bound by at most that factor.
Choose $m$ independent tight equations and clear at most $m+1$
denominators per row. Each integer entry has absolute value
at most $2^{(m+1)L}$. Cramer's rule gives one parameter
denominator and absolute numerators at most $m!\,2^{m(m+1)L}$.

\paragraph*{Recovering the dual vectors.}
For each sign interval in a block of rank three, evaluate its three coordinate
forms on the columns of $V_i$. This gives a fixed change of
coordinates of coefficient bound $(2^b a_0)^{O(1)}$ by minors.
Let $D_{\rm par}$ be the parameter denominator just obtained
and $D_{\rm for}$ the common denominator in
Lemma~\ref{lem:uniform-forest}. All evaluations in blocks of rank three can
be written over $D_{\rm par}D_{\rm for}D_{\rm bas}$, where
$D_{\rm bas}$ is the product of the entry denominators of these
$O(k+1)$ changes of coordinates. Indeed, each unnormalized forest
coordinate is a sum of products of a substitution coefficient
and a parameter. Thus
\[
 \log_2 D_{\rm bas}=O((k+1)(b+\log_2 a_0)),\qquad
 \log_2(D_{\rm par}D_{\rm for}D_{\rm bas})
 \le L_{\nu_2}
\]
for some absolute $\nu_2$. The same logarithmic bound holds
for one plus each absolute numerator, since each evaluation uses $O(k+1)$ such products.

In a plane the retained endpoint evaluations also have
coefficient bound $2^{L_{\nu_2}}$. By
Lemma~\ref{lem:plane-elimination} each interior ratio is the
initial ratio or a bound from one column. Also
$\|V_i\|\le B^{O(1)}$ by minors. Thus
Lemma~\ref{lem:plane-integrality} applies with $H=2^{L_{\nu_3}}$
for an absolute $\nu_3$. Its bound satisfies
\[
 H^{O(s+1)}\le 2^{L_\nu}\le(2B)^{s_0^c}
\]
for suitably enlarged absolute constants, since $s\le k$
and $1+b\le2\log_2(2B)$. This estimate is independent of
the number of positions in the planes.
\end{proof}

\subsection{Compression and dual values along runs}\label{sec:flow-traversal}

\subsubsection{Ordered increments in a plane}\label{sec:ordered-increments}
To prove the compression used in Corollary~\ref{cor:flow-vass}(1),
we retain at most two increments between consecutive marks of a
block of rank two. Over $\QQ$ we can rescale the suffix, so it
suffices to preserve the output ray. The calculation below also
applies to the repeated words in Section~\ref{sec:between-rays}.

\Needspace{7\baselineskip}
\begin{lemma}[Two selected positions]\label{lem:two71}
Let $K$ be a pointed two-dimensional rational cone. Consider an interval
of a block in which $\Vec{x}_0,\ldots,\Vec{x}_m\in\operatorname{relint}K$
satisfy~\eqref{eq:within-block}. Fix a nonnegative rational coefficient vector for
each increment. For some rational $\rho>0$ there is
another solution of~\eqref{eq:within-block} from $\Vec{x}_0$ to $\rho\Vec{x}_m$,
still in $\operatorname{relint}K$ at every cut. For some $I\subseteq[m]$
with $|I|\le2$, the new coefficient vector at $i$ is a positive multiple of the
original one if $i\in I$ and zero otherwise.
\end{lemma}
\begin{proof}[Proof of Lemma~\ref{lem:two71}]
In coordinates $(\xi,\eta)$ consider increments $(p,q)$
that may be rescaled, possibly interspersed with fixed steps. A single increment
with $p<0<q$ takes $(-p,0)$ to $(0,q)$. An ordered pair
\[
 (p,q),\ (-c,-d),\qquad p\ge0,\ q>0,\ c>0,\ d\ge0,\ cq>pd
\]
takes $(1,0)$ to $(0,1/c)$ via $(1+\tau p,\tau q)$ with multipliers
$\tau=(d+1)/(cq-pd)$ and $(1+\tau p)/c$, respectively.

Suppose neither choice exists. Then $(0,q)$ with $q>0$ precludes
any later increment with negative first coordinate. On a prefix
excluding such vertical gains and starting each step at $\xi>0$,
put $\lambda=0$ initially and replace it by $\max(\lambda,q/p)$
just before each increment with $p>0$. Only fixed steps can increase
$\eta-\lambda\xi$. Indeed raising $\lambda$ cannot increase it,
and for $p\ge0$ we have $q\le\lambda p$. For $p=-c<0$ write
$q=-d\le0$. Every earlier slope $q'/p'$ with $p'>0$ is at most $d/c$ by
the ordered-pair test, so again $q-\lambda p\le0$.

If the endpoint rays agree, set all coefficient vectors to zero and choose
$\rho$ so that $\Vec{x}_0=\rho\Vec{x}_m$. Otherwise use the endpoint
vectors as a basis, so the increments take $(1,0)$ to $(0,1)$
with no fixed steps. Stop at the first $\xi\le0$. In the absence
of both choices above a vertical gain before this cut is impossible,
since a later negative first increment is necessary. Thus
$\eta\le\lambda\xi\le0$ at the cut. The vector then belongs to the
negative cone as well as the relative interior of the pointed cone,
a contradiction. In the single-increment case scale by $1/(-p)$
to start at $(1,0)$. In either case multiply the coefficient vectors
at the selected positions by the indicated positive factors, and use
zero coefficient vectors elsewhere. Every resulting cut vector is a nonzero nonnegative
combination of the two original endpoints, hence lies in
$\operatorname{relint}K$.
\end{proof}

\Needspace{6\baselineskip}
\begin{lemma}[Compression in rank two]\label{lem:uniform-cut-support}
If $(D,\mathcal L)$ in Section~\ref{sec:flows-vass} admits a
positive flow, so does some compression $(D',\mathcal L')$.
For $d_i=2$ we have $|J_i|\le 3|M_i|-2$. Extending a positive
flow of the compression by zeros preserves all original tests
except possibly the edge counts at omitted positions.
\end{lemma}

\begin{proof}
Fix a positive flow. Take consecutive $a<b$ in $M_i$ with
$b>a+1$. By~\eqref{eq:vass-positivity} and~\eqref{eq:relative-support},
\[
 \Vec{x}_{i,a},\ldots,\Vec{x}_{i,b-1}\in\operatorname{relint}K_i .
\]
Apply Lemma~\ref{lem:two71} to positions $a+1,\ldots,b-1$.
Keep the input $\Vec{x}_{i,a}$ and at most two positions,
each with a positive multiple of its old coefficient vector.
All intermediate cuts stay in $\operatorname{relint}K_i$ and
the output is $\rho\Vec{x}_{i,b-1}$ for some $\rho>0$.
Scale the suffix starting at $b$ by $\rho$, including both copies
of the coefficients at every subsequent gate. This preserves
the balances and all remaining strict inequalities. If no position
is retained, the two boundary cuts coincide after scaling.

Repeat in order. The first and last positions are marked, so
$|J_i|\le |M_i|+2(|M_i|-1)$. Conversely, insert zero coefficient
vectors at omitted positions, copying the merged cut vector across
each insertion. All cut requirements still hold. Every individually
prescribed coefficient is retained, so only edge counts at the
omitted positions can lose positivity.
\end{proof}

\Needspace{4\baselineskip}
\paragraph*{Using the compressed flow.}
Once Corollary~\ref{cor:flow-vass}(1) has supplied an integral flow,
extend it by zeros as in Lemma~\ref{lem:uniform-cut-support}.
Each omitted $\mathcal V_{i,j}$ keeps its fixed simple path and
the rate at the merged cut, positive on $\Supp K_i$.
For a signed correction, every cycle $\theta\in\Theta_{i,j}$ with
$j\notin J_i$ has a cycle $\theta'\in\Theta_{i,h}$ for some $h\in M_i$
with $\Eff(\theta')=\Eff(\theta)$, by the choice of $M_i$.
Moving its signed count to $\theta'$ preserves the total displacement.
At intervening cuts the change belongs to $W_i$, so all rigidity
equations are preserved. The positive circulation in $\mathcal V_{i,h}$
covers each edge of $\theta'$ even when its own coefficient is zero.
Appendix~\ref{sec:sched-outcome-details} verifies the guards and
the Euler traversals.

\Needspace{6\baselineskip}
\subsubsection{Bounding the dual values}
In the second case of Corollary~\ref{cor:flow-vass} we need to
bound the accumulated error within a segment independently of its
number of SCCs.
Consider a traversal of $s$ consecutive segments as in
Section~\ref{sec:flows-vass}, with an ordered sequence of mixed
integral dual vectors $\Vec{p}_i$, one per SCC, of norm at most $P\ge1$.
For each segment $S$ take as columns of $V_S$ a basis of $W_S$
consisting of primitive generators of extreme rays of $K_S$.
As in Lemma~\ref{lem:plane-integrality}, put
\[
 A_S=V_S(V_S^\top V_S)^{-1},\qquad
 \Vec{p}=A_S V_S^\top\Vec{p}\quad(\Vec{p}\in W_S).
\]
Write $\Vec{v}\in V_S$ for a column of this matrix $V_S$.
Suppose that for some $R\ge0$ the following hold.
\begin{enumerate}[nosep]
\item Each exterior vector and each internal cut vector before
its bridge is a vector of the corresponding cone plus an error of
maximum norm at most $R$.
\item The sum of the maximum norms of the updates along bridges
and residual paths after cycle erasure is at most $R$, also when
one visit is split at the point being measured before erasure.
\end{enumerate}

\Needspace{7\baselineskip}
\begin{lemma}[Bounds along a run]\label{lem:dual-restriction}
The sum of the charges of the erased cycles and the cone parts
at all cuts, including both ends, and each absolute value
$|\Inner{\Vec{p}_i,\Vec{x}}|$ on the traversal are bounded by
\[
 PR\left(12+8(s-1)+8\sum_S\|A_S\|_\infty
                         \sum_{\Vec{v}\in V_S}\|\Vec{v}\|_1\right).
\]
\end{lemma}

\begin{proof}[Proof of Lemma~\ref{lem:dual-restriction}]
Each erased cycle has nonnegative inner product with the local
dual vector. Across a boundary $\Vec{y}+\Vec{e}$ followed
by a bridge of effect $\Vec{d}$ the change in the dual value is
\[
 \Inner{\Vec{p}_{i+1}-\Vec{p}_i,\Vec{y}}
 +\Inner{\Vec{p}_{i+1}-\Vec{p}_i,\Vec{e}}
 +\Inner{\Vec{p}_{i+1},\Vec{d}}.
\]
The first term is nonnegative. At a gate the absolute value
of the second is at most $8PR$.
Inside $S$ use the same basis $V_S$ and map $A_S$ throughout.
For $C_S=4\|A_S\|_\infty$ we have
$\|\Vec{p}\|_1\le C_S\sum_{\Vec{v}\in V_S}|\Inner{\Vec{p},\Vec{v}}|$
for every $\Vec{p}\in W_S$. Apply this to consecutive differences. Order gives
\[
 \sum_{i,i+1\in S}\|\Vec{p}_{i+1}-\Vec{p}_i\|_1
 \le C_S\sum_{\Vec{v}\in V_S}
     \Inner{\Vec{p}_{\rm last}-\Vec{p}_{\rm first},\Vec{v}}
 \le 2PC_S\sum_{\Vec{v}\in V_S}\|\Vec{v}\|_1 .
\]
Multiplying this last bound by $R$ pays for all errors at
cuts internal to $S$. The bridge and simple-path errors together
cost at most $4PR$. Write the exterior vectors as
$\Vec{y}_-+\Vec{e}_-$ and $\Vec{y}_++\Vec{e}_+$.
Their cone parts contribute the nonnegative charges
$\Inner{\Vec{p}_{\rm first},\Vec{y}_-}$ and
$-\Inner{\Vec{p}_{\rm last},\Vec{y}_+}$, and the two
errors cost at most $8PR$. Thus extending the telescoping sum
by the zero vector at both exterior cuts bounds the sum of
all nonnegative charges by the displayed expression.
Telescoping from the left gives a lower bound on each dual value
and telescoping from the right an upper bound, with the same
absolute error estimate. Splitting a visit adds no order error
because both parts have the same dual vector.

If $\|A_S\|_\infty,\|\Vec{v}\|_\infty\le B$
for every $S$ and $\Vec{v}\in V_S$, with $B\ge1$, the bound
is $O(sPB^2R)$ since $V_S$ has at most three columns.

For an edge count use shortest-path potentials in each visit
with cost $\Inner{\Vec{p}_i,\Vec{v}}$ for each update $\Vec{v}$ in visit $i$.
No cycle has negative cost. The adjusted costs are nonnegative
integers, and on each erased cycle they sum to its original
charge. Thus the total charge bounds the number of edge occurrences
of positive adjusted cost on erased cycles. Add the lengths of
the residual simple paths separately.
\end{proof}

In dimension three a mixed dual vector gives an independent
rigidity constraint. Encoding its value in the control states leaves a plane
by Lemma~\ref{lem:rigidity}. Appendix~\ref{sec:sched-outcome-details}
applies this reduction at the affected gates.

%% file: appendices/E-Preparation.tex
\section{Proof for Section~\ref{sec:main-preparation}}\label{app:preparation}

Appendix~\ref{app:safe-prefix} treats single cycles and the first
crossing in projection. Appendix~\ref{sec:sim70} proves
Lemma~\ref{lem:full-support-pumping} for both starting conditions.
Appendix~\ref{sec:front71} finds the required reserve from a point.
We then prove Proposition~\ref{prop:independent-prep} in
Appendix~\ref{sec:one71}. Appendix~\ref{sec:fourb71} gives the
transverse estimate for private rays and recovers the ray index
at shared endpoints.

\subsection{Pumping by a single cycle in projection}\label{app:safe-prefix}
Work on a nonempty set $J$ of varying coordinates. Put
$V_J=\pi_J W$, where $W=\Span K$ and $\dim W\le3$.
If a nonzero period vanishes on $J$, then $\dim V_J\le2$.
In all cases $V_J$ contains a vector positive on $J$.
A projected prefix is \emph{safe} if no configuration on it
admits a $J$-increasing cycle. The test uses only the coordinates
in $J$, after checking the rigid coordinates in the graph.

\begin{claim*}[Bounds on a projected traversal]
Assume the projected cycle effects lie on a line. On a safe
traversal in a graph with $m$ controls and update norm at most $U$,
the projected norm, starting at $\Vec{x}$, is at most
$\|\Vec{x}\|+mU$ if the line has a nonnegative generator.
On a mixed-sign line with primitive generator $\Vec{r}$ the bound
is $\PolyF{1+\|\Vec{r}\|}(\|\Vec{x}\|+mU)$.

Suppose instead that $\dim V_J=2$. Let $A$ bound the size of
one SCC and suppose $V_J^\perp$ has a basis of integer vectors
of norm at most $A$.
A safe traversal of this SCC has projected norm at most
$A^{O(1)}(1+\|\Vec{x}\|)$.
\end{claim*}
\begin{proof}[Proof of the projected bounds]
On a line with a nonnegative generator two visits to one control
are comparable. Safety prevents a strict increase, so only first
visits can raise the running maximum. This includes rank zero.
On a mixed-sign line choose a strictly positive integral
vector $\Vec{\eta}\in\Vec{r}^\perp$ of norm $O(1+\|\Vec{r}\|)$. For example,
on positive entries use the sum of absolute negative entries,
on negative entries use the sum of positive entries, and elsewhere
use one. Erasing cycles gives
$\Inner{\Vec{\eta},\Vec{y}}\le\Inner{\Vec{\eta},\Vec{x}}+mU\|\Vec{\eta}\|_1$
at every position $\Vec{y}$.

\emph{Reduction to a line.}
For the SCC it suffices first to exclude a $J$-positive cycle at
entry. If the projected cycle cone misses the positive orthant,
separation gives a nonzero integral vector $\Vec{\alpha}\ge\Vec{0}$
with $\Inner{\Vec{\alpha},\Eff(\theta)}\le0$ for every projected cycle
$\theta$. Indeed impose coordinate sum one, take a vertex and
clear denominators. The simple cycle effects have
norm at most $A^2$, so $\|\Vec{\alpha}\|\le A^{O(1)}$. Erasing cycles gives
\[
 0\le\Inner{\Vec{\alpha},\Vec{y}}\le\Inner{\Vec{\alpha},\Vec{x}}+A^2\|\Vec{\alpha}\|_1 .
\]
Otherwise there is a tour at the exit of strictly positive
projected effect and debt $A^{O(1)}$, by the simple-cycle
construction at the start of Lemma~\ref{gain66} below.
Apply Lemma~\ref{lem:sim-cover}(2) in the projection with this
debt as target. If each projected coordinate had maximum at least
the threshold on this visit, the debt would be coverable at the exit.
Repeating the tour sufficiently often and
returning to the entrance would give a $J$-positive cycle there.
Hence one coordinate remains below a threshold $A^{O(1)}$.
This argument works also for a partial visit.

In the control states, encode $\Inner{\Vec{\alpha},\Vec{y}}$ in
the first case and the bounded coordinate in the second. The corresponding vector lies outside
$V_J^\perp$ by positivity, so all lifted cycles lie on a common line. Minors
bound its primitive generator by $A^{O(1)}$. The lifted graph
has at most $A^{O(1)}(1+\|\Vec{x}\|)$ controls and inherits
safety by projection. The line estimate applied once to this
entire graph proves the claim.
\end{proof}

We count one additional edge separately when entering the first
unsafe configuration. We do not multiply the single-visit
factors over a long sequence of visits. The crossing argument
below uses the whole sequence.
\subsubsection{Short increasing cycles}\label{prep66}

At the first unsafe configuration we need a cycle whose length
is bounded independently of the counter values there.

\begin{lemma}[Short increasing cycles]\label{gain66}
For each fixed dimension $d\ge1$ there is a polynomial $p_d$ such
that the following holds for every $d$-VASS $\mathcal V$ with
$A=\Size(\mathcal V)$ and configuration $q(\Vec{x})$. If $q(\Vec{x})$ admits a
$[d]$-positive cycle, it admits one of length at most $p_d(A)$.
The same implication holds for $[d]$-increasing cycles if the
cycle effects lie in a space of dimension at most two containing
a strictly positive vector.
\end{lemma}
\begin{proof}[Proof of Lemma~\ref{gain66}]
Suppose $q(\Vec{x})$ admits a $[d]$-positive cycle. Decompose
it into simple cycles and eliminate dependent columns to obtain
at most $d$ simple cycles whose nonnegative combination is
strictly positive.
By fixed-dimensional minors one may take integral multiplicities
bounded by $\PolyF{A}$ with aggregate effect at least $\Vec{1}$.
Connect their roots in the SCC of $q$ by simple paths starting and
ending at $q$. Multiplying the cycle counts by one plus the total
variation of the connecting paths gives a tour $\tau$ with
strictly positive effect and polynomial length and debt.
Repeating the given $[d]$-positive cycle covers this
debt at $q$. By Lemma~\ref{lem:sim-cover}(1), an access path to
such a configuration has length $a\le\PolyF{A}$. For update bound
$U$, appending $1+aU$ copies of $\tau$ gives net effect at least
$-aU\Vec{1}+(1+aU)\Vec{1}=\Vec{1}$.

Now assume the stated condition on the space of cycle effects.
Suppose $\sigma$ is a $[d]$-increasing cycle at $q(\Vec{x})$
but no $[d]$-positive cycle exists there. Let $J'$ be the set
of zero coordinates of its effect.
Projection onto $J'$ kills the effect of $\sigma$ and preserves a
strictly positive direction, so the projected space is a line.
If two visits to a control have distinct projected values, one
of the two cyclic intervals between them strictly increases all
of $J'$. Insert it at its root during one further traversal of
$\sigma$. The wrap-around interval is enabled on $J'$ because
$\sigma$ returns to the same projected value. Sufficiently many
earlier copies cover every other debt and give a $[d]$-positive
cycle at $q(\Vec{x})$, a contradiction. Thus each used control
has a fixed projected value. Apply the first part to the used
subgraph projected outside $J'$, then restore these fixed,
nonnegative values along the resulting word. This gives the
required increasing cycle. The polynomial $p_d$ may be chosen
uniformly over the at most $d$ possible projected dimensions.
\end{proof}
At the first unsafe configuration, Lemma~\ref{gain66} in the
projection therefore suffices for the lift of
Section~\ref{sec:prefix-lifting}. The following result controls
the safe part in rank two.

\Needspace{7\baselineskip}
\subsubsection{A scale-dependent first crossing}
Consider a private ray in a three-dimensional space $W=\Span K$,
with $\dim V_J=2$ and $\ker(\pi_J|_W)=\QQ\Vec{g}$. Assume
$\Supp(\Vec{g})$ consists of the varying coordinates outside $J$.

At the inlet retain its prescribed origin, if any, assuming that
its norm is at most $\hbound(1+X)$. At all other cuts, and at
the inlet if no origin is prescribed, take the least nonnegative
integral point on the line through the reference vector $\Vec{x}^*$,
\[
 \Vec{a}=\Vec{x}^*-
   \left(\min_{g_i>0}\left\lfloor x_i^*/g_i\right\rfloor\right)\Vec{g}.
\]
Primitivity makes every integral displacement on the line an
integer multiple of $\Vec{g}$. Across a guarded bridge keep both
origins fixed. The two reference indices can decrease by the same
number of steps as long as both stay nonnegative and the input
still meets the bridge guard.
Only the indices at the two ends of a removed portion may be
shared with other portions.

The nonnegative cone of $V_J$ is pointed and two-dimensional.
Choose physical coordinates $x,y$ defining its two facets. On $V_J$ every
other coordinate in $J$ is a nonnegative combination of these
two, by duality. On $A_q$ add the corresponding offset at $q$.
The visit count, total bridge variation and norm of each rigidity
constraint are at most $\hbound$, independently of $X$.
Each native visit has size
at most $\sbound$. The initial transverse readings have norm at
most $\hbound(1+X)$. Stop at the first
configuration admitting a $J$-increasing cycle or at the
opposite cut, whichever comes first.

\begin{lemma}[Crossing or a bounded prefix]\label{lem:cross70}
Under the preceding rank-two assumptions, fix an integer reserve
$1\le R\le\hbound$ and choose $C\le\hbound$ above both the inlet
factor and $R$, independently of $X$. For $X\ge1$ put
$Z=\lceil C(1+X)\rceil$. Before the first safe cut with
\[
                    \max(x,y)\ge Z,\qquad \min(x,y)\ge R
\]
both facet coordinates are bounded by $Z+B$ for a structural
$B\le\hbound$. Include the edge entering the first such cut
or, if no such cut occurs, the last edge into the first unsafe
position when present. Fix the reference transverse readings at
the visit boundaries. The resulting relation on the two exterior
private-ray indices contains a diagonal strip through
the reference pair, with bases at most $\hbound(1+X)$ and step
at most $\hbound$.
\end{lemma}
\begin{proof}[Proof of Lemma~\ref{lem:cross70}]
On a maximal excursion with $x\ge Z$ before the cut, $y<R$.
Two occurrences of the same control and the same $y$ cannot have
strictly increasing $x$, since the intermediate closed walk would
be enabled and nonnegative on every missing coordinate.
Use distinct control copies for visits. If $n$ counts these copies
and $U\ge1$ bounds all edge changes, there are at most $nR$
pairs of a control and a $y$-value on this excursion. Only
a first occurrence can increase the running maximum. Counting
the two bounding edges gives $B=U(2+nR)\le\hbound$. Interchange
$x,y$ for the other case. The nonnegative readouts and their
offsets bound all transverse readings by $\hbound(1+X)$.

Apply the reduction to a line above to each safe visit.
In the separating case mutually reachable copies of one control
have the same encoded value by the cycle sign. In the other case the
range has native size. The defining vector is orthogonal to
$\Vec{g}$ and lies outside $W^\perp$. Thus the lifted direction is
a plane containing $\Vec{g}$, of rank one on $J$. After checking
all newly rigid coordinates recompute the SCCs and take the
sequential sub-VASS selected by the lifted reference run.
For a range of native size the original cycles may have both
signs. In both cases the resulting segment $\mathcal U$ has
$\LocSize(\mathcal U)\le\hbound$ independently of $X$.
There are at most $\hbound(1+X)$ control copies and each
update has structural norm, so $\Size(\mathcal U)\le\hbound(1+X)$
since each lifted control has at most the original outdegree.
Fixing the missing coordinates at a visit endpoint leaves
a private ray with the same primitive $\Vec{g}$ throughout.
At each normalized origin $a_i<g_i$ for some $i$ with $g_i>0$.
Together with the fixed missing values and the rigidity constraints,
this bounds the base affinely by minors. Outside $\Supp(\Vec{g})$,
the coordinates in $J$ satisfy the transverse bound above.
All others were already rigid and have affinely bounded readings. On the lifted SCCs of each
original visit, these readings, the number of SCCs and the fixed
variation are thus affine. Hence
Theorem~\ref{thm:local70} yields one strip per original visit.
For a bridge $\pi$ from the ray with origin $\Vec{a}$, write
$v=u+\delta$ for its index shift.
The reference ensures the guard where $g_i=0$. The least admissible
input index is
\[
 \max\bigl(\{0,-\delta\}\cup
  \{\lceil(\Drop(\pi)_i-a_i)/g_i\rceil:g_i>0\}\bigr).
\]
The shift and hence both least indices are affinely bounded.
This gives a strip of axial cap zero, also for the last single edge.
Compose by Theorem~\ref{thm:chain70}. The number of original
visits and bridges, unlike the number of lifted SCCs, is bounded
independently of $X$. The sum of these bases is therefore affine.
\end{proof}

\subsection{Pumping to full support}\label{sec:sim70}
We give a length estimate used in the point scan, then prove the
two-coordinate correction needed also at shared endpoints.
Appendix~\ref{sec:full-support-proof} combines this correction
with the three-dimensional construction from a point.

Constants $Q(A)=A^{O(1+\log A)}$ may differ between occurrences.
In particular $Q(\hbound)$ is still of class $\hbound$.
We need linear dependence on the endpoint norms.

\begin{lemma}[Affine length in a plane]\label{lem:planar-length70}
Let $\mathcal V$ be a geometrically $2$-dimensional VASS with
at most three counters. For $A=\Size(\mathcal V)$ and some
absolute $c$,
\[
 p(\Vec{s})\xrightarrow{*}q(\Vec{t})\quad\Longrightarrow\quad
 \min\{|\pi|:p(\Vec{s})\xrightarrow{\pi}q(\Vec{t})\}
 \le A^{c(1+\log_2 A)}(1+\|\Vec{s}\|+\|\Vec{t}\|).
\]
\end{lemma}
\begin{proof}[Proof of Lemma~\ref{lem:planar-length70}]
Pad to three counters. Simple cycle effects have norm at most
$A^2$ and span a space of dimension at most two. By minors,
there is a common nonzero integer normal of norm $A^{O(1)}$.
By~\cite[Theorem~3.4]{FYZ} fix a linear path scheme of length
$A^{O(1)}$ witnessing reachability.
Count each fixed transition and each factor $\beta^*$ as one
slot. The empty scheme needs no transitions.

Any nonempty interval of slots is realized by a sequential $3$-VASS.
Give each slot private controls. Use one edge for a fixed transition
and a directed cycle labelled by $\beta$ for $\beta^*$, entering
and leaving at the same control. Join consecutive slots by zero
edges. This enforces the order even for adjacent stars. In either
orientation all cycle effects are orthogonal to the chosen normal,
and the SCC count, SCC sizes and bridge norms are $A^{O(1)}$.

Split an interval of at least two slots into two nearly equal
halves. From its current ends $\Vec{s}',\Vec{t}'$ apply
Lemma~\ref{lem:mixed-repair}(1) to the first half forwards and
the second backwards with singleton inputs. Choose two hybrid
sets containing the same witnessing midpoint. Their period norms
are $A^{O(1)}$ and their base norms are at most
$A^{O(1)}(1+\|\Vec{s}'\|+\|\Vec{t}'\|)$.
Equating the two representations gives three equations.
Lemma~\ref{lem:fixedrows}(2) gives a solution dominated by the
concatenation of the two original coefficient vectors. This preserves both caps and bounds the new midpoint
by $A^{O(1)}(1+\|\Vec{s}'\|+\|\Vec{t}'\|)$.

Recurse with this midpoint. The largest endpoint norm $M_j$ at
depth $j$ satisfies $1+M_{j+1}\le A^{O(1)}(1+M_j)$, so after
$O(1+\log A)$ levels all endpoint norms are bounded by
$A^{O(1+\log A)}(1+\|\Vec{s}\|+\|\Vec{t}\|)$.
At a single star of nonzero effect the repetition count is at
most the sum of the endpoint norms. A zero-effect star can be
skipped. Summing over the slots and counting the length of each
cycle word costs only another factor $A^{O(1)}$.
\end{proof}

\subsubsection{The four periods in projection}\label{sec:purchase70}
First consider an independent endpoint. Write $\Lambda=W\cap\ZZ^4$
and let $\Vec{g}$ be the primitive nonnegative generator of the kernel of
the missing projection on $W$. Take a lattice basis
$(\Vec{\ell}_1,\Vec{\ell}_2,\Vec{g})$ of $\Lambda$ and denote
by a bar the first two lattice coordinates.
The physical facet coordinates $x,y$ on the missing projection are
linear coordinates on this quotient, with control offsets on affine
translates. Suppose $W^\perp$ is generated by a nonzero integer
vector of norm at most $\sbound$ and the native simple-cycle
effects have norm at most $\sbound$. The lattice basis can be
chosen with norm at most $\sbound$. Both changes of coordinates
and their inverses then have coefficient bound $\sbound$, as
shown below. The line of $\Vec{g}$ is determined by $W$
and the missing positions. The arithmetic step itself can be
$h \Vec{g}$ for an integer $1\le h\le \hbound$.

\begin{lemma}[Exact two-coordinate correction]\label{lem:exact70}
Use the projected setting and bounds on visits and bridges above. Fix the
structural upper bound on $h$ first. There are integers
$1\le R\le\hbound$ and $1\le N_0\le\sbound$, uniform in the
cut, input, cap and multiplier, with the following property.
At the cut take an arithmetic inlet
$\{\Vec{a}+kh\Vec{g}:k\in\NN,\ k\le\budgetcap\}$
and a reference traversal starting from a member of this set.
Suppose the two facet readings satisfy $x\ge Z$, $y\ge R$,
where $Z\ge R$ is an integer. For any integer $1\le M\le\hbound$
put $L=3+N_0\lceil\log_2(2+hM)\rceil$.
Starting at the cut, consider $L$ consecutive nonempty
portions $S_1,\ldots,S_L$ with at most $\hbound$ visits in
total. Each $S_i$ must
satisfy~\eqref{eq:pump-prefix}. In particular one may take the successive
shortest prefixes of Section~\ref{sec:ordered-pumping}.
Choose one simple cycle in each of $S_{L-1},S_L$ with independent
projected effects. Let $\Delta$ be the absolute determinant of
their two quotient coordinate columns. This choice may be fixed
before specifying the arithmetic inlet.
Positivity below is relative to the varying coordinates.
There are a nonnegative
integral base $\Vec{w}$ of norm at most $\|\Vec{a}\|+\hbound$ and
a matrix of four positive periods
\[
 P_{\rm pump}=(\Vec{v},\ \Vec{v}+h\Delta\Vec{\ell}_1,
 \ \Vec{v}+h\Delta\Vec{\ell}_2,\ \Vec{v}+h\Delta\Vec{g})
\]
of norm at most $\hbound$, with $1\le\Delta\le\sbound$,
satisfying the following property.
For each $\Vec{\lambda}\in\NN^4$ with
$Z\le T=\|\Vec{\lambda}\|_1\le MZ$, the point
$\Vec{w}+P_{\rm pump}\Vec{\lambda}$ is attainable at the end of $S_L$
with input coefficient $k\le B_0+B_1T$ whenever
$B_0+B_1T\le \budgetcap$, for structural constants
$B_0\le\hbound$, $B_1\le\sbound$. The reference output belongs
to $\Vec{w}$ plus the integer span of the four periods. The
bounds on the base, periods and constants are uniform in $M$
and the choice of $S_1,\ldots,S_L$.
The period bound and $B_1$ are independent of the reserve and
absolute offsets as well.
\end{lemma}
\begin{proof}[Proof of Lemma~\ref{lem:exact70}]
Write $\Vec{\lambda}=(T-z_1-z_2-z_3,z_1,z_2,z_3)^\top$,
where $z_i\in\NN$ and $\sum_i z_i\le T$. The target is
\[
 \Vec{w}+T\Vec{v}+h\Delta
 (z_1\Vec{\ell}_1+z_2\Vec{\ell}_2+z_3\Vec{g}).
\]
\paragraph*{Selecting cycles for growth and correction.}
The span condition permits the stated choice of cycles.
For their effects $\Vec{b}_1,\Vec{b}_2$ the matrix
$B=(\overline{\Vec{b}}_1,\overline{\Vec{b}}_2)$ is nonsingular
and $\Delta=|\det B|$. By the positivity condition,
$S_1$ contains a simple cycle of effect $\Vec{r}$ with
$y$-increment $r_y>0$. In each $S_i$ with $1<i<L-1$, choose
a nonnegative integral combination of simple cycles positive on
both facets.
Indeed, require both increments to be at least one. At a vertex
of this nonempty pointed polyhedron at most two coefficients are
nonzero. Clearing the corresponding minor gives multiplicities and
physical effect of norm
at most $\sbound$ by minors. Let $U\ge2$ be a common integral
bound on the fixed variation of each cycle and of a whole
combination. We may take $U\le\sbound$. There are at most
$(2U+1)^4$ physical effects of such combinations. Among the
$L-3$ middle portions one effect $\Vec{d}$ occurs at least
$(L-3)/(2U+1)^4$ times. Retain these portions for growth.

\paragraph*{Preserving residues within each visit.}
We give a uniform estimate for every modulus up to $K_*$,
where $K_*$ bounds $h\Delta$ for all candidate corrections. For $1\le K\le K_*$ shorten
the reference control walk of each visit modulo $K$ on all four
physical coordinates by erasing loops in the residue product.
A visit with $n$ controls needs at most $nK^4$ edges. Include a
closed detour repeated $K$ times to each selected cycle root, using
simple paths to and from that root and the first pass for insertions.
There are at most two roots per visit. Write $m$ for the number of
visits, $V_{\rm br}$ for bridge variation, and $s_0$ for a
common bound on SCC sizes and internal update $1$-norms. We may use
\[
 V=V_{\rm br}+m s_0^2(K_*^4+6K_*)
\]
as a bound on the total fixed variation. This allows three roots
per visit, as needed below. Thus $V\le\hbound$ for $K_*\le\hbound$.
All control paths here use the SCCs left after the rigid checks.

Take $\eta\ge1$ so that $x,y\ge\eta$ suffice for every other
missing guard. For a readout $\alpha x+\beta y+\delta_q$
it suffices to take $\eta\ge|\delta_q|/(\alpha+\beta)$.
Here $\alpha,\beta\ge0$ and $\alpha+\beta>0$. The coefficient bounds on
$\alpha,\beta$ and the offset bound give $\eta\le\hbound$.
It suffices throughout to take
\[
         R\ge\max\{4(V+\eta+U),\,64U^2K_*\}.
\]
For this lemma use $K=h\Delta$. Write $\Vec{\sigma}$ for the
displacement of the shortened walk with detours, before any
insertions. Take $\Vec{w}=\Vec{a}+\Vec{\sigma}+k_0h\Vec{g}$,
choosing $k_0\ge0$ large enough to cover all fixed debts on the
support of $\Vec{g}$ and congruent to the reference inlet count modulo
$\Delta$. The residue costs fewer than $\Delta$ extra copies, so
$k_0\le\hbound$. The reserve covers the missing guards by their
nonnegative readout. The inlet adjustment and the change of walk
both lie in $W\cap h\Delta\ZZ^4=h\Delta\Lambda$ by construction.
Thus the reference output lies in $\Vec{w}+h\Delta\Lambda$, as required
since differences of the displayed periods generate $h\Delta\Lambda$.

\paragraph*{Executing the cycles in visit order.}
In $S_1$ insert
\[
 a_0=h\Delta\left\lfloor\frac{Z}{4Uh\Delta}\right\rfloor
 \quad\text{copies of the cycle of effect }\Vec{r},\qquad
 Z/(8U)\le a_0\le Z/(4U),
\]
where the lower bound uses $Z\ge R\ge8Uh\Delta$. The $x$-loss is
at most $Z/4$. On $y$ the prefix debt is at most $U$ because
each copy increases $y$ by at least one. After setting aside $\eta+V$ on
both facets there remains at least $Z/(8U)$ on each. For this
account keep only the initial readings and accumulated insertions,
so the fixed variation is counted just once.

Next make exactly $hR_{\rm g}T$ copies of the combination of effect
$\Vec{d}$, for the multiple $R_{\rm g}$ of $\Delta$ chosen below.
In each selected $S_i$, group all copies of each cycle at its
root in the fixed walk, respecting the order of the visits.
If $H$ is the smaller current facet reserve
after setting aside fixed costs, take the largest multiple of
$h\Delta$ at most $H/(2U)$, truncated to the remaining count.
Initially $H\ge4Uh\Delta$. Each untruncated batch costs at most
$H/2$ in prefix debts and increases each reserve by at least
$H/(4U)$. The other missing coordinates obey their guards by the
reserved offsets. Once $H\ge4UhR_{\rm g}MZ$ the entire remaining count
fits in one batch. Starting from $H\ge Z/(8U)$, at most
\[
     1+\left\lceil\log_{1+1/(4U)}(32U^2hR_{\rm g}M)\right\rceil
\]
selected portions suffice. Let $R_{\rm g}^*$ be the uniform upper
bound on $R_{\rm g}$ obtained below. Since
$\ln(1+1/(4U))\ge1/(8U)$, we can take
\[
 N_0=(2U+1)^4
 \bigl(2+\lceil 8U(1+\log_2(32U^2R_{\rm g}^*))\rceil\bigr).
\]
Indeed the required number is at most
$N_0\lceil\log_2(2+hM)\rceil/(2U+1)^4$.

\paragraph*{Correcting the displacement and bounding the input.}
Put
\[
             \Vec{v}=h\bigl(R_{\rm g}\Vec{d}+q(\Vec{b}_1+\Vec{b}_2)+C \Vec{g}\bigr).
\]
In $S_{L-1}$ and $S_L$ use the respective counts
\[
              hqT\Vec{1}+
              B^{-1}\bigl(h\Delta(z_1,z_2)^\top-a_0\overline{\Vec{r}}\bigr).
\]
They are multiples of $h$ by the adjugate formula. Since $a_0\le Z\le T$,
choose the least integer $q$ larger than
$2(2\Delta\|B^{-1}\|+\|B^{-1}\overline{\Vec{r}}\|)$ to put the two counts in
$[hqT/2,2hqT]$. Put
$D_\ell=\max\{\|\Vec{\ell}_1\|,\|\Vec{\ell}_2\|,\|\Vec{g}\|\}$
and take the least multiple $R_{\rm g}$ of $\Delta$ above
$4Uq+\Delta D_\ell$. Each varying missing coordinate of
$\Vec{d}$ is a positive integer by the facet representation.
Thus all four projected periods are positive, and
$hR_{\rm g}T\Vec{d}$ covers the correcting debts on both facets. The desired variable displacement and the actual inserted
displacement now agree in the quotient. Their difference belongs
to $h\ZZ\Vec{g}$, since each is in $h\Lambda$. In units of $h\Vec{g}$ the
difference is $CT+\varepsilon$.
The three period corrections total at most $h\Delta D_\ell T$
in norm. Subtract the initial $a_0$ copies and the deviations
from $hqT$ on the two correcting cycles. The growth terms cancel.
Since $\|\Vec{g}\|\ge1$, we obtain
\[
 |\varepsilon|\le H_{\rm ax}T,\qquad
 H_{\rm ax}=\Delta D_\ell+U(1+2q).
\]
All insertions together have negative variation on any supported
coordinate at most $hH_{\rm debt}T$, where
$H_{\rm debt}=U(1+R_{\rm g}+4q)$. Both constants are at most $\sbound$.
Take $C=1+H_{\rm ax}+H_{\rm debt}$, or any larger integer
of the same size bound. This exceeds $U(R_{\rm g}+2q)+\Delta D_\ell$,
so every period is positive also on $\Supp(\Vec{g})$.
Since each positive entry of $\Vec{g}$ is at least one, the additional
$CT+\varepsilon\ge H_{\rm debt}T$ units cover all these debts. The
complete inlet count satisfies
\[
 0\le k=k_0+CT+\varepsilon\le k_0+(C+H_{\rm ax})T.
\]
For each correcting pair we may use worst-case bounds on
$\Vec{r},\Vec{d}$ when choosing $q,R_{\rm g},C$ in that order. All three
depend polynomially only on the native data and the lattice basis
and inverse. In particular, $U$ and $R_{\rm g}$ determine $N_0$
independently of the absolute offsets, $K_*,R,Z,M$ and the cap.
Use $B_1=C+H_{\rm ax}$ and a uniform upper bound on $k_0$ as $B_0$.
\end{proof}

Thus $\Vec{w}+P_{\rm pump}^{[Z,MZ]}$ consists of attainable
outputs whenever $\budgetcap\ge B_0+B_1MZ$. The reference output
need only belong to the signed affine lattice. At a shared endpoint
we also need the original ray index for matching with the adjoining
interval. Lemma~\ref{lem:obs71} retains this value in the lift.

\begin{claim*}[Direction data and transverse bounds]
If $W$ admits a nonzero integer normal of norm at most $\hbound$, the
preceding construction still has $1\le\Delta\le\sbound$ and
costs at most $\hbound(1+T)$ inlet copies. In addition, consider a
safe projected part of the reference before the first
$J$-increasing cycle becomes available. If $Y\ge1$ bounds its
initial transverse norm and fixed offsets, the true transverse
norm over $L$ successive shortest prefixes satisfying
\eqref{eq:pump-prefix} in projection, followed by a possible
suffix with no such prefix, is at most $B_*^{c(L+1)}Y$ for
structural $B_*\le\hbound$ and an absolute $c$. This last
estimate concerns only the safe part and its final outgoing edge.
\end{claim*}
\begin{proof}[Proof of the direction and transverse bounds]
We first compare the correcting determinants and then bound the transverse readings.
\paragraph*{Dependence on the normal to $W$.}
The map from quotient lattice coordinates to the physical facet
pair has an integral
nonsingular matrix $F_{\rm fac}$.
The matrix $F_{\rm fac}B$ consists of the physical facet increments of the
two native correcting cycles. Thus
$1\le\Delta\le|\det(F_{\rm fac}B)|\le\sbound$.
The combinations growing both facets are also chosen in physical
coordinates. Their costs and the growth factor per batch are native.
Let $s_0$ bound the native SCC sizes. In four coordinates
(padding with zeros if needed), fix $\Vec{\alpha}\in\ZZ^4$
with $W=\Vec{\alpha}^\perp$ and $\|\Vec{\alpha}\|\le2^b$.
The lattice basis extending $\Vec{g}$ and its inverse on
$W$ can be chosen with coefficient
bounds $(s_0 2^b)^{O(1)}$. Indeed, apply unimodular column
operations to $\Vec{\alpha}^{\top}$ until a single nonzero entry
remains. The other three columns of the transformation form a basis of
the saturated lattice $\Lambda$. By minors, the primitive generator
$\Vec{g}$ of the kernel of the projection and its coordinates in
this basis have norm $2^{O(1+b)}$. Its coordinate tuple is primitive.
Send the tuple to the last unit vector by unimodular row operations,
changing the basis by the inverse. Both reductions use successive
two-entry gcd computations. The B\'ezout
coefficients at each step are at most the current largest entry
in absolute value, so constantly many such steps cost only a
fixed power. Thus $\max\{q,R_{\rm g},C\}\le(s_0 2^b)^{O(1)}$. In the
bound on the number of growth batches the logarithm of $R_{\rm g}$
contributes additively. In the displayed choice of $N_0$, the
factor $(2U+1)^4$ and $U$ are polynomial in $s_0$, so
$N_0\le s_0^c(1+b)$ for an absolute $c$. Likewise
$B_1\le(s_0 2^b)^{O(1)}$. The fixed costs may use the modulus
bound, but the homogeneous choices do not.

\paragraph*{Bounding the reference traversal along a pumping interval.}
Let $Y$ bound the entering transverse norm, offsets and one.
Every safe portion failing~\eqref{eq:pump-prefix} in projection
costs a single growth factor $B_*$ of class $\hbound$, independent
of $Y,M$. Indeed, use private control copies for visits. If the
span condition fails, the projected rank is at most one, so the
line estimate of Appendix~\ref{app:safe-prefix} applies to the
entire graph. In rank two the combined cone misses strict
positivity. For a common separating vector, the inner product with
the counters is bounded by its initial value plus its variation
on simple paths and bridges. Encoding it in the control states
as in Appendix~\ref{app:safe-prefix} gives a line with at most
$\hbound Y$ control copies. Apply the line
estimate once to the lift.

A single visit satisfying~\eqref{eq:pump-prefix} also costs at
most $B_*$ by the coverability argument in
Appendix~\ref{app:safe-prefix} and the same line estimate. Removing the last visit from a shortest prefix
satisfying~\eqref{eq:pump-prefix} leaves an empty portion or one
failing the condition. Thus the entire prefix costs at most
$B_*^2$. One more factor handles the remaining suffix if no
further prefix exists. Enlarge $B_*$ to include the
fixed variation and the bound for the final outgoing edge.

Use Lemma~\ref{lem:cross70} at a fixed structural multiple of
$Y$ as threshold. If there is no crossing its estimate suffices.
Otherwise form the pumping interval in projection with
$L=3+N_0\lceil\log_2(2+hM)\rceil$, retaining the remaining
suffix if fewer than $L$ prefixes exist. The same estimate
applies to any initial part of the last prefix. Throughout, the
transverse norm is at most
$B_*^{O(L+1)}Y$. Since $h,M\le\hbound$, both $L$ and $\log B_*$
are at most $\sbound$ after enlarging the class representatives,
so this factor remains of~class~$\hbound$.
\end{proof}

\Needspace{12\baselineskip}
\subsubsection{Proof of Lemma~\ref{lem:full-support-pumping}}\label{sec:full-support-proof}

\fullSupportPumping*

\begin{proof}[\normalfont\bfseries Proof of Lemma~\ref{lem:full-support-pumping}]
\leavevmode\par\nobreak
\noindent
Write $\Lambda=W\cap\ZZ^4$. Use the bounds of
Section~\ref{sec:main-preparation} on the original segment.
In particular the total number of visits and the total bridge
variation are at most $\hbound$, independently of $X$ and $M$.
We fix the reserve and the coefficient of the logarithm in $L$
using these bounds, before choosing the interval. Write
$S_1,\ldots,S_L$ for its successive prefixes. Only the two
conditions in~\eqref{eq:pump-prefix} are needed here.

\paragraph*{In projection.}
Use Lemma~\ref{lem:exact70} with the bound on the normal to $W$
in Appendix~\ref{sec:purchase70}. The two physical facet increments of
each simple cycle have norm at most $s_0^2$, so the determinant
comparison there gives $\Delta\le H_0=2s_0^4$. Take
$K_*=2^{b_{\rm dir}}H_0$ to bound $h\Delta$, then choose $R$.
The estimate there gives
$N_0\le s_0^c(1+b_{\rm dir})$. These choices are uniform over
the possible correcting pairs. For the given interval first choose
the correcting cycles in $S_{L-1},S_L$, fixing their determinant
$\Delta$. Only now choose an input at the starting cut.

Write $\Vec{x}^*=\Vec{a}_{\rm cut}+j^*e\Vec{g}$ in the arithmetic interval.
Replace $j^*$ by its least nonnegative residue $j_0$ modulo
$h\Delta/\gcd(e,h\Delta)$. Then
\[
 \Vec{u}=\Vec{a}_{\rm cut}+j_0 e\Vec{g},\qquad
 \Vec{x}^*-\Vec{u}\in h\Delta\NN\Vec{g}.
\]
Since $j_0\le j^*$, the chosen member respects the cap.
Also $j_0<h\Delta$ and $\|\Vec{g}\|\le\|P\|$, so
$\|\Vec{u}\|\le\hbound X$. The starting condition gives a lift
with input coefficient sum at most $\hbound X$.

Apply Lemma~\ref{lem:exact70} to the auxiliary inlet
$\Vec{u}+\{h\Vec{g}\}^*$ with no cap. The reference starts in this
inlet and the two facet readings are unchanged. The lemma gives
the base $\Vec{w}$ and the four periods, whose differences from
the first generate $h\Delta\Lambda$. In particular the reference
output lies in $\Vec{w}+P_{\rm pump}\ZZ^4$. The reserve covers
the fixed debts on $J$ and the initial $k_0$ copies cover those on
$I$. Thus $\Vec{w}\in A_q\cap\NN^4$ and
$\|\Vec{w}\|\le\|\Vec{u}\|+\hbound$. The period norm is at most
$(s_0 2^{b_{\rm dir}})^{O(1)}$.

For the prescribed coefficient vector the corrected walk uses
$k\le\hbound(1+T)$ inlet copies. Translate the prefix to $\Vec{u}$
by $kh\Vec{g}$, then translate the entire run by $sh\Vec{g}$.
If the old column $j$ supplies $h\Vec{g}$ and $\Vec{\xi}$ is the
input coefficient vector for $\Vec{u}$ embedded in the designated positions of
$P$ with zeros elsewhere, return
\[
                 \Vec{\xi}+(k+s)\Vec{e}_j .
\]
The returned coefficient vector has one-norm at most
$\hbound(X+T+s)$. Test all preceding constraints on this vector.
The auxiliary inlet relaxes none of them.

\paragraph*{From a point.}
Here $J=\Supp(K)$, $Z=X$ and $h=1$. Since $\pi_J$ is injective
on $W$, \eqref{eq:pump-prefix} gives $\CycleSpace(S_i)=W$ for every $i$.
Choose independent simple-cycle effects $\Vec{b}_1,\Vec{b}_2,\Vec{b}_3$,
one successively from each of $S_{L-2},S_{L-1},S_L$.

Each effect has norm at most $s_0^2$. Applied to any such triple,
the lattice calculation of Appendix~\ref{sec:purchase70} gives
a basis $(\Vec{\ell}_1,\Vec{\ell}_2,\Vec{\ell}_3)$ of $\Lambda$
and inverse coordinates of coefficient bound $s_0^{O(1)}$.
Let $B$ have the three effects as columns in this basis.
Factoring out $B$ shows that $\Delta=|\det B|$ divides every
three-row minor of the physical effect matrix. Some minor is
nonzero, so $\Delta\le H_0=6s_0^6$.

In each of the first $L-3$ prefixes, choose a combination of
simple cycles strictly positive on $J$. Requiring increments at least one
on $J$ and taking a basic solution uses at most three cycles by
the rank bound. Clearing its minor gives integral multiplicities
bounded by $s_0^{O(1)}$. Fix $U\ge2$ polynomial in $s_0$ bounding
the total variation of any chosen combination and of each
correcting cycle. With the visit and bridge bounds $m,V_{\rm br}$
of Lemma~\ref{lem:exact70}, take
\[
 V=V_{\rm br}+m s_0^2(H_0^4+6H_0),\qquad
 R=2V+8UH_0+2 .
\]
For each candidate triple take $a=1+2\|\Delta B^{-1}\|$ and
let $R_{\rm g}$ be the least multiple of $\Delta$ strictly above
$6aU+\Delta\max_i\|\Vec{\ell}_i\|$. Both are positive integers
bounded by $s_0^{O(1)}$. With a common upper bound $R_{\rm g}^*$ for $R_{\rm g}$,
the choice of $N_0$ in Lemma~\ref{lem:exact70} gives $N_0\le s_0^c$.

For the actual triple, use the prefix in the reference residue
modulo $\Delta$ supplied by the starting condition. Shorten the
remaining reference walk modulo $\Delta$ and repeat each closed
detour to a selected cycle root $\Delta$ times, inserting cycles
on the first pass. Before insertions the fixed variation is at most
$V$, allowing three roots per visit. Thus the resulting base
$\Vec{w}\in A_q\cap\NN^4$ has norm at most $H_{\rm in}X+V$.
The difference from the reference output belongs to
$W\cap\Delta\ZZ^4=\Delta\Lambda$.

Some positive effect $\Vec{d}$ occurs in at least
$(L-3)/(2U+1)^4$ of the first $L-3$ prefixes. Put
\[
 \Vec{p}_0=R_{\rm g}\Vec{d}+a\sum_{i=1}^3\Vec{b}_i,\qquad
 \Vec{p}_i=\Vec{p}_0+\Delta\Vec{\ell}_i\quad(1\le i\le3).
\]
By the choice of $R_{\rm g}$ the periods are positive on $J$ with norms
$s_0^{O(1)}$. Their differences generate $\Delta\Lambda$.

For $X\le T\le MX$, insert $R_{\rm g}T$ copies of the combinations with
effect $\Vec{d}$ in visit order. Set aside $V$ and start with
reserve $Y=RX-V\ge\max\{X,4U\Delta\}$ on $J$.
At each selected prefix take $\Delta\lfloor Y/(2U\Delta)\rfloor$
copies, truncated to the remaining count. Group all copies of
each cycle at its first detour. In any visit order the total
variation of these insertions is at most $Y/2$.
An untruncated batch multiplies $Y$ by at least
$1+1/(4U)$. Once $Y\ge2UR_{\rm g}MX$, the remaining multiple of $\Delta$
fits in one batch. Hence
\[
 1+\left\lceil\log_{1+1/(4U)}(2UR_{\rm g}^*M)\right\rceil
 \le (L-3)/(2U+1)^4
\]
prefixes suffice. For the last three entries $\Vec{z}$ of $\Vec{\lambda}$ use the
three final cycles with counts
\[
              aT\Vec{1}+\Delta B^{-1}\Vec{z}.
\]
These counts are integral by the adjugate formula and lie in
$[aT/2,2aT]$ since $\|\Vec{z}\|_1\le T$. The growth $R_{\rm g}T\Vec{d}$
covers the prefix debt of at most $6aUT$ and brings the total
effect to $P_{\rm pump}\Vec{\lambda}$. The input coefficient vector is empty.
A common bound on the factors above gives $H$ independently of $M$.
\end{proof}

\subsection{Scanning from a point to the first simultaneous reserve}\label{sec:front71}
For a point inlet we must control all visits up to the first
position admitting a simultaneous reserve. We use the global
bound classes of Section~\ref{sec:strategy}. An affine bound
is $\hbound X$ with $X\ge1$ and coefficient independent of $X$.

\paragraph*{Setting and inputs.}
An interval is a fixed ordered sequence of at most $\hbound$ visits.
A visit traverses a strongly connected graph between prescribed
controls. Use separate copies for the visits and keep the fixed
bridges. Specify rigidity constraints with a common three-dimensional
direction space $W$ in at most four physical coordinates.
Use defining vectors of norm at most $\sbound$. After the
rigid checks, keep all constraints and
project onto the varying coordinates. Assume $W$
contains a vector strictly positive on these coordinates. The size, including update norms, of
each native visit is at most $\sbound$. At each control $q$ assume
$A_q=\Vec{a}_q+W$ for some $\Vec{a}_q$ of norm at most $\hbound$. The total fixed variation and the total
simple-path variation are each at most $\hbound$. Edges otherwise test only nonnegativity.

The prefix argument also allows defining vectors of norm
at most $\hbound$. Use the larger bound in the projection minors
and in the parameter $A$ of Lemma~\ref{lem:select71}. The logarithm of
$A^{O(1+\log A)}$ is $O((1+\log A)^2)$, hence at most $\sbound$.
When the cycle effects of a portion span $W$, three independent
native effects already give a basis of norm at most $\sbound$.
For a pumping interval in projection the preceding quotient
calculation applies.

We use two consequences of the preceding transfer results.
For a segment in a plane, assume its local size and inlet step
are structural, while its SCC count, total bridge variation,
offsets and inlet base are affine. By Lemma~\ref{band66} with the
\hyperref[par:bridge-estimate]{bridge estimate}, the outputs have
a finite hybrid cover with affine bases and structural periods
and weights. These hypotheses hold when we encode a form of
structural norm over an affine range in the native graph and its
cycle increments have one sign in each SCC. Indeed the native
graph size is structural, and the local size after encoding is
bounded independently of the range by Section~\ref{sec:encoding-sizes}.
The same cover bounds
hold for coherent hybrid inlets with structural periods and
weights by Appendix~\ref{transfer66}.
Restricting to an exit interval with affine base and structural
step gives a finite union of arithmetic intervals.
Select a member containing the reference output. A selected output $\Vec{y}$ lifts to an input
of norm at most $\hbound(X+\|\Vec{y}\|)$ by reverse extraction and
Lemma~\ref{lem:fixedrows}(2). Passing to a componentwise minimal solution
below the combined coefficient vector preserves all caps.

For a common primitive ray $\Vec{g}$ with rank-one transverse
projection, fix the transverse values at each interface. Under
the local assumptions of Appendix~\ref{sec:ray70}, including affine
transverse bounds, slot count and fixed variation, apply
Lemma~\ref{lem:diagonal-strips} to the chain. The strip has affine
bases and structural step. Lemma~\ref{lem:axial70} propagates the
inlet cap with the same bounds on bases and input coefficients in the lift.

Different coordinates may attain their maxima at different
positions. We need a simultaneous reserve on the unprotected
coordinates while respecting the lower bounds on the others.

\Needspace{5\baselineskip}
\begin{lemma}[Selective simultaneous covering]\label{lem:select71}
There are fixed functions $Q,Q'$ and a constant $c$ such that
$1\le Q(A),Q'(A)\le A^{c(1+\log_2 A)}$ for all $A\ge2$ and
the following holds. Consider a $d$-VASS $\mathcal V$ with
$d\le4$ and $\Size(\mathcal V)\le A$. Suppose all cycle effects
belong to a space $W\subseteq\QQ^d$ of dimension at most three
such that $W^\perp$ has a basis of integer vectors of norm at
most $A$. Suppose the counter vectors on a run from $p(\Vec{s})$
to $q(\Vec{x})$ lie in $W+[-AT,AT]^d$
for $T\ge1$. On a protected set $J\subseteq[d]$ prescribe
lower bounds $0\le l_i\le\min(A,x_i)$. Suppose every coordinate
outside $J$ has maximum at least $Q(A)T$ on the run. Then from
$p(\Vec{s})$ a run reaches $q$ with final readings at least
$l_i$ on $J$ and at least $T$ elsewhere.
The final norm is at most $\|\Vec{s}\|+Q'(A)T$ for starting counter vector $\Vec{s}$,
with the functions specified above. Finite residue controls can
be included in $A$. The length is at most $Q'(A)T^4$.
If $\dim W\le2$ and $d\le3$, it is at most
$Q'(A)(1+\|\Vec{s}\|+T)$.
\end{lemma}
\begin{proof}[Proof of Lemma~\ref{lem:select71}]
Induct on $\dim W$. If all coordinates are protected,
Lemma~\ref{lem:sim-cover}(1) gives a witness of polynomial length in
$A$. Otherwise $\dim W=0$ is impossible for $Q(A)>A$ by the offset
bound. In the induction step put $Q(A)=F^5$ with an integer
$F$ chosen using only $A$ and lower-dimensional bounds.

Cut at the first position where some coordinate is at least $F^5T$,
possibly the initial position. At this cut one of the intervals
$[F^jT,F^{j+1}T)$, $0\le j<5$, contains no coordinate.
The high reading lies outside their union, leaving at most
$d-1\le3$ readings in the five intervals. Write $L=F^jT$ for its left endpoint and retain
the coordinates below $L$. If projection onto them were injective
on $W$, inversion by minors and the offset bound would give
norm at most $P(A)(L+AT)<FL$ at the cut, taking
$F>(1+A)P(A)$ for a fixed polynomial $P$. This contradicts the
high reading. Thus the dimension drops to at most two and at
most three coordinates remain.

Each retained unprotected coordinate has maximum at least $F^5T$
on the suffix by minimality of the cut. Projection preserves the
offset bound. By Lemma~\ref{lem:rigid-bases}, $W$ has a basis of
integer vectors of norm $A^{O(1)}$. Project these vectors and
retain a basis of the image. By the same lemma, the orthogonal
complement of the image has a basis of integer vectors of norm
at most $A'=A^{O(1)}$, with $A'\ge A$.
Take $F$ above the lower-dimensional threshold at $A'$.
Induction gives a projected endpoint of norm at most
$L+Q'_{\rm low}(A')T$. The projected graph is geometrically
$2$-dimensional. Lemma~\ref{lem:planar-length70} gives a witness
of length at most $C(A)(1+L+T)\le3C(A)L$, where
$C(A)\le A^{O(1+\log A)}$ absorbs $Q'_{\rm low}(A')$ and is
independent of $F$. For an empty projection take
a simple control path. Taking also $F>5A(C(A)+1)$ leaves
each omitted coordinate above both $T$ and $A$ throughout.
Its initial reading at the cut is at least $FL$ and its loss
is at most $3AC(A)L$.

The cut norm is at most $\max(\|\Vec{s}\|,F^5T+A)$.
Before a noninitial cut erase repeated configurations. Thus the
length and the excess of the final norm over $\|\Vec{s}\|$ are at most
\[
 A(1+F^5T)^4+3C(A)F^4T,\qquad
 F^5T+A+3AC(A)F^4T,
\]
respectively. Since $(A')^{O(1+\log A')}=A^{O(1+\log A)}$ and there
are at most three dimension drops, taking fixed powers, products
and maxima preserves this bound for $Q,Q'$.
If $\dim W\le2$ and $d\le3$, shorten once more to
the selected endpoint by Lemma~\ref{lem:planar-length70} and take
the shorter witness.
\end{proof}

A source of norm at most $AT$ supplies the offset bound after a
polynomial enlargement of $A$ by erasing cycles from each prefix.
This also works in a fixed residue product. Covering may change the
endpoint. To evaluate dual vectors for the old continuation, we still
need bounds on the original run.

\Needspace{4\baselineskip}
\begin{theorem}[A prefix with no common reserve]\label{thm:prefix71}
Fix a point inlet of norm at most $\hbound X$, a reserve $RX$
with $1\le R\le\hbound$ independent of $X$, and an integer
$1\le H_0\le\hbound$. For $C\ge1$ call a position of the
reference run \emph{affirmative} if for each integer
$1\le\Delta\le H_0$ separately there is a run from the inlet
to its control of length at most $CX^4$ whose final vector
is congruent to the reference vector modulo $\Delta$, has
norm at most $CX$ and is at least $RX$ in every varying coordinate.
There are structural $C,H\le\hbound$ such that the prefix up to
the first affirmative position, including the entering edge if present,
has a sound output hybrid containing the true counter vector, with
base $\Vec{b}$, periods $P$ and weight vector $\Vec{w}$ satisfying
\[
 \|\Vec{b}\|\le HX,\qquad \max\{\|P\|,\|\Vec{w}\|\}\le H.
\]
If no position qualifies the conclusion holds at the exit of the interval.
For $X\le\hbound$ every selected output of norm at most
$\hbound X$ is reachable from the inlet by a run of length
at most $\hbound$.
\end{theorem}
\begin{proof}[Proof of Theorem~\ref{thm:prefix71}]
Write $I$ for the varying coordinates. We choose $C$ to cover
two applications of Lemma~\ref{lem:select71}. At each modulus
track the physical counter changes modulo $\Delta$ in the
controls. This multiplies their number by at most $H_0^4$.
The cycle space is still contained in $W$. The initial norm and
total simple-path variation give the offset hypothesis at a
common structural size bound, using $T\ge X$.

First use target $T=RX$ and no protected coordinates, projecting
away the checked rigid coordinates. There is a uniform
$B\le\hbound$ such that any prefix on which each coordinate
in $I$ has maximum at least $BX$ ends at an affirmative position. Increase $C$ to
include the fixed rigid readings restored at the terminal control.

Second, at a nonaffirmative position let
$\varnothing\ne J\subseteq I$. If every coordinate in
$I\setminus J$ has already reached at least $B'X$ for a sufficiently
large structural $B'$, this position admits no $J$-positive cycle.
Otherwise Lemma~\ref{gain66} applied to the projection gives a
$J$-positive cycle of length and debt bounded by $\hbound$
independently of $X$. At this position use the short cycle's
projected debt as the protected target in each residue product.
The original protected values cover this debt because the cycle
is enabled in projection there.
Let $D_0$ bound the short words' debts and negative effects
uniformly over the native visits and sets $J$. For the residue
products up to modulus $H_0$ take one structural size bound
and apply Lemma~\ref{lem:select71} with outside target
$T=(1+H_0D_0)\lceil RX\rceil$. Choose $B'$ so $B'X$ covers
its threshold for every $X\ge1$. The resulting run covers the
debt on $J$ and has enough credit elsewhere for
$\Delta\lceil RX\rceil$ copies of the short cycle, leaving at
least $RX$ there. On $J$ the copies are enabled and yield
at least $RX$. They preserve the residue and add length and
variation $O(H_0\lceil RX\rceil D_0)$, taking $D_0$ also above
the maximum word length and variation. Thus $C$ can be chosen
before testing any position.

If the inlet is affirmative, its singleton and the empty run suffice.
Otherwise set aside the edge into the first affirmative position, if any.
Consider the preceding nonaffirmative positions, or the whole run
if no position qualifies. Partition this part backwards. Choose
$F>\max(B,B',2)$ as specified below. Start with a coordinate
below $BX$ throughout, using the first implication. At stage
$j=|J|$ the coordinates of $J$ have stayed below $F^jX$ on the
remaining prefix. Keep its suffix starting at the first position
by which each coordinate in $I\setminus J$ has reached at least
$F^{j+1}X$. If none exists, take the empty suffix.
Keep the intervening edge, if any, separately. If the remaining prefix
is empty, stop. Otherwise add to $J$ one coordinate of
$I\setminus J$ that stayed below this threshold on that prefix.
There are at most $|I|$ nonempty intervals, and $J$ shrinks by
inclusion in forward order. The projection ranks are therefore
nonincreasing, and the nested
kernels coincide whenever the ranks agree. The second implication excludes $J$-positive cycles throughout
each retained interval.

If a physical coordinate is determined on $W$ by $\pi_J$,
its reading is a linear combination of the $J$-readings plus
a control offset. Fixed-dimensional minors therefore bound it
by $C_1(1+F^jX)$ on the corresponding prefix, with one structural
$C_1$ for all $J$. Take $F>2C_1$ as well. This bound is below
$F^{j+1}X$, so no such coordinate can lie in $I\setminus J$
on a retained nonempty interval.

Put $k=\dim\pi_J W$. For $k=3$ the whole counter vector is affine by
minors. Such a bounded prefix can be fixed to its true terminal
counter vector and shortened by deleting repeated configurations.
For $k=1$ all projected coordinates vary proportionally with
positive ratios. Each visit can be restricted to a subgraph
with nonincreasing projected cycles. To see this, start from
the first actual counter vector of the visit, ignoring the other guards.
Unbounded projected values would permit a $J$-positive cycle.
Indeed, on the reachable controls the projected values lie
on translates of one positively oriented line. Unbounded values
at a control could pay the debt of a fixed return path and
strictly increase every $J$-coordinate at entry. Hence at
each reached control the integral values have a componentwise
maximum. Every used edge is enabled at the maximum of its
source and reaches at most the maximum of its destination.
Summing on cycles proves the claim. Choose $j$ from the last
nonempty $J$. It belongs to every earlier such $J$. Encode $x_j$
in the control states throughout the rank-one intervals. For $J'\subseteq J$,
$\ker(\pi_J|_W)\subseteq\ker(\pi_{J'}|_W)$, with equality
for equal ranks. Take $J'=\{j\}$. By Lemma~\ref{lem:rigidity}
each resulting interval is $j$-rigid with the same direction
$\ker(\pi_J|_W)$. Thus the rank-one projection intervals form
one segment. Since all cycles have nonpositive $j$-effect, its
SCC sizes are at most $\hbound$ independently of $X$
by Lemma~\ref{lem:encoded-cones}(1) applied to $-\Vec{e}_j$.

For $k=2$ the kernel in $W$ is a line, the same throughout
the rank-two part by nesting. If the line has mixed signs,
write the vectors as an affine-size representative plus a
multiple of the primitive generator. Two opposite signs bound
this multiple on both sides by nonnegativity, so we may include
the whole part in the bounded prefix. Otherwise take the
nonnegative primitive generator $\Vec{g}$. Its support equals
$I\setminus J$: another zero would make that coordinate determined
by $\pi_J$ on $W$. At each visit apply the alternative of
Appendix~\ref{app:safe-prefix}, justified by the second
implication. There may still be a $J$-increasing cycle with
zero effect on some coordinate of $J$. The bounds on $J$
already follow from the division into intervals, so we only
need the encoding in the proof of Lemma~\ref{lem:cross70}.
In the control states, encode the inner product with a separating
vector or a structurally bounded coordinate. In either case the defining vector lies outside
$(\pi_J W)^\perp$ since $\pi_J W$ contains a strictly positive vector. Thus Lemma~\ref{lem:rigidity}
gives a plane of projected rank one containing $\Vec{g}$.
Keep the fixed starting point of the rank-two part as its
first ray origin, using $h=1$ and $K_0=0$ in
Lemma~\ref{lem:axial70}. At the other visit boundaries fix
the actual $J$ values and subtract as many copies of
$\Vec{g}$ as nonnegativity permits. The resulting bases are
affine by minors. In each original visit the range of
encoded values is affine, giving at most an affine number of
control copies. Take the sequential sub-VASS selected by the
lifted reference run. Its SCC sizes are independent of $X$ by
the same two cases as in the proof of Lemma~\ref{lem:cross70}. Apply the
private-ray concatenation after Lemma~\ref{lem:trans71} in each
such sub-VASS, using the actual bound on $J$ throughout the visit.
The scheme lengths and fixed variation are affine. Apply
Theorem~\ref{thm:local70} once per original visit and
Theorem~\ref{thm:chain70} once from the fixed point after the
bounded prefix. Equal-rank nested sets have identical kernels,
so the primitive step is the same throughout. Include the
internal bridges of this rank-two part in that same composition.
Each is a shifted equality of indices with a common lower bound
from its guard. Subtracting the least allowed pair leaves a
diagonal strip with axial cap zero.

The intervals with $k=1$, if any, now form one segment
entered from a point or the resulting arithmetic member. If it
has an incoming ray, nesting gives $g_j=0$ for the coordinate $j$
chosen above, so the ray belongs to $W\cap\Vec{e}_j^\perp$.
The rank-one projections and the rigidity constraints determine
the remaining fixed readings from $x_j$.
Apply the arithmetic transfer to this segment. At a bridge between parts or
the last edge into the affirmative position, pay the full drop
$\Vec{d}$. Freeze copies from the reference coefficient vector, each raising
a deficient coordinate until the base dominates $\Vec{d}$.
This takes at most $\|\Vec{d}\|_1$ copies. Deduct their weight
and translate by the bridge effect. All remaining points satisfy
the guard and the reference remains in the set.
For each chosen small output first recover the input of this
last segment, if present, by dominated reverse extraction. Then use the intermediate
index bound of Theorem~\ref{thm:chain70} and the original inlet
cap of Lemma~\ref{lem:axial70}. This fixes small endpoints of
all the resulting geometrically $2$-dimensional segments. For $X\le\hbound$ their sizes, rigidity constraint norms
and offset norms are at most $\hbound$. The point
witness bound of Lemma~\ref{lem:point-two} in each such segment
and the erased prefix give the required length in total.
\end{proof}

\Needspace{5\baselineskip}
\subsection{Induction at two independent endpoints}\label{sec:one71}
\independentEndPreparation*
\begin{proof}[Detailed proof of Proposition~\ref{prop:independent-prep}]
\emph{Induction and invariants.}
Put $r=2|\Supp(K)|-\iota(\mathcal X)-\iota(\mathcal Y)$. Assume the two
bounds of Proposition~\ref{prop:independent-prep} for every smaller
$r$, uniformly in the reference, caps and cuts. For the linear
case keep the bound independent of the installed upper multipliers
for given bounds on the linear data and $Z/X$. At an endpoint
of the second type, require a coefficient
sum $T\ge Z$ on the four designated periods, where $Z\le C_0 X$
for structural $C_0$. Check $T\le MZ$ when lifting the run
through that interval. Require strictly
positive coefficients in the homogeneous flow for all endpoint periods
selected for the signed correction, including the four designated ones.

When a genuine inlet $\Vec{a}+P^{\le\Vec{w},\budgetcap}$ at
$q$ has not yet been restricted to $A_q$, use the integral vectors
of the specified rigidity constraints, which form a basis of $W^\perp$.
For each such $\Vec{\alpha}$ impose
$\Inner{\Vec{\alpha},P\Vec{\lambda}}=h_{\Vec{\alpha}}(q)-\Inner{\Vec{\alpha},\Vec{a}}$.
By Lemma~\ref{lem:fixedrows}(2), the reference coefficient vector is a sum of
a componentwise minimal solution $\Vec{\lambda}_0$ and nonnegative
homogeneous solutions $\Vec{\mu}$. With at most four equations,
$\|\Vec{\lambda}_0\|_1$ is affinely bounded and each $\|\Vec{\mu}\|_1$
is polynomially bounded in the norms of the basis vectors and periods.
Use base $\Vec{a}+P\Vec{\lambda}_0$ and deduct
$\Inner{\Vec{w},\Vec{\lambda}_0}$ from the cap. For each nonzero
period $P\Vec{\mu}\in W$ retain its preimage $\Vec{\mu}$ and
weight $\Inner{\Vec{w},\Vec{\mu}}$.

At each call keep a closed subinterval of the reference traversal.
At each endpoint retain a hybrid set containing the reference vector.
A prefix or reversed suffix transfer replaces just that side by
its new cut. Split a partially used visit there at the actual
configuration, with two copies of its SCC. Stop every scan at
the opposite current cut, including when forming a pumping interval.
When the cuts meet, drop the constraints on the linear sets and
equate the two hybrid representations. A minimal pair below the
common reference witness preserves both weight bounds and has
norm at most $\hbound(X+E)$ by the four-row bound. Each step of
the reference thus belongs to at most one of the two transfers.

\paragraph*{Case 1. Full pumping index ($r=0$).}
Both linear sets have full support. Use the representatives of
Section~\ref{sec:independent-proof} in the two linear systems.
The sublist has the same cone, integer span and nonnegative
integer sums as the original list. Indeed, to represent a given
sum, add the coefficients of identical copies within each
selected class. This preserves the weight at an ordinary end.
At an end of the second type it leaves each designated
coefficient and the separate translation unchanged. Conversely,
extend any computed coefficient vector by zeros in the original list. This
preserves its $1$-norm. Each nonzero entry uses its own original
lift, and every preceding constraint is tested on the complete
returned coefficient vector. We leave the genuine hybrid sets unchanged.
Thus the same reference vectors have signed representations
on the selected columns, and the cone inclusions for separation
still hold. Test~\eqref{eq:vass-positivity} using just these columns.

\emph{Positive flow.}
Apply Corollary~\ref{cor:flow-vass}(1) as in
Section~\ref{sec:independent-proof} to obtain a small positive
integral flow. We give the single-segment Euler calculation
directly. Each reference endpoint
belongs to its signed translate. Erase cycles from the reference
to obtain a simple path in each visit. The erased cycle counts solve
the remaining four displacement equations. Group equal cycle
effects and assign each signed count to one occurrence. The fixed-row
bound gives magnitude $\hbound X$ including partial sums.
Let $f_e$ be the total signed count on edge $e$ after adding
the simple path and all its signed cycles. Take
$j=1+\max_e|f_e|$ over all visits, with empty maximum zero.
Adding $j$ copies of the integral flow gives a positive Euler
trail in every nontrivial visit. Use $k-j$ circuits before this
trail for $k\ge j$. At circuit boundary $i$ the added vector is
$(k-i)\Vec{h}+i\Vec{h}'$ for the two positive endpoint rates on
the varying coordinates. For a circulation $\Vec{c}$, update
norm $U$ and signed starting vector $\Vec{x}$ take
\[
 k\ge\max\{j,\|\Vec{x}\|+U(\|\Vec{f}\|_1+j\|\Vec{c}\|_1)\}
\]
to cover the drop of a circuit and of the trail. At every bridge
$\pi$ also take $k\ge\|\Vec{x}_{\pi}\|+\|\Drop(\pi)\|$, where
$\Vec{x}_\pi$ is its signed initial vector. Each varying coordinate
has rate at least one there. Preprocessing ensures that the
rigid coordinates are nonnegative at every control of the Euler
walks, even those omitted by the reference. All these thresholds are affine in $X$. Make all
signed endpoint coefficients nonnegative by their strictly
positive integral rates. If the four designated coefficients
have signed total $T^0$ and total rate $t>0$, also require
$k\ge\lceil(Z-T^0)/t\rceil$. Thus one $k\le\hbound X$ satisfies
all lower bounds independently of $E$. Since the periods are
nonzero and nonnegative, their coefficient sums are at most
four times the respective endpoint norms.

\emph{No positive flow.}
Full support gives~\eqref{eq:segment-access}.
Corollary~\ref{cor:flow-vass}(2) gives an ordered sequence of
mixed integral dual vectors throughout this single block.
Reduce it as in Section~\ref{sec:matching-chain}, preserving both
exterior vectors and the norm bound $\hbound$ independent of $X,E$.
At each endpoint $\Cone(Q)\subseteq\Cone(P)$ preserves the exterior
dual inequality on returning to the hybrid sets.

The hybrid bases have norm at most $\hbound(X+E)$. At internal cuts
the distance to $K$ is at most $\hbound$ by fixed-dimensional minors
using the rigidity constraints. The same bound covers the total
variation of bridges and residual simple paths by the size assumption.
For the single segment $S$, the basis matrix $V_S$ of primitive
ray generators and $A_S=V_S(V_S^\top V_S)^{-1}$ in
Lemma~\ref{lem:dual-restriction} have norm at most $\hbound$ by minors. The lemma therefore bounds
the absolute dual values on the reference run and the total charge
by $\hbound(X+E)$.

Freeze the positively charged periods at their reference counts
and deduct their weight. Each positive charge is an integer, so
these counts sum to at most the total charge. On each constant
interval the dual vector $\Vec{p}$ belongs to $W\cap\ZZ^4$ and
is nonzero. By Lemma~\ref{lem:rigidity}, encoding
$\Inner{\Vec{p},\Vec{x}}$ makes the interval $\Vec{p}$-rigid
with direction $W\cap\Vec{p}^\perp$. The remaining endpoint periods
have zero charge. Since each restricted hybrid set contains the
reference endpoint, it lies in the affine plane of that endpoint copy.
By Appendix~\ref{sec:audit71}, at each bounded joint fix the
reference pair of norm at most $\hbound(X+E)$. At each unbounded
joint use origins of the same bound and a primitive direction
of norm at most $\hbound$.
Apply the hybrid-set representation on the first and last
segments from the respective ends,
imposing the terminal line inside the extraction.
For just one plane intersect the forward hybrid set with the
opposite hybrid set by a dominated integer solution. For several planes this
leaves capped arithmetic intervals of ray indices.

Within each string fix both indices on every link that is not
positive and meets the affine bound of
Lemma~\ref{lem:positive-decomposition}. Treat each maximal
positive chain as one relation. At a fixed chain end impose the singleton arithmetic
interval containing its prescribed index. Between fixed cuts there are at most two end intervals,
$s_0^{O(1)}$ individual links and at most one more chain than
individual links. Use point-to-ray extraction at a fixed end
of an individual link.

Apply Lemma~\ref{lem:match-restricted} with $N=s_0^{O(1)}$,
$B\le\hbound$ covering also the original number of visits,
which bounds every chain length. By Lemma~\ref{lem:encoded-cones}(1),
encoding a form with one sign on cycles does not increase the
maximum SCC size. The total number of copies and
fixed variation are affine in $X+E$, even counting the entire
range of encoded values per native control. Take $Y$ to be a common
structural multiple of $X+E$ covering these data, the bases,
the original readings and the encoded values at the joints.
The factor $B^{N^c}$ is of class $\hbound$.
Recover the independent endpoints by the uniform reverse estimate
of Appendix~\ref{transfer66}, retaining both original caps.
This gives the hybrid case.

\paragraph*{Case 2. Increasing the pumping index ($r>0$).}
Choose an endpoint with incomplete support and orient it inwards,
reversing the suffix at the right endpoint. This endpoint is
ordinary, since pumping along a complete interval gives full support.
Denote its linear set by $\mathcal X$ in this orientation.
Write $P$ for its periods, $I=I(\mathcal X)$ for their support
and $J=\Supp(K)\setminus I$. We first justify the lifting rule
of Section~\ref{sec:prefix-lifting}. We then scan from nonempty
support or from a point. Either scan may also reach the opposite
cut or give full support by pumping an ordered sequence of cycles.

\emph{Lifting after a single cycle or a transfer from a point.}
Suppose the transfer through the prefix gives a hybrid set
$\mathcal H=\Vec{\beta}+Q^{\le\Vec{\omega},\budgetcap}$
containing the reference endpoint at a new cut.

First suppose $P\ne\varnothing$ and the scan reaches a
configuration admitting a $J$-increasing cycle, with affinely
bounded readings on $J$. Fix these reference readings in the
transfer. Lemma~\ref{gain66} on the projection supplies a short
$J$-increasing cycle $\gamma$ there. For each supported
coordinate choose one old period positive there.
Take $1+\|\Drop(\gamma)\|+\|\Eff(\gamma)\|$ copies of that
period for this coordinate and let $\Vec{p}$ be the resulting
coefficient vector. The initial reserve $P\Vec{p}$ ensures that
$\Vec{d}=P\Vec{p}+\Eff(\gamma)$ is positive on the old support.
It is also positive on at least one missing coordinate.
The new linear set $\mathcal X_{\rm new}$ consists of points
\[
 \Vec{y}=\Vec{\beta}+Q\Vec{z}+P\Vec{u}+t\Vec{d},
 \qquad \Vec{z},\Vec{u}\ge\Vec{0},\quad t\ge0,
\]
with integral coefficients, so $I(\mathcal X)\subsetneq I(\mathcal X_{\rm new})$.

At a point $P$ is empty and we use only $\Vec{\beta}+Q\Vec{z}$.
If $Q$ is then empty, we obtain a singleton and proceed as below.

Suppose $\Inner{\Vec{\omega},\Vec{z}}\le\budgetcap$. For
$\Vec{v}=\Vec{\beta}+Q\Vec{z}$ the prefix admits a lift whose
input coefficient sum is at most $\hbound(X+\|\Vec{v}\|)$.
For nonempty support use the reverse extraction in
Appendix~\ref{transfer66} in rank one and Lemma~\ref{lem:collinear-inlet}
in rank two. At a point the input coefficient vector
is empty. The old base has norm at most $HX$ and $\|P\|\le H$, so the
input vector $\Vec{x}_0$ satisfies
$\|\Vec{x}_0\|\le C(X+\|\Vec{v}\|)$ for a structural $C\le\hbound$.
Enlarge $C$ to cover $1$ and $\|P\Vec{p}\|$ when present.

Extend the input coefficient vector to the full list $P$, using the
designated occurrences of the old hybrid periods and zeros elsewhere. For a single cycle,
add $\Vec{u}+t\Vec{p}$ before checking any preceding constraint.
If the linear case gives $\|\Vec{y}\|\le A_+X$ with structural
$1\le A_+\le\hbound$, Lemma~\ref{lem:lift-support} bounds the preceding
endpoint by $C(1+2A_+)X\le\hbound X$. Its one-norm bounds the
full coefficient sum since all periods are nonzero and nonnegative.
In the hybrid case lift through
$\mathcal H$ alone, omitting both $\Vec{u}$ and $t\Vec{p}$.

\emph{Testing the weight constraint.}
Keep the original cap on the hybrid set. Use the smaller-$r$
estimate with the constraint on $\Vec{z}$ deferred only in the
linear case, obtaining $A_+$ independently of $\budgetcap$.
A hybrid answer lifts immediately. In a linear answer
Lemma~\ref{lem:cap71} suffices when $\budgetcap\ge4W_0 A_+X$,
where $W_0=\max(1,\|\Vec{\omega}\|_\infty)$. Otherwise fix
the restricted periods of $Q$ at their reference counts, absorb
them in the enlarged base and retain all free periods. For nonempty
support the period $\Vec{d}$ and the old periods $P$ remain
available in the linear set, since their
coefficients are included in the full vector tested at the
preceding endpoint. The pumping index still increases, so the smaller-$r$
bound applies at the enlarged scale. At a point this requires
a surviving period of $Q$. If none survives, the new set is a
singleton, treated below. The frozen weight bound needs no further
test.

\paragraph*{Case 2a. Nonempty support ($I\ne\varnothing$).}
Projection onto $J$ kills an old period, so its rank on $W$ is
at most two. Scan up to the first configuration admitting a
$J$-increasing cycle or the opposite cut, whichever comes first.

\emph{Rank one.} At each repeated control the later
$J$-vector is at most the earlier one by safety and comparability.
Only first visits can increase the running maximum. Thus the
actual $J$-readings are bounded by the starting norm plus the
number of controls times the update bound. The maximum-reachable
argument of Theorem~\ref{thm:prefix71} restricts the safe prefix
to a subgraph with nonpositive cycle effects on $J$. Encode one
coordinate of $J$ in the control states and keep the final
entering edge separately.
Apply the weighted inlet transfer. If the scan finds a
$J$-increasing cycle, increase the pumping index as above.
If the scan reaches the opposite cut,
fix the actual $J$ values there. In the opposite hybrid set the
total reference count of periods affecting $J$ is at most the
sum of these values. Freeze their coefficients and intersect
in the plane. This gives a run between the two hybrid sets.

\emph{Rank two.} Let $\Vec{g}$ be the primitive generator of the
nonnegative kernel ray. Its support is $I$. Until a crossing with both projected facets
supplied as in Lemma~\ref{lem:cross70}, use the private-ray
construction there. In fact any affine upper bound on all
transverse readings suffices. Apply Lemma~\ref{lem:collinear-inlet}
to the collinear hybrid inlet.
Use its shifted base as origin and impose its step and cap
only after composing the strips. The same lemma gives a lift
of every selected output with input coefficients bounded
affinely in $X$ and the output norm. If an affine bound holds
up to the stop, increase the pumping index with a single cycle
or intersect the two hybrid sets as in rank one.

\emph{A pumping interval in projection.}
Choose an old period $h\Vec{g}$, then the reserve of
Lemma~\ref{lem:full-support-pumping}. At the first crossing of
Lemma~\ref{lem:cross70} the two facet readings, interchanged if
necessary, meet the projected starting condition with
$Z=\lceil C(1+X)\rceil$ and $C\ge1$ structural.
Lemmas~\ref{lem:axial70} and~\ref{lem:collinear-inlet} give the
arithmetic interval through the reference vector, including the
bound on input coefficients. Its base and step satisfy the required
bounds, taking step $\Vec{g}$ for a singleton. These choices
precede $M$.

Form the pumping interval in the remaining safe part, retaining
the suffix if fewer than $L$ prefixes exist.
Appendix~\ref{sec:purchase70} bounds the true transverse readings by
\[
     B_*^{O(L+1)}X\le C_{\rm ex}(M)X,\qquad C_{\rm ex}(M)\le\hbound .
\]
For an incomplete interval this reaches the end of the safe prefix.
For a complete interval use Lemma~\ref{lem:full-support-pumping}
with the separate translation column $h\Vec{g}$. For an output
$\Vec{y}$ with $Z\le T\le MZ$, we have $T+s\le\|\Vec{y}\|_1$ by
nonnegativity and integrality of the five nonzero columns.
Thus the lift returns a coefficient sum at most
$H(X+4\|\Vec{y}\|)$, independently of $C_{\rm ex}(M)$.

\emph{The hybrid set at the same exit.}
Follow the reference through the $L$ prefixes using
its transverse bound $C_{\mathrm{ex}}(M)X$. Private-ray
composition gives an arithmetic interval containing the reference
endpoint. Its period is collinear with $h\Vec{g}$, hence in
the new linear cone. After enlarging $C_{\mathrm{ex}}(M)$ its
base contributes $e_{\rm new}\le C_{\mathrm{ex}}(M)X$.
Only this bound and the corresponding hybrid lift use the
growth of the reference traversal.

\emph{Choosing the multiplier.}
Pumping along all $L$ prefixes gives full support and decreases $r$.
In the linear case, induction bounds the endpoint norm and each
of the four coefficients by $A_+X$ uniformly in $M$ and in the new
error. With $A=4A_+$ choose $M=\max\{1,\lceil A\rceil\}$ before
looking for the $L$ prefixes. At this scale $Z\ge X$, so the linear case
gives $Z\le T\le AX\le MZ$ and the correction applies.
In the hybrid case lift
the arithmetic member through the original sequence of visits. In the bounded
alternative for this fixed $M$, increase the pumping index
using a $J$-increasing cycle or intersect the hybrid sets as above.

\paragraph*{Case 2b. A point ($I=\varnothing$).}
Round $X$ up to an integer, at a cost of at most a factor of two.
Apply Theorem~\ref{thm:prefix71} with $R,H_0$ chosen in
Lemma~\ref{lem:full-support-pumping}. If no position is affirmative,
intersect the output hybrid set with the opposite hybrid set and
finish. Otherwise the first affirmative position satisfies the
point condition for every $\Delta\le H_0$ separately.

Set $h=1$ and $Z=X$. The bounds in Lemma~\ref{lem:full-support-pumping}
are uniform over the possible exit cuts. As in Case~2a, choose
$M$ from the smaller-$r$ bound on the sum of the four coefficients.
Now take the $m\le L$ successive shortest prefixes $S_1,\ldots,S_m$
starting at this cut. When $m=L$ the lemma supplies the linear set
without a translation column, and the chosen $M$ ensures
$X\le T\le MX$ in the linear case.

\emph{Following the reference through singletons.}
Before invoking that continuation we must either increase
the pumping index along the reference or construct the corresponding
hybrid set. First apply the point rule to the hybrid set from
Theorem~\ref{thm:prefix71}. Then follow the reference along
the pumping interval, including all remaining visits if fewer
than $L$ prefixes exist. Split off the last visit of each $S_i$.
The portion preceding that visit in $S_i$ fails~\eqref{eq:pump-prefix}
by minimality whenever nonempty. The same holds for a nonempty
remaining suffix if $m<L$. If the cycle span has dimension at
most two, extend the defining vectors of the rigidity constraints
to a basis of the orthogonal complement of that span. Choose the
additional vectors from an integral basis given by
Lemma~\ref{lem:rigid-bases} applied to a maximal independent set
of simple cycle effects. Their norms are thus bounded independently
of the entrance readings. For each new vector $\Vec{\alpha}$ apply
Lemma~\ref{lem:propagation} with the integer
$\Inner{\Vec{\alpha},\Vec{x}}$ at the current counter vector
$\Vec{x}$. The resulting direction space is the cycle span.

Otherwise the cycle effects span $W$ but their cone misses the
open orthant on the varying coordinates. Separation on these
coordinates gives a nonzero nonnegative integral vector $\Vec{\alpha}$,
extended by zero on the rigid coordinates, with
$\Inner{\Vec{\alpha},\Eff(\theta)}\le0$ for every cycle $\theta$. Its norm is
structurally bounded by fixed-dimensional minors, using the
simple cycle effects. Since $W=\Span K$, a sum of generators of
$K$ is positive on all varying coordinates. Thus $\Vec{\alpha}\notin W^\perp$.
Cycle erasure bounds $\Inner{\Vec{\alpha},\Vec{x}}$ affinely
in the entering scale, and nonnegativity bounds it below by zero.
Encode this inner product in the control states. Lemma~\ref{lem:rigidity} gives direction
$W\cap\Vec{\alpha}^\perp$ of dimension two. In either case we obtain
one geometrically $2$-dimensional segment.

At the last visit of each $S_i$, if the entrance admits a
$J$-positive cycle, Lemma~\ref{gain66} gives a short such
cycle. Its effect is a free period with reference count zero,
increasing the pumping index immediately. Otherwise apply the
separation or coverability argument of
Appendix~\ref{app:safe-prefix}. This part of that argument
only needs a strictly positive direction on $J$. Encode the
separating linear form or the structurally bounded coordinate
in the control states, giving a plane by Lemma~\ref{lem:rigidity}. Each
point transfer costs an affine factor and has period and weight
bounds independent of the current point. The same argument
works for a partial initial visit.

The number of transfers is at most
$1+2m+1\le2L+2$. The terms count the initial
prefix, the two pieces of each $S_i$ and a possible final
suffix. Include connecting bridges with their guards in these
transfers. Each point test uses the smaller-$r$ bound at the
current scale. If a period survives, stop the construction of
the pumping interval and
continue with increased pumping index. Include both the
enlargement up to this cut and the new continuation in the
coefficient bound at the preceding endpoint. No upper bound
from the abandoned construction remains.
Otherwise keep the singleton and discard all temporary periods.
Local SCCs are native or lie in a structural product, so each
failure multiplies the scale by at most the same structural $A_1$.
The opposite endpoint and any pending lower bound there stay unchanged
and satisfy their estimates at every larger scale.

Thus $A_1^{2L+2}$ is of class $\hbound$ by the logarithmic estimate
in Section~\ref{sec:independent-proof}. If no visits remain, match
the hybrid sets. Otherwise the final singleton contributes at
most $C_{\mathrm{ex}}(M)X$ to $e_{\rm new}$, with no
periods, and lifts along the reference points with shortened
links. For the complete interval the linear case uses the replacement
prefix of Lemma~\ref{lem:full-support-pumping} at the original
scale $X$, bypassing these freezes.
Its bound is therefore precisely the one used to choose $M$.

\emph{Closing the induction.}
The cuts can meet at any stage. Otherwise each recursive call
strictly decreases $r$, and the consecutive singleton transfers
have already been bounded within one call. A new hybrid base
contributes at most a structural multiple of $X$ to $E$. Thus
the hybrid estimate remains a structural multiple of $X+E$.
The linear estimate uses only $X$ and structural changes of scale.
Since $r\le8$, taking the maximum over the branches gives
the two stated bounds with a common structural factor. We detail
the uniform bounds below. Appendix~\ref{sec:two-weights}
then checks the pending constraints at the two original inlets.
\end{proof}

\begin{claim*}[Uniform local costs of preparation]
Take $s_0\ge2^{p(t)}$ with $p$ from Corollary~\ref{cor:flow-vass}.
It bounds the native SCC sizes. Enlarge it if needed so that
$2^{s_0}$ bounds the total graph size, visit count, fixed variation
and norm of each initial rigidity constraint. Set $b=b_{\mathrm{dir}}$ so that the
defining vectors, periods and weights have norm at most $2^b$.
In one preparation every new integral direction vector, period,
weight or strip step retained for a later call has norm at most
$2^{s_0^{O(1)}(1+b)}$.

Take an integer $\sigma\ge\max(2,s_0,b)$ such that $2^\sigma$ dominates
the supplied affine factors, the bounds on $Z/X$ and any
prescribed modulus bound. For $r$ missing coordinates, the factors in the
two conclusions of Proposition~\ref{prop:independent-prep}
are at most $2^{P_r(\sigma)}$,
where $P_0=P$ for a fixed increasing polynomial $P\ge\mathrm{id}+2$
with integer coefficients,
and for $1\le r\le8$ we may take
\begin{equation}\label{eq:prep-costs}
\begin{aligned}
 Q_r(\sigma)&=P\bigl(\sigma+P_{r-1}(P(\sigma))\bigr),\\
 P_r(\sigma)&=P\bigl(Q_r(\sigma)+P_{r-1}(Q_r(\sigma))\bigr).
\end{aligned}
\end{equation}
Here $\sigma$ excludes $X,E$, reference counts, caps and installed
upper multipliers. A lift through one new transfer returns input
coefficients bounded affinely in the allowance and the output norm.
For a hybrid lift through an interval with prescribed multiplier $M$
the logarithm of the factor is at most $\PolyF{\sigma,\log_2(2+M)}$.
\end{claim*}
\begin{proof}[Proof of the uniform local costs]
\emph{Directional data.}
Each surviving interval in a three-dimensional segment inherits
its rigidity constraints, even when a cut splits an SCC.
The primitive generators of the extreme rays of $K$ have norm at most
$2^{O(1+b)}$ by minors and contain a basis of $W$.
Lemma~\ref{lem:rigid-bases} gives offsets $\Vec{a}_q$ of norm
at most $2^{O(b+s_0)}$.
The extra equations for encoded values apply only to the consumed
portions of geometric dimension at most two. The total number of original visits and
their simple-path and bridge variation have logarithms polynomial
in $s_0$, independent of the allowance.

As in the claim on hybrid inlets in Appendix~\ref{transfer66},
use $B$ for local sizes and exit step norms and $Y$ for the
affine data. A separating vector in a projection may
be chosen by minors of the native projected cycle effects. A
structurally bounded coordinate within one visit uses only the
native positive tour and Lemma~\ref{lem:sim-cover}(2), so this
encoding still gives a graph of size polynomial in $s_0$.
If the encoded form has increments of one sign on cycles,
Lemma~\ref{lem:encoded-cones}(1) bounds each resulting SCC size by
the native SCC size, even after the rigid checks. For a range of size $Y$, one original
visit has at most
$s_0^{O(1)}(1+Y)$ control copies in total. Its local schemes
thus have affine total length and variation. For a private
ray, apply the local strip estimate once to the whole lift of
each original visit and sum the resulting bases. The strip step is
bounded by the largest local step by Theorem~\ref{thm:chain70}.
Other fixed paths contribute their variation. Thus the encoded values,
total slot count and affine offsets can all be charged to $Y$,
with $\log B\le s_0^{O(1)}(1+b)$.

Fixed-row lifts, bridge guards and the claim on uniform bounds for hybrid inlets
take fixed powers of these local data for periods and weights.
For a private ray the extra step factor in
Lemma~\ref{lem:axial70} is just the inlet stride. For a
single $J$-increasing cycle, the initial reserve uses at most
four old periods with multiplicities bounded in terms of the
short native cycle. For an ordered sequence of cycles, the
determinant and basis estimates in the proof of
Lemma~\ref{lem:full-support-pumping} bound the new periods by fixed
powers of $B$ and $s_0$. The same holds for the input rates in
Lemma~\ref{lem:obs71} by Appendix~\ref{sec:purchase70}.
Pumping from a point uses a native basis whenever the three
independent correcting effects exist. The number of successive
increases in pumping index is bounded by eight. An unsuccessful point
test leaves no period or weight to enter the next test. Thus these
fixed powers are composed only a bounded number of times along
any sequence that transmits coefficients.

\emph{Affine factors.}
In Lemma~\ref{lem:select71},
$\log_2\max\{Q(A),Q'(A)\}\le c(1+\log_2 A)\log_2 A$. The parameter
$A$ bounds the graph size after tracking residues, the norms
of the integer vectors in the chosen basis of $W^\perp$
and the input factors.
The scale occurs only in the target $T$. In
Lemma~\ref{lem:exact70} the fixed variation bound is polynomial
in the number and size of visits, bridge variation and $K_*$.
The same holds in Lemma~\ref{lem:obs71} with $K_*=D_*\Delta_*$.
Thus converting a prefix to a strip, choosing a reserve and
constructing the linear data at a complete interval use affine
factors at most $2^{\PolyF{\sigma}}$, uniformly over the cut and $M$.
In particular these bounds exclude the error in the hybrid base
at the other endpoint. In a hybrid transfer, reverse extraction
in Appendix~\ref{transfer66} or the estimate of
Lemma~\ref{lem:collinear-inlet} is affine in the output norm and the
allowance. For an installed interval, only its already supplied
hybrid data enter the next call.

\emph{Order of the estimates.}
Choose $P$ uniformly in $r$. For $r=0$, the native SCC bounds of
Section~\ref{sec:independent-proof} give $g\le2^{2^t}$.
In Corollary~\ref{cor:flow-vass}, $F_t\le\max\{s_0,2^b\}^{s_0}$
and $r_0\le4(1+2^b)^5+10$, so $(g+r_0)F_t\le2^{s_0^{O(1)}(1+b)}$.
The fixed-row and Euler estimates give a linear factor $2^{\PolyF{\sigma}}$.
Lemma~\ref{lem:match-restricted} gives a hybrid factor $B_*^{N^c}$ with
$N\le s_0^{O(1)}$ and $\log_2 B_*\le\PolyF{\sigma}$.
Let $P_0$ dominate both logarithms.

For $r>0$ there are two stages.
\begin{enumerate}[nosep]
\item Before choosing $M$, the proposed linear base norm and
lower threshold are at most $2^{P(\sigma)}X$. The linear and hybrid
periods and weights have norm at most $2^{P(\sigma)}$. Charge the hybrid
base increase to $E$. Put $u=P_{r-1}(P(\sigma))$. By induction
the unit-scale linear bound on the sum of the four coefficients
is at most $2^u$, so take $M=2^u$.
No error or bound depending on this choice has entered $u$.
For a transfer from a singleton use its current scale and the
same $u$ for the test at the larger pumping index.
\item With $M$ fixed, the ordered construction uses
$L\le 3+s_0^{O(1)}(1+b)\lceil\log_2(2+hM)\rceil$ portions.
The logarithm of the transverse factor is $O((L+1)\log B_*)$.
In a point scan, a transfer to a singleton costs at most a
factor $F$ with $\log_2 F\le\PolyF{\sigma+u}$. Indeed, take
$A=2^u$ in Lemma~\ref{lem:cap71} and include the preceding
base and reverse estimates. The singleton discards all trial
periods and weights. Use the new allowance as the unit for
the next transfer, so the same $F$ applies throughout.
Hence the logarithm of the product is at most $(2L+2)\log_2 F$.
Both logarithms are polynomial in $\sigma+u$.
\end{enumerate}
Thus $2^{Q_r(\sigma)}$ bounds the factors of all changes of scale and
the new coefficients before the continuing call. In a bounded alternative or an abandoned
construction these changes can affect the linear estimate at
the \emph{preceding} endpoint only. When the proposed complete
interval is used, its linear lift bypasses the transfers along
the reference. At the continuing call the factor is at most
$2^{P_{r-1}(Q_r(\sigma))}$. For a failed cap test with surviving
periods, freezing by Lemma~\ref{lem:cap71} enlarges the scale by
a factor whose logarithm is polynomial in
$Q_r(\sigma)+P_{r-1}(Q_r(\sigma))$. Neither the period data nor the normalized lower
bound increases. Hence the same smaller-$r$ bound applies at
that scale. Including the factor of Lemma~\ref{lem:lift-support} for the
single-cycle and point transfers now gives~\eqref{eq:prep-costs}.

Only one continuation is retained, so the estimates are independent
of the number of trials. The same induction bounds a linear return
whenever successful matching at $r=0$ has a uniform factor
at most $2^{\PolyF{\sigma}}$. If a trial ends in a restriction, it
returns only its genuine data with the affine cost just bounded.
It requires no estimate on a solution of the restricted problem.
\end{proof}

\subsubsection{Weight constraints at independent endpoints}\label{sec:two-weights}
To check a deferred weight bound, we must estimate the complete
coefficient vector returned by the lift, including the copies used to enable
the removed prefix.

\begin{claim*}[Testing the entrance constraints]
In Lemma~\ref{lem:lift-support} suppose $\|\Vec{y}\|\le A_+X$.
Let $W_0$ be the maximum of one and the weights at the preceding
ordinary endpoint. The full returned coefficient vector has total weight at most
$4W_0 C(1+2A_+)X$.
For the initial inlets $P=Q$
one can enforce both weight bounds, retaining the affine
estimates. The first comparison threshold is independent of
both caps.
\end{claim*}
\begin{proof}[Proof of the claim]
By Lemma~\ref{lem:lift-support}, $\|\Vec{x}\|\le C(1+2A_+)X$.
As in Lemma~\ref{lem:cap71}, the weight of the full returned coefficient vector
is at most $W_0\|\Vec{x}\|_1\le4W_0\|\Vec{x}\|$.

Let $2^{U_j(\sigma)}$ bound the factors when $j\le2$
initial weight constraints remain to be tested. Start with
$U_0=P_8$ from~\eqref{eq:prep-costs}. For $j+1$ constraints
defer the first in the linear case and solve for the remaining
$j$. The hybrid case already satisfies the first cap. In the
linear case the returned coefficient vector at the initial inlet has norm
bounded independently of the caps. Apply Lemma~\ref{lem:cap71}
using this bound on the full endpoint. A large cap is then
satisfied. Otherwise freeze all restricted coefficients there
and replace this inlet by the resulting linear subset. Its
periods are a sublist and its new allowance is at most
\[
 \bigl(1+4\|Q\|W_0\,2^{U_j(\sigma)}\bigr)X .
\]
The other endpoint is unchanged. At this larger scale the
remaining $j$ constraints have the same input bound, since
freezing increases no period, weight or normalized lower bound.
A second application of the $j$-constraint estimate therefore
suffices. Restoring the frozen coefficients adds at most
$4W_0\,2^{U_j(\sigma)}X$ copies. Thus
$U_{j+1}(\sigma)=P(\sigma+U_j(\sigma))$ suffices after a fixed enlargement
of $P$. The comparisons only select the inlet for the current
construction. On a restriction retain the resulting hybrid
sets or strips. No temporary coefficient vector is tested against the scale
of a later subproblem.
\end{proof}

\subsection{Private rays and shared endpoints}\label{sec:fourb71}
The strip argument and the correction at a shared endpoint both
use the primitive ray direction. For the strip we control the
intermediate transverse values. At a shared endpoint we also
express the input ray index in terms of the output coefficients.

\subsubsection{Preserving a transverse bound in the strip argument}
For large ray indices we need a short scheme whose transverse
excursion beyond the endpoint readings has a bound independent
of the absolute offsets.

\Needspace{4\baselineskip}
\begin{lemma}[One transverse coordinate]\label{lem:trans71}
There is an absolute $c$ with the following property.
Fix a VASS with at most four counters and specified rigidity
constraints whose direction space is a plane $V$ containing a
primitive nonnegative vector
$\Vec{g}\ne\Vec{0}$. On $J$, the coordinates outside its support,
the plane has rank one. At each control check every $J$-coordinate
rigid on $V$ against its nonnegative guard, and delete that control
if the test fails. Work in one SCC $\mathcal V_\ast$ of the remaining graph.
Let $A\ge\LocSize(\mathcal V_\ast)$ and choose a varying physical coordinate
$z$ in $J$.
For a true traversal with endpoint readings $z_{\rm in},z_{\rm out}$,
some scheme of length at most $A^c$ represents a path with the same
displacement respecting all guards on $J$. Every $z$-value along
this path belongs to
\[
 [\,\min(z_{\rm in},z_{\rm out})-A^c,\
       \max(z_{\rm in},z_{\rm out})+A^c\,].
\]
The bound is independent of the offsets $\Vec{a}_q$ in $A_q=\Vec{a}_q+V$.
\end{lemma}
\begin{proof}[Proof of Lemma~\ref{lem:trans71}]
The remaining guards on $J$ are an interval $[l_q,u_q]$ on the
integer reading of $z$, possibly unbounded above. Indeed, every
other varying coordinate in $J$ reads $\alpha z+\beta_q$. By
Lemma~\ref{lem:rigid-bases}, the fixed nonzero slope $\alpha$ is a
ratio of entries of an integer direction in $V$ of norm $A^{O(1)}$
with nonzero $z$-coordinate. Across an edge its offset changes by
its physical increment minus $\alpha$
times the increment of $z$. Following simple paths, rounding and
taking maxima or minima show that all lower endpoints differ by
at most $A^{O(1)}$, as do all finite upper endpoints. Upper bounds
are present throughout or absent throughout. All connecting paths
below are taken in the component in the statement.

First ignore all guards. For a given walk decompose its edge
counts into a simple path and simple cycles. Retain one cycle
occurrence for each used edge outside the simple path, avoiding
duplicate selections. The retained counts have the whole support
and hence admit an Euler path of polynomial length. Every remaining
cycle can be inserted there. Group equal effects, keeping one
representative per effect. There are at most $(2A^2+1)^4$
effects, since a simple cycle uses at most $A$ edges.

Take two remaining effects with $z$-increments $a>0,-b<0$.
A packet of $b$ copies of the first and $a$ of the second has
effect $\delta \Vec{g}$ for a signed integer $\delta$. If $\delta=0$,
erase all available packets. Otherwise construct a short closed
walk at the first base visiting the second, using simple paths
both ways (empty if the bases coincide). Repeat this tour
$\gcd(a,b)$ times, then correct its $z$-increment $e$ by
nonnegative copies of the two cycles at the corresponding roots.
Indeed $a m-b n=-e$ has a solution by divisibility. Choose
$0\le m<b/\gcd(a,b)$ in the required residue and add copies of
$(b,a)/\gcd(a,b)$ until $n\ge0$. The repeated connecting
tour has length $O(A^3)$ since $a,b\le A^2$, so
$|e|=O(A^4)$ and all correction counts are polynomial.
The resulting walk has effect $c\Vec{g}$ for an integer $c$
of polynomial magnitude. Add at most $1+|c|$ packets at the
respective roots to obtain an effect $\delta'\Vec{g}$ of the
same strict sign as $\delta$. Its length is $A^{O(1)}$.
Replace each group of
$|\delta'|$ available packets by $|\delta|$ copies of the closed
walk. Since $\delta$ and $\delta'$ have the same sign, the old
and new effects both equal $|\delta'|\delta\Vec{g}$. Of the two original
types one now has only polynomially many copies. Make those
fixed and repeat on the remaining types. The replacements
are zero on $z$ and never enter the pairing again. More explicitly,
with counts $m_1,m_2$, one can remove packets in multiples of
$\max(1,|\delta'|)$ in the replacement case. The residual counts
satisfy $m_1<b|\delta'|$ or $m_2<a|\delta'|$. For erasure the
same inequalities hold with $|\delta'|$ replaced by one. Each
step eliminates at least one original type from further pairing.

Thus every large remaining star has the same sign on $z$ or
zero increment. Between star boundaries the net progress
stays within a polynomial of the endpoint interval. A partial
copy incurs at most another polynomial. Every insertion root
can be visited on the retained Euler path. This proof also
applies when the two roots coincide.

Let $P$ bound the unguarded overshoot and $U_{\rm guard}$ the variation of
each guard endpoint over this component. Call a position deep if
its distance inside each finite guard is at least $P+U_{\rm guard}+1$.
Between the first and last deep positions use the unguarded
construction. Its overshoot and the possible guard change sum
to less than this depth, so all guards hold. On either side keep
the edge into or out of the deep part, if present.

On a remaining shallow piece the readings lie within $P+U_{\rm guard}+1$
of one of the two guard endpoints at their respective controls.
If the side changes on an edge, its increment is at most $A$
in magnitude, so the entire distance between the two guards
is $O(P+U_{\rm guard}+A+1)$ throughout the component. Otherwise
the piece stays by one guard, whose variation is at most
$U_{\rm guard}$. In either case it lies in one interval of
polynomial width. Encode the offset of $z$ from the bottom of
this interval in the control states, retaining only legal states
and edges. Apply just the Euler-path decomposition to the resulting
graph. It has polynomially many states, and every star preserves
the encoded value at its root.
This argument also covers the whole walk when there is no deep
position. Every shallow reading differs from the corresponding
outer endpoint by at most the interval width, so the two deep
endpoints, when present, are within this width plus $A$ of
their respective outer readings. Adding the middle overshoot
proves the assertion.
\end{proof}

Fixing the actual readings at each boundary lets us use the same
excursion bound throughout a sequence of visits.

\begin{claim*}[Concatenation on a private ray]
Consider a genuine traversal through $m$ lifted SCCs
$\mathcal V_1,\ldots,\mathcal V_m$ in a common plane as above,
with $\LocSize(\mathcal V_i)\le A$ for all $i\in[m]$.
If its $J$-vectors have norm at most $Y$ throughout, there are schemes
of total length $mA^{O(1)}$ in the visits that, together with the
bridges, represent a path of the same displacement respecting the
$J$-guards. Along this path the chosen transverse scalar is at most
$Y+A^{O(1)}$, and the $J$-vectors
have norm at most $A^{O(1)}(1+Y)$.
\end{claim*}
\begin{proof}[Proof of the private-ray concatenation claim]
At each original visit perform the rigid checks for the current
plane and recompute the SCCs. Keep the sequential sub-VASS
selected by the reference run in the remaining graph, including its
bridges, and the actual vectors at both ends of each subvisit. There are at most $A$ subvisits per
original visit. Apply Lemma~\ref{lem:trans71} separately in these
components. Every new endpoint reading is bounded by the
whole-traversal hypothesis, so the additive estimate holds on
each subvisit. For another coordinate use its affine readout,
bounding the offset at the entrance by $(1+|\alpha|)Y$ and
its change by a simple path in that component. The same argument
with slope zero covers rigid readings. No sum of transverse
maxima over lifted SCCs is needed.
\end{proof}

The concatenated scheme need only respect guards off $\Supp(\Vec{g})$.
Theorem~\ref{thm:local70} covers the remaining guards by common
translation for large indices and uses point-to-ray extraction
for small indices.

\subsubsection{Recovering the ray index after pumping in projection}
At a shared endpoint retain
the input index in the construction of Lemma~\ref{lem:exact70}.
The correction below makes that index an affine
function of the output coefficients. Its rates are fixed before
the modulus $D$ used in Section~\ref{sec:synchronization}.

\Needspace{3\baselineskip}
\begin{lemma}[Coefficient constraints at a shared endpoint]\label{lem:obs71}
Use the projected setting of Lemma~\ref{lem:exact70} with $h=1$,
allowing a nonzero integer normal to $W$ of norm at most $\hbound$ as
in the claim on direction data in Appendix~\ref{sec:purchase70}.
Let $u$ be the ray index at the original shared endpoint,
measured in primitive units. Include $\Vec{g}$ as a fifth column of rate one for
unrestricted simultaneous translation.

Fix an integer modulus bound $1\le D_*\le\hbound$ first. There are
structural $R,C_0\le\hbound$ such that the following holds for
every $X\ge1$ and every integer $1\le M\le\hbound$. Take the first
safe crossing of Lemma~\ref{lem:cross70} with this $R$ and
$Z=\lceil C_0(1+X)\rceil$, interchanging the facets if necessary.
Suppose the prefix up to that crossing has a diagonal strip through
the reference indices with affine strip bases and physical ray
origins and structural step in primitive units, uniformly in $M$.
Suppose the $L$ consecutive portions of Lemma~\ref{lem:exact70}
are available beyond it.

For this choice of portions, in particular for a complete pumping
interval in projection, one can choose a matrix $P$ of the
five columns and a positive integral rate vector $\Vec{\rho}$,
valid simultaneously for every integer $1\le D\le D_*$.
The bounds on $\|P\|$ and $\|\Vec{\rho}\|$ are independent of $D_*,R,M,X$.
For each such $D$ there are $\Vec{w}_D\in\NN^4$ and $c_D\in\ZZ$
with $\|\Vec{w}_D\|,|c_D|\le H'X$, where $H'\le\hbound$ is
independent of $X,M,D$. For a coefficient vector $\Vec{n}$ put
\[
  u=c_D+\Inner{\Vec{\rho},\Vec{n}},\qquad
  \Vec{y}=\Vec{w}_D+P\Vec{n}.
\]
The true output belongs to $\Vec{w}_D+DP\ZZ^5$. For
$\Vec{n}\in D\ZZ^5$ the input $u$ has the reference residue
modulo $D$. For every $\Vec{n}\in\NN^5$ with
$Z\le T=\sum_{i=1}^4 n_i\le MZ$, a run from the input of index $u$
reaches $\Vec{y}$ while respecting the strip cap. The
translation coefficient $n_5$ is unrestricted and does not
contribute to $T$.
\end{lemma}
\begin{proof}[Proof of Lemma~\ref{lem:obs71}]
Apply the construction of Lemma~\ref{lem:exact70} with $h=1$,
using the unbounded simultaneous translation of the strip.
Write $B_{\rm phys}=(\Vec{b}_1,\Vec{b}_2)$ for the two physical
correcting columns and $B=\overline{B_{\rm phys}}$ for their
projection in lattice coordinates. Choose $\Vec{g}^*\in W$ with
$\Inner{\Vec{g}^*,\Vec{\ell}_i}=0$ for $i=1,2$ and
$\Inner{\Vec{g}^*,\Vec{g}}=1$. Its inner product with a
lattice vector gives the last lattice coordinate, hence an integer.
For each candidate correcting pair preselect $q,R_{\rm g},C$ as in
that proof, increasing $C$ as specified below. Use common upper
bounds for these choices. Divisibility of $R_{\rm g}$ is required only
by the determinant of its own pair.
Let $\Delta_*$ bound the correcting determinants
and set $K_*=D_*\Delta_*$. Use the variation bound $V$ in
Lemma~\ref{lem:exact70} for this $K_*$. Take
$R\ge\max\{4(V+\eta+U),64U^2K_*\}$, then $C_0$ as in the
crossing lemma above $R$ and the inlet factor. In particular
we place the crossing independently of both the subsequent
choice of portions and the actual $D$.

Once $S_1,\ldots,S_L$ are given, fix the growth subsequence, its
effect $\Vec{d}$, the first transfer $\Vec{r}$, the correcting
cycles and hence $B_{\rm phys},B,\Delta$. With $q,R_{\rm g},C$ chosen as above,
the four periods of Lemma~\ref{lem:exact70} and $\Vec{g}$
form $P$. Keep these choices for all $D$. Now fix $D$ and
suppress its subscript on the base.
Reduce both reference strip counts modulo $D\Delta$, preserving
the axial cap. The crossing vector now differs from its true
value by a multiple of $D\Delta\Vec{g}$. Shorten the control walk
modulo $D\Delta$ in all physical coordinates, repeating each detour
$D\Delta$ times. Cover its fixed support debts by the least sufficient
number of simultaneous translations divisible by $D\Delta$,
at most $V+D\Delta$. The resulting input $u_0$ and base output
$\Vec{w}$ have affine size uniformly for $D\le D_*$, since the
strip bases and physical ray origins are affine and the reduced
counts are below $D_*\Delta_*$. They have the respective reference
residues modulo $D\Delta$. Hence the output difference belongs to
$D\Delta(W\cap\ZZ^4)$, generated by $D$ times differences of the
four positive columns.

Round the initial transfer count $a_0$ down from $Z/(4U)$ to a
multiple of $D\Delta$. The choice of $R$ preserves the bounds
$Z/(8U)\le a_0\le Z/(4U)$ and all batch estimates. Growth batches
still use modulus $\Delta$. Write the counts as
$(T-z_1-z_2-z_3,z_1,z_2,z_3,t)$ and put
$\Vec{z}=(z_1,z_2)^\top$. Subtracting the insertions of
Lemma~\ref{lem:exact70} from the target augmented by $t\Vec{g}$
leaves only the last lattice coordinate to supply. This gives
\[
 \begin{aligned}
  u={}&u_0+a_0\Inner{\Vec{g}^*,B_{\rm phys}B^{-1}\overline{\Vec{r}}-\Vec{r}}\\
      &+CT+\Delta z_3-\Inner{\Vec{g}^*,B_{\rm phys}B^{-1}\Delta \Vec{z}}+t .
 \end{aligned}
\]
The term involving $a_0$ is divisible by $D$ since
$D\Delta\mid a_0$ and $\Delta B^{-1}$ is integral by the
adjugate formula. Its sum with $u_0$ is $c_D$, which may
be signed. For $i=1,2$ put
$\gamma_i=\Inner{\Vec{g}^*,B_{\rm phys}B^{-1}\Delta\Vec{e}_i}$.
These values are integral since the second arguments are lattice vectors. The five homogeneous input rates are
\[
                  C,\quad C-\gamma_1,\quad C-\gamma_2,\quad C+\Delta,\quad 1 .
\]
In particular signed counts divisible by $D$ suffice for the
residue assertion. Take $C$ above $|\gamma_1|+|\gamma_2|$ as well as the
debt and positivity requirements of Lemma~\ref{lem:exact70}.
For a coefficient vector $\Vec{n}\in\NN^5$ with $Z\le T\le MZ$,
that calculation uses $a_0\le Z\le T$ and gives $u-u_0-t\ge H_{\rm debt}T$.
This much additional simultaneous translation is available
without changing the reduced axial count. It covers all variable
support debts. The other guards hold by the same facet estimates.
Thus the entire output after adding the required copies is genuine, including the extra
$t$ translations. No congruence is needed on this final coefficient vector.
The constant correction is bounded by a structural multiple of
$Z$ in absolute value. The affine bounds may depend on $D_*$,
while the columns and their rates have the claimed uniform bounds.
\end{proof}

%% file: appendices/F-Synchronization.tex
\section{Proof for Section~\ref{sec:synchronization}}\label{app:synchronization}

For rays with a common direction, Appendix~\ref{sec:ray70}
proves Lemma~\ref{lem:diagonal-strips} by composing diagonal strips.
For two prescribed rays, Appendix~\ref{sec:tworay71} proves
Lemma~\ref{lem:tworay71} by selecting at most two cycles or
finding a bounded configuration. Appendix~\ref{sec:audit71}
bounds compatible rates along a chain. Appendix~\ref{sec:marked-pilots} scales them to obtain runs on
every link. Appendix~\ref{sec:all-ray-proof} completes the matching.

\subsection{Rays with a common direction}\label{sec:ray70}
Theorem~\ref{thm:local70} constructs a diagonal strip for one
relation. Theorem~\ref{thm:chain70} composes such strips while
keeping the largest step as an upper bound. Both arguments use
two elementary facts. We first select an arithmetic progression
of sums, then show which copies can be deleted and restored
without violating the guards.

\Needspace{5\baselineskip}
\begin{lemma}[Bounded sums]\label{lem:sum70}
Let a finite multiset of integers of magnitude at most $A\ge2$
have sum $D$, and put $D^-=\max(0,-D)$. Its submultiset sums
contain an integer progression $\{a+jd:0\le j\le r,\ j\in\NN\}$
with $r\in\NN$, $a+rd=D$, $-D^-\le a\le4A^3$ and integer step
$1\le d\le A$. Each term is the sum of a submultiset whose
negative entries have total magnitude at most
$D^-+A^2$.
\end{lemma}
\begin{proof}[Proof of Lemma~\ref{lem:sum70}]
Choose a submultiset minimal under deletion among those with sum $D$.
It has no nonempty zero-sum submultiset, so any ordering has
distinct partial sums including the initial zero. For $D\ge0$,
take a negative entry whenever the partial sum is positive and a
negative entry remains, and a positive entry otherwise. Each negative
step starts in $[1,A]$ while negative entries remain. Whenever
the partial sum falls to zero or below, the nonnegative final sum
allows a positive step unless the walk has finished.
There are at most $A$ such distinct starting heights. Hence the
negative magnitude is at most $A^2$. For $D<0$ reverse all
signs and apply the argument to $-D$. The old positives then
have total at most $A^2$, so the negatives have magnitude
at most $D^-+A^2$. Use the singleton $D$.

Suppose $D\ge0$. If every positive integer occurs fewer than
$A$ times, then $D\le A^3$ and we take the singleton $D$.
Otherwise reserve all $n\ge A$ copies of some $d>0$. From any
$d$ remaining positives, two of the $d+1$ partial sums agree
modulo $d$. Remove the corresponding batch, repeating until
fewer than $d$ entries remain. Each batch has sum $qd$ with
$1\le q\le A$. The reserved copies give all multiples of $d$
from $0$ to $nd$. Each optional batch extends this interval
without a gap since $q\le n$. Including the leftovers and all
negatives shifts its base by at most $A^2$ in absolute value.
The last term is $D$. If necessary discard the negative terms,
leaving a first term below $d$.
\end{proof}

\subsubsection{Cancellation in a bounded transverse coordinate}
To apply Lemma~\ref{lem:sum70} to a run, we group copies so that
restoring any subset of the groups preserves the transverse guards.
Use a simple linear path scheme with fixed steps and stars.
The boundaries below include the entrance and exit of every slot.

\Needspace{5\baselineskip}
\begin{lemma}[Deleting transverse excursions]\label{lem:packet70}
At every slot boundary let $z$ have a lower guard $l$ and possibly
an upper guard. These guards are constant within each star.
Write $q=z-l$. On a legal traversal let $N$ be the number of
stars, $A\ge1$ a bound on the absolute star increments and $V$
the total absolute change of $q$ on fixed steps.
One can delete groups of copies, each a single zero increment or
two opposite batches of equal height, positive first, with at most
$A$ copies per batch. Any subset of the groups can be restored
while preserving both guards and the two endpoint values of $z$. A group is \emph{open}
at a slot boundary if its positive batch has ended and its negative
batch has yet to start. Zero increments are never open.
At each slot boundary at most the original $q$ groups are open.
The remaining negative and positive star variations are bounded
respectively by
\[
       q_{\rm in}+V+NA^2 \qquad\text{and}\qquad
       q_{\rm out}+V+NA^2 .
\]
\end{lemma}
\begin{proof}[Proof of Lemma~\ref{lem:packet70}]
Delete all zero increments. For a positive star $a$ followed by a
negative star $-b$, use batches of $b/\gcd(a,b)$ and $a/\gcd(a,b)$
copies. The removed up- and down-batches have identical height
$h=ab/\gcd(a,b)\le A^2$, so their total $z$-displacement vanishes.
Delete them whenever the slack $q$ from the exit of the positive star
through the entrance to the negative star is at least $h$ and the
counts suffice. This decreases intermediate heights and leaves the
outer ends unchanged. Stop when no such deletion is possible.
At slot boundaries every deleted group contributed a nonnegative
height on an interval. Restoring a subset gives intermediate heights
between the last and the original traversal. Inside stars both
bounds follow by monotonicity in the number of executed copies.
Each open group contributes at least one, giving the open-group bound.

On the remaining traversal set $H=A^2$. Flag a boundary if
some positive star ending at or before this boundary has at
least $A$ copies and every boundary from its exit through the
present one has $q\ge H$.
Use the potential $P=H$ at flagged boundaries and $P=q$ elsewhere.
Let $D$ be the cumulative negative star variation. We claim
\[
       \Delta(D+P)\le
       \begin{cases}
         |\Delta q| &\text{at a fixed step},\\
         H &\text{at a star}.
       \end{cases}
\]
A fixed step cannot create a flag, and if it removes one the
new value is below $H$. At the exit of a positive star with
at least $A$ copies, either $q<H$ or this very star flags the
boundary. In both cases $P\le H$. A positive star with fewer
copies increases $P$ by at most $H$.
For a negative star starting without a flag, the decrease in
$P$ pays the increase in $D$ exactly. Starting with a flag, it
has fewer than $A$ copies, since otherwise the two indicated
stars would admit another deletion. Then $D$ increases by at
most $H$ and $P$ cannot increase. This proves the claim.
Sum from $P=q_{\rm in}$ and use $P\ge0$. Reverse the traversal
and negate all increments for the other bound. This operation
preserves irreducibility since it reverses each potential pair
and exchanges its two signs.
\end{proof}

\subsubsection{A strip for one relation}
\paragraph*{Local assumptions.}\phantomsection\label{par:strip-assumptions}
Let $\mathcal U$ be a sequential $n$-VASS segment with $n\le4$
and direction space $W_0$ of dimension at most two.
For $\Vec{g}\in\NN^n\setminus\{\Vec{0}\}$ put
$I=\Supp(\Vec{g})$, $J=[n]\setminus I$ and assume
\[
  J\ne\varnothing,\qquad \ker(\pi_J|_{W_0})=\QQ\Vec{g}.
\]
For the entrance and exit controls $p,q$ take the rays
$\Vec{a}+\NN\Vec{g}$ and $\Vec{a}'+\NN\Vec{g}$ with
$\Vec{a}\in A_p\cap\NN^n$ and $\Vec{a}'\in A_q\cap\NN^n$.
The relation consists of the index pairs joined by runs in this
segment. Fix a pair $(u,v)$ and a witnessing run.
Let $B$ bound $\LocSize(\mathcal U)$ and $\|\Vec{g}\|$.
Let $Y$ bound the two base norms, the SCC count, the total
bridge variation and the norms of the $J$-vectors on this run.
Only the chosen run needs the last bound. Write $C(B)$ for a
fixed polynomial, enlarged when necessary.

\Needspace{5\baselineskip}
\begin{theorem}[One relation]\label{thm:local70}
Under the \hyperref[par:strip-assumptions]{local assumptions},
the relation contains a diagonal strip through $(u,v)^\top$ with
base $\Vec{b}=(b,c)^\top$ and step $d$ satisfying
\[
  \max\{b,c\}\le P(B)Y,\qquad 1\le d\le P(B)
\]
for a fixed polynomial $P$ independent of the indices and the axial cap.
\end{theorem}
\begin{proof}[Proof of Theorem~\ref{thm:local70}]
Reverse the segment if necessary so that $u\le v$.
Since $\Vec{g}\in W_0$, adding $\Vec{g}$ to every counter vector
of a run preserves both the rigidity constraints and nonnegativity.
Thus we need only construct the bases and the axial progression.

\paragraph*{Two ways to represent the relation.}
At input index $w$ the singleton inlet has norm at most
$C(B)(Y+w)$ and the output ray has step of norm at most $B$.
Apply Lemma~\ref{lem:compose-planes} with the
\hyperref[par:bridge-estimate]{bridge estimate} to this segment.
The output indices form a finite union of arithmetic intervals
with bases at most $C(B)(Y+w)$ and steps at most $C(B)$.
In any nonsingleton interval the first two points on the
prescribed ray differ by an integral multiple of $\Vec{g}$.
This proves the index bounds even if $\Vec{g}$ is not primitive.
We use this extraction on the whole segment, before selecting a scheme.

For large indices we use a scheme that preserves the displacement
and the guards on $J$. Put $p_0=\gcd(g_1,\ldots,g_n)$, so
$1\le p_0\le B$. To apply Lemma~\ref{lem:trans71} and the
concatenation following it, we need a plane $V$ of rank one on
$J$ containing $\Vec{g}/p_0$. If $\dim W_0=2$, take $V=W_0$.

If $W_0=\QQ\Vec{g}$, choose $i\in I$ and $j\in J$ and take
$V=\Span\{\Vec{g},\Vec{e}_j\}$. The vectors
$g_i\Vec{e}_r-g_r\Vec{e}_i$ for $r\notin\{i,j\}$ form a basis
of $V^\perp\subseteq W_0^\perp$ of norm at most $B$. Keep the
graph and impose just the constraints with these vectors and
readings at $p$ given by $\Vec{a}$. By Lemma~\ref{lem:propagation}
the readings are integral. Simple paths from $p$ have variation
at most $BY+Y$, so every reading has magnitude at most $C(B)Y$.
Every path starting on the entrance ray still satisfies the
original equations by propagation. The same holds in reverse.

After checking the rigid coordinates of $J$, recompute the SCCs
and use the sequential sub-VASS selected by the run. Each old
SCC gives at most $B$ new ones and at most $B$ additional bridges
of norm at most $B$. The concatenation gives local schemes of
length $B^{O(1)}$ and total length at most $C(B)Y$, with
$J$-readings at most $C(B)Y$ along the selected path.

For a fixed bridge word of drop $\Vec{d}_0$ and effect $\Vec{f}$,
use unit steps for $-\Vec{d}_0$ followed by unit steps for
$\Vec{d}_0+\Vec{f}$ on fresh controls. Propagate every rigidity
reading along these steps. Keep one zero step if both vectors
vanish. The guard is exactly $\Vec{x}\ge\Vec{d}_0$ and no
counter exceeds the larger of its two endpoint values.
In each coordinate the original word visits its minimum prefix
sum before ending at its final sum, so its variation pays for
these unit steps. The bridge count pays for the zero steps.

Drop unused stars. For a used cycle word $\beta$ of drop
$\Vec{a}_0$ and effect $\Vec{h}$, consider $\beta^{j+1}$ starting at
$\Vec{x}$, $j\ge0$. Replace it by the fixed step $-\Vec{a}_0$, $j$ copies of $\Vec{h}$ and the
fixed step $\Vec{a}_0+\Vec{h}$. Both words have effect
$(j+1)\Vec{h}$. By Lemma~\ref{lem:fixed-path} and linearity in
the copy index, both pass the guards on $J$ exactly when the two
inner vectors $\Vec{x}-\Vec{a}_0$ and $\Vec{x}+j\Vec{h}-\Vec{a}_0$
are nonnegative on $J$. The same equivalence holds on all coordinates.
The two inner vectors are bounded above by the respective outer
vectors since $\Vec{a}_0,\Vec{a}_0+\Vec{h}\ge\Vec{0}$. Thus all
$J$-readings remain bounded by $C(B)Y$. The resulting simple
scheme has at most $C(B)Y$ slots, fixed variation at most
$C(B)Y$ and individual updates of norm at most $C(B)$.
We use the two guard steps only in the calculation and restore
the original words in the resulting runs.

\paragraph*{Deleting and restoring copies.}
Choose a physical $J$-coordinate $z$ nonconstant on $V$.
At each scheme boundary, every other $J$-coordinate equals
$\alpha_j z+\beta_j$ with $\alpha_j$ fixed on $V$ and the offset
constant on each star. By minors $|\alpha_j|$ and, if nonzero,
$1/|\alpha_j|$ are bounded by $C(B)$. The offset changes by
at most $C(B)$ on a fixed step and has magnitude at most
$C(B)Y$ from the initial readings and total fixed variation.
Positive
coefficients give lower guards on $z$, negative coefficients upper
guards, and zero coefficients give a fixed test. Include $z\ge0$.
The largest rounded lower guard changes by at most $C(B)$ per fixed
step. Hence Lemma~\ref{lem:packet70} applies with parameters at most
$C(B)Y$ for the affine bounds and $C(B)$ for the local increments.
All zero increments have been deleted. Each remaining copy changes
$z$ by at least one in magnitude, so the bounds on the two
variations give at most $C(B)Y$ fixed steps and individual copies.

Each deleted group has effect $k\Vec{g}/p_0$ with $k\in\ZZ$,
since it lies in $\ker(\pi_J|_V)=\QQ\Vec{g}$ and
$\Vec{g}/p_0$ is primitive. A group contains at most $2C(B)$
copies, so its total variation and $|k|$ are bounded by $C(B)$
after a polynomial enlargement. For each $k$ order the groups
by closing slot and batch them in sets of $p_0$. Restore the
fewer than $p_0$ leftovers of each type permanently. Their
total cost is at most $C(B)$. Every complete batch has effect
$k\Vec{g}$. At a slot boundary at most $C(B)Y$ groups are open
by Lemma~\ref{lem:packet70}, since the lower guard includes zero.
For each of the at most $2C(B)+1$ values of $k$, at most one batch
has some but not all of its groups closed. Its closed groups cost
at most $p_0 C(B)$. Thus the cost of partially executed batches
is at most $C(B)Y$ after another polynomial enlargement. Inside
each star it suffices to check the two boundaries.

Write $D$ for the total signed effect of all optional batches in
units of $\Vec{g}$. The displacement $\Vec{w}$ with all optional
batches omitted satisfies
\[
 \Vec{w}+\Vec{a}-\Vec{a}'=\delta\Vec{g},\qquad
 \delta=v-u-D,\qquad |\delta|\le C(B)Y
\]
by the remaining length bound. Lemma~\ref{lem:sum70} gives totals
$a+jd$, $0\le j\le r$, ending at $D$. Since $u\le v$,
$D^-\le|\delta|$. Thus completed negative batches cost at most
$C(B)Y$ for each selected total. Completed positive batches
only help. All $I$-debts are therefore at most $C(B)Y$.
The $J$-guards hold by the deletion lemma.

\paragraph*{Choosing the bases.}
Take $u_*=\lceil C(B)Y\rceil$ large enough to pay these debts
and ensure $u_*+\delta+a\ge0$. For $u\ge u_*$ the progression
with bases $(u_*,u_*+\delta+a)$ and axial term
$jd\Vec{e}_2$, $0\le j\le r$, gives a diagonal strip by common
translation. Its last pair translated by $u-u_*$ is $(u,v)$.
For $u<u_*$ use fixed-input extraction at $u$ and select an
output interval containing $v$. Its base is at most
$C(B)(Y+u_*)$. Translate the two indices together, using
step one and axial cap zero for a singleton. Reversing back
interchanges the axes.
\end{proof}

\subsubsection{Composition of diagonal strips}
At each internal cut the exit and the next entrance use the same
index. We may truncate each axial cap to the count in a chosen
representation of the reference pair. The resulting strip still
contains the pair.

\Needspace{5\baselineskip}
\begin{theorem}[Composition of diagonal strips]\label{thm:chain70}
Let $m$ consecutive relations use the same ray index on both
copies of each common endpoint. Fix indices $t_0,\ldots,t_m\in\NN$.
For each $i=1,\ldots,m$ suppose the $i$th relation contains
a diagonal strip through $(t_{i-1},t_i)$ with bases
$b_i,c_i$ and step $d_i\le A$, $A\ge2$. Put
\[
          L=1+\sum_{i=1}^m(b_i+c_i+A^3).
\]
The composite relation contains a diagonal strip through
$(t_0,t_m)$ with bases $b,c'$ and step $d$ satisfying
\[
              \max(b,c')\le6L,\qquad 1\le d\le A .
\]
For each pair $(u',v')$ in this strip there is a sequence of
indices from $u'$ to $v'$ satisfying all $m$ relations, with every
intermediate index at most $\max(u',v')+3L$.
\end{theorem}
\begin{proof}[Proof of Theorem~\ref{thm:chain70}]
For $m=0$ take equality with step one and axial cap zero.
Otherwise reverse the chain if necessary so that the reference
pair $(u,v)$ satisfies $u\le v$. Reversal replaces every strip
by its inverse, interchanging its bases and the side of its
axial period. Use the notation $b_i,c_i,d_i$ in the chosen
orientation. Each strip acts on one nonnegative counter by
\[
      -b_i,\qquad (\pm d_i)^{[0,K_{\mathrm{ax},i}]},\qquad +c_i .
\]
The plus sign gives an output period and the minus sign an input
period. Fix one axial count per link witnessing its reference pair.
All subsequent choices keep or decrease these counts. Write $B_0=\sum_i b_i$, $C_0=\sum_i c_i$ and
$V=B_0+C_0$. We may take $A$ integral by rounding down and
recomputing $L$, which can only decrease the bounds.

First obtain the same difference $v-u$ from $u_*=\min(u,L)$.
If $u\le L$ keep the reference. Otherwise the signed star sum
$D=v-u+B_0-C_0$ satisfies $D^-\le C_0$. Use the submultiset
for the last term $D$ in Lemma~\ref{lem:sum70}. All decrements
together have magnitude at most $B_0+D^-+A^2\le L$, so the
chosen copies can be executed in their original order from $L$.
The new endpoint is $v_*=u_*+v-u$.

Apply Lemma~\ref{lem:packet70} with lower guard zero to this
traversal. The remaining negative stars have total variation
at most $u_*+V+mA^2\le2L$. Let $H\le3L$ be the total magnitude
of the remaining decrements, including all $b_i$. Keep the fixed
steps and negative copies. Keep the earliest positive copies
until their sum $P$ reaches $H$ or they run out. Thus $P-H\le A$.
Every subset of the later positive copies can be used. Indeed,
if any are left, the unchanged prefix is legal and $P$ already
covers every decrement of the traversal.

Apply Lemma~\ref{lem:sum70} to the optional positive copies.
Its progression has first term $a\le4A^3$, step $d\le A$ and
last term the sum of all these copies. The corresponding outputs
from $u_*$ end at $v_*$ and start at
\[
 c'=u_*+C_0-H+P+a\le L+C_0+A+4A^3\le6L .
\]
Translating all indices by the same nonnegative integer preserves
each axial count. This gives the strip with $b=u_*$ and recovers
$(u,v)$ by translating the last pair by $u-u_*$.
Each selected traversal, also after translation, has total
decrements at most $3L$ in this orientation. No intermediate
index exceeds its final index by more than $3L$. Reversing
back if necessary proves both assertions.
\end{proof}

\Needspace{7\baselineskip}
\diagonalStrips*
\begin{proof}[Proof of Lemma~\ref{lem:diagonal-strips}]
For each of the $m$ consecutive relations of
Section~\ref{sec:between-rays} apply Theorem~\ref{thm:local70}
with the common $B$ and its own $Y_i$. The resulting strips
contain the consecutive reference pairs and satisfy
$b_i,c_i\le P(B)Y_i$ and $d_i\le P(B)$. Take
$A=\max\{2,\lceil P(B)\rceil\}$ in Theorem~\ref{thm:chain70}.
Since every $Y_i\ge1$,
\[
 L=1+\sum_{i=1}^m(b_i+c_i+A^3)
   \le (1+2P(B)+A^3)\sum_{i=1}^m Y_i .
\]
The composite strip has bases at most $6L$ and step at most $A$.
For each of its pairs $(u,v)$ the theorem provides intermediate
indices at most $\max(u,v)+3L$. Concatenating the witnessing
runs at these indices proves all assertions.
\end{proof}

\subsubsection{Passing a capped endpoint through the whole chain}
When only the output is prescribed, we need a bounded input
that yields this output and respects the inlet cap.

\begin{lemma}[Preserving the axial bound]\label{lem:axial70}
In primitive ray units let the inlet indices be $h\lambda$,
$0\le\lambda\le K_0$, with $h\ge1$ integral and
$K_0\in\NN\cup\{\infty\}$. Suppose a diagonal strip
$(b,c)^\top+t\Vec{1}+sd\Vec{e}$ contains the reference pair and
its input belongs to this inlet. Some arithmetic interval of
attainable output indices contains the reference output, has base
at most $c+2hd$ and step at most $hd$. Every index $v$ of that
interval is attainable from an allowed input $u\le b+v+hd$.
\end{lemma}
\begin{proof}[Proof of Lemma~\ref{lem:axial70}]
Put $\ell=\mathrm{lcm}(h,d)$. Fix the reference residues
$t=t_0+\ell i$ and $ds=r+\ell j$ with $0\le t_0,r<\ell$.
Write $(u_0,v_0)^\top=(b,c)^\top+t_0\Vec{1}+r\Vec{e}$. If $\Vec{e}=\Vec{e}_1$ set $j=0$,
which preserves the output and reduces the input by a nonnegative
multiple of $h$. Thus $h\mid u_0$ and both cases give
\[
    (u,v)=(u_0+\ell i,\ v_0+\ell(i+j)).
\]
The inlet cap and the strip cap give independent initial intervals
for $i,j$ (with $j=0$ for an input period), so their sum fills
an interval containing the reference output coefficient. This
gives step $\ell\le hd$ and $v_0<c+2\ell$. For each chosen
sum take any admissible splitting. Then $u-v\le b+r<b+\ell$.
Only the output is prescribed here. At a shared input endpoint keep the
joint strip relation instead.
\end{proof}

With several collinear periods, first select one progression
through the reference input.

\Needspace{5\baselineskip}
\begin{lemma}[A single period at a collinear inlet]\label{lem:collinear-inlet}
Let the inlet periods be $h_i\Vec{g}$ with $\Vec{g}$ primitive
and $1\le h_i\le H$ for $H\ge1$, subject to one weight constraint.
For each admissible coefficient vector there is an arithmetic interval
of admissible inputs containing the point it represents, of step $h\le H$ and
base increase at most $hH$ in primitive units. Use the shifted
inlet base as origin. For a diagonal strip with bases $(b,c)$
and step $d$ through the reference pair, each output index $v$
of the interval in Lemma~\ref{lem:axial70} lifts to an original
coefficient vector of one-norm at most $h-1+(b+v+hd)/h$.
\end{lemma}
\begin{proof}[Proof of Lemma~\ref{lem:collinear-inlet}]
Select a column of length $h$ minimizing weight per unit. Among
any $h$ copies of the other columns, two partial sums, including
the initial zero, agree modulo $h$. Replace the intervening
copies by the equivalent number of selected columns. The cost
does not increase. Repeat until fewer than $h$ other copies
remain, then freeze these copies and deduct their weight from
the cap. They add less than $hH$ to the base. The residual cap
gives the allowed count of the selected column, infinite for
zero weight. By Lemma~\ref{lem:axial70} we need at most
$(b+v+hd)/h$ such copies. With no periods use the singleton
inlet, represented by $h=1,K_0=0$ and an empty coefficient vector.
\end{proof}

\Needspace{6\baselineskip}
\subsection{Reachability between two rays}\label{sec:tworay71}
Fix the segment, direction space $V$ and bounds $B,Y$ of
Lemma~\ref{lem:tworay71}. Write the two rays as
$\Vec{x}_*+\NN\Vec{u}$ and $\Vec{y}_*+\NN\Vec{v}$, with
primitive nonnegative directions $\Vec{u},\Vec{v}\in V$.
Fix a reference pair $\Vec{r}=(r_1,r_2)^\top$ joined by a run.
We first show that we can require one copy of each selected
cycle word in a new run. We then select the words before
specifying any congruences.

\Needspace{6\baselineskip}
\begin{lemma}[Splitting visits at selected cycles]\label{lem:split-scheme}
There is a linear path scheme representing a run for $\Vec{r}$
whose cycle words have length at most $B^{O(1)}$ and whose
slot count and fixed variation are at most $B^{O(1)}Y$.
Mark at most two used stars in order. Requiring a copy of each
marked word at its root preserves the reference pair in a
sequential segment of local size at most $B$ with SCC count
and total bridge variation at most $B^{O(1)}Y$. These bounds
hold in either orientation and on either side of a cut.
\end{lemma}

\begin{proof}[Proof of Lemma~\ref{lem:split-scheme}]
Fix the two endpoint configurations of each visit of the run.
Every SCC has cycle space contained in $V$ and hence geometric
dimension at most two. By~\cite[Theorem~3.4]{FYZ} its two
configurations are joined by a run in a scheme of length
$B^{O(1)}$. All rigidity readings propagate from its entrance.
Concatenate these schemes in order, retaining the bridges.
Each cycle word has variation at most $B^{O(1)}$.
Summing the local lengths and fixed variations over the SCCs
and adding the bridge count and variation gives $B^{O(1)}Y$.
Discard unused stars.

At each mark choose a used copy, split its visit at the root
and put this copy on a fixed path between two copies of the SCC.
For two marks in one SCC use three copies in their prescribed
order. This adds at most two SCC copies and two paths of length
and variation $B^{O(1)}$. Expand each path on fresh controls,
propagating the affine spaces along it. Each added SCC is a copy
of an old SCC or a single control. We retain the defining vectors,
so the local size is at most $B$ and the direction space is
still $V$. The reference run in the scheme traverses this split
segment, and identifying the copies
maps every run back to the original segment with the required
words in order.

Reversal preserves the bounds. A cut inside a visit takes the
same SCC on the two sides with the cut control as its exit and
entrance, respectively. A cut inside a fixed path splits that
path. Each part inherits the same estimates. Thus we can use
Lemma~\ref{lem:compose-planes} for one segment with the
\hyperref[par:bridge-estimate]{bridge estimate} in either
orientation. In particular, from a fixed configuration of norm
at most $B^{O(1)}Y$ as a singleton inlet, the attainable
indices on the corresponding exterior ray form a finite union of
arithmetic intervals with bases at most $B^{O(1)}Y$ and steps
at most $B^{O(1)}$. Indeed the prescribed ray directions have
norm at most $B$, and an interval on either ray has these
bounds in indices whenever it has them in physical coordinates.
\end{proof}

The next estimate allows different moduli at the two ends.
Its bounds on the initial indices do not depend on the rates
or the number of copies to be inserted.

\Needspace{7\baselineskip}
\begin{lemma}[Prescribed residues and marked cycles]\label{lem:marked-residues}
In the scheme of Lemma~\ref{lem:split-scheme} mark $m\le2$ used
stars in order, with effects $\Vec{w}_1,\ldots,\Vec{w}_m$.
Suppose that $h,h'$ are positive integers and $n_j\in\NN$ satisfy
\[
 \Vec{z}_0=h\Vec{u},\qquad
 \Vec{z}_j=\Vec{z}_{j-1}+n_j\Vec{w}_j\ge\Vec{0}
       \quad(1\le j\le m),\qquad
 \Vec{z}_m=h'\Vec{v}.
\]
For every $L_1,L_2\in\NN_{>0}$ there exist $a,b\in\NN$ with
\[
 a\equiv r_1\pmod{L_1},\qquad b\equiv r_2\pmod{L_2},\qquad
 \max\{a,b\}\le (B L_1 L_2)^cY
\]
for an absolute $c$. For every $k\in\NN$ a run joins the two
rays at indices $(a+kh,b+kh')$.
\end{lemma}
\begin{proof}[Proof of Lemma~\ref{lem:marked-residues}]
Use the split segment of Lemma~\ref{lem:split-scheme}, keeping
the same mandatory words in both orientations. At the entrance
take the least nonnegative residue $a_0$ of $r_1$ modulo $L_1$
and the progression
\[
   \Vec{x}_*+a_0\Vec{u}+\NN L_1\Vec{u}.
\]
Its base has norm at most $B^{O(1)}L_1Y$ and its step has
norm at most $BL_1$. Apply Lemma~\ref{lem:compose-planes}
with one segment and the exit ray, before imposing the second
residue. The output indices form a finite union of arithmetic
intervals with bases at most $(BL_1)^{O(1)}Y$ and steps at most
$B^{O(1)}L_1$. Select a member $c_0+e[0,K]$ containing $r_2$.
If $e>0$, replace the count of $r_2$ by its least nonnegative
residue modulo $L_2/\gcd(e,L_2)$. This respects the cap and gives
$b\equiv r_2\pmod{L_2}$ with $b<c_0+eL_2$. For a singleton
take $b=c_0$. By the endpoint bound of the same lemma,
$\Vec{y}_*+b\Vec{v}$ has a witnessing input with index
\[
 a\le\|\Vec{x}_*+a\Vec{u}\|\le (BL_1L_2)^{O(1)}Y
\]
in the prescribed progression. The witness still traverses the
mandatory copies.

Increase the input by $k\Vec{z}_0$ and insert $kn_j$ copies
immediately before mandatory copy $j$. Relative to its old start,
the extra vectors at the starts of these copies and the mandatory
copy interpolate from $k\Vec{z}_{j-1}$ to $k\Vec{z}_j$. Both
are nonnegative, so each copy satisfies the full word guard.
Between marks the extra vector is constant and nonnegative.
All extra vectors lie in $V$, preserving the prescribed readings.
The output has increased by $k\Vec{z}_m$. This includes common
translation when $m=0$.
\end{proof}

\Needspace{8\baselineskip}
\twoInsertionsOrCut*
\begin{proof}[\normalfont\bfseries Proof of Lemma~\ref{lem:tworay71}]
\leavevmode\par\nobreak
\noindent
Take the scheme and the witnessing run of
Lemma~\ref{lem:split-scheme}. It suffices for the first alternative
to find marks as in Lemma~\ref{lem:marked-residues} with
$h,h'\le B^{O(1)}$ before choosing $D$. Indeed, setting
$L_1=L_2=D$ gives the required bound since
$(BD^2)^c\le (BD)^{2c}$. When $\Vec{u}=\Vec{v}$ take no
marks and $h=h'=1$.

\paragraph*{Choosing the marks.}
Otherwise primitivity implies that the directions are independent,
so they span $V$. Use two independent physical coordinates to
obtain a rational left inverse $R$ of $[\Vec{u}\ \Vec{v}]$.
By minors its coefficients have numerator and denominator
bounded by $B^{O(1)}$. For a counter vector $\Vec{x}$ write
\[
 (\xi,\eta)^\top=R\Vec{x},\qquad
 \Vec{\rho}=\Vec{x}-\xi\Vec{u}-\eta\Vec{v}.
\]
Each star has displacement $p\Vec{u}+q\Vec{v}$ with
$\ndsize{p},\ndsize{q}\le B^{O(1)}$. Test the boundaries
after every whole copy and every fixed step, including the
initial boundary. The residual $\Vec{\rho}$ is invariant under
each whole copy. Initially the contribution $r_1\Vec{u}$
cancels. The total variation on fixed steps is $B^{O(1)}Y$,
so $\|\Vec{\rho}\|\le B^{O(1)}Y$ at all tested boundaries.

Apply the calculation in the proof of Lemma~\ref{lem:two71}
to these copies, keeping the fixed steps separate. If one copy
or two ordered copies allow passage from the positive $\xi$-axis
to the positive $\eta$-axis by the formulas there, mark their stars.
Those formulas use a constant number of rational operations on
entries of coefficient bound $B^{O(1)}$. Clearing their denominators
gives positive integer rates and counts bounded by $B^{O(1)}$.
All intermediate extra vectors are nonnegative combinations of
$\Vec{u}$ and $\Vec{v}$.

\paragraph*{Finding a bounded configuration.}
Suppose neither choice exists. Let $D_\xi$ be the total absolute
change of $\xi$ on fixed steps. Stop at the first tested boundary
with
\[
 \xi\le T=1+D_\xi+|(R\Vec{y}_*)_1| .
\]
It exists since the final first coordinate is $(R\Vec{y}_*)_1$.
Initially $\xi=(R\Vec{x}_*)_1+r_1$. Thus if the initial
boundary is selected then $|\xi|\le B^{O(1)}Y$. Otherwise the
same estimate follows from the bound on a single increment or
fixed step. Before this cut a copy with $p=0<q$ would exclude
every later copy with $p<0$ by the single and paired
increments in Lemma~\ref{lem:two71}. Then $\xi$
could decrease by at most $D_\xi$, too little to reach its final
value.

Up to this cut, every step starts at $\xi>T>0$ and no copy
has $p=0<q$. As in the proof of Lemma~\ref{lem:two71}, let
$\lambda$ be the running maximum of zero and the slopes $q/p$
for $p>0$, including the current copy. Only fixed steps can
increase $\eta-\lambda\xi$. Since $\lambda\le B^{O(1)}$, their
total contribution is at most $B^{O(1)}Y$. Initially the expression is $(R\Vec{x}_*)_2$.
The bound on $|\xi|$ now bounds $\eta$ above at the cut.
Choosing $j$ with $v_j>0$, the inequality
$0\le \xi u_j+\eta v_j+\rho_j$ gives the matching lower bound.
Consequently the witnessing run passes through a configuration
with counter norm at most $B^{O(1)}Y$.
\end{proof}

\Needspace{6\baselineskip}
\subsection{Compatible rates along a chain}\label{sec:audit71}

Use the reduced sequence and the bounds $N,B,Y$ of
Section~\ref{sec:matching-chain}. We first separate the links
that require the full two-ray argument. For the others, erasing cycles either bounds both
indices or determines their ratio up to an affine error.
We then bound integral rates for a whole positive chain.

\Needspace{6\baselineskip}
\positiveDecomposition*

\begin{proof}[\normalfont\bfseries Proof of Lemma~\ref{lem:positive-decomposition}]
\leavevmode\par\nobreak
\noindent
Reduce the ordered sequence of mixed integral dual vectors on the original
SCCs before encoding the linear forms in the control states. Thus on each interior constant
interval some native simple-cycle inequality fails for the next
dual vector. We use this inequality even if its cycle is absent
from the SCCs retained after encoding.

\paragraph*{Directions at changes of dual vector.}
At a change from $\Vec{p}$ to $\Vec{p}'$ the planes
$W\cap\Vec{p}^{\perp}$ and $W\cap(\Vec{p}')^{\perp}$ are distinct.
Otherwise the two vectors in $W$ would be proportional, and
$\Inner{\Vec{p}'-\Vec{p},K}\ge0$ together with mixedness of
$\Vec{p}$ would force equality. The planes therefore intersect
in a line.

Impose the two encoded values using $\Vec{p},\Vec{p}'\in W\cap\ZZ^4$
of norm at most $B$. Add the original rigidity constraints and
the bridge equation and guard of Lemma~\ref{lem:fixed-path}.
By fixed-dimensional minors the vertices of the resulting
relation have norm at most $B^{O(1)}Y$. At a bounded joint we
can thus fix the reference pair. At an unbounded joint subtract
the largest allowed integral multiple of its primitive direction
$\Vec{u}_i\ge\Vec{0}$ from both reference vectors. This gives
origins of norm at most $B^{O(1)}Y$, since at least one coordinate
is within one step of its lower bound. Both dual vectors are
orthogonal to $\Vec{u}_i$. Their difference is nonnegative on $K$
and nonzero in $W=\Span K$, so it is strictly positive on
$\operatorname{relint}K$. Hence $\Vec{u}_i$ is on the boundary of $K$.

All native cycles have nonnegative charge. By the proof of
Lemma~\ref{lem:encoded-cones}(1), projection is injective on the
controls of each retained SCC, even after deletions. Every simple
cycle in it therefore projects to a native simple cycle.
In particular $V_i$ is spanned by native effects of norm at most $N$.

\paragraph*{Counting the exceptional links.}
Call a link \emph{exceptional} if $\dim V_i=2$ or $V_i$ is a
line parallel to an incident ray. Both joint directions and
$V_i$ lie in the plane of the constant interval. Thus a link is
exceptional exactly when at least one direction has zero image
modulo $V_i$. Then $\rho_i\Vec{u}_{i+1}-\Vec{u}_i\in V_i$
has either no positive solution or every positive number as a
solution. On all other links positivity is equivalent to positive
proportionality of the two nonzero images, with unique ratio.

Put $d_0=(2N+1)^4$, an upper bound on the number of native
effects of simple cycles. If $\dim V_i=2$, two such effects
determine the plane. Comparable mixed dual vectors defining
the same plane coincide, as shown above. Order then forces
equality throughout the intervening interval, since $K$ spans $W$.
This gives at most $d_0^2$ links of this kind.

A line $V_i$ parallel to an incident ray fixes one of at most
$d_0$ primitive nonnegative directions. Fix one such direction
$\Vec{u}$. By order, the dual vectors orthogonal to $\Vec{u}$
form an interval. Every change within it has joint direction
$\Vec{u}$. We bound its length by counting the native cycle
inequalities that can become violated.

The section of $K_{\RR}$ by coordinate sum one is a triangle
or quadrilateral, since $\dim W=3$ and there are at most four
coordinate inequalities. Identify each ray with its point in
this section. If $\Vec{u}$ lies inside an edge, the evaluations
on both endpoints are constant throughout the interval. Indeed,
their increments are nonnegative with a positive combination
equal to zero. A third independent evaluation is nondecreasing,
so each native cycle inequality can change from satisfied to
violated at most once.

If $\Vec{u}$ is a vertex, project along it. The projected cone
is generated by the two adjacent vertices. Their evaluations
have opposite strict signs by mixedness, fixed by monotonicity.
Write them as $a>0,-b<0$. For fixed projected coordinates
$\alpha,\beta$ a cycle inequality reads $\alpha(a/b)\ge\beta$.
Again it can become violated at most once since $a/b$ is
nondecreasing. In the consecutive sequence of constant intervals
orthogonal to $\Vec{u}$, each interior interval gives a violation
at the next dual vector by reduction. The sequence therefore has
length at most $d_0+2$ including the ends.
Thus at most $d_0^2+d_0(d_0+2)$ links are exceptional. Additional
bounded cuts only shorten the strings of interior links.

\paragraph*{The other links.}
Erase cycles from each visit of the reference traversal. The
remaining paths, bridge shifts and bases give
\[
 t_{i+1}\Vec{u}_{i+1}-t_i\Vec{u}_i\in\Vec{w}_i+V_i,
 \qquad \|\Vec{w}_i\|\le B^{O(1)}Y .
\]
If the two images modulo $V_i$ are independent, solve for the
two indices using a basis of $V_i$ of native effects. Minors
bound both by $B^{O(1)}Y$. Otherwise the two nonzero images are
proportional with a unique ratio $\rho_i\ne0$. By minors
$\ndsize{\rho_i}\le B^{O(1)}$, and there is
$\Vec{f}\in V_i^\perp$ with $\Inner{\Vec{f},\Vec{u}_{i+1}}=1$
and $\ndsize{\Vec{f}}\le B^{O(1)}$. Hence
\[
 |t_{i+1}-\rho_i t_i|
   =|\Inner{\Vec{f},\Vec{w}_i}|\le B^{O(1)}Y .
\]
For $\rho_i<0$ this bounds both indices since they are nonnegative
and $1/|\rho_i|\le B^{O(1)}$. For $\rho_i>0$ this is the required
error bound. On a positive link equal directions give $\rho_i=1$,
and distinct directions force $V_i$ to be a line.
\end{proof}

It remains to clear the denominators of all positive ratios
with a bound independent of the number of links.

\Needspace{4\baselineskip}
\varyingChainRates*
\begin{proof}[\normalfont\bfseries Proof of Theorem~\ref{thm:rates71}]
\leavevmode\par\nobreak
\noindent
Take the section by coordinate sum one from the proof of
Lemma~\ref{lem:positive-decomposition}. Partition
the ordered sequence of dual vectors into maximal intervals with constant signs
(positive, negative or zero) of all vertex evaluations. There
are at most nine such \emph{sign intervals}, since each of at
most four evaluations changes sign class at most twice. Treat
the links incident to their boundaries separately. Minors give
$\ndsize{\rho_i}=\ndsize{1/\rho_i}\le B^{O(1)}$ on each such link. If one vertex evaluation
vanishes throughout a sign interval, each pair of consecutive distinct
dual vectors there is orthogonal to that vertex. Their planes intersect precisely
along its line, so all internal links have ratio one. In a strict sign interval the zero
line cuts two fixed edges of the section. A change
uses one of them. Across a constant interval distinct rays
use different edges, since a mixed dual vector has
a unique zero on each crossed edge. Delete equal-ray
steps, which have ratio one. If none remain, use rates one.
Otherwise the remaining rays alternate between the two edges.

\paragraph*{Monotonicity on each facet.}
Fix the two physical facets $x_i=0,x_j=0$
containing these edges. Choose a physical coordinate
$\varphi$ independent of $x_i,x_j$ on $W$. On the first facet
put $s=x_j$, $f=\varphi(\Vec{x})$ and, for $s>0$, $t=f/s$.
Interchange $i,j$ on the next facet. Each joint ray meets the
relative interior of its edge, where $s>0$.
The parameters $t$ on successive visits to one facet are
monotone. Write the restriction of the dual vector to the facet
as $As+Cf$. If both endpoints have $s>0$, the opposite signs of
their evaluations and the order of their $t$-values determine the
strict sign of $C$. At an endpoint with $s=0$ we have $f>0$ by
independence, so the evaluation there gives the sign of $C$ directly.
For $s>0$ the evaluation divided by $s$ is $A+Ct$ with $C$ of
fixed strict sign. The later dual vector has nonnegative inner
product with the zero ray of the earlier one. This orders the two roots in the same sense
throughout the interval.
The order is strict after deletion of equal-ray
steps. Otherwise the repeated ray would be orthogonal to
every intervening dual vector, excluding any different ray
between its occurrences.

\paragraph*{Counting changes of scale.}
Start with one copy of the first primitive ray. On a link $\ell$
with distinct directions, pass from $h_\ell\Vec{u}_\ell$ to
$\rho_\ell h_\ell\Vec{u}_{\ell+1}$. The difference lies on
the line $V_\ell$ spanned by a native effect $\Vec{r}$. Going from $x_i=0$ to $x_j=0$ therefore
acts on the two coordinates by
\[
       s'=\alpha s,\qquad f'=f+\beta s,\qquad
       \alpha=-r_i/r_j>0,\quad\beta=-\varphi(\Vec{r})/r_j .
\]
Indeed the multiplier on $\Vec{r}$ is $-s/r_j$, where
$r_j\ne0$ because the disappearing coordinate decreases strictly.
Interchange $i,j$ for the reverse direction. Pair consecutive links starting on one facet.
Since a single link sends $t$ to $(t+\beta)/\alpha$, each pair
acts by $T(t)=at+c$ with $a>0$ and
$\ndsize{a},\ndsize{c}\le N^{O(1)}$, and
multiplies $s$ by $1/a$. There are at most $N^{O(1)}$ such maps.

For $a\ne1$ put $\tau=c/(1-a)$. At each use of this map the
distance to $\tau$ is multiplied by $a$. Strict monotonicity
excludes $\tau$ at either end. Moreover
$T(t)-t=(a-1)(t-\tau)$ has the same strict sign at every use,
so all uses lie on the same side of $\tau$. Between uses the
distances change in the same sense. Since $\ndsize{t}\le B$
on primitive rays and $\ndsize{\tau}\le N^{O(1)}$, each
nonzero distance at these uses lies in
$[(BN^{O(1)})^{-1},B+N^{O(1)}]$. Thus $n$ uses satisfy
$n|\log a|\le O(\log B+\log N)$. Now
$|\log a|\ge N^{-O(1)}$ by the rational coefficient bound.
Summing over map types leaves at most $N^{O(1)}(1+\log B)$
nonunit pairs.

\paragraph*{One common denominator.}
Let $r$ be the number of nonunit pairs. In order, write their
scale multipliers $1/a$ as $a_j/b_j$ in lowest terms. Set
\[
 D_0=\prod_{j=1}^{r}b_j,\qquad
 \Lambda=\operatorname{lcm}(1,\ldots,\lceil N^{c_0}\rceil),
\]
where $N^{c_0}$ bounds all single-step denominators of
$\alpha,\beta$. Write $s_{\rm prim}$ for the $s$-coordinate of
the first primitive ray and start with $D_0\Lambda^2$ copies of it.
After any number of pairs, of which $l$ are nonunit, we have
\[
 s=s_{\rm prim}\Lambda^2\prod_{j\le l}a_j\prod_{j>l}b_j .
\]
All paired scales are therefore multiples of $\Lambda^2$ and all
intermediate scales multiples of $\Lambda$, including an unpaired
final step. Hence each $\beta s$ is integral, as is every $f$.

The equations for each facet use the defining vectors of
$W$ and coordinate unit vectors. Their norms are at most $B$,
so by minors the two fixed inverse maps $(s,f)\mapsto\Vec{x}$
have coefficient bound $B^{O(1)}$. Their constantly many
denominators have product at most $B^{O(1)}$. Multiply all
scales and $f$-values by this product once. Every resulting
vector on a primitive ray has integral coefficient by B\'ezout's
identity. The corresponding coordinate of the primitive ray is
at least one, so this coefficient is at most the scale $s$.
The scale formula, the possible half-step and
$\log\Lambda\le N^{O(1)}$ give
\[
 \log(2+s)\le O(1+\log B)+N^{O(1)}+O(r\log N)
             \le N^{O(1)}(1+\log B).
\]
For a boundary link with $\rho_i=u/v$ in lowest terms use
rates $v,u\le B^{O(1)}$. To join two sequences
with rates $h,h'$ at their common end, multiply the first
sequence by $h'$ and the second by $h$. The common rate is
$hh'$ and the maximum rate is at most the product of the
two previous maxima. At most eight changes of sign interval,
each incident to at most two boundary links, require only
constantly many such products. Reinsert
equal-ray steps by copying the common rate. Thus
$\log_2(2+\max_i h_i)\le N^{O(1)}(1+\log_2 B)$, which gives
$\max_i h_i\le B^{N^c}$ for an absolute $c$ since $B\ge N\ge2$.
\end{proof}

\Needspace{6\baselineskip}
\subsection{Matching a positive chain}\label{sec:marked-pilots}

Theorem~\ref{thm:rates71} gives rates satisfying the required
ratios. We show how to use the same rate at a joint on both
incident links, with a single scaling chosen before the modulus.

\Needspace{6\baselineskip}
\positiveChainMatching*

\begin{proof}[\normalfont\bfseries Proof of Corollary~\ref{cor:positive-chain}]
\leavevmode\par\nobreak
\noindent
Take the positive integral rates of Theorem~\ref{thm:rates71}
and put $R=\max_i h_i$. Lemma~\ref{lem:positive-decomposition}
gives, for an absolute $c_0$,
\[
 \left|\frac{t_{i+1}}{h_{i+1}}-\frac{t_i}{h_i}\right|
     =\frac{|t_{i+1}-\rho_i t_i|}{h_{i+1}}
     \le B^{c_0}Y .
\]
Summing from an index attaining the minimum gives
$\max_i t_i\le R(\min_i t_i+m B^{c_0}Y)$.
Absorbing $RB^{c_0}$ into $B^{N^c}$ gives the first bound.

\paragraph*{Scaling the rates once.}
Assume $\min_i t_i>B^cY$, with $c$ large enough as specified
below. Equal directions use common translation and need no mark.
For a link with distinct directions choose local schemes for the
reference configurations as in the proof of Lemma~\ref{lem:tworay71}.
Projection is injective on the controls of each retained SCC
by the proof of Lemma~\ref{lem:encoded-cones}(1).
Write the displacement as
\[
 t_{i+1}\Vec{u}_{i+1}-t_i\Vec{u}_i
     =\Vec{w}_i+\sum_j n_j\Vec{w}_{ij},
\]
where $\Vec{w}_{ij}$ are the effects of the used stars,
$n_j>0$ their multiplicities and $\Vec{w}_i$ collects fixed
displacements and base offsets. The two-ray hypotheses give
$\|\Vec{w}_i\|\le B^{O(1)}Y$.

The primitive directions are linearly independent. By minors
choose $\Vec{f}_i\in\ZZ^4$ of norm $B^{O(1)}$ with
$\Inner{\Vec{f}_i,\Vec{u}_i}=0$ and
$\Inner{\Vec{f}_i,\Vec{u}_{i+1}}\ge1$. Take $c$ so that
$B^cY\ge|\Inner{\Vec{f}_i,\Vec{w}_i}|$ on every link.
Some used effect $\Vec{w}_{ij}$ then has positive inner product
with $\Vec{f}_i$. Mark one copy of its star. Both this effect
and
\[
            h_{i+1}\Vec{u}_{i+1}-h_i\Vec{u}_i
\]
lie on the line $V_i$ and have positive inner product with
$\Vec{f}_i$. They are positive integral multiples of the same
primitive vector.

The gcd of the entries of each marked effect is at most
$N^{c_1}$ for an absolute $c_1$, by the native bounds on
updates and local word lengths. Multiply every rate by
$\operatorname{lcm}(1,\ldots,\lceil N^{c_1}\rceil)$.
Each required difference is now a nonnegative integer multiple
of its marked effect. This multiplier has logarithm at most
$\lceil N^{c_1}\rceil\log_2\lceil N^{c_1}\rceil$.
Continue to write $\Vec{h}$ for the scaled rates and $R$ for
their maximum. We still have $R\le B^{N^{O(1)}}$.
All marks and rates are fixed before choosing $D$.

\paragraph*{Matching at the internal joints.}
Fix $D\ge1$. Lemma~\ref{lem:marked-residues} with moduli
$Dh_i,Dh_{i+1}$ gives indices $(\bar a_i,\bar b_i)$ congruent to
$(t_i,t_{i+1})$ in these respective moduli. For an absolute
$c_2$ we have
\[
  0\le \bar a_i,\bar b_i\le Z=(BD^2R^2)^{c_2}Y ,
\]
and every pair $(\bar a_i+k_ih_i,\bar b_i+k_ih_{i+1})$ with
$k_i\in\NN$ is attainable. Indeed the single mark changes the
extra vector from $h_i\Vec{u}_i$ to
$h_{i+1}\Vec{u}_{i+1}$, both nonnegative. With equal
directions the two vectors coincide.

Put $k_i=D z_i$. Equality at each internal joint requires
\[
 z_i-z_{i+1}=\frac{\bar a_{i+1}-\bar b_i}{D h_{i+1}}\in\ZZ
 \qquad(1\le i<m).
\]
Apply Lemma~\ref{lem:match-indices} with all rates one and
lower bounds zero. Multiplying back by $D$ gives $k_i\in D\NN$
with
\[
 \max_i k_i\le
   \sum_{i<m}\frac{|\bar a_{i+1}-\bar b_i|}{h_{i+1}}\le(m-1)Z.
\]
The resulting common indices form a tuple $\Vec{a}\in\mathcal R$
with $\Vec{a}\equiv\Vec{t}\pmod D$ and
\[
 \|\Vec{a}\|\le [1+(m-1)R]Z\le m B^{N^c}D^cY
\]
after increasing $c$. Adding the same $k\in\NN$ to every $k_i$
preserves equality at every joint and gives $\Vec{a}+k\Vec{h}$.
Only the initial tuple $\Vec{a}$ needs the prescribed residues.
\end{proof}

\Needspace{6\baselineskip}
\subsection{Matching along rays}\label{sec:all-ray-proof}

Use the four types of relations and the bounds $N,B,Y$ of
Section~\ref{sec:all-ray-matching}. We keep the reference values
of small indices and match the other arithmetic intervals below
their reference indices, enforcing the caps independently of their sizes.

\Needspace{6\baselineskip}
\matchRestrictedSegment*

\begin{proof}[\normalfont\bfseries Proof of Lemma~\ref{lem:match-restricted}]
\leavevmode\par\nobreak
\noindent
Apply Lemma~\ref{lem:tworay71} to each individual two-ray problem.
At a bounded cut retain two independent arithmetic intervals
through the reference indices, using Lemma~\ref{lem:compose-planes}
in both orientations at the same fixed configuration. Otherwise keep the rates given by
the lemma. This leaves sequences of at most $2N$ problems.
Record the reference indices at all problem endpoints, including
free exterior ends, and the minimum over \emph{all} indices of
each positive chain. There are $n=O(N)$ recorded numbers.

\paragraph*{A uniform estimate at a trial scale.}
Write $C$ for a bound of the form $B^{N^{O(1)}}$, increasing
it as needed. A product of $N^{O(1)}$ such factors is still of
this form. Consider a scale $Y'\ge Y$ and fix the recorded
indices at most $Y'$ at their reference values. We first derive
estimates uniform in $Y'$ and the choice of fixed indices.
We then choose $Y'$ so that they justify all the following
decisions.

\begin{enumerate}
\item If a chain of $m\le B$ links has minimum at most $Y'$,
Corollary~\ref{cor:positive-chain} bounds every index by
$B^{N^{c_0}}(Y'+mY)\le CY'$ for a suitable $C$. We will fix the
entire chain in this case. With both ends of an individual
problem fixed, retain the reference pair. With one fixed end
use the point-to-ray slice of Lemma~\ref{lem:compose-planes}
in the appropriate orientation, retaining an arithmetic interval
through the other reference index. Its base is at most $CY'$
and its step at most $C$.

For a diagonal strip with base $(b,c)^\top$ and fixed first
index $u$, the second is
$c+u-b+sd$ for an output step and $c+u-b-sd$ for an input step.
In both cases $0\le s\le K_{\rm ax}$, with the additional
condition $sd\le u-b$ in the latter. This again gives an
arithmetic interval of base at most $CY'$ and step at most $C$.
Interchange the indices for a fixed second index.

\item For each chain left to match, assume its minimum exceeds
the threshold in Corollary~\ref{cor:positive-chain}. Choose its
rates before forming any modulus. Only its two exterior rates
enter the product. Use rates $(1,1)$ for a diagonal strip and
the step for a nonsingleton arithmetic interval. We will have
fixed all singletons. For each remaining sequence let $D$ be
the product of its rates as in Section~\ref{sec:matching-equations}.
There are at most $4N$ factors, so $D\le C$.

At each nonsingleton interval take the least term in the
reference residue modulo $D$. It is at most the base plus $D$
times the step. On a strip reduce the two reference counts
modulo $D$, preserving the axial cap. On an individual two-ray
problem with neither end fixed use the residue alternative of
Lemma~\ref{lem:tworay71}. On a chain apply
Corollary~\ref{cor:positive-chain} at $D$. Since $m\le B$ and
$D\le C$, all initial indices, including the internal ones, are
at most $CY'$.

\item Temporarily omit the caps on the arithmetic intervals.
At each intervening ray the two initial indices are congruent
modulo $D$. Let $S$ be the sum of the absolute differences
at these rays. Then $S\le CY'$ since there are at most $2N$
problems. Lemma~\ref{lem:match-indices} with all lower bounds
zero gives nonnegative multipliers at most $DS$. Thus every
matched index is at most $CY'$ after enlarging $C$. This
includes each internal chain index, which increases by the
chain multiplier times its own rate. Translation of a strip
does not change its axial count.
\end{enumerate}

\paragraph*{Choosing the scale and checking the caps.}
Take $A>1$ above all these uniform factors and the threshold
per unit of $Y$ in Corollary~\ref{cor:positive-chain}, still
with $A\le B^{N^{O(1)}}$. One of the $n+1$ intervals
$(A^jY,A^{j+1}Y]$, $0\le j\le n$, contains no recorded number.
Set $Y'=A^jY$ for that interval. Every recorded number above
$Y'$ exceeds $AY'$.

A chain with minimum at most $Y'$ has both exterior indices at
most $AY'$, hence at most $Y'$. Conversely one fixed exterior
index forces a small minimum. Thus fixing the whole chain
in the first case leaves no chain with just one fixed end.
All other chains exceed the required threshold. Every singleton,
including one exposed by fixing an endpoint, has its recorded
reference index at most $AY'$ and was therefore already fixed.

Each matched index of an unfixed arithmetic interval lies between
its initial term and $AY'$, strictly below the reference index.
It stays in the same progression and respects its cap. The
diagonal strips and chains already give attainable pairs at the
matched indices. Finally $AY'\le A^{n+1}Y\le B^{N^c}Y$ for
an absolute $c$, as $n=O(N)$.
\end{proof}

%% file: appendices/G-Scheduling.tex
\section{Proof for Section~\ref{sec:scheduling}}\label{app:scheduling}

We first prove Lemma~\ref{lem:sched-gates} and prepare the ends of
the coupled sequences. Appendix~\ref{sec:sched-outcome-details}
proves Lemma~\ref{lem:sched-step} using the positivity test.
Appendix~\ref{sec:sched-growth-details} proves the bounds for one step.

\Needspace{6\baselineskip}
\subsection{Gate decomposition and boundary preparation}\label{sec:sched-access-details}

\schedGates*
\begin{proof}[\normalfont\bfseries Proof of Lemma~\ref{lem:sched-gates}]
\leavevmode\par\nobreak
\noindent
\emph{Normalizing the direction spaces.}
In each segment put $K=W\cap\QQ_{\ge0}^4$ and
$J=[4]\setminus\Supp K$. Suppose $H\ge2$ bounds the size of
the current instance and the norms of its rigidity constraints.
By Lemma~\ref{lem:rigid-bases}, each $A_q$ has a rational
representative $\Vec{a}_q$ of norm at most $H^{O(1)}$. Lemma~\ref{lem:bounded-coordinates} gives
\[
  \|\Vec{x}_J\|\le H^{O(1)}
  \quad(\Vec{x}\in A_q\cap\QQ^4_{\ge0}),\qquad
  W\cap\ker\pi_J=\Span K .
\]
For each $j\in J$ still varying, encode $x_j$ in the control
states using this range.
By Lemma~\ref{lem:rigidity} this intersects the current direction
space with $\Vec{e}_j^\perp$ and lowers its dimension by one.
The cone $K$ is unchanged. The final direction space is therefore
$\Span K$, and its varying coordinates are precisely $\Supp K$.

Preprocess the newly rigid coordinates and choose the sequential
sub-VASS of the lifted reference run.
At each bridge between segments keep the copies of its ends
used by this run and the original guarded word. This construction
preserves the reference and projects every run to a run of the
original instance of the same length. Each encoding
multiplies the numbers of controls and transitions by at most
$H^{O(1)}$, preserves the updates and adds a constraint of norm
at most $H^{O(1)}$. There are at most four rounds in parallel
over all segments, starting with $H=2^{2^t}$.

\smallskip\noindent
\emph{Merging equal directions.}
If adjacent segments have the same direction $W$ and bridge
$\pi$ from $q$ to $q'$, then $A_q+\Eff(\pi)=A_{q'}$.
Indeed the two spaces have direction $W$ and contain the same
reference entrance vector. Keep the bridge with its guard
inside the merged segment. Throughout a maximal sequence with
direction $W$, keep the defining vectors of the first segment.
Their readings at $q$ are the inner products with $\Vec{a}_q$.
These are integral by the reference entrance and
Lemma~\ref{lem:propagation}. Inside a bridge add the inner product
with the corresponding prefix effect. This preserves all affine
spaces without increasing the maximum norm of the defining vectors.
The readings have magnitude at most a fixed power of $H$.

If a three-dimensional segment retains its dimension, no new
coordinate was encoded there. Since its rigid coordinates were
already preprocessed, it keeps every SCC and every internal edge.
No two such segments merge. Adjacent directions were distinct and
each intervening segment still contributes a visit. Thus we keep
at most $m$ segments and preserve the bounds on SCC sizes and on
the total number of distinct cycle cones in dimension three.
Designate all positions
of the planes obtained so far as static, including those resulting
from encoding the bounded coordinates.

\smallskip\noindent
\emph{The relation across a bridge.}
Let $W,W'$ now be distinct and let $\pi$ join $q$ to $q'$.
By Lemma~\ref{lem:fixed-path} the rational polyhedron of possible
boundary pairs is given by
\[
  \Vec{x}\in A_q,\qquad \Vec{y}\in A_{q'},\qquad
  \Vec{y}=\Vec{x}+\Eff(\pi),\qquad \Vec{x}\ge\Drop(\pi).
\]
The guard implies nonnegativity of both vectors. The recession
cone consists of $(\Vec{v},\Vec{v})$ for $\Vec{v}\in
G=W\cap W'\cap\QQ^4_{\ge0}$. Since $\dim(W\cap W')\le2$,
there are three cases.

For use at later cuts, let $B\ge2$ bound the norms of the integral
defining vectors and $X\ge1$ the magnitudes of the readings,
bridge effect and drop. By fixed-dimensional minors the primitive
extreme generators of $G$ and $K$ have norm at most $\PolyF{B}$
and the vertices have norm at most $\PolyF{B}X$,
since only the right-hand sides depend on $X$.
As $W=\Span K$, the bound on the generators of $K$ also covers
the chosen integral basis, even in a segment with no gates.
The polyhedron is pointed and contains the reference pair.
Every pair is thus the sum of a bounded convex combination of
vertices and a common translation in $G$. The same argument gives
the bound $\PolyF{B}X$ on the distance from each nonnegative
vector in $A_q$ to $K$.

\begin{enumerate}
\item If $\dim\Span G=0$, the vertex bound applies to the reference
pair itself. Fix both configurations.
\item If $\dim\Span G=1$, write $\Vec{g}$ for its primitive generator.
For the reference pair $(\Vec{x},\Vec{y})$ put
\[
 u_0=\min_{g_i>0}\left\lfloor
           \frac{x_i-\Drop(\pi)_i}{g_i}\right\rfloor,\qquad
 \Vec{a}=\Vec{x}-u_0\Vec{g}.
\]
The residual pair still satisfies all constraints. At a minimizing
$i$ it satisfies $a_i\le\Drop(\pi)_i+g_i-1$. Adding this upper
bound removes the sole recession ray, so the same minor estimate
bounds both origins by $\PolyF{B}X$. Retain the pairs
\[
   \bigl(\Vec{a}+u\Vec{g},\ \Vec{a}+\Eff(\pi)+u\Vec{g}\bigr),
   \qquad u\in\NN .
\]
Every pair satisfies the guard and both rigidity systems, and
$u=u_0$ recovers the reference. We need only this translate of the ray.
\item If $\dim\Span G=2$, retain the full relation. We have
$\Span G=W\cap W'$. Even for signed solutions of the equations
alone, differences are $(\Vec{v},\Vec{v})$ with $\Vec{v}\in\Span G$.
Thus each coordinate outside $\Supp G$ has its reference value
on each side. If one incident segment is a plane, its entire
nonnegative cone equals $G$.
\end{enumerate}

\noindent
In particular, two consecutive planes at a two-dimensional gate
would have equal directions and would already have been merged.
A coupled sequence with $r$ three-dimensional segments has at
most $r+1$ planes and at most $2r+1$ blocks in the system of
Section~\ref{sec:flows-vass}. Outside these sequences all
segments have dimension at most two.

Finally, in the expanded graph $(Q,T)$ the bridges use disjoint
edges. Their total length and variation are at most $|T|$ and
$4|T|\|T\|$, respectively. Choosing one simple path in each SCC
adds at most $|Q|$ edges of the same update bound. Together with
the preceding estimates this gives a common integer bound
\[
                  2\le H_{\rm init}\le(2^{2^t})^{O(1)}
\]
on the normalized instance size, number of positions, norms of
the constraints, chosen bases and affine representatives, fixed
length and variation, fixed configurations, ray origins and
primitive gate generators. The reference ray indices do not
enter this bound.
\end{proof}

We next prepare the ends used in Lemma~\ref{lem:sched-step}.
At each scan let $X$ denote the current allowance on the affine
data, as in Section~\ref{sec:main-preparation}. We use the
reserves, modulus bound and multipliers in the order justified
in Appendix~\ref{sec:sched-growth-details}.

\Needspace{7\baselineskip}
\begin{lemma}[Boundary preparation]\label{lem:sched-boundary}
Consider a coupled sequence with its reference traversal and
the endpoint relations of Section~\ref{sec:recursive-construction}.
An inward scan at a two-dimensional gate, a shared endpoint
or an independent endpoint can do one of the following.
\begin{enumerate}[nosep]
\item Prepare the end for~\eqref{eq:segment-access}, retaining
the coefficient constraints and the equation for any shared index.
\item Retain a lower-dimensional prefix, a diagonal strip or a
hybrid set at a new cut, or resolve a meeting at the opposite cut.
\end{enumerate}
In the first case each new linear set admits a signed
representation of the reference output, with the prescribed
input residue at a shared endpoint. A run lifts when the matched
indices and full coefficient vectors satisfy all coefficient constraints.
If the linear reductions are discarded or the second case occurs,
each relation passed to a child contains the reference data
and every joint solution lifts through the consumed portions.
\end{lemma}
\begin{proof}[\normalfont\bfseries Proof of Lemma~\ref{lem:sched-boundary}]
\leavevmode\par\nobreak
\noindent
\emph{Order of the scans.}
Work on the unconsumed closed interval of the reference, reversing
the VASS at an exit. At an interior cut keep the actual control
and all internal edges of its SCC in the current graph. Two cuts
in the same SCC leave a single traversal, possibly empty.
A scan stops at the opposite cut or the segment exit, whichever
comes first. Advance one side at a time. When selecting shortest
prefixes for pumping, use only the remaining visits, counting a
final partial visit once. Neither the prefixes nor their reserves
can use any part already taken from the other side.

Process two-dimensional gates before any temporary reductions.
Keep the resulting cuts, encoded values and guards. In each
interval between fixed configurations only the two exterior
ends can require independent preparation. After the simultaneous
cuts of Appendix~\ref{sec:sched-growth-details}, prepare these
ends before the remaining shared ones. Keep the local index and
cap of every arithmetic interval and every matching equation,
including shifts of origin.

\paragraph*{Access at gates and shared endpoints.}
The incoming cone is $G$ at a gate of rank two and
$\QQ_{\ge0}\Vec{g}$ at a direct shared endpoint. Let $I$ be
its support and put $J=\Supp K\setminus I$.
The readings on $J$ are fixed by the bridge equations or the
ray origin. With access, choose a short word by Lemma~\ref{gain66}
when $J\ne\varnothing$. Its effect belongs to the first cycle
cone, or the negative of the last one at an exit. Thus the
argument in Section~\ref{sec:recursive-construction} gives the
required half of~\eqref{eq:segment-access} at this cut.

Otherwise $J\ne\varnothing$. The projection $\pi_J|_W$ kills
$\Span G$ at a two-dimensional gate and $\Vec{g}$ at a shared
endpoint. Its image contains a strictly positive vector since
$W=\Span K$. Its rank is therefore one at a two-dimensional
gate and at most two at a shared endpoint. Look for the first
configuration admitting a $J$-increasing cycle, testing the
current root first. At a stopping cut use the meeting rules below
even if a cycle is available there.

\smallskip\noindent
\emph{Projection of rank one.}
Every $J$-increasing cycle is $J$-positive since the image is a
line with a strictly positive direction. On the safe prefix,
successive visits to the same control have comparable projected
values and cannot increase them. Hence only first visits can
raise the running maximum. The entrance readings plus simple-path
and bridge variation bound the readings throughout, including
the last entering edge counted separately.

In each safe visit restrict to its used edges. As in
Appendix~\ref{sec:front71}, at each reached control the
$J$-values reachable from the visit entrance in projection
have a greatest element. Otherwise arbitrarily large values on all of
$J$ could pay for a fixed return path in the SCC, giving a
$J$-positive cycle at the entrance. Each used edge is enabled
at the maximum of its source and reaches at most the maximum of
its target. Summing on cycles proves that their projected effects
are nonpositive. Encode $x_j$ for any $j\in J$ in the control states
and keep the sequential sub-VASS of the reference after checking
the rigid guards. By Lemma~\ref{lem:encoded-cones}(1) applied
to $-\Vec{e}_j$, each lifted SCC has size at most that of
the original SCC. Deleting controls can only split SCCs. By Lemma~\ref{lem:rigidity} the direction is
\[
             W_0=W\cap\Vec{e}_j^\perp=\ker(\pi_J|_W).
\]
All $J$-values are now rigid. If a cycle is found before the stop,
keep the original SCC on the remaining side with the actual
$J$-values at the cut and the short access word there. Otherwise
retain the resulting prefix up to the stop.

From a three-dimensional segment this gives a plane. At a
two-dimensional gate $W_0=\Span G$. At a shared endpoint
$\Vec{g}\in W_0$ is positive on every varying coordinate of
$W_0$. Thus in both cases the new plane is spanned by its
nonnegative cone and has full support at its incoming end.
Its gate to a surviving three-dimensional remainder has this
same cone, so the word just found gives access there as well.
Merge equal adjacent planes across their guarded bridge.

Starting from a plane, we obtain a prefix with direction
$W_0=\QQ\Vec{g}$. Apply Theorem~\ref{thm:local70} once to this
entire prefix. The original plane has rank one outside
$\Supp(\Vec{g})$, so this complement is nonempty. On the prefix
all these coordinates are rigid and bounded by their offsets.
Keep the old origins. At a new cut with reference vector $\Vec{x}$
use
\[
   \Vec{x}-\left(\min_{g_i>0}\lfloor x_i/g_i\rfloor\right)\Vec{g}.
\]
Some coordinate with $g_i>0$ is now below $g_i$. Its value
and the rigidity equations determine the origin, giving an
affine bound by minors. By the estimate for encoding a form
with cycle increments of one sign in
Appendix~\ref{sec:sched-growth-details}, the SCC count and
fixed variation are affinely bounded. This verifies the local assumptions
of the theorem, including in reverse. Keep the resulting diagonal
strip, with its original input index and its terminal ray index.

\smallskip\noindent
\emph{Projection of rank two.}
This occurs only at a shared endpoint of a three-dimensional
segment, with $\ker(\pi_J|_W)=\QQ\Vec{g}$. Use $h=1$.
For the bound $D_*$ on the modulus choose $R,C_0$ from
Lemma~\ref{lem:obs71} and use the first safe crossing of
Lemma~\ref{lem:cross70} with $Z=\lceil C_0(1+X)\rceil$.
Up to the crossing, or up to the stop if there is none, that
lemma supplies a diagonal strip through the reference indices.
After a crossing take the pumping interval in the remaining
safe part. By Appendix~\ref{sec:purchase70} the transverse
readings up to its end are bounded by
$C_{\rm ex}(M)X$, with $C_{\rm ex}(M)\le\hbound$.
Apply the same strip construction on the additional visits and
compose by Lemma~\ref{lem:diagonal-strips}, including the guarded
shifts on the bridges. For an incomplete interval this reaches
the first increasing cycle or the stopping cut. Keep the strip
through the entire consumed part for use in a subproblem, matching
its terminal index to the next part.

For a complete interval before the stopping cut use also
Lemma~\ref{lem:obs71}. The four columns of $P_{\rm pump}$ give
full support and the fifth column gives free translation.
Keep the input equation
\[
 u=c_D+\Inner{\Vec{\rho},\Vec{n}},\qquad
 \Vec{y}=\Vec{w}_D+P\Vec{n},\qquad
 Z\le \sum_{i=1}^4 n_i\le MZ .
\]
The columns and rates are chosen before $D$. The signed
representation of the reference output uses $\Vec{n}\in D\ZZ^5$
and recovers the input residue. For the lift we use the actual
matched input and a nonnegative coefficient vector satisfying the displayed
bounds. Only the retained strip needs the transverse error
$C_{\rm ex}(M)X$.

\smallskip\noindent
\emph{An increasing cycle without a complete interval.}
If the first $J$-increasing cycle is reached before the stopping
cut, retain the SCC at its root with the actual transverse
readings. A $J$-positive cycle gives access as above. Otherwise
choose a short $J$-increasing cycle $\pi$ by Lemma~\ref{gain66}.
Write $\Vec{r}=\Eff(\pi)$ and partition $J$ into the nonempty
sets $J_1,J_2$ on which $\Vec{r}$ is positive and zero,
respectively. Projection onto $J_2$ kills the independent
vectors $\Vec{g},\Vec{r}$ and retains a strictly positive
direction, so its rank is one.

No path $\sigma$ executable on $J_2$ from this root within its SCC
can lead to an enabled $J_2$-positive cycle $\gamma$.
Otherwise choose a return path $\delta$ to the root. For large
$k$ the word $w=\sigma\gamma^k\delta$ is enabled on $J_2$ and
strictly increases every coordinate there. Since $\pi$ preserves
the $J_2$-readings, taking
$\ell>\|\Drop(w)\|+\|\Eff(w)\|$ makes $\pi^\ell w$
a $J$-positive cycle at the root, a contradiction.

Apply the rank-one construction to $J_2$ up to the first
$J_2$-positive cycle or the stopping cut. The resulting plane
is spanned by $\Vec{g},\Vec{r}$. The vector $k\Vec{g}+\Vec{r}$
for large $k$ is positive on $I\cup J_1$ and zero elsewhere,
so its nonnegative cone spans the plane. At the entrance $q$
add an optional copy of $\pi$ as a loop via a private control,
with updates $-\Drop(\pi)$ and $\Drop(\pi)+\Vec{r}$. Give
each defining vector $\Vec{\alpha}$ the intermediate reading
\[
             h_{\Vec{\alpha}}(q)-\Inner{\Vec{\alpha},\Drop(\pi)} .
\]
The second update restores the reading since
$\Inner{\Vec{\alpha},\Vec{r}}=0$. This loop has exactly the
guard and effect of $\pi$. During the expansion the
newly encoded values may vary but return to their initial values
at the root.
The reference uses zero copies. On the fixed coordinates
outside $I$ the loop is enabled and increases every coordinate
in $J_1$. A sufficient multiple of $\Vec{g}$ covers the other
debts, giving access on the plane at the shared endpoint.

Keep the first SCC of the plane with this loop and the guarded
bridge even if the reference takes no further internal edge
of that SCC. If a later SCC supplies a $J_2$-positive cycle
before the stopping cut, the gate between the plane and the
remaining segment has rank two and both sides have access.
Otherwise retain the plane up to the stop.

\paragraph*{Independent endpoints.}
At a three-dimensional segment use the local constructions
of Appendix~\ref{sec:one71}, stopping at full support or at the
opposite cut or segment exit. Full support gives the corresponding
half of~\eqref{eq:segment-access}. Keep both the linear
set with its coefficient constraints and the hybrid set
containing the reference vector, with their lifts to the
previous endpoint. A further tentative advance requires a
strict increase of the pumping index. A complete pumping interval
used in the linear reduction gives full support. A point test
returning a singleton continues within the same bounded scan.
Test the weight constraint even at full support as in
Appendix~\ref{sec:two-weights}. If the segment is exhausted,
keep the hybrid set at the new cut.

Consume a plane from an independent endpoint by one weighted
transfer of Appendix~\ref{transfer66}. Choose the output hybrid
set containing the reference output. To cross a two-dimensional
gate impose both rigidity systems and the bridge equation on
this output, adding four nonnegative slacks for the guard.
In these equations keep the period counts and the next counter
vector as nonnegative variables. By Lemma~\ref{lem:fixedrows}(2)
the reference tuple is a componentwise minimal solution plus
bounded nonnegative homogeneous solutions. Deduct the minimal
solution's weight from the cap. Project to the next vector,
retaining for each nonzero projected period its preimage and
induced weight. Discarding zero projections can only decrease
the weight. The result is a coherent hybrid set containing
the reference entrance vector. The number of rows is bounded,
so the minimal tuple is affinely bounded and each retained
preimage has structural norm. Every nonzero projected period
has one-norm at least one. Hence the sum of the new counts is
at most the one-norm of the returned vector, preserving the
reverse estimate of Appendix~\ref{transfer66}. At an exposed
ray use the arithmetic slice there with the original ray index.

\paragraph*{Meetings and changes at the opposite end.}
When a scan reaches a prepared opposite cut, including just
after a complete pumping interval, discard the temporary linear
reductions on both sides. Equate the actual vectors across the
intervening word with its guard, using the empty word at a
common control. Retain the relations on the original indices.

\begin{enumerate}
\item For two hybrid sets use Lemma~\ref{lem:fixedrows}(2) on
the reference tuple, including the guard slacks. A dominated
minimal solution fixes a bounded meeting pair without increasing
either weight. Lift both sides to solve this interval.
\item For a hybrid set and a strip impose the strip's terminal ray
on the hybrid set. The same decomposition and projection as for
a bridge now give a scalar output with nonnegative periods.
Drop zero periods. Lemma~\ref{lem:collinear-inlet} gives an
arithmetic interval through the reference index, including its
cap, or a singleton. Keep the strip between this interval
and the original neighbour.
\item For two strips with independent terminal directions, two
rows determine both terminal indices, affinely by minors.
For equal primitive directions retain their shifted equality
with its least admissible pair as origins, as computed below.
This is a diagonal strip of axial cap zero.
\end{enumerate}

\noindent
More generally, suppose a strip reaches a gate with terminal
vector $\Vec{a}+u\Vec{g}$, bridge effect $\Vec{d}$, guard
$\Vec{d}_0$ and opposite space $\Vec{b}+W'$. If
$\Vec{g}\notin W'$, some integral basis vector
$\Vec{\alpha}\in(W')^\perp$ fixes
\[
   u=\frac{\Inner{\Vec{\alpha},\Vec{b}-\Vec{a}-\Vec{d}}}
           {\Inner{\Vec{\alpha},\Vec{g}}}
\]
with nonzero integral denominator, giving an affine bound.
Otherwise $\Vec{a}+\Vec{d}\in\Vec{b}+W'$ and the guard holds
where $g_i=0$, by the reference. Put
\[
 u_*=\max\Bigl(\{0\}\cup
   \{\lceil ((d_0)_i-a_i)/g_i\rceil:g_i>0\}\Bigr).
\]
Use the new origin $\Vec{a}+\Vec{d}+u_*\Vec{g}$ and retain
$u=u_*+v$ for $v\in\NN$. For an existing opposite ray with
origin $\Vec{b}$ and the same direction use $v=u+\delta$,
where $\Vec{a}+\Vec{d}-\Vec{b}=\delta\Vec{g}$ with integral
$\delta$ by the reference. Include $-\delta$ among the lower
bounds on $u$. Thus the least admissible pair is affinely
bounded and common translation gives every other pair.
A rank-two projected scan reaching a segment exit leaves at
most this one index because fixing its transverse readings
restricts differences to $\ker(\pi_J|_W)=\QQ\Vec{g}$.

If the resulting plane reaches the opposite gate, impose the new
rigidity equations and repeat the bridge calculation of
Lemma~\ref{lem:sched-gates}. A stricter gate constraint is
retained in every descendant. At an opposite hybrid endpoint
freeze the reference coefficients of periods affecting the
newly fixed coordinates and deduct their weights. By
nonnegativity their total count is at most the sum of the fixed
readings. At an opposite shared endpoint the ray direction
either belongs to the plane or its index is fixed and affinely
bounded by the same one-equation calculation. In the latter
case keep the fixed reference configuration.

With an independent end use the weighted transfer and, if needed,
its ray slice. If both ends of the plane are shared, the
directions lie in the plane, so subtracting the reference ray
multiples leaves origins satisfying the respective rigidity
constraints. Keep the plane with both endpoint equations and
apply Lemma~\ref{lem:tworay71} to its joint relation. At a
bridge keep the shifted equality first. In particular an
edgeless singleton with identical rays imposes equality of the
indices, which projection to either index would lose.

Finally, keep every proper lower-dimensional prefix exposing
access and its actual cut when passing to a child. Undo unrelated
tentative advances, for which we saved the original cuts and
relations. An advance from an independent end within a surviving
three-dimensional segment is temporary. No discarded coefficient
constraint passes to a child. The retained hybrid sets lift
through their prefixes, and the strips and segments with the new constraints
retain the joint endpoint equations. Matching these data and
expanding the guarded words therefore restores the consumed
portions in the original order.
\end{proof}

\Needspace{10\baselineskip}
\subsection{Proof of Lemma~\ref{lem:sched-step}}\label{sec:sched-outcome-details}

\schedStep*

\begin{proof}[\normalfont\bfseries Proof of Lemma~\ref{lem:sched-step}]
\leavevmode\par\nobreak
\noindent
We prove the assertion for one step, conditional on the local
parameter bounds specified below. Appendix~\ref{sec:sched-growth-details}
verifies these bounds on arbitrary finite prefixes of the construction.
No solution of a child is needed to select the parameters of this step.

\paragraph*{Preparing the cuts.}
In the decomposition of Lemma~\ref{lem:sched-gates}, first apply
Lemma~\ref{lem:sched-boundary} on both sides of each two-dimensional gate. Retain the resulting cuts and encoded values.
If a scan removes an entire three-dimensional segment, keep its
restriction and pass to the resulting subproblems. Otherwise
identify the coupled sequences and the relations between them.
Outside these sequences use the bounded cuts of
Section~\ref{sec:matching-chain} and Lemma~\ref{lem:tworay71}.
The witness for a bounded cut in Lemma~\ref{lem:tworay71} may
differ from the reference traversal. Substitute it first. It has
the same endpoints, so all neighbouring equations and guards
are preserved. A cut inside a visit leaves a copy of its SCC
on each side, allowing empty traversals. Keep the two one-ended
arithmetic intervals at this cut. Only fixed configurations
separate independent problems.

Record all exposed reference indices and, for each maximal positive
chain, both exterior indices and the minimum over the chain.
Use a scale $Y$ and a factor $A>1$ with no recorded number in
$(Y,AY]$, taking $A$ above the uniform costs per unit of $Y$
in Appendix~\ref{sec:sched-growth-details}. Fix all recorded
indices at most $Y$ and all chains with minimum at most $Y$
simultaneously. The gap ensures that both ends of each such chain
are fixed and that every other chain meets the threshold of
Corollary~\ref{cor:positive-chain}. Continue at the same scale on
each resulting interval. These cuts alone require no recursive call.

If no coupled sequence remains, use the transfers of
Section~\ref{sec:compose-planes} and match the ray indices by
Lemma~\ref{lem:match-restricted}. At a fixed chain end impose the
singleton containing its index. For a single segment of dimension
at most two with fixed ends use Lemma~\ref{lem:point-two}.

In an interval containing coupled sequences prepare the independent
endpoints before the shared ones, as in Appendix~\ref{sec:sched-access-details}.
Tests at increased pumping indices belong to this step. For shared
endpoints take a common bound $D_*$ on the eventual product modulus
before choosing the reserves and the pumping intervals.

An empty prefix with access requires no further scan. If the scans
meet, use the two hybrid sets or diagonal strips and the intervening
guarded bridge. This fixes the cut or preserves the joint relation
on the ray indices. If a preparation stops early, retain the
prefix, diagonal strip or lower-dimensional remainder supplied by
Lemma~\ref{lem:sched-boundary}. In a projected scan of rank two,
retaining a strip and performing the subsequent access test
constitute one operation. After the initial gate scans and
simultaneous cuts, stop at the first retained boundary change or
dimension reduction in each remaining interval. We check the
decrease for every such change below.

\paragraph*{The homogeneous systems.}
After successful preparation test~\eqref{eq:vass-positivity} on
each full coupled sequence. At independent endpoints take the
selected columns of Section~\ref{sec:independent-proof} without
their coefficient constraints. At a direct shared endpoint use the
ray generator. For a complete pumping interval at a shared endpoint
use the five columns and positive input rates of Lemma~\ref{lem:obs71}.
The prepared ends give~\eqref{eq:segment-access} on each segment,
and each gate cone is the full intersection of the incident
nonnegative cones. Appendix~\ref{sec:sched-growth-details} verifies
the size assumptions of Corollary~\ref{cor:flow-vass}.

\paragraph*{Failure of a positivity test.}
Choose a coupled sequence with no positive homogeneous flow.
By Corollary~\ref{cor:flow-vass}(2), a nonempty interval of
whole segments admits an ordered sequence of mixed integral dual
vectors with the norm bound of Appendix~\ref{sec:sched-growth-details}.

If the selected interval consisted only of planes, it would have
a two-dimensional gate to a
neighbouring segment outside the interval, since the coupled
sequence contains a three-dimensional segment. The gate cone
equals the entire cone $K$ of the incident plane, so the exterior
sign condition would contradict mixedness. Thus at least one
selected segment is three-dimensional.

\paragraph*{Encoding the linear forms defined by the dual vectors.}
Discard the temporary reductions and retain the genuine endpoint
descriptions at the cuts.
In each selected three-dimensional segment reduce the dual sequence
as in Section~\ref{sec:matching-chain}. This preserves the exterior
vectors of each segment and hence all gate comparisons.
Apply Lemma~\ref{lem:dual-restriction}
to the selected segments of the reference run. At a cut gate
the sign holds on the full cone. At an independent endpoint it holds
on the periods of the hybrid set by cone inclusion. For a pumping
interval at a shared endpoint, the diagonal strip gives an affine
offset plus a nonnegative multiple of $\Vec{g}$, covered by the
free translation column.
The restriction estimate gives affine bounds on all charges and
on the absolute values of the linear forms, including the errors
in the hybrid bases and strip offsets.
At an affected endpoint use the genuine prefix up to its current cut.
For an independent endpoint freeze every charged column at its true count
and deduct its total weight, leaving the periods of zero charge and
the residual cap.
A positive charge on an integral column is at least one.
At a shared endpoint keep the diagonal strip, using equality at
a direct endpoint. If the incident dual vector is nonzero on the
terminal ray, its integral pairing with the primitive generator
has absolute value at least one. The bounds on the linear form and
the origin therefore bound the terminal index. Fix it at its reference value
and retain the opposite slice with its cap. Otherwise the ray lies
in the restricted direction space.

Recover the previous
genuine data at every untouched outer endpoint, including its original
unconsumed interval. Such an advance was confined to a segment
outside the selected sequence, since exhaustion of a segment
already ends this step. Thus no deleted portion is restored across a cut
imposed by the sequence.

\Needspace{3\baselineskip}
In each SCC with dual vector $\Vec{p}\in W\cap\ZZ^4$, encode
$\Inner{\Vec{p},\Vec{x}}$ in the control states. Thus $q_h$
retains the old constraints and requires $\Inner{\Vec{p},\Vec{x}}=h$.
Since every cycle has nonnegative charge, each lifted SCC has
size at most that of its original SCC by Lemma~\ref{lem:encoded-cones}(1).
Mixedness gives $\Vec{p}\ne\Vec{0}$. By Lemma~\ref{lem:rigidity},
the new direction $W'=W\cap\Vec{p}^\perp$ has codimension one
in $W$. The dual vector takes both signs on $K$ and hence on
$\operatorname{relint}K$, by adding a sufficiently small positive
multiple of a relative interior point to each witness. Thus $W'$
meets $\operatorname{relint}K$, so $W'=\Span(K\cap W')$.
For $\dim W=3$ this gives one plane per constant interval.

At each cut impose the encoded values on the respective sides
and retain the guarded bridge relation. At a two-dimensional gate
$G$ the remaining directions are those in $G$ orthogonal to
every incident dual vector. For a three-dimensional segment
the new plane equals $\Span G$ if $\Vec{p}\in(\Span G)^\perp$.
Otherwise the remaining gate has rank at most one, even if
$\Inner{\Vec{p},G}$ contains values of both signs. A mixed dual vector on a
plane leaves a line, and distinct line directions meet only
at a bounded pair of configurations across a bridge.
Merge adjacent equal planes across a fixed bridge, keeping the
bridge guard and using a common integral basis of the orthogonal
complement of the plane.

Within each selected three-dimensional segment, consecutive equal
planes correspond to a single constant interval, by mixedness
and order on a spanning cone.
For each constant interval keep all its lifted SCCs and the
intervening bridges as a single sequential sub-VASS. Only the
first and last planes can retain two-dimensional gates to
surviving neighbours. Match the intervening portions along rays
or split them at bounded points.
With the native bound $N$ of Section~\ref{sec:matching-chain},
Lemma~\ref{lem:positive-decomposition} leaves $N^{O(1)}$ individual
links and positive chains per string between bounded cuts. Fixed
points separate independent problems, so only the two exterior
strings can interact with the rest.

If the selection begins at a prepared independent endpoint, the
hybrid set at its cut accounts for all consumed prefixes. At a
prepared shared endpoint the retained strip accounts for them.
The same argument in reverse applies at the other end. Thus no
unprocessed part of a selected segment reappears. This restriction
removes at least one surviving three-dimensional segment.
The new encoded values and shifts need not satisfy the upper bounds
imposed by the discarded temporary reductions.

\paragraph*{Positive flows on all coupled sequences.}
Suppose now that all tests succeed. In each block $i$ of rank two
choose $M_i$ as in Section~\ref{sec:flows-vass}, keeping one
position per distinct dynamic effect in addition to the static
positions, the ends and the positions supplying access.
By Corollary~\ref{cor:flow-vass}(1) each coupled sequence admits
a compression with a positive integral flow.
Across each maximal sequence of omitted SCCs copy the rate at
the corresponding compressed cut. Their fixed paths have zero
homogeneous increment. Keep all edge requirements on retained
SCCs and all positivity requirements on end periods.

Before fixing residues let $a$ bound
the total length of all access words reserved in any one SCC,
including both ends when they coincide. For update norm $U\ge1$
scale the integral flow by $1+aU$. Every required edge then retains at
least one copy after the access words are removed. Their removal
preserves circulation since they are closed. On supported coordinates
the inward rate is at least $1+aU-aU=1$, and on missing coordinates
the access word has strictly positive effect. Both inward rates of
the Euler part are therefore positive on all varying coordinates.

\paragraph*{Rates and residues at shared endpoints.}
Choose rates for the remaining local problems as in
Section~\ref{sec:synchronization}.
For an individual plane outside a positive chain, use the size
of the already expanded SCC at each static position.
When encoding a linear form whose increments on cycles have one sign,
the maximum SCC size does not increase by
Lemma~\ref{lem:encoded-cones}(1). Thus the scheme bound
of~\cite[Theorem~3.4]{FYZ}, applied as in
Appendix~\ref{sec:tworay71}, uses structural data alone in
each SCC. Marking at most two used words adds
at most two local traversals and two fixed words by splitting at
their roots. The slot count and total fixed variation remain
affine by Appendix~\ref{sec:sched-growth-details}. The single-segment case of
Lemma~\ref{lem:compose-planes} applies in both orientations, also
after these visits are split. Use the alternative of
Lemma~\ref{lem:tworay71} selected before the pumping intervals,
including the two one-ended intervals at a bounded cut.
At a fixed endpoint
use point-to-ray extraction in the appropriate orientation. A diagonal
strip with a fixed index leaves a capped or uncapped arithmetic
interval at the other end. Fix singletons and use the positive
step as the rate otherwise.
For each remaining positive chain take the rates of
Corollary~\ref{cor:positive-chain}. Each remaining diagonal strip
has rates $(1,1)$. For fixed pumping intervals at shared endpoints,
Lemma~\ref{lem:obs71} gives the same five columns and input rates
for every $1\le D\le D_*$, with offsets allowed to depend on $D$.
The reserve is uniform over these moduli.

Form the product modulus $D$ of the exterior rates with multiplicity,
separately between fixed cuts. Only the two outer rates of
a positive chain occur in this product. Choose residue solutions
witnessed by runs outside the coupled sequences. On each arithmetic
interval take the least term in the reference residue class modulo
$D$. It lies within $D$ steps of the first term. On each diagonal
strip reduce both counts modulo $D$, so the axial count cannot
increase.

\paragraph*{Signed residue solutions on coupled sequences.}
In each coupled sequence fix a simple path in every SCC. For a
segment let $\Vec{f}_0$ be the total effect of these paths and the
internal bridges. With one representative per distinct cycle effect
$\Vec{v}$ impose only the segment equation
\[
 \Vec{x}_{\rm exit}-\Vec{x}_{\rm entry}
       =\Vec{f}_0+\sum_{\Vec{v}} n_{\Vec{v}}\Vec{v},
       \qquad n_{\Vec{v}}\in\ZZ .
\]
Deleting cycles from the reference supplies a choice of the simple
paths and counts. Choose each representative in a retained SCC.
For a cycle in an omitted SCC, the marks in its segment
include a representative of the same effect.
At each two-dimensional gate impose both
rigidity systems and the bridge shift. Check the guard when
constructing the run.
At an independent endpoint with linear set $\Vec{a}+P^*$ use
$\Vec{a}+P\ZZ^{m_P}$. At a direct shared endpoint impose the ray
equation $\Vec{x}=\Vec{a}+u\Vec{g}$ and prescribe the
reference residue of $u$ modulo $D$.
For a complete pumping interval at a shared endpoint the true output lies
in the signed translate of Lemma~\ref{lem:obs71}. Thus the five
column counts can be multiples of $D$ with the required input
residue. The true \emph{output} has a signed representation.
The induced input need only have the reference residue. The adjacent
local problems will agree on the new input value once their
ray indices are matched. Thus the signed system has a solution.
By the rank-two case in the proof of Lemma~\ref{lem:sched-gates},
the gate equations fix all coordinates outside $\Supp G$.

Choose an integral basis $\mathcal B$ of $W^\perp$. At each
endpoint $q(\Vec{x})$ impose $\Inner{\Vec{\alpha},\Vec{x}}=h_{\Vec{\alpha}}(q)$
for all $\Vec{\alpha}\in\mathcal B$. Choose the basis independently
of the readings. The latter are integral by the reference run and
affinely bounded by Lemma~\ref{lem:rigid-bases}. Simple paths and
internal bridges propagate each constraint. Every cycle effect
lies in $W$, hence so do all signed cycle contributions.
Thus the rigidity constraints require only endpoint equations.
Move the shifts to the right. Write each congruence using the
least nonnegative residue and one signed multiple of $D$.
For a pumping interval at a shared endpoint substitute $D$ times
a signed variable for each of its five counts. Then split all
signed variables. In particular there is no congruence row for each
internal SCC. With $s$ segments there are at most $4s$
displacement rows, $4(s-1)$ bridge rows, $8s$ rigidity equations
at segment ends, eight exterior coordinate rows and two congruences.
The number $d$ of rows thus satisfies $d\le16s+6$, where
$s\le 2m+1$ for $m$ initial segments. The norm of this integer
matrix is bounded by some $B\ge D$ depending only on the cycle effects,
chosen basis vectors, end columns and their products with $D$.
With the parameters of
Appendix~\ref{sec:sched-growth-details}, for a fixed polynomial
$\Phi$ we have $\log_2(2+B)\le\Phi(s_0,b_{\rm dir})$.
Let $Y_0$ be the allowance after preparing the independent ends. The right-hand side has
$1$-norm at most $2^{\Phi(s_0,b_{\rm dir})}Y_0$.
By Lemma~\ref{lem:fixedrows}(2) choose a solution of the split
system with $1$-norm at most
\[
 (2B+1)^d(d+1)d!B^d\,2^{\Phi(s_0,b_{\rm dir})}Y_0
 \le 2^{\Phi'(s_0,b_{\rm dir})}Y_0
\]
for a fixed polynomial $\Phi'$. Restoring signs and undoing
the substitutions multiplies this bound by at most $D\le B$,
absorbed by enlarging $\Phi'$. Assign each count to its representative.
Summing the fixed variation and the absolute contributions of these
counts bounds every intermediate vector of the signed solution
affinely.

\paragraph*{From a positive integral flow to a run.}
In a retained SCC let $\Vec{f}$ be the edge multiplicities of
the signed residue solution and $\Vec{c}$ the positive integral
circulation of the scaled flow after reserving access words.
Write $\Vec{x}_{\rm in}$ and $\Vec{x}_{\rm out}$ for the endpoint
counter vectors of the signed solution.
Let $\Vec{r}_{\rm in},\Vec{r}_{\rm out}$ be the two inward rates after access.
Thus the displacements of $\Vec{f}$ and $\Vec{c}$ are respectively
$\Vec{x}_{\rm out}-\Vec{x}_{\rm in}$ and $\Vec{r}_{\rm out}-\Vec{r}_{\rm in}$.
Choose the common integer $j=1+\max\|\Vec{f}\|_\infty$ over retained
SCCs of this flow, taking the empty maximum as zero. Then
$\Vec{f}+j\Vec{c}$ is positive on all edges and has the required
source and target imbalance. It admits an Euler trail by strong
connectivity. For an edgeless singleton use the empty word.

For an integer multiplier $k\ge j$, execute the $k$ inlet words, $k-j$
circuits of $\Vec{c}$ rooted at the entrance, the Euler trail of
$\Vec{f}+j\Vec{c}$ and the $k$ forward outlet words. The successive
circuit boundaries are
\[
 \Vec{x}_{\rm in}+(k-i)\Vec{r}_{\rm in}+i\Vec{r}_{\rm out},
 \qquad 0\le i\le k-j .
\]
The trail therefore ends at $\Vec{x}_{\rm out}+k\Vec{r}_{\rm out}$.
On varying coordinates both inward rates are positive integers,
so each displayed boundary dominates $k-\|\Vec{x}_{\rm in}\|$.
If the local update norm is $U$, both a circuit and the trail have
drop at most $U(\|\Vec{f}\|_1+j\|\Vec{c}\|_1)$. Thus it suffices here to take
\[
 k\ge\max\{j,\ \|\Vec{x}_{\rm in}\|+
                   U(\|\Vec{f}\|_1+j\|\Vec{c}\|_1)\}.
\]
On the rigid coordinates, preprocessing ensures nonnegativity
at every control of the circuit and the trail.
Also require $k\ge\|\Vec{x}\|+\|\Drop(\pi)\|$ for each access word,
bridge or omitted SCC's simple path $\pi$ with initial vector
$\Vec{x}$ in the signed solution, orienting outlet access in reverse. On supported coordinates
the two rates before and after access are positive, so interpolation
covers every copy. The fixed values on the missing coordinates
enable the first copy there and increase thereafter. On a bridge or the fixed path of an omitted SCC
the zero-rate coordinates agree with the reference at the start
of the word. At two-dimensional gates this follows from both
rigidity systems and the bridge shift. At a shared ray the origin
fixes these coordinates. At cuts inside a segment they are rigid.
Thus the reference supplies the required guards. The maximum of
these thresholds is affine since
$\Vec{c}$ and the access costs are structural.

\paragraph*{Matching the multipliers and checking the bounds.}
For each signed period coefficient or signed ray index $u^0$ use
its strictly positive integral rate $v$. For each endpoint obtained
by pumping along a complete interval, let $T^0$ be the sum of
the four coefficients of $P_{\rm pump}$ in the signed solution
and $v_T\ge1$ the sum of their rates.
Exclude any separate translation period from both sums.
Include in the lower threshold $\ell_i$ for this coupled sequence all the bounds
\[
 k\ \ge\ \max\{0,\lceil -u^0/v\rceil\},\qquad
 k\ \ge\ \max\{0,\lceil (Z-T^0)/v_T\rceil\}.
\]
All period coefficients and ray indices then become nonnegative, and
the total $T$ on $P_{\rm pump}$ satisfies $T\ge Z$. No generator
decomposition of a gate vector is needed in the signed residue solution.
At each gate the two vectors satisfy their respective rigidity
constraints and the bridge equation. Adding the prescribed
multiple of the homogeneous flow preserves these equations and
ensures the guard.

After the bridge shift of Section~\ref{sec:matching-equations},
the adjacent indices in the residue solutions differ by a multiple
of $D$. Include the bridge guards and all the preceding lower
bounds in the respective thresholds $\ell_i$.
Lemma~\ref{lem:match-indices} gives one multiplier per local
problem, matching the indices while meeting all thresholds.
By the choice of $A$ the resulting exposed indices are at most
$AY$, whereas the unfixed reference indices exceed $AY$.
Thus on each capped arithmetic interval the matched index lies
between the chosen least term and the reference index. On a
diagonal strip common translation preserves the axial count.
The congruences are needed only for the initial residue solutions.

Use the weight tests of Appendix~\ref{sec:two-weights} and
Lemma~\ref{lem:cap71} at independent ends. For each complete pumping
interval, $M$ was chosen to dominate the uniform bound on $T/Z$
in Appendix~\ref{sec:sched-growth-details}. Thus $Z\le T\le MZ$. Lift
through every prefix or reversed suffix using the full coefficient
vector at the computed input. This yields a run with all required
edge counts, rigidity constraints and bridge guards.

In each part of dimension at most two shorten the path between
the resulting fixed endpoints by Lemma~\ref{lem:point-two},
keeping all required marks in the controls and retaining the
guarded copies of the optional cycles introduced in
Appendix~\ref{sec:sched-access-details}. Only then expand each
copy to its native word. Its effect preserves the readings fixed
at the loop root, although they may vary inside the expanded word.

\paragraph*{Children and lifting.}
For each unresolved interval discard the temporary linear
reductions and undo the preparations at untouched ends.
Retain the hybrid sets or diagonal strips at affected cuts,
all encoded values, fixed configurations and the lifts through
consumed portions. Until a shared ray index is fixed, retain its
equation, including any shift of origin, even between adjacent
lines of the same direction. In particular, neither side of an
unfixed index can be solved independently of the other.

Only cuts at fixed configurations separate children. The
reference traversal is finite and we cut it in order. Within
each interval the temporary tests terminate by
Appendix~\ref{sec:one71}, and we stop at the first retained
change. This gives finitely many children. The reference restricts
to a solution of each child. Conversely, any solution of a child
respects the retained matching equations and lifts through its
consumed portions. Concatenating these lifts with the runs already
constructed at the fixed cuts gives a solution of the parent.
If there are no children, the constructed runs alone suffice.

\paragraph*{Strict decrease of $(r,\beta_{\rm end})$.}
Consider a transition to a child, evaluating the boundary terms
after undoing all unretained preparations.
Identify each surviving three-dimensional segment by its original
segment. Scans remove prefixes or suffixes, retaining a single
interval of visits, possibly with partial visits at the ends.
No operation creates a three-dimensional segment. A restriction
by dual vectors acts on whole surviving intervals and removes
at least one such segment, as proved above. A meeting or exhaustion
in a three-dimensional segment also removes it. Passing to one
side of a fixed cut can only discard further segments.
It remains to consider a transition with $r$ unchanged.

At each oriented end follow the two-dimensional gates to the
next surviving three-dimensional segment, shared endpoint or
independent endpoint. There is at most one intervening plane,
since two planes joined by such a gate have equal direction
and are merged. Only an available access word counts as access,
even if a complete pumping interval has been found.

Access cannot be lost at an unchanged root. The bridge
equations at a two-dimensional gate fix the values outside its
support. On a ray the origin fixes them and shifting along the
ray preserves them. Trimming at the opposite end retains the SCC
and all its internal edges at the root, even in a partial visit,
until the cuts meet. At a two-dimensional gate a nonempty scan
with the segment surviving inserts exactly the plane spanned by
its cone and leaves access on the three-dimensional side.
It changes $\eta_e$ from one to zero. Extending an incident
plane in the same direction preserves its other root and access
there, so $\sigma_e$ cannot increase. In particular, if two
surviving three-dimensional segments were joined through this gate, they remain joined through
two-dimensional gates. This accounts for all changes between such
segments.

For the other ends we check the remaining operations in
Appendix~\ref{sec:sched-access-details}.
\begin{enumerate}[nosep]
\item At a shared end of a plane without access a proper rank-one
scan removes a line prefix and leaves access, giving $4\to2$.
If the scan exhausts the plane, its line lies in the next
three-dimensional direction space since the gate had rank two.
Keep the terminal index of the strip with the guarded shift at
the new root. This gives $4\to3$ or $4\to2$. If the index is fixed,
keep the singleton there and the opposite slice of the strip with
its cap, giving $4\to0$.
\item At a shared end on the three-dimensional segment without
access the rank-one scan creates a plane supported by the ray. In rank two, if the scan stops
without a complete pumping interval, retain a diagonal strip up to the
first increasing cycle or the opposite cut. A positive cycle there gives direct access. In
the two-step case the optional loop gives access on the new plane
at the ray. Whenever a plane is created, its gate to the
surviving segment has access on both sides. This gives $3\to2$
without increasing $\eta_e$. Reaching the opposite cut instead
removes the segment.
\item Fixing the outer ray index changes one of $4,3,2$
to $1$ or $0$. Consume a plane from an independent endpoint
by one weighted transfer, giving $1\to0$. At an independent end
on the three-dimensional segment an advance is temporary unless
the segment is removed.
\end{enumerate}
These operations cannot introduce an unprepared two-dimensional
gate. At a shared end with access the scan stops at its root,
so there is no transition back from $2$ to $3$ or $4$.
An independent inlet remains independent. In particular a fixed
cut farther along a string of ray equations leaves the incident
index shared until that index itself is fixed.

Thus no retained change increases any end contribution while $r$
is unchanged. Every retained boundary change strictly decreases
at least one of them. Without such a change, a cut either
decreases $r$ on the chosen branch or leaves the same coupled
sequences to be processed within this step. The remaining
preparations are temporary. The positivity test then finishes
the interval or decreases $r$. Hence every transition to a child
strictly decreases $(r,\beta_{\rm end})$ in lexicographic order.
\end{proof}

\Needspace{6\baselineskip}
\subsection{Bounds for one recursive step}\label{sec:sched-growth-details}

We prove the estimates for the construction of
Lemma~\ref{lem:sched-step}. We first count the local problems
on a branch up to the current step. This count is independent of
the scale and of the number of subsequent calls. We then choose
the parameters for this step and bound the work needed to lift
its solution.

\subsubsection{Counting the local problems}
We must count the rates entering the modulus and the indices
used to choose the scale. Before choosing the scale, retain
the fixed configurations supplied
by the bridge calculation and the bounded alternatives in
Section~\ref{sec:matching-chain}. Treat intervals separated by
these configurations independently. Within each interval perform
the following operations.
\begin{enumerate}[nosep]
\item In a three-dimensional segment already restricted by dual
vectors keep its division into constant intervals. Set aside both
end intervals and apply Lemma~\ref{lem:positive-decomposition} to
the intervening string. Fix both ends of the links selected for
bounded cuts. Contract each maximal positive chain and retain the
remaining links individually.
\item Outside the coupled sequences and positive chains, transfer
a plane from an independent endpoint by Appendix~\ref{transfer66}.
With two independent endpoints intersect the endpoint sets by a
dominated solution. With two ray endpoints use the rates or the
bounded cut of Lemma~\ref{lem:tworay71}, retaining the two
one-ended arithmetic intervals in the latter case. A line uses
common translation and a residue solution without marks, or a
point-to-ray extraction at a fixed end. Keep each diagonal strip
with its axial cap.
\end{enumerate}
Retain the new bounded cuts as well. A \emph{connected problem}
is now one interval between consecutive fixed configurations,
allowing the original exterior ends. Count each coupled sequence,
contracted positive chain, individual relation between two rays
(including a diagonal strip) and one-ended arithmetic interval once.
Record the reference index at each exposed ray endpoint, including
singletons. For each contracted chain record both end indices,
even at an end already fixed by a neighbouring link, and the
minimum over the chain. Denote the number of recorded
numbers by $N_{\rm gap}$.

\Needspace{5\baselineskip}
\begin{lemma}[Number of local problems]\label{lem:sched-count}
Let $N\ge2$ bound the native SCC sizes, simple cycle effects and
local scheme lengths in the restricted three-dimensional segments.
There is an absolute $c$ such that
in each connected problem the number $l$ of local problems and
$N_{\rm gap}$ satisfy
\[
      l\le N^c(m+1)^2,\qquad N_{\rm gap}\le3l .
\]
\end{lemma}
\begin{proof}[Proof of Lemma~\ref{lem:sched-count}]
A connected problem meets at most one string between fixed cuts
of any one restricted three-dimensional segment, by contiguity.
Let $e$ count the links retained individually between its two end
intervals. Then $e\le N^{O(1)}$ by Lemma~\ref{lem:positive-decomposition}.
The at most $e+2$ separate intervals leave at most $e+3$ maximal
positive chains. Cutting one separate interval at a fixed point
leaves at most two one-ended relations. A later cut can shorten
this string but cannot join it to another across a fixed point.

Only end intervals can merge with a plane from outside the
restricted segment. Indeed consecutive distinct mixed dual vectors in
reduced order define different planes in the common space,
and encoding a linear form never enlarges a gate. Keep all original internal
ray equations. Thus no merger inserts a foreign cycle into a
positive chain. If a later restriction acts on an incident plane,
each constant interval in the plane becomes a line. Distinct lines
at a bridge give a fixed pair by minors, and equal lines concatenate.
Hence at most one such line per restricted plane occurs in a
connected problem.

There are at most $m$ original segments of each kind. On any
finite branch prefix, a restriction removing $a\ge1$
three-dimensional segments acts on at most $a+1$ planes,
since planes are never consecutive in a coupled sequence.
The removed segments are distinct, so summing over restrictions
gives at most $2m$ such planes.

The other relations arise at the ends of surviving segments.
A retained boundary change in Section~\ref{sec:recursive-construction} adds
at most a constant number of relations. These comprise a consumed
prefix represented by a plane, a line or a strip, a possible
second plane in the two-step test and a bounded number of shifted
equalities at their ends. A scan through singletons retains just
its final inlet. With $r$ surviving three-dimensional segments
and no loss, the boundary sum $\beta_{\rm end}$ is initially at most
$10r$ and each
retained change decreases it by at least one. Thus all phases
without a loss account for at most $5m(m+1)$ changes in total.
At any of the at most $m$ losses there are at most $2m$ ends,
each allowing at most five decreases before the loss. The
same bounds apply to the history ending at the current step.
Consequently, for absolute constants $c_1,c_2$,
\[
    l\le c_1(m+1)^2+c_1m(1+N^{c_2}).
\]
Each local problem contributes at most two exposed indices
and one chain minimum. These estimates give both bounds.
\end{proof}

\subsubsection{Parameters fixed at the root}
Use the initial bound $H_{\rm init}$ of Lemma~\ref{lem:sched-gates}.
In particular $\log_2 H_{\rm init}\le 2^{O(t)}$. This covers the
initial graph after the bounded coordinates have been encoded
and adjacent segments with the same direction have been merged.

Each native SCC in a three-dimensional segment has size at most
$2^t$. The local graphs of Lemma~\ref{lem:sched-count} come from
these SCCs by deleting controls and encoding linear forms whose
increments on cycles have one sign. Applying
Lemma~\ref{lem:encoded-cones}(1) within each SCC at each encoding
preserves the bound $2^t$ on SCC sizes. Thus these sizes,
simple-cycle effect norms, short access lengths and scheme lengths
admit a common integer bound $2\le N\le(2^t)^{O(1)}$
by Lemma~\ref{gain66} and \cite[Theorem~3.4]{FYZ}.
This includes the two-edge representation of an optional cycle
by its drop and effect.

At the root fix an integer $t'=O(t)$ with
\[
 t'\ge 2t+1,\qquad 2^{t'}\ge\max\{N,\lceil\log_2 H_{\rm init}\rceil\}.
\]
Each coupled sequence has at most $2m+1\le t'$ segments. Its
three-dimensional segments together contain at most
$H_{\rm init}\le 2^{2^{t'}}$ SCCs, each of size at most $2^t$,
with at most $t$ distinct cycle cones by hypothesis~\textup{(c)}.
Thus Corollary~\ref{cor:flow-vass} applies with $t'$.
Its exponent $s_0=2^{p(t')}$ satisfies
$\log_2 s_0\le\PolyF{t}$ and $s_0\ge2^{t'}$.
In a plane each dynamic effect has norm at most $N^2$, so at most
$(1+2N^2)^4$ distinct effects require marks. These bounds are
independent of the number of dynamic SCCs.

Use the bounds $b=b_{\rm dir}$ and $X$ of
Section~\ref{sec:short-run-proof} for all current and retained data.
In particular the chosen integral bases and primitive gate generators
have norm at most $2^b$. We have $b_0,\log_2 X_0\le s_0$.
Neither a reference index nor an unknown cap enters these bounds.
A surviving three-dimensional segment retains a subinterval of
its original visits. The initial bounds still apply to its
native graphs, bridge effects and rigidity constraints.
The new encoded values belong only to lower-dimensional portions.

\Needspace{8\baselineskip}
\subsubsection{Proof of Lemma~\ref{lem:sched-growth}}
\schedGrowth*

\begin{proof}[\normalfont\bfseries Proof of Lemma~\ref{lem:sched-growth}]
\leavevmode\par\nobreak
\noindent
We first derive explicit bounds in $s_0,b,X$ for one step.
For a trial scale $Y\ge X$ call a bound affine if it is at most
$CY$, where $\log_2(2+C)\le\PolyF{s_0,b}$ independently of $Y$,
the reference indices and the caps. We may enlarge such factors
uniformly over the choices of indices to be fixed at values at
most $Y$. A product of at most $\PolyF{s_0,b}$ factors $C$ still has
logarithm at most $\PolyF{s_0,b}$. We apply this observation to
the factors alone, keeping a single factor $Y$. We use the
numerical estimates of Section~\ref{sec:main-preparation} with
their explicit parameters. We check their size assumptions along
finite branch prefixes below.

\paragraph*{Indices on chains and fixed ends.}
Allow any subset of the recorded numbers to be fixed at their
true values at most $Y$. In Corollary~\ref{cor:positive-chain}
take $B_{\rm ch}\ge N$ large enough that $B_{\rm ch}Y$ covers
the affine data of every link. Applying the corollary at this
scale absorbs the extra $B_{\rm ch}$ by increasing $c$ in both
$C_{\rm ch}=B_{\rm ch}^{N^c}$ and the threshold below.
A chain has at most $H_{\rm init}$ links, one per distinct
original constant interval. If $\min_i t_i\le Y$, then
\[
    \max_i t_i\le C_{\rm ch}(1+H_{\rm init})Y.
\]
If $\min_i t_i>B_{\rm ch}^cY$, choose the rates $h_i$ of the corollary
before the modulus, with $\max_i h_i\le C_{\rm ch}$.
For any prescribed upper bound $D_*$ and each $1\le D\le D_*$ the corollary gives simultaneous indices
$a_i\equiv t_i\bmod D$ for the entire chain. With any additional
common multiplier $k\in\NN$, all joints remain matched and
\[
    \max_i(a_i+kh_i)\le H_{\rm init}C_{\rm ch}D_*^cY+C_{\rm ch}k .
\]
The gap chosen below excludes intermediate minima.

With both ends fixed use point reachability. With one fixed
end of a single link in a direction plane, apply
Lemma~\ref{lem:compose-planes} from that configuration, reversing
if needed. Choose the interval containing the other reference
index. Its base is affine and its step is bounded independently
of $Y$. With one fixed end of a
strip orient it so the fixed index $u$ is first and write its
bases as $(b_1,b_2)$. For an output period the least opposite
index is $b_2+u-b_1$. For an input period it is
\[
   b_2+u-b_1-d\min\bigl\{K_{\rm ax},\lfloor(u-b_1)/d\rfloor\bigr\}.
\]
Indeed the common translation is $u-b_1$ in the first case
and $u-b_1-sd$ in the second. Thus the opposite indices form
a progression of step $d$ or a singleton, with first term
bounded by the two bases and the fixed index. At a fixed endpoint of a coupled
sequence take the independent point inlet. Include all new
interval bases in the estimates, also for singletons.

\paragraph*{Exterior rates before the modulus.}
The three-dimensional segments inherit the SCC and cycle cone
bounds on every subinterval. A plane is fully supported at its
two-dimensional gate. A rank-one scan from the other end removes
a line and keeps only the unexpanded remainder. Thus the static
SCCs that remain form a subsequence of the original ones.
In each plane mark these SCCs, both ends, at most two access
positions and one position per distinct dynamic effect.
All $S_{i,j}$ are empty, even when an edge lies on a unique cycle. Hence
$|M_i|\le H_{\rm init}+4+(1+2N^2)^4$.
By Lemma~\ref{lem:uniform-cut-support} each plane retains at most
$3|M_i|-2$ SCCs. Including the three-dimensional segments gives
\[
 g'\le H_{\rm init}+3t'\bigl(H_{\rm init}+4+(1+2N^2)^4\bigr),
 \qquad \log_2(2+g')\le\PolyF{s_0}.
\]

Fixed-dimensional minors, the transfer of Appendix~\ref{transfer66}
and the conversion of Lemma~\ref{lem:collinear-inlet} take fixed
powers of the local data for directions, periods and weights.
For a change of integral basis in $W^\perp$, let $B$ bound the norms of both bases.
Composing the right inverse for the old basis with the reading
map for the new one gives readings of norm at most $\PolyF{B}X$
by Lemma~\ref{lem:rigid-bases}. The new readings are
integral at the entrance by the reference run and hence at every
control by propagation. Neither readings nor bridge shifts enter
the choice of basis. At independent ends use the representatives
of Section~\ref{sec:independent-proof} in both systems, extending
by zeros on lifting. At shared ends keep the five generators or the
direct ray. At most four increases of pumping index add lists per
independent end. An unsuccessful point test discards its list.
By Appendix~\ref{sec:one71} and the minor bounds of
Lemma~\ref{lem:sched-gates}, the defining vectors, weights, direction
bases, gate and end generators and input rates of Lemma~\ref{lem:obs71}
have norm at most $2^\beta$ for some $b\le\beta\le s_0^{O(1)}(1+b)$
independent of the portions, modulus bound, reserves, upper multipliers
and scale.

Initial and dynamic SCCs have size at most $H_{\rm init}$ and $N$,
respectively. Only the exterior columns contribute to $r_0$,
at most $2(1+2^\beta)^5+5$ per end as in Section~\ref{sec:independent-proof}.
In Corollary~\ref{cor:flow-vass} we therefore have
\[
 \log_2\bigl((g'+r_0)F_{t'}\bigr)
 \le \log_2(g'+r_0)+s_0\max\{\log_2 H_{\rm init},\log_2 N,\beta\}
 \le s_0^{O(1)}(1+b).
\]
Thus $2^{s_0^{O(1)}(1+b)}$ bounds the dual vectors on the original
SCCs of the selected interval and the compressed flow, including
the cycle coefficient sum per retained SCC.
Let $a$ bound the total access length in any SCC and $U$ the local
update norm. Each end needs at most one short access word, so
$\log_2(1+aU)=O(\log_2(2+H_{\rm init}+N))$ by the local bounds.
Scaling by $1+aU$ in Appendix~\ref{sec:sched-outcome-details}
therefore preserves this estimate. The same holds for a shared rate obtained
from one coefficient or a sum of five products of coefficients
and input rates.

Lemma~\ref{lem:tworay71} bounds the individual rates. For a chain,
the preceding bounds and minors give
$\log_2 B_{\rm ch}\le s_0^{O(1)}(1+b)$, hence
$\log_2 C_{\rm ch}=N^c\log_2 B_{\rm ch}\le s_0^{O(1)}(1+b)$.
Only its two exterior rates enter $D$. Fix an integer $d_0\le\PolyF{s_0,b}$
so that $p_i,q_i\le2^{d_0}$, including the steps at one-ended
intervals. With $l\le l_*:=N^{c_l}(m+1)^2$ from
Lemma~\ref{lem:sched-count},
\[
 D\le D_*=2^{2l_*d_0},\qquad
 \log_2 D\le 2l_*d_0\le\PolyF{s_0,b}.
\]
This holds after simultaneous cuts since each local relation
leaves at most one relation per resulting interval. Use $D_*$
to choose the reserves and then the crossing constant in
Lemma~\ref{lem:obs71}. The strip residues, shortened walks and
initial transfer use $D\Delta$, but the growth batches use
$\Delta$, so the rates are independent of the actual $D$.

\paragraph*{Linear case at full support.}
Let $Y_0\ge Y$ include the independent preparations.
Appendix~\ref{sec:sched-outcome-details} and the preceding rate bounds
give a common structural factor $C$ such that $CY_0$ bounds
the initial indices, signed counts, Euler thresholds and lower
bounds $Z$ in absolute value. Recover original ray indices by
Lemma~\ref{lem:obs71} where needed. For a bridge of
Section~\ref{sec:matching-equations},
\[
 |\delta_i|\le\|\Vec{a}+\Eff(\pi)-\Vec{b}\|,\qquad
 r_i\le|\delta_i|+\|\Drop(\pi)\|+\|\Vec{a}\|.
\]
Indeed the reference meets the guard wherever $g_j=0$ and
$g_j\ge1$ elsewhere. Since $q_i\ge1$, enlarge $C$ to cover
$\ell_i$ and $|a_{i+1}-\delta_i|$ in units of $Y_0$. Then
$\sum_{i<l}|a_{i+1}-\delta_i-b_i|\le2l_*CY_0$, so
Lemma~\ref{lem:match-indices} gives
$\max_i k_i\le(2l_*+1)D_*CY_0$.

Applying these multipliers bounds the matched indices, all
period counts and the inputs of Lemma~\ref{lem:obs71} by
$2^{\PolyF{s_0,b}}Y_0$. At an ordinary endpoint the coefficient
sum is at most four times its norm. At a complete pumping interval
use the four signed counts plus the rate increments. This bound
excludes the new hybrid or strip error and the upper multiplier.
Earlier strip bases are included in $X$.

\paragraph*{Uniformity over independent endpoints.}
The bounds apply even when the ends lie in different coupled
sequences. Without a coupled sequence insert the bridge strips
of Section~\ref{sec:all-ray-matching}. This at most doubles $l$,
with at most two additional singletons for fixed exterior indices.
Use Lemma~\ref{lem:match-restricted} with
$\bar N=\max\{N,2\lceil l_*\rceil+2\}$ and scale $BY$, choosing
$B$ to cover $\bar N,H_{\rm init}$, the structural data and all
affine factors on the links and strips. By Lemma~\ref{lem:sched-count}
and $m,N\le s_0$, the resulting bound $B^{\bar N^c+1}Y$ satisfies
$(\bar N^c+1)\log_2 B\le\PolyF{s_0,b}$.

For independent endpoints still to be prepared, sum
$|\Supp K|-\iota(\mathcal X)$ over the at most two such endpoints,
taking $K$ in their respective three-dimensional segments.
The sum is at most eight. Exhaustion or a meeting ends this
preparation. Otherwise each advance decreases the sum, except
for successive singleton transfers within a point scan.
Use the induction of Appendix~\ref{sec:one71} with the preceding
matched positive-case bound as its base at sum zero.
An unsuccessful preparation or a restriction uses the genuine
sets or strips. It needs no bound on coefficients returned by
a subsequent child in order to choose the current parameters.

At local allowance $Y_0$ let $A_TY_0$ bound the sum of the four
designated coefficients at a proposed complete interval, using
the estimate at the smaller sum of missing coordinates. The new
linear data and $Z/Y_0$ have bounds independent of the proposed
$M$. Set $M=\max(1,\lceil A_T\rceil)$. In the linear case
$T\le A_TY_0\le MZ$ since $Z\ge Y_0$. The true hybrid base or
strip offset is used only upon abandoning this case, so its
error does not enter $A_T$.
An incomplete interval can enlarge the scale of the continuation.
Include this enlargement in the bound returned to the preceding
endpoint, after discarding the proposed upper bound.

For a single-cycle or point transfer let $A_+Y_0$ bound the
returned endpoint norm at the larger pumping index, independently
of the cap being tested. For the transferred list apply
Lemma~\ref{lem:cap71} with factor $A_+$. For the preceding endpoint
Lemma~\ref{lem:lift-support} gives the factor $C(1+2A_+)$.
With either factor $A_{\rm test}$ a small cap increases the current
allowance by a factor at most $1+4\|Q\|W_0 A_{\rm test}$,
where $Q$ and $W_0=\max(1,\|\Vec{\omega}\|)$ refer to the list
being tested and the allowance covers its base. If the first test
enlarges the scale, use that scale for the return estimate.

Freezing restricted periods of the transferred list preserves the
support increase whenever the new cycle period or a new free
period survives. Otherwise the point transfer gives a singleton.
The initial weight constraints are handled separately below.
For a point scan
Lemma~\ref{lem:full-support-pumping} gives
$L=3+N_0\lceil\log_2(2+M)\rceil$ with $N_0\le s_0^{c_0}$ for a
fixed $c_0$. For a common per-transfer factor $F_{\rm pt}\ge2$
this gives
\[
  \log_2(F_{\rm pt}^{2L+2})\le
  \bigl(8+2s_0^{c_0}\lceil\log_2(2+M)\rceil\bigr)\log_2 F_{\rm pt}.
\]
The next singleton inherits no periods or weights, so the same
factor applies at every transfer with the new allowance as unit.
In projection $L\le s_0^{O(1)}(1+b)(1+\log_2(2+hM))$ for
inlet stride $h$ and the transverse cost has logarithm
$O((L+1)\log B_*)$ by Appendix~\ref{sec:purchase70}.
Thus each increase bounds the logarithms of the new factors
by fixed polynomials in the preceding logarithms,
as in~\eqref{eq:prep-costs}. For the at most two
initial weight constraints apply the outer induction of
Appendix~\ref{sec:two-weights}. Its small-cap branch repeats the
estimate with one fewer untested constraint. Both inductions
have bounded depth. These calculations bound all unit costs,
including the retained errors, by $2^{\PolyF{s_0,b}}$.

\paragraph*{Choosing the scale and preparing the endpoints.}
Choose an integer $A>1$ strictly above all preceding factors,
including $C_{\rm ch}(1+H_{\rm init})$, $B_{\rm ch}^c$ for the chain test,
all singleton and marked-word thresholds, the bounds on indices
fixed before the gap, and the bounds on
the endpoints and coefficients in the linear case, in units of $Y$.
Also take $A>1+C_\delta$ for the bound $|\delta_i|\le C_\delta Y$
above, absorbing the uniform factor for $Y_0/Y$.
We can choose $\log_2 A\le\PolyF{s_0,b}$. In each connected
problem the $N_{\rm gap}+1$ intervals $(A^h X,A^{h+1}X]$,
$0\le h\le N_{\rm gap}$, are disjoint. Choose one containing
none of the $N_{\rm gap}$ recorded numbers and set $Y=A^h X$.
By Lemma~\ref{lem:sched-count},
\[
  \log_2 Y-\log_2 X\le N_{\rm gap}\log_2 A\le\PolyF{s_0,b}.
\]
Across a bridge an index at most $Y$ bounds the other by
$(1+C_\delta)Y<AY$, hence by $Y$.
Fix all small indices and chains with small minimum simultaneously.
A small end forces a small minimum, which bounds both recorded ends
below $AY$, hence by $Y$. Only the ends are shared.
Any singleton forced by a fixed end of a link or strip also lies
below $AY$ by the slice estimate and was already fixed.
These cuts require no recursion.
Every remaining chain has minimum greater than $AY$ and hence
greater than $B_{\rm ch}^cY$. All resulting intervals inherit
the same scale. Solve intervals without a coupled sequence
at once. In each other interval keep the first retained boundary
change or restriction of Appendix~\ref{sec:sched-outcome-details} before
recursing. For disjoint intervals add lengths and take maxima
of the parameters $b$ and $X$.

Only now conditionally drop the weight constraints and prepare
the independent ends, obtaining allowance $Y_0$. Choose pumping
intervals in projection at shared ends last, with $C_{\rm reg}Y_0$
bounding all their four-column totals simultaneously.
Choose $M_{\rm sh}=\lceil C_{\rm reg}\rceil$ and
$Z_i=\lceil C_{0,i}(1+Y_0)\rceil$ with $C_{0,i}\ge1$
from the crossing estimate. The preceding induction included
$C_{\rm reg}Y_0/Y$ in the bound for $A$ in every positive case.
If a required pumping interval at a shared endpoint cannot be
completed, undo the temporary reductions and use the corresponding
case of Appendix~\ref{sec:sched-access-details}.
In the positive case we have
$Z_i\le T_i\le C_{\rm reg}Y_0\le M_{\rm sh}Z_i$ for each such interval.
Fix the actual modulus after choosing all positive flows and
rates. Unfixed exposed ray indices exceed $AY$ in the reference
run and are at most $AY$ after matching. Thus the cap check in
Appendix~\ref{sec:sched-outcome-details} applies.
Recompute the gap only in a child after removing a three-dimensional
segment or retaining a strict decrease of $\beta_{\rm end}$.
Keep the affected hybrid sets or strips and discard the temporary
reductions. No pumping interval is tested against a later allowance.

\paragraph*{Encoding linear forms and passing bounds to a child.}
Minors give affine bounds on the vertices of $A_q\cap\QQ_{\ge0}^4$
and the guarded bridge polyhedra, hence on the errors from their
recession cones (Appendix~\ref{sec:sched-access-details}).
For each of at most $2m+1$ segments $S$, $\|V_S\|\le 2^\beta$ and
$\|A_S\|\le 2^{O(1+\beta)}$ by minors, since $\det(V_S^\top V_S)\ge1$.
Bridges and residual simple paths have affine total variation,
including one extra path per split visit.
Lemma~\ref{lem:dual-restriction} thus bounds all absolute dual values
and the total charge affinely. Freeze exterior columns of positive
charge at their true counts. By integrality the counts sum to at
most the charge, keeping the base affine.

Let $v$ count visits and $Q$ bound total charge. A structural $L_0\ge1$
bounds the control and edge counts and update norms per visit, including
static SCCs. In each visit with dual vector $\Vec{p}$ encode
$h=\Inner{\Vec{p},\Vec{x}}$ in the control states.
The costs $\Inner{\Vec{p},\Vec{u}}$ have nonnegative cycle sums.
For a shortest-path potential $\phi$ put $\widetilde h=h-\phi(q)$.
On $(q,\Vec{u},q')$ we have
\[
 \widetilde h'-\widetilde h
   =\Inner{\Vec{p},\Vec{u}}+\phi(q)-\phi(q')\in\NN.
\]
Since potentials telescope, at most $Q$ edge occurrences
on erased cycles have positive adjusted cost. Residual paths add
at most $vL_0$. For nonpositive cycle effects on coordinate $j$,
use $-x_j$ instead. Final nonnegativity bounds the cycle charge by
the entrance value plus simple-path and bridge variation, including
the stopping edge on the one-sided subgraphs of Appendix~\ref{sec:front71}.

Put $z=Q+vL_0$. Removing edges of positive adjusted cost leaves
at most $v+z$ subpaths, including isolated vertices. On each,
$\widetilde h$ is constant, so each control $q$ determines a unique
copy with $h=\widetilde h+\phi(q)$. Even after the rigid checks each
subpath meets at most $L_0$ SCCs. Thus the new visit count $v'$
and fixed variation $V'$ satisfy
\[
  v'\le L_0(v+z),\qquad
  V'\le V+4L_0(v'+z),
\]
where $V$ includes the old bridges and any stopping edges.
The fixed length increases by at most $v'+z$. Count any split
at a cut before applying these estimates. The new local size is
structurally bounded by the SCC sizes and the norms of the old
and new defining vectors. The \hyperref[par:bridge-estimate]{bridge
estimate} in Section~\ref{sec:compose-planes} lets us use $v'+V'$
in place of the graph size in Lemma~\ref{band66}. This sum is
affine in $Y$, and the period bound is independent of it.
Simple paths and the chosen schemes add
at most $L_0^{O(1)}v'$ slots and variation.

Corollary~\ref{cor:flow-vass}(2) bounds the dual vectors
by $2^{s_0^{O(1)}(1+b)}$. Each end retains a bounded number of
successive conversions of direction data. Basis changes use minors
of order at most four. A strip uses the largest local step
(Theorem~\ref{thm:chain70}), and consecutive singleton transfers pass
no period forward. Thus the same bound covers all retained direction
data after increasing the exponent of $s_0$. The reading, path and
encoding estimates give, for a uniform $C_*$,
\[
  b'\le s_0^c(1+b),\qquad X'\le C_*Y,\qquad
  \log_2 C_*+N_{\rm gap}\log_2 A\le\PolyF{s_0,b}.
\]
Taking maxima over the disjoint intervals and using
$Y\le A^{N_{\rm gap}}X$ gives the forward estimates.

\paragraph*{Returning endpoints and coefficients.}
Let $U_{\rm ret}$ bound the norms of all endpoints and coefficient vectors
and all ray indices of the child solutions, including the internal
indices of chains. Take $U_{\rm ret}=0$ if there are no children. Each fixed cut already costs at most $C_*Y$.
For a returned point $\Vec{x}$ of a hybrid set, a coefficient vector
representing it on nonzero periods has one-norm at most $\|\Vec{x}\|_1\le4\|\Vec{x}\|$.
Unused periods have count zero. For a returned vector on a ray,
its index is bounded by its norm because its direction is
nonzero and nonnegative. Thus the actual inputs to the lifts
are bounded even if there are repeated columns.

Appendix~\ref{transfer66} and Lemmas~\ref{lem:axial70}
and~\ref{lem:collinear-inlet} bound each recovered input and its
coefficient vector by a structural multiple of $Y+U_{\rm ret}$.
For a composed strip Theorem~\ref{thm:chain70} adds at most
$3L$ to the larger exterior index. Its $L$ is affine since the
construction on a ray has at most $H_{\rm init}$ original visits
and Lemma~\ref{lem:sched-boundary} treats the resulting line as a whole.
For a positive chain the simultaneous estimate above bounds the
internal indices. A chain retained inside a child already has its
indices in the child solution. A point scan fixes the intermediate
singletons within the factor $F_{\rm pt}^{2L+2}$ computed at
that scan. Every other successive lift at the same end belongs to
the bounded inductions on pumping indices and weight constraints.
For a shared endpoint keep the full returned index and for a cycle
transfer keep the full coefficient vector of Lemma~\ref{lem:lift-support},
including all additional copies. Lifts on disjoint intervals use
the maximum of their bounds. We obtain the uniform estimate
\[
             2^{\PolyF{s_0,b}}(Y+U_{\rm ret})
       \le   2^{\PolyF{s_0,b}}(X+U_{\rm ret}),
\]
where the polynomial on the right absorbs the factor $Y/X$.

\paragraph*{Number of children.}
Choose a fixed increasing polynomial $\Phi$ with nonnegative
integer coefficients large enough for all preceding factors,
including $2^b$, the forward and reverse estimates and the
counts of marked positions. Put
\[
  F=2^{\Phi(s_0,b)},\qquad P_0=FX,\qquad P_1=F(X+U_{\rm ret}).
\]
Only the cuts and traversals kept in the construction of the
witness are counted. The step starts with at most $X$ visits
and fixed edges of total length at most $X$. The encoding
estimate for $v'$ and $V'$ also applies when the resulting
interval is solved immediately. Thus each retained sequence
of visits, including its fixed paths, has size $P_0^{O(1)}$.
Indeed the visit count and fixed length have affine bounds,
and the size of each local graph is bounded by a fixed power
of $H_{\rm init}$ and $N$. A cut inside a visit splits it into
two copies with the same local bound. A marked word adds one
such split and one fixed path of polynomial length by
Lemma~\ref{lem:split-scheme}.

First cut at the prescribed bridges and joints and at the
bounded configurations of Lemma~\ref{lem:tworay71}. Each such
configuration splits one individual link at most once. Links
use disjoint intervals of visits, so there are $P_0^{O(1)}$
initial pieces. In each connected problem the simultaneous
cuts use at most $3l_*$ recorded numbers and can fix at most
$l_*$ chains, each with at most $H_{\rm init}$ links.
This introduces at most $O(1+l_*(1+H_{\rm init}))$ pieces
per problem, still polynomial in $P_0$.
A scan stops at the other cut or at the end of its segment.
The number of its singleton transfers is at most $2L+2$,
with $L\le\PolyF{s_0,b}$ by the choice of $M$ above. There
are at most eight support increases and at most two initial
weight tests along a retained preparation. After the cuts a
remaining interval retains at most one boundary change or one
restriction before the recursive calls. That restriction has
at most one constant interval per visit and the preceding
encoding bound controls any resulting cuts. These bounds give
$P_0^{O(1)}$ children in total and do not depend on any child
solution.

\paragraph*{Local length in native transitions.}
We count only the part supplied by this step. On a portion of
dimension at most two keep the selected endpoints and, when
required, the marked controls and the mandatory words in the
split segment. The graph sizes, norms of all rigidity constraints
and norms of the two endpoints are bounded by $P_1^{O(1)}$.
Lemma~\ref{lem:point-two} gives length $P_1^{O(1)}$ there. The
same argument applies separately between the restored indices
of a strip or chain. Retain each guarded loop for an optional
cycle as the two updates in Lemma~\ref{lem:sched-boundary}.
The two updates enforce the exact drop. Each use expands to a
native word of length at most $N$ restoring the readings at the
root. Count this word at the step that constructs the traversal,
even if the loop was introduced at an earlier step.

In a retained SCC of a positive flow, the Euler construction
in Appendix~\ref{sec:sched-outcome-details} has length at most
\[
       \|\Vec{f}\|_1+k\|\Vec{c}\|_1+ka ,
\]
where $k$ is the matched multiplier and $a$ bounds the total
length of the access words at the SCC. The signed counts
and the fixed paths give $\|\Vec{f}\|_1\le P_1^{O(1)}$.
Multiply the coefficient sum from Corollary~\ref{cor:flow-vass}(1)
by the maximum simple-cycle length and the access scaling factor
to obtain $\|\Vec{c}\|_1\le P_1^{O(1)}$. The same bound holds
for $a,k$. Omitted SCCs contribute only their simple paths.

For the prefixes and reversed suffixes of
Appendix~\ref{sec:one71}, a bounded prefix is shortened by
deleting repeated configurations. A simultaneous reserve from
a point has length at most a structural multiple of the fourth
power of its allowance by Theorem~\ref{thm:prefix71}. A
single-cycle transfer inserts at most the returned count of
copies of its short cycle. In a complete pumping interval
the fixed walks use the residue products of
Lemma~\ref{lem:full-support-pumping} or Lemma~\ref{lem:obs71}.
Their sizes are polynomial in the local graphs and the modulus
bounds. The growth and correcting counts are bounded by a
structural multiple of $1+T$, where $T$ is the sum on the
four designated columns. The extra ray translation changes
only the initial credit. Thus these portions have length
$P_1^{O(1)}$ as well. There are polynomially many portions by
the preceding count, and each expansion uses the corresponding
native word once per occurrence.

Child intervals occur in reference order and meet only at fixed
configurations. Lifting concatenates prefixes, traversals and
reversed suffixes in this order. Translation preserves the word,
and only local cycles and access words are repeated. Each child
traversal is therefore used at most once. Both local length and
child count are at most $P_1^{c'}$ for an absolute $c'$.

\paragraph*{Uniformity on finite branch prefixes.}
Fix $c,c',\Phi$ from the degrees in the local bounds. To justify
each use of Section~\ref{sec:main-preparation}, consider an arbitrary
prefix of completed steps. By Appendix~\ref{sec:sched-outcome-details},
at most $m$ steps decrease $r$ and at most $10r$ decrease
$\beta_{\rm end}$ at each fixed $r$. Including the next step gives
at most $J=1+m+5m(m+1)$ steps. Put
\[
 b^\circ=(1+s_0)(1+s_0^c)^J,\qquad
 x^\circ=s_0+J\Phi(s_0,b^\circ).
\]
Both are at most $2^{\PolyF{t}}$, since $\log_2 s_0\le\PolyF{t}$
and $m\le t$. Initially $b,\log_2 X\le s_0$. The forward bounds
on the first $j$ steps give at depth $j$
\[
  1+b\le(1+s_0)(1+s_0^c)^j,\qquad
  \log_2 X\le s_0+j\Phi(s_0,b^\circ).
\]
Thus the logarithms of the structural factors, moduli and upper
multipliers are at most $\PolyF{s_0,b^\circ}$, and those of their
products with $X$ at most $x^\circ+\PolyF{s_0,b^\circ}$. Both
bounds lie in $\sbound$, validating the hypotheses at the next
step and closing the induction. This choice of parameters is
independent of $U_{\rm ret}$. Only the reverse estimate assumes
solutions of the children.
\end{proof}